\documentclass[11pt,a4paper]{article}

\usepackage{jheppub}
\usepackage{pstricks,pst-node,pst-tree}

\usepackage{epic}
\usepackage{mathrsfs}
\usepackage[T1]{fontenc}
\usepackage[ansinew]{inputenc}
\usepackage[export]{adjustbox}
\usepackage[english]{babel}
\usepackage{array}
\usepackage{multirow}

\usepackage{float}
\usepackage[font={small}]{caption}
\usepackage{subcaption}

\usepackage{bbold}

\usepackage{tabularx}

\usepackage{xcolor}

\usepackage{physics}

\usepackage{cleveref}

\newcommand{\beq}{\begin{equation}}
\newcommand{\eeq}{\end{equation}}
\newcommand{\beqq}{\begin{equation*}}
\newcommand{\eeqq}{\end{equation*}}
\newcommand\beqa{\begin{eqnarray}}
\newcommand\eeqa{\end{eqnarray}}
\newcommand\beqaa{\begin{eqnarray*}}
\newcommand\eeqaa{\end{eqnarray*}}
\newcommand\bea{\begin{array}}
\newcommand\eea{\end{array}}
\def\({\left(}
\def\){\right)}
\def\[{\left[}
\def\]{\right]}

\def\<{\langle}
\def\>{\rangle}

\makeindex

\usepackage{tikz}
\usetikzlibrary{arrows}
\usetikzlibrary{arrows.meta}
\usetikzlibrary{decorations.pathmorphing}
\usetikzlibrary{decorations.pathreplacing,decorations.markings,decorations.pathmorphing}
\usetikzlibrary{calc}
\usetikzlibrary{shapes.misc}

\usepackage{slashed}

\title{Multi-detector event shapes from CFT correlators}

\renewcommand{\afterAffiliationSpace}{\vspace{0.5cm}}

\usepackage{fontawesome5}

\author{Carlos Bercini\textsuperscript{\faCrown},}
\emailAdd{carlosbercini@gmail.com}

\author{Vasco Gon\c{c}alves\textsuperscript{\faWineGlass},}
\emailAdd{vasco.dfg@gmail.com}

\author{Sebastian Harris\textsuperscript{\faPlusSquare},}
\emailAdd{sharris@phys.ethz.ch}

\author{Ricardo Rodrigues\textsuperscript{\faWineGlass},}
\emailAdd{rical.rodri@gmail.com}

\author{Eduardo Silva\textsuperscript{\faWineGlass},}
\emailAdd{up202106121@edu.fc.up.pt}

\author{Jo\~ao Vilas Boas\textsuperscript{\faChessQueen} \textsuperscript{\faWineGlass}}
\emailAdd{joaomiguelvb@gmail.com}

\affiliation{\textsuperscript{\faCrown} Department of Mathematics, King's College London, The Strand, London WC2R 2LS, UK}

\affiliation{\textsuperscript{\faWineGlass} Centro de F\'isica do Porto, Departamento de F\'isica e Astronomia, Faculdade de Ci\^encias da Universidade do Porto, Rua do Campo Alegre 687, 4169-007 Porto, Portugal}

\affiliation{\textsuperscript{\faPlusSquare} Institut f\"ur Theoretische Physik, ETH Z\"urich, CH-8093 Z\"urich, Switzerland}

\affiliation{\textsuperscript{\faChessQueen} School of Mathematical Sciences, Queen Mary University of London, Mile End Road, London, E1 4NS, United Kingdom}

\abstract{We extend the correlation-function approach to event shapes beyond two detectors.
For any number $k$ of scalar detectors in a conformal field theory, the event shape can be expressed in terms of the Mellin amplitude of the $(k+2)$-point correlator integrated against a universal kernel, which we determine explicitly. 
The kernel separates kinematics from dynamics and indicates where event shapes can become singular.
We also show that, alternatively, the event shape can be written as an integral of a $k$-fold discontinuity of the same correlator.
To demonstrate the general formalism, we compute the event shape of three scalar detectors in $\mathcal{N}=4$ SYM at both weak and strong coupling. 
At weak coupling, the Born term is localised on coplanar configurations and the one-loop correction diverges there, whereas at strong coupling the event shape is regular everywhere.
The non-Gaussianities of the two results differ already in the collinear limit, and they evolve in opposite directions as the angles between the detectors grow. Going beyond three detectors, at Born-level and one-loop we find recursion relations that write the $k$-scalar detector correlator as a simple integral of the $k-1$-scalar detector correlation function. Finally, we discuss the extension to detectors with spin.
As an example, we compute the event shape of one energy detector and two scalar detectors at strong coupling, and find that at leading order the energy detector is uncorrelated with the scalar ones.}

\begin{document}

\maketitle
\section{Introduction} \label{sec:intro}
Event shapes characterise the final state of a high-energy collision through the flow of quantum numbers, such as energy or charge, reaching detectors placed far away from the collision point. 
The best-known example is the energy--energy correlation, introduced in the early days of QCD \cite{Basham:1978bw,Basham:1978zq}, which measures how the energies deposited in two calorimeters are correlated as a function of the angle between them.
In recent years, energy correlators have become a meeting point of collider phenomenology and formal quantum field theory, see \cite{Moult:2025nhu} for a review.
On the one hand, they have been reformulated as jet-substructure observables \cite{Chen:2020vvp} and are now measured with high precision at the LHC \cite{Komiske:2022enw,CMS:2024mlf}. 
On the other hand, the calorimeters that define them have a clean field-theoretic description as light-ray operators, i.e.~integrals of local operators along null lines at future null infinity \cite{Sveshnikov:1995vi,Korchemsky:1999kt,Hofman:2008ar,Kravchuk:2018htv}.
Energy correlators are therefore well-defined observables in any quantum field theory, including conformal field theories (CFTs), which have no asymptotic particle states.
In the latter, conformal symmetry provides a high degree of computational control which enables detailed studies of energy correlations both at weak and at strong coupling \cite{Hofman:2008ar}.

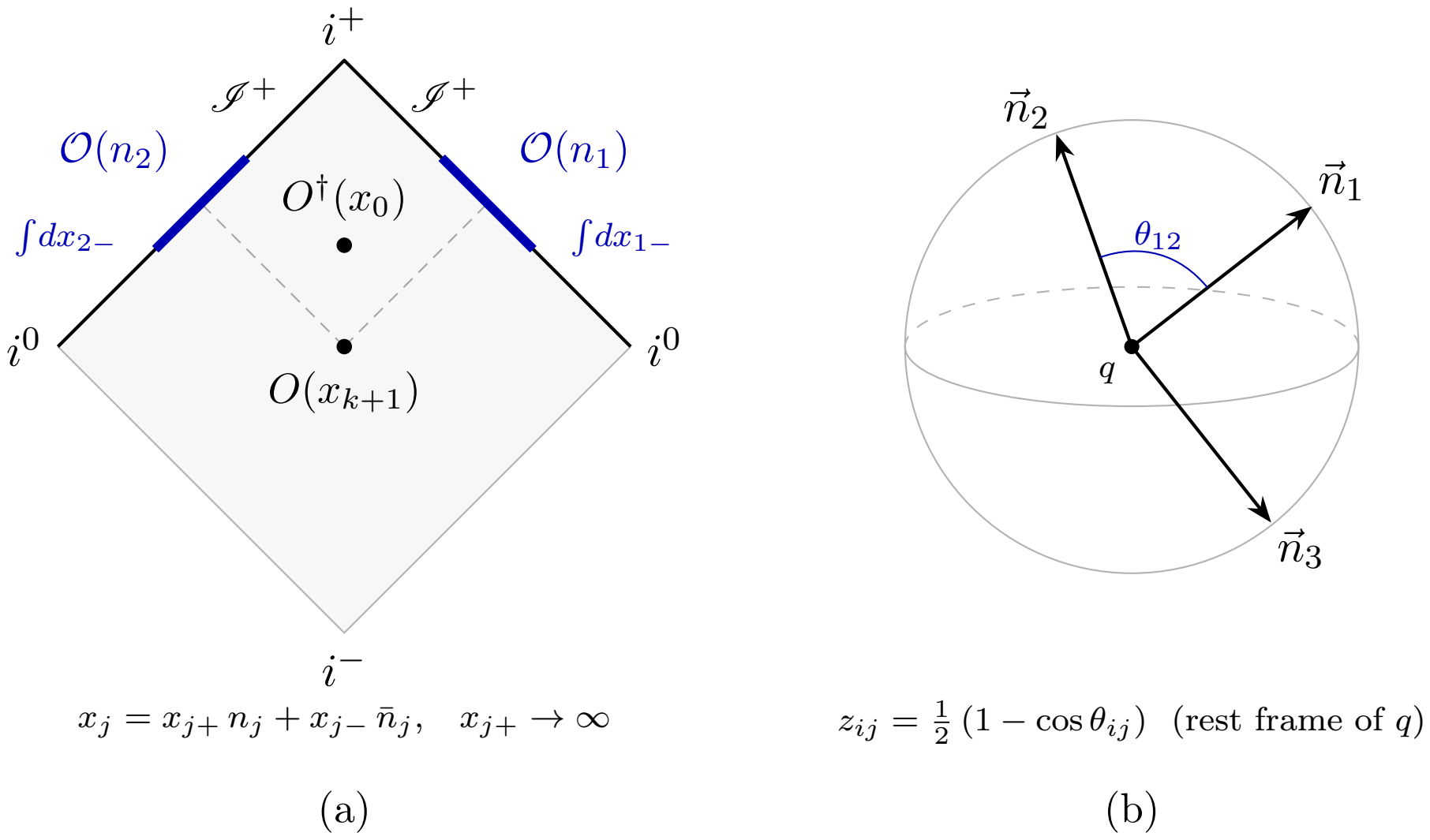
\begin{figure}[t]
    \centering
    \begin{tikzpicture}[scale=1.0,line join=round,
      >={Stealth[length=2.2mm]},
      det/.style={-{Stealth[length=2.2mm]},thick},
      ray/.style={line width=2.2pt,blue!70!black},
      null/.style={densely dashed,gray!70},
      pt/.style={circle,fill=black,inner sep=1.3pt}]
    \begin{scope}
      \coordinate (ip) at (0,2.4);  \coordinate (im) at (0,-2.4);
      \coordinate (iR) at (2.4,0);  \coordinate (iL) at (-2.4,0);
      \fill[gray!6] (ip) -- (iR) -- (im) -- (iL) -- cycle;
      \draw[gray!60] (iR) -- (im) -- (iL);
      \draw[thick] (iL) -- (ip) -- (iR);
      \node[above] at (ip) {$i^+$};
      \node[right] at (iR) {$i^0$}; \node[left] at (iL) {$i^0$};
      \node[below] at (im) {$i^-$};
      \node[font=\small] at ($(ip)!0.12!(iR)+(0.55,0)$) {$\mathscr I^+$};
      \node[font=\small] at ($(ip)!0.12!(iL)+(-0.55,0)$) {$\mathscr I^+$};
      \coordinate (xk) at (0,0); \coordinate (x0) at (0,0.85);
      \coordinate (a1) at ($(iR)!0.34!(ip)$); \coordinate (b1) at ($(iR)!0.66!(ip)$);
      \coordinate (a2) at ($(iL)!0.34!(ip)$); \coordinate (b2) at ($(iL)!0.66!(ip)$);
      \draw[null] (xk) -- ($(a1)!0.5!(b1)$);
      \draw[null] (xk) -- ($(a2)!0.5!(b2)$);
      \draw[ray] (a1) -- (b1); \draw[ray] (a2) -- (b2);
      \node[pt,label={[font=\small]below:$O(x_{k+1})$}] at (xk) {};
      \node[pt,label={[font=\small]above:$O^\dagger(x_0)$}] at (x0) {};
      \node[font=\small,blue!70!black,anchor=south west,inner sep=1pt] at ($(a1)!0.5!(b1)+(0.22,0.22)$) {$\mathcal{O}(n_1)$};
      \node[font=\small,blue!70!black,anchor=south east,inner sep=1pt] at ($(a2)!0.5!(b2)+(-0.22,0.22)$) {$\mathcal{O}(n_2)$};
      \node[font=\scriptsize,blue!70!black,anchor=south west,inner sep=1pt] at ($(a1)+(0.27,-0.10)$) {$\int\! dx_{1-}$};
      \node[font=\scriptsize,blue!70!black,anchor=south east,inner sep=1pt] at ($(a2)+(-0.27,-0.10)$) {$\int\! dx_{2-}$};
      \node[font=\scriptsize,align=center] at (0,-3.15) {$x_j=x_{j+}\,n_j+x_{j-}\,\bar n_j$,\quad $x_{j+}\to\infty$};
      \node[font=\small] at (0,-3.9) {(a)};
    \end{scope}

    \begin{scope}[shift={(6.6,0)}]
      \draw[gray!60] (0,0) circle (1.9);
      \draw[gray!60] (-1.9,0) arc (180:360:1.9 and 0.5);
      \draw[gray!60,dashed] (1.9,0) arc (0:180:1.9 and 0.5);
      \fill (0,0) circle (1.8pt);
      \node[font=\scriptsize,below left] at (0,0) {$q$};
      \coordinate (n1) at (1.12*1.35,1.12*1.05); \coordinate (n2) at (-1.15*0.55,1.15*1.55); \coordinate (n3) at (1.23*0.95,-1.23*1.2);
      \draw[det] (0,0) -- (n1) node[above right,inner sep=1pt] {$\vec n_1$};
      \draw[det] (0,0) -- (n2) node[above left,inner sep=1pt] {$\vec n_2$};
      \draw[det] (0,0) -- (n3) node[below right,inner sep=1pt] {$\vec n_3$};
      \draw[blue!70!black] ($(0,0)!0.42!(n1)$) to[bend right=35] node[above,font=\scriptsize,inner sep=1pt] {$\theta_{12}$} ($(0,0)!0.42!(n2)$);
      \node[font=\scriptsize,align=center] at (0,-3.15) {$z_{ij}=\tfrac12\,(1-\cos\theta_{ij})$ \ (rest frame of $q$)};
      \node[font=\small] at (0,-3.9) {(b)};
    \end{scope}
    \end{tikzpicture}
    \caption{(a) Penrose diagram of the configuration in~\eqref{eq: k-point scalar flow correlator from correlation function}. The operators at $x_{k+1}$ and $x_0$ create and absorb the state, and each detector $\mathcal{O}(n_j)$ is a light-ray operator on future null infinity $\mathscr I^+$: the operator at $x_j=x_{j+}n_j+x_{j-}\bar n_j$ is sent to $x_{j+}\to\infty$ and integrated over the retarded time $x_{j-}$. Only two detectors are drawn, and the dashed lines are the null rays that connect the source to them. (b) In momentum space, with the source at total momentum $q$, the detectors measure the flux along the directions $\vec n_j$ in the rest frame of $q$. The correlator depends on them only through the angles $\theta_{ij}$, i.e.~through the cross-ratios $z_{ij}$ of~\eqref{eq:zij}.}
    \label{fig:detectors}

\end{figure}

In particle physics, an event shape observable is a quantity that characterises the geometry of collision events.
The particular event shapes that we analyse in this work are expectation values of products of detectors in a state created by a local operator $O$ with momentum $q$,\footnote{We use the terms event shape and detector correlator interchangeably. Detectors built from scalar operators are also known as scalar flow operators~\cite{Belitsky:2013bja}.}
\begin{equation}\label{eq:intro-def}
    \langle \mathcal{D}_1(n_1)\cdots\mathcal{D}_k(n_k)\rangle_q
    =\frac{\displaystyle\int d^4x\;e^{iq\cdot x}\,\langle 0|\,O^\dagger(x)\,\mathcal{D}_1(n_1)\cdots\mathcal{D}_k(n_k)\,O(0)\,|0\rangle}
          {\displaystyle\int d^4x\;e^{iq\cdot x}\,\langle 0|\,O^\dagger(x)\,O(0)\,|0\rangle}\,.
\end{equation}
Each detector $\mathcal{D}_i(n_i)$ is obtained from a local operator by sending it to future null infinity along the null direction $n_i$ and integrating it over the retarded time, see figure~\ref{fig:detectors}.
In particular, integrating the stress tensor in this way leads to the energy detector $\mathcal{E}(n)$, integrating a conserved current leads to a detector that measures the flow of the corresponding charge, and other operators, such as scalar primaries, define a wider class of detectors \cite{Hofman:2008ar,Belitsky:2013bja,Kravchuk:2018htv,Korchemsky:2021okt,Caron-Huot:2022eqs}.
The matrix element in \eqref{eq:intro-def} is a Wightman function, and each detector is an integral of a local operator, so that an event shape with $k$ detectors is an integral transform of a correlation function of $k+2$ local operators.
In this paper we work in a CFT, where two simplifications occur.
Namely, conformal symmetry strongly constrains these correlation functions, and scale invariance implies that, up to a kinematical prefactor, the event shape \eqref{eq:intro-def} depends only on the angles between the detectors in the rest frame of the source.

There are two ways of computing event shapes. In the on-shell approach, which is the standard one in perturbative QCD, the state created by the source is expanded in asymptotic multi-particle states. The event shape becomes a weighted cross section, where squared amplitudes are integrated over phase space, with weights that implement the detectors. In the off-shell approach one never refers to asymptotic states and works directly with the correlation function \cite{Sveshnikov:1995vi,Korchemsky:1999kt,Belitsky:2001ij,Hofman:2008ar}.
In a CFT, this was turned into a practical method for two detectors in \cite{Belitsky:2013xxa,Belitsky:2013bja,Belitsky:2013ofa} (see \cite{Chicherin:2020azt} for QCD).
Starting from the Euclidean four-point function, the analytic continuation to the Wightman function, the detector limits and retarded-time integrals, and the Fourier transform to momentum space can all be performed in Mellin space \cite{Mack:2009mi}.
The event shape is then a convolution of the Mellin amplitude of the correlator, which carries all the dynamics, with a universal detector kernel that depends only on the quantum numbers of the operators involved.
Equivalently, it can also be expressed as an integral of a double discontinuity of the four-point function \cite{Belitsky:2013xxa,Henn:2019gkr,Georgoudis:2026vjm}.

The off-shell approach has several virtues.
It is manifestly free of infrared divergences, since real and virtual corrections are never separated, and it automatically produces the contact terms that event shapes develop at special configurations of the detectors.
It does not rely on perturbation theory, i.e.~whatever is known about the correlator, be it from Feynman diagrams, holography, integrability, supersymmetric localisation or the conformal bootstrap, is directly translated into knowledge of the event shape.
Moreover, it makes kinematic limits transparent. Indeed, for the energy--energy correlation, the small-angle limit is governed by the light-ray operator product expansion (OPE) \cite{Hofman:2008ar,Kologlu:2019mfz,Dixon:2019uzg}, and the back-to-back limit by the limit in which the four operators sit at the vertices of a null rectangle \cite{Korchemsky:2019nzm}.
In $\mathcal{N}=4$ super Yang--Mills theory (SYM), the energy--energy correlation is by now known analytically through next-to-next-to-leading order at weak coupling \cite{Belitsky:2013ofa,Henn:2019gkr} and, at strong coupling, together with its first stringy and quantum-gravity corrections \cite{Hofman:2008ar,Goncalves:2014ffa,Chen:2024iuv,Ren:2026zxs,Jackson:2026eml}.
It has been studied in states created by heavy and large-charge operators \cite{Chicherin:2023gxt,Grassi:2026tdb,Georgoudis:2026vjm}, and bounded at finite coupling by combining the conformal bootstrap with integrability and localisation \cite{Dempsey:2025yiv} (see also \cite{Mecaj:2025ecl,Chen:2026lic}).

Much less is known about event shapes with three or more detectors, even though this is where they start to carry shape information: the two-detector correlator is a function of a single angle, whereas the three-detector one depends on the size and on the shape of a triangle on the celestial sphere.
This makes them interesting for theory and for experiment alike.
They probe the iterated light-ray OPE and its expansion in celestial blocks \cite{Chang:2022ryc,Chen:2022jhb} and, for energy detectors, they obey an infinite hierarchy of positivity constraints \cite{Zhiboedov:2013opa,Belin:2026wkc,Ricci:2026kst}.
They also give access to new observables such as the non-Gaussianity of \cite{Chen:2022swd}, a ratio of three- and two-point correlators that isolates the intrinsically three-body part of the correlation and that has been extracted from LHC data.
On the computational side, the three-point energy correlator is known at leading order for generic angles in $\mathcal{N}=4$ SYM \cite{Yan:2022cye} and in QCD \cite{Yang:2022tgm,Yang:2024gcn}, its collinear and coplanar limits have been analysed in~\cite{Chen:2019bpb,Gong:2025jqi} and in \cite{Gao:2024wcg}, respectively, and higher-point correlators have been explored in the multi-collinear limit \cite{Chicherin:2024ifn,He:2024hbb,Volovich:2026pup}.
All of these results were obtained with on-shell methods.
At strong coupling, multi-point energy correlators are uniform at leading order, and their first stringy correction was derived in \cite{Hofman:2008ar} from shock-wave arguments in the bulk (see also \cite{Chang:2022ryc}), again without reference to a correlation function.
Whether the off-shell approach can be made to work beyond two detectors was raised as an open question in \cite{Yan:2022cye}.

The difficulty is easy to identify: $k$ detectors require a $(k+2)$-point function, and until recently neither the correlators nor the tools to process them were available for $k\geq3$.
This has changed.
In $\mathcal{N}=4$ SYM, correlation functions of half-BPS operators with more than four points have been constructed at weak coupling, at one loop for any number of points \cite{Drukker:2008pi} and at higher loops for five and six points \cite{Bargheer:2022sfd,Bercini:2024pya,Bargheer:2025uai,Bargheer:2025ybg}, and at strong coupling, in the supergravity approximation \cite{Goncalves:2019znr,Goncalves:2023oyx,Goncalves:2025jcg,Fernandes:2025eqe} and beyond \cite{VilasBoas:2025vvw}.
Many of these results are naturally formulated in terms of Mellin amplitudes \cite{Mack:2009mi,Penedones:2010ue,Fitzpatrick:2011ia}, which is precisely the language in which the detector transform is simplest.
That higher-point functions could be turned in this way into multi-point event shapes has been anticipated, for instance in \cite{Moult:2025nhu,Bargheer:2025uai}.

In this paper we extend the correlation-function approach beyond two detectors, in two steps.
First, we derive general formulas for an arbitrary number $k$ of scalar detectors in any CFT, and we then use them to compute event shapes with three detectors in $\mathcal{N}=4$ SYM.
The first step, in section~\ref{sec:formalism}, is purely kinematical.
Starting from the Mellin representation of the Euclidean $(k+2)$-point function, we perform the continuation to the Wightman function, take the detector limits and compute the integrals over the detector times for all $k$ detectors at once, obtaining three representations of the event shape, valid for any $k$.
In position space it is a Mellin integral in which every detector contributes a simple ratio of Gamma functions, eq.~\eqref{eq:Dkernel}.
Alternatively, it can be written as an integral over $k$ parameters of a $k$-fold discontinuity of the Euclidean correlator, eq.~\eqref{eq:Gdisc}, where every detector contributes one discontinuity in the channel that connects it to the source.
This generalises the double-discontinuity formula of \cite{Belitsky:2013xxa} and can be used when the Mellin amplitude is not known.
Finally, in momentum space we find
\begin{equation}\label{eq:intro-master}
    \langle \mathcal{O}_1(n_1)\cdots\mathcal{O}_k(n_k)\rangle_q
    =\frac{1}{\sigma_{\text{tot}}}\int[d\delta]\;\widetilde{M}(\delta_{ij})\,K(\delta_{ij},z_{ij})\prod_{1\le i<j\le k}\Gamma(\delta_{ij})\,z_{ij}^{-\delta_{ij}}\,.
\end{equation}
Here $\mathcal{O}_i(n_i)$ are the scalar detectors \eqref{eq:scalar detector covariant def}, $\widetilde{M}$ is the reduced Mellin amplitude of the $(k+2)$-point function, the integral runs over its independent Mellin variables $\delta_{ij}$, and $\sigma_{\text{tot}}$ is the denominator of \eqref{eq:intro-def}, corresponding to the total cross section.
The detector kernel $K$ is the product of a kinematical prefactor and a multi-variable hypergeometric function, which we determine in closed form for any $k$, eqs.~\eqref{eq:kernel_K}--\eqref{eq:def_K}. For $k=2$ it reduces to the kernel of \cite{Belitsky:2013xxa}.
Apart from the prefactor, the detector directions enter only through the cross-ratios $z_{ij}$ defined in eq.~\eqref{eq:zij}, one for each pair of detectors, which in the rest frame of the source depend only on the angle between detectors $i$ and $j$.

The kernel is universal: it depends on the theory only through the scaling dimensions of the operators.
Formula \eqref{eq:intro-master} thus separates kinematics from dynamics, and it allows us to characterise, in any CFT, the configurations at which a multi-detector event shape can be singular (section~\ref{sec:kin-general}).
When a subset of the detectors becomes collinear the kernel is regular, and singularities arise from the poles of the Mellin amplitude, with exponents controlled by the light-ray OPE \cite{Hofman:2008ar,Kologlu:2019mfz}.
The kernel itself can only be singular at what we call \emph{exclusive configurations}, where the momentum of the source can be shared among massless quanta moving exactly along the directions of some of the detectors.
For two detectors this is the back-to-back configuration.
For three detectors it is the configuration in which the three directions are coplanar and surround the source, the natural analogue of the back-to-back limit (see also \cite{Gao:2024wcg}), while for four or more detectors momentum balance can be satisfied in an open region of angles.

In the second step we apply this formalism to three detectors in $\mathcal{N}=4$ SYM, where the required five-point functions are available both at weak and at strong coupling.
We focus on scalar detectors built from the half-BPS operator $O_2$ in the $\mathbf{20'}$ representation of the $R$-symmetry group, the superconformal primary of the stress-tensor multiplet.
Energy detectors are of primary phenomenological interest, but correlation functions of several stress tensors involve a large number of tensor structures, and scalar detectors are the simplest setting in which to develop the multi-detector technology.
In $\mathcal{N}=4$ SYM they are more than a toy model.
For two detectors, superconformal Ward identities relate the scalar, charge and energy correlations to one another \cite{Belitsky:2013bja,Belitsky:2014zha,Korchemsky:2015ssa}, so that the scalar event shape determines the energy--energy correlation.
For three or more detectors this is no longer the case, because the correlator of the superconformal primaries does not fix all the components of the higher-point super-correlator and scalar and energy correlators become independent probes of the same dynamics.
While simplifying the kinematics, shifting the focus to scalar detectors introduces new dynamical subtleties:
scalar detectors do not measure a conserved charge, and thus their correlation functions are generically not guaranteed to be well defined, finite observables. 
In order to obtain a finite observable, suitable $R$-symmetry polarisation projections have to be performed.
These guarantee the absence of cross-talk between the detectors \cite{Belitsky:2013bja}. For $k$ scalar detectors in a state created by a half-BPS operator $O_p$, a non-trivial finite result only exists if $p\geq k$ (section~\ref{sec:cross-talk}), i.e.~if the source and sink are sufficiently heavy.

For three scalar detectors the simplest source is therefore $O_3$, and the relevant correlator is $\langle O_3O_2O_2O_2O_3\rangle$.
At weak coupling we evaluate the event shape at Born level and at one loop (section~\ref{sec:weak}).
At Born level the final state consists of three scalars, and the event shape is a contact term supported on coplanar configurations, eq.~\eqref{eq:OOO Born level expression through correlators rest frame}.
At one loop the five-point function is built from four-point box integrals \cite{Drukker:2008pi}, so that in position space the result is a sum of dilogarithms, each depending on a single pair of detectors.
The Fourier transform to momentum space nevertheless correlates all three directions, and the result, eq.~\eqref{eq:OOO 1 loop from correlators final expression}, is not a combination of two-detector event shapes. Instead, it is given by Clausen functions of the angles and of the area of the spherical triangle spanned by the detectors.
We verify this result in two independent ways: with the discontinuity formula (appendix~\ref{app:disc_one_loop}), and with a conventional computation in which the form factors of $O_3$ are squared and integrated over the three- and four-particle phase space (section~\ref{sec:triple detector correlators from amplitudes}).
The final expression shows that at one loop this event shape vanishes when the three detectors become collinear and diverges on the coplanar configurations that support the Born term, where it becomes a distribution whose contact term we determine (appendix~\ref{app:endPoints}).
At this order we were also able to go beyond three detectors through a recursion relation, which expresses the one-loop event shape of $k$ scalar detectors as an integral of the one with $k-1$ detectors (section~\ref{sec:multi-detectors-one-loop}).
At Born level, the event shape of $k$ scalar detectors can even be obtained in closed form (section~\ref{sec:multi-detectors-born}). It is the volume of the polytope of energies of $k$ free massless scalars, moving along the detector directions, that is allowed by momentum conservation. Unlike for two and three detectors, from four detectors on it is no longer a contact term. For four detectors it is inversely proportional to the volume of the tetrahedron spanned by the detector directions and is non-zero in an open region of angles, while for $k\geq5$ it is a piecewise rational function of the detector directions that becomes smoother as $k$ grows.

At strong coupling we use the supergravity five-point functions $\langle O_pO_2O_2O_2O_p\rangle$ of \cite{Goncalves:2023oyx} (section~\ref{sec:strong}).
Convergence of the Mellin integrals imposes a restriction on the polarisations, eq.~\eqref{eq:rholocus}, that goes beyond the absence of cross-talk.
The resulting event shape is, for any $p\geq3$, a quadratic polynomial in the cross-ratios $z_{ij}$, eq.~\eqref{eq:general_p_result}.
In contrast with weak coupling it is regular at all configurations of the detectors, including the coplanar ones, and in the limit of a heavy source, $p\to\infty$, its angular dependence is washed out, as expected for heavy states \cite{Chicherin:2023gxt}.

Since the three-detector event shape is now known in two opposite regimes, weak and strong coupling, we can compare how an intrinsically three-point observable behaves in each of them.
In section~\ref{sec:non-gaussianities}, we do this for the scalar analogue of the non-Gaussianity of ref.~\cite{Chen:2022swd}.

In the collinear limit the weak- and strong-coupling results for the source $O_3$ both reduce to simple functions of the shape of the triangle, but to different ones: the event shape vanishes linearly in the $z_{ij}$ at weak coupling and quadratically at strong coupling.
As the triangle grows, the non-Gaussianity becomes more pronounced at weak coupling and diverges on coplanar configurations, whereas at strong coupling it decreases and remains finite. Moreover, at strong coupling the angular dependence of the non-Gaussianity is washed out as $1/p^2$ when the source becomes heavy.

Finally, as a first step towards energy detectors, in section~\ref{sec: EOO strong coupling} we compute the correlator of one energy detector and two scalar detectors at strong coupling.
Here the state is created by $O_2$ rather than by $O_3$: the energy detector is an $R$-symmetry singlet, so that the absence of cross-talk constrains only the two scalar detectors and a source of weight two suffices.
The correlator that we need is then the five-point function of four $\mathbf{20'}$ operators and one stress tensor, which we extract from the supergravity six-point function of $\mathbf{20'}$ operators \cite{Goncalves:2025jcg} by means of a light-cone OPE (appendix~\ref{ap: Strong-coupling correlation functions with one spinning operator}), together with an analysis of the conformal tensor structures \cite{Costa:2011mg} that survive the detector limit (appendix~\ref{ap: Spinning detector correlators}).
The result is the product of the energy one-point function and the two-scalar event shape, eq.~\eqref{eq: EOO complete result}. At this order the energy detector is not correlated with the scalar ones, in agreement with the uniform distribution of energy at strong coupling \cite{Hofman:2008ar}.
Its dependence on the detector directions and on the polarisations is precisely the one required by the energy sum rule, which is a non-trivial check of the whole construction.

To the best of our knowledge, these are the first event shapes with more than two detectors to be obtained from correlation functions.
We expect the formalism to apply equally well to energy detectors at weak coupling, to higher loops and to stringy corrections, and to give a new handle on kinematic limits.
In particular, we anticipate the coplanar limit to be governed by a limit of the five-point function in which each detector becomes light-like separated from both the source and the sink, and to be accessible to the light-cone bootstrap of higher-point functions \cite{Bercini:2020msp,Antunes:2021kmm} in the same way as the back-to-back limit of two detectors \cite{Korchemsky:2019nzm}.
We come back to these directions in section~\ref{sec:discussion}.

The paper is organised as follows.
In section~\ref{sec:formalism} we define detectors and event shapes, derive the three representations of the $k$-detector correlator, and discuss its kinematics and singularities.
Section~\ref{sec:triple-scalar} is devoted to three scalar detectors in $\mathcal{N}=4$ SYM at weak and at strong coupling, and section~\ref{sec:non-gaussianities} to their non-Gaussianity.
In section~\ref{sec: EOO strong coupling} we compute the mixed energy--scalar correlator at strong coupling, and in section~\ref{sec:multi-detectors} we extend the Born-level and one-loop results to an arbitrary number of scalar detectors.
In section~\ref{sec:triple detector correlators from amplitudes} we recompute the weak-coupling results of section~\ref{sec:weak} with amplitudes.
Section~\ref{sec:discussion} contains our conclusions and a discussion of open directions.
The appendices contain the derivation of the detector kernel (appendix~\ref{app:multi-detector_derivation}), the discontinuity formula for two and three detectors and the one-loop computation from discontinuities (appendix~\ref{app:disc_two_three}), a discussion of the Mellin representation of two-loop five-point integrals (appendix~\ref{app:two-loop-mellin}), the contact terms at the end points (appendix~\ref{app:endPoints}), details on scalar--scalar detector correlations at strong coupling (appendix~\ref{app:scalar-scalar-strong}), the tensor structures in the detector limit (appendix~\ref{ap: Spinning detector correlators}), the five-point function with one stress tensor (appendix~\ref{ap: Strong-coupling correlation functions with one spinning operator}), and the form factors and phase-space integrals of the amplitude computation (appendices~\ref{app:amplitudes for triple detectors correlators at weak coupling} and \ref{app:phase space integrals}).

\section{Event shapes from CFT correlators} \label{sec:formalism}

    This section deals with universal, theory-independent, kinematical aspects of multi-detector correlations in CFTs.
    Section~\ref{sec:detectors} reviews the definition of detector operators and their normalised correlation functions.
    It is well known that these Lorentzian observables can be conveniently extracted from Euclidean correlation functions by going through Mellin space.
    This procedure is discussed in section~\ref{sec:analytic-continuation}.
    Section~\ref{sec:discontinuities} uses the Mellin-space expressions of section~\ref{sec:analytic-continuation} to express general position-space scalar detector event shapes in terms of nested discontinuities of local correlators.

    The relation between detector correlators and physical collider experiments is most transparent in momentum space.
    Section~\ref{sec:momentum space} derives a universal detector-kernel that provides a direct route to extract detector correlators from Mellin amplitudes by performing contour integrals over the Mellin variables. 
    Finally, section~\ref{sec:kin-general} qualitatively discusses the kinematics of momentum-space detector correlators, with a special focus on limits in which these observables can develop physical singularities. 

\subsection{Detectors and event-shape correlators} \label{sec:detectors}

    We start with the energy flow operator, which measures the integrated energy flux in the direction defined by a null vector $n$.
    In a CFT, this operator can be constructed in a covariant way\footnote{We work in four spacetime dimensions with mostly minus Minkowski metric $(+---)$.} by integrating the stress-energy tensor $T_{\mu\nu}$ over a null line \cite{Hofman:2008ar, Kravchuk:2018htv},
    \begin{align}\label{eq:energy flux operator covariant def}
        \mathcal{E}(n) = (n \cdot \bar{n}) \int_{-\infty}^{\infty} dx_{- }\lim_{x_+ \to \infty} x_{+}^2 \, T_{+ +}(x_+ n + x_- \bar{n}) \, ,
    \end{align}
    where $\bar{n}$ is an arbitrary null vector satisfying $n \cdot \bar{n} \neq 0$, and the light-cone coordinates are defined by
    \begin{align} \label{eq:lightcone coordinates covariant def}
        x_{+} = \frac{x \cdot \bar{n}}{n \cdot \bar{n}} \,\, , \quad x_{-} = \frac{x \cdot n}{n \cdot \bar{n}} \, ,
    \end{align}
    such that the detector coordinates can be decomposed as
    \begin{align} \label{eq:lightcone coordinates decomposition}
        x = x_+ \, n + x_{-} \, \bar{n} \, .
    \end{align}
    Moreover, we have used the notation $T_{+ +} = \bar{n}^\mu \bar{n}^\nu T_{\mu \nu}(x)/(n \cdot \bar{n})^2$ for the light-cone component of the stress-energy tensor.

    As explained in the Introduction, in this paper we mostly consider scalar detectors.
    The scalar flow operator (or scalar detector) is defined by integrating a scalar primary operator $O(x)$ of conformal dimension $\Delta$ along the same null contour.
    Throughout, we use $O$ for local scalar operators, including the source and sink, and $\mathcal{O}$ for their scalar flow operators,
    \begin{align} \label{eq:scalar detector covariant def}
        \mathcal{O}(n) = (n \cdot \bar{n}) \int_{-\infty}^{\infty} dx_{-} \lim_{x_+ \to \infty} x_{+}^\Delta \, O(x_{+} n + x_{-} \bar{n}) \, .
    \end{align}

    Scalar flow operators do not measure a conserved charge, and their correlation functions are not guaranteed to be finite.
    In the $\mathcal{N}=4$ SYM examples below, finiteness is ensured by restrictions on the $R$-symmetry polarisations of the detectors, which are discussed in sections~\ref{sec:cross-talk} and \ref{sec:strong}.
    We focus on the normalised correlators
    \begin{align} \label{eq: k-point scalar flow correlator from correlation function}
        &\langle \mathcal{O}(n_1) \dots \mathcal{O}(n_k) \rangle = \frac{\bra{0} O^{\dagger}(x_0) \mathcal{O}(n_1) \dots \mathcal{O}(n_k) O(x_{k+1}) \ket{0}}{\bra{0} O^{\dagger}(x_0) O(x_{k+1}) \ket{0}} \\      & =  \frac{\prod_{j=1}^k \left( (n_j \cdot \bar{n}_j)\int^{\infty}_{-\infty} dx_{j-} \, \underset{x_{j+} \rightarrow \infty}{\lim} x^{\Delta_j}_{j+}\right) \bra{0} O^{\dagger}(x_0) O(x_1) \dots O(x_k) O(x_{k+1}) \ket{0}}{\bra{0} O^{\dagger}(x_0) O(x_{k+1}) \ket{0}} \, , \nonumber
    \end{align}
    of $k$ scalar detectors. 
    Here, $\Delta_j$ is the scaling dimension of the local operator $O$ inserted at $x_j$.
    Moreover, the positions $x_j$ are related to the null-vectors $n_j$ as in eq.~\eqref{eq:lightcone coordinates decomposition}.

    The physical picture, shown in figure~\ref{fig:detectors}(a), is that the operators at $x_{k+1}$ and $x_0$ create and absorb an excitation, and the detectors at the remaining points measure it. 
    Similarly, we can define correlators for spinning detectors simply by replacing $\mathcal{O}(n)$ with the corresponding detector operator $\mathcal{O}_J(n)$, defined as
    \begin{align}\label{eq: spinning detector definition}
        \mathcal{O}_J (n) = (n\cdot\bar n)\int_{-\infty}^{\infty}\! dx_- \lim_{x_+\to\infty} x_+^{\Delta-J}\, \frac{\bar n^{\mu_1}\cdots\bar n^{\mu_J}}{(n\cdot\bar n)^J}\, O_{\mu_1\ldots\mu_J}(x_+ n + x_-\bar n)\,.
    \end{align}
    For the particular case of $J=2$ we get the energy flux operator (\ref{eq:energy flux operator covariant def}) and the associated correlators. 

    The natural setting for comparison with collider observables is momentum space, where the source injects a specified total momentum $q$ and the detectors probe the angular distribution of the resulting state, see figure~\ref{fig:detectors}(b). 
    For scalar detectors, the momentum-space event shape~\eqref{eq:intro-def} reads
    \begin{equation}\label{eq:momentum event shape definition}
        \langle \mathcal{O}(n_1)\dots\mathcal{O}(n_k)\rangle_q=
        \frac{\displaystyle\int d^4x\,e^{iq\cdot x}
        \bra{0}O^\dagger(x)\mathcal{O}(n_1)\dots\mathcal{O}(n_k)O(0)\ket{0}}
        {\displaystyle\int d^4x\,e^{iq\cdot x}
        \bra{0}O^\dagger(x)O(0)\ket{0}} \, ,
    \end{equation}
    where, compared with eq.~\eqref{eq: k-point scalar flow correlator from correlation function}, translation invariance was used to place the source at $x_{k+1}=0$ and the sink at $x_0=x$.
    The denominator is the total cross section $\sigma_{\mathrm{tot}}$, which removes the arbitrary normalisation of the source.
    In the $\mathcal{N}=4$ SYM computation of section~\ref{sec:weak}, it is given by eq.~\eqref{eq:sigma_tot final expression}.

    Finally, let us point out that, throughout this work, we use normalised null-vectors
    \begin{equation} \label{eq:n's choice}
        n^\mu=(1,\vec n),\qquad
        \bar n^\mu=(1,-\vec n),\qquad
        |\vec{n}|^{\,2}=1,\qquad n\cdot\bar n=2 \, .
    \end{equation}
    As explained in section 4.1 of ref.~\cite{Belitsky:2013bja}, we are free to choose the time component of $n$ and $\bar{n}$ to be 1 since the expressions for the event shapes need to be homogeneous under independent rescalings of $n$ and $\bar{n}$. 
    With \eqref{eq:n's choice} the light-cone coordinates \eqref{eq:lightcone coordinates covariant def} become $x_\pm=\tfrac12(t\pm r)$, with $t=x^0$ and $r=|\vec x|$, so that $\tau\equiv t-r=2x_-$
    is the retarded time, and the scalar \eqref{eq:scalar detector covariant def} and energy flux \eqref{eq:energy flux operator covariant def} operators take the familiar form,
    \begin{align}
        \mathcal{O}(\vec n)&=\int_{-\infty}^{\infty}d\tau\,\lim_{r\to\infty}r^{\Delta}\,
        O(\tau+r,r\vec n)\,, \label{scalarDetec}\\
        \mathcal{E}(\vec n)&=\int_{-\infty}^{\infty}d\tau\,\lim_{r\to\infty}r^{2}\,
        n^iT^{0i}(\tau+r,r\vec n)\,.
    \end{align}
    In this form, the physical interpretation is clear: they measure a given flux through a sphere of radius $r\to\infty$ in the direction $\vec n$,
    integrated over the retarded time.

\subsection{Scalar flow correlations in Mellin space} \label{sec:analytic-continuation}

    Equation \eqref{eq: k-point scalar flow correlator from correlation function} defines a scalar detector correlator as a Wightman function of local operators, with the detector points sent to null infinity and integrated along a null direction.
    In this subsection, we show how to compute this observable starting from the Euclidean correlation function of the same operators.
    We work with the Mellin representation~\cite{Mack:2009mi,Penedones:2010ue} of the latter, which makes the coordinate dependence explicit and provides a convenient way to implement the required Wightman ordering and the subsequent detector integrations~\cite{Belitsky:2013bja, Belitsky:2013xxa}.
    We start by reviewing the Mellin representation of local correlators and their analytic continuation to Lorentzian signature.
    We then take the detector limits and perform the retarded-time integrations, obtaining the position-space event shape for a generic number of scalar detectors, eq.~\eqref{eq:Ggamma}.

    In principle, any Euclidean CFT correlator can directly be continued to Lorentzian signature in position space.
    However, performing such a continuation is a rather complex and subtle operation that requires a great amount of analytical control.
    As observed by Mack \cite{Mack:2009mi}, resorting to the Mellin representation of the correlation function circumvents these issues and allows us to efficiently perform analytic continuations of generic Euclidean correlators by deforming the squared distances $x_{ij}^2 = (x_i-x_j)^2$ to their Lorentzian analogues. 
    The Mellin representation for the correlation function of $n$ scalar primary operators $O_i$ of scaling dimensions $\Delta_i$ is
    \begin{align} \label{eq:scalar correlator Mellin def}
         \langle O_1(x_1)\dots O_n(x_n)\rangle = 
         \int [d\delta] \, M(\delta_{ij}) \hspace{-0.3 cm} \prod_{1 \le i < j \le n} \hspace{-0.2 cm} (x_{ij}^2)^{-\delta_{ij}}, 
    \end{align}
    where the Mellin variables $\delta_{ij}$ satisfy the standard constraints
    \begin{align}\label{eq:Mellin variables constraints}
        \sum_{i}\delta_{ij}=0, \quad \delta_{ii}=-\Delta_i \quad \text{and} \quad \delta_{ij} = \delta_{ji}.
    \end{align}
    These constraints give $n(n-3)/2$ independent Mellin variables, such that the integration measure is
    \begin{align} \label{eq:Mellin integration measure}
        [d \delta] = \prod_{a=1}^{n(n-3)/2} \frac{d\delta_a}{2\pi i} \, .
    \end{align}
    Each integral runs along contours parallel to the imaginary axes and their real parts are chosen so that the contours separate the relevant pole families of the full Mellin integrand and the resulting residue expansions reproduce the OPE of the local correlator.

    This requirement typically restricts the allowed real parts of the contours to a window of finite width that separates sequences of left-going and right-going poles and it will be analysed case-by-case below. 
    When this window closes, the procedure has to be modified, for instance by analytically continuing the scaling dimensions of external operators and restoring their physical value only after the Mellin integrals are done, as we discuss in section~\ref{sec:strong}.

    Starting from the Mellin representation \eqref{eq:scalar correlator Mellin def}, it is straightforward to analytically continue the Euclidean correlation function to the Wightman function that appears in eq.~\eqref{eq: k-point scalar flow correlator from correlation function}.
    Indeed, we can obtain the latter by separating the operator insertions in Euclidean time by using different factors of $\epsilon > 0$ mimicking the ordering of operators in the Wightman function. 
    After that, one simply needs to Wick rotate and take the $\epsilon \to 0$ limit. 
    The desired ordering in the Wightman correlator~\eqref{eq: k-point scalar flow correlator from correlation function} is obtained by replacing
    \begin{align}\label{eq:euclidean_to_lorentzian}
        x_{ij}^2 \rightarrow \hat x_{ij}^2 = - x_{ij}^2 + i  \epsilon  x_{ij}^0\theta(j-i)\,,
    \end{align}
    where the theta function imposes the ordering of the operators.

    In order to perform the detector integrations, it is convenient to separate the universal Gamma-function factors from the Mellin amplitude $M$ in eq.~\eqref{eq:scalar correlator Mellin def}. 
    This defines the reduced Mellin amplitude
    \begin{align}
        \widetilde{M}(\delta_{ij}) = M(\delta_{ij}) \prod_{1 \le i < j \le n} \Gamma(\delta_{ij})^{-1}, 
        \label{eq:MellinToReduced}
    \end{align}
    which we use in our main formulas.

    We apply the Mellin representation to the local correlator with two source insertions and $k$ detector insertions. 
    We first compute the non-normalised position-space scalar flow correlation appearing in the numerator of \eqref{eq: k-point scalar flow correlator from correlation function}, which we denote by
    \begin{align} \label{eq:curly G def}
        \mathcal{G}(x_0,x_{k+1};n_i)\equiv\langle 0 | O^\dagger(x_0) \mathcal{O}_1(n_1) \dots \mathcal{O}_k(n_k) O(x_{k+1}) | 0 \rangle \, ,
    \end{align}
     and which can be written as the following integral transform of a Wightman function,
    \begin{align}
       \mathcal{G}(x_0,x_{k+1};n_i) = \prod\limits_{i=1}^k \left[(n_i \cdot \bar n_i)\int\limits_{-\infty}^\infty d x_{i-} \lim_{x_{i+} \rightarrow \infty} x_{i+}^{\Delta_i} \right]\langle 0 | O^\dagger(x_0)O_1(x_1) \dots O_k(x_k)O(x_{k+1}) | 0 \rangle .
    \end{align}
    Utilising the analytic continuation~\eqref{eq:euclidean_to_lorentzian}, the Wightman function reads
    \begin{align}\label{eq:Mellin_amplitude}
        \langle 0 | O^\dagger(x_0)O_1(x_1) \dots O_k(x_k)O(x_{k+1}) | 0 \rangle = \lim_{\epsilon \rightarrow 0}  \int  [d \delta]\,
        \widetilde{M}(\delta_{ij})\,
        \prod_{i<j} \Gamma(\delta_{ij}) \left( \hat{x}_{ij}^2 \right)^{-\delta_{ij}}.
    \end{align}

    The Mellin indices run from $0$ to $k+1$, with the end points $0$ and $k+1$ labelling the sink and source, respectively. 
    We take the detector limits at fixed retarded times, fixed source positions and distinct detector directions. 
    As in the two-detector case~\cite{Belitsky:2013xxa}, we assume that these limits and the subsequent retarded-time integrations can be performed before the Mellin integration.

    Every squared distance $\hat x_{ij}^2$ involving the position $x_{i}$ of the $i^{\text{th}}$ detector is, to leading order, proportional to $x_{i+}$.
    Combined, the factors of $\left( \hat{x}_{ij}^2 \right)^{-\delta_{ij}}$ in the product on the r.h.s.~of eq.~\eqref{eq:Mellin_amplitude} hence produce the $x_{i+}$-scaling
    \begin{equation}\label{eq:scaling_in_x+i}
            \prod_{j \neq i}  \left( \hat{x}_{ij}^2 \right)^{-\delta_{ij}} \sim x_{i+}^{-\sum_{j\neq i}\delta_{ij}} = x_{i+}^{-\Delta_i}.
    \end{equation}
    This relation ensures that the radial factors in the detector definitions cancel the dependence on the large detector coordinates in each Mellin monomial. 
    The $x_{i+} \rightarrow \infty$ detector limits can therefore be taken monomial by monomial. 
    To promote the relation \eqref{eq:scaling_in_x+i} to a precise equation, i.e.~to determine the appropriate coefficient in front of $x_{i+}^{-\Delta_i}$ on its r.h.s., we need to distinguish three different types of factors occurring in the product. 
    These different contributions, arising, respectively, from squared distances between two detectors, the sink to a detector, or the source to a detector, are collected in table \ref{tab:leading-separations} below.

    \begin{table}[htbp]
       \centering
        \setlength{\tabcolsep}{5pt}
        \setlength{\abovedisplayskip}{4pt}
        \setlength{\belowdisplayskip}{4pt}
        \renewcommand{\arraystretch}{1.3}
        \noindent
        \begin{tabular}{@{}>{\raggedright\arraybackslash}m{0.20\textwidth}m{\dimexpr0.80\textwidth-2\tabcolsep\relax}@{}}
        \hline
        \textbf{Pair} & \hspace{2.5em}\textbf{Leading squared separation} \\
        \hline
        Detector--detector\newline $0<i<j<k+1$ &
        {\begin{minipage}{\linewidth}
        \begin{flalign}\label{eq: replacements detector detector}
        &\hspace{2.5em}\hat{x}_{ij}^2=2x_{i+}x_{j+}(n_i\cdot n_j)+\dots &&
        \end{flalign}
        \end{minipage}}
        \\
        Sink--detector\newline $0<j<k+1$ &
        {\begin{minipage}{\linewidth}
        \begin{flalign}\label{eq:x0j}
        &\hspace{2.5em}\hat{x}_{0j}^2=-2x_{j+}\big[(n_j\cdot\bar n_j)x_{j-}-(n_j\cdot x_0)+\tfrac12 i\epsilon\big]+\dots &&
        \end{flalign}
        \end{minipage}}
        \\
        Source--detector\newline $0<j<k+1$ &
        {\begin{minipage}{\linewidth}
        \begin{flalign}\label{eq:xjk+1}
        &\hspace{2.5em}\hat{x}_{j\,k+1}^2=-2x_{j+}\big[(n_j\cdot\bar n_j)x_{j-}-(n_j\cdot x_{k+1})-\tfrac12 i\epsilon\big]+\dots &&
        \end{flalign}
        \end{minipage}}
        \\
        \hline
        \end{tabular}
        \caption{Leading contributions to the squared separations in the $x_{i+}\rightarrow \infty$ limit for detector--detector,
        sink--detector, and source--detector pairs.}
        \label{tab:leading-separations}
    \end{table}

    After changing variables to $t_j = x_{j-} \, (n_j \cdot \bar n_j)$, the position-space scalar flow correlation for a generic number of detectors can then be written as
    \begin{align}\label{eq:C_position_space}
        &\mathcal{G}(x_0,x_{k+1};n_i) = \lim_{\epsilon \rightarrow 0}  2^{- \sum\limits_{j=1}^{k} \Delta_j} \int  [d \delta] 
        \widetilde{M}(\delta_{ij}) \frac{\Gamma(\delta_{0 \,  k+1})}{(\hat x^2_{0 \, k+1})^{\delta_{0 \, k+1}}}  \prod_{0<i<j<k+1} \Gamma(\delta_{ij}) \left( \frac{n_i \cdot n_j}{2} \right)^{- \delta_{ij}}  \nonumber\\ 
        &\times \prod\limits_{j=1}^k \left[\Gamma(\delta_{0j})\Gamma(\delta_{j \, k+1})\int\limits_{-\infty}^\infty d t_j \left(n_j \cdot x_0 - t_j - \tfrac{1}{2} i \epsilon  \right)^{-\delta_{0j}}  \left(n_j \cdot x_{k+1} - t_j + \tfrac{1}{2} i \epsilon \right)^{-\delta_{j \, k+1}} \right].
    \end{align}

    As in the two-detector case~\cite{Belitsky:2013xxa}, convergence of the remaining integrals over the rescaled retarded times requires that
    \begin{align}\label{eq:t_j_constraint}
       a_j\equiv\delta_{0j}+\delta_{j\,k+1}-1 && \text{satisfies} && \mathrm{Re}(a_j) > 0\,,
    \end{align} 
    so that the integrand falls off faster than $1/|t_j|$ at large $|t_j|$.
    If this condition is fulfilled, the integrals over the $t_j$ variables can be evaluated using the identity
    \begin{align}
        \int_{-\infty}^\infty\frac{dt}{\big[n\cdot x_0-t-\tfrac{1}{2}i\epsilon\big]^{a}\big[t-n\cdot x_{k+1}-\tfrac{1}{2}i\epsilon\big]^{b}}=\frac{\Gamma(a+b-1)}{\Gamma(a)\Gamma(b)}\frac{2\pi i}{\big[n\cdot x_{0 \, k+1}-i\epsilon\big]^{a+b-1}},
    \label{eq:tint}
    \end{align}
    with $a = \delta_{0\,j}$ and $b = \delta_{j\, k+1}$. 
    In effect, each retarded time integral replaces the factors $\Gamma(\delta_{0j})\Gamma(\delta_{j\,k+1})$ in the second line of eq.~\eqref{eq:C_position_space} by a factor of $\Gamma(\delta_{0j}+\delta_{j\,k+1}-1)$ times a power of $(n_j\cdot x_{0\,k+1})$.
    Concretely, using the variable $x\equiv x_0-x_{k+1}$ for the source--sink separation and considering a common scaling dimension for the source and sink operators $\Delta_O\equiv\Delta_0=\Delta_{k+1}$, the non-normalised position-space scalar flow correlation can be expressed as
    \begin{equation}
        \mathcal G(x_0,x_{k+1};n_i)=\frac{(2\pi i)^k(-1)^{-\Delta_O}}{2^{\sum_j\Delta_j}}\;\frac{\big(x^2-i\epsilon x^0\big)^{\frac12\sum_j\Delta_j-\Delta_O}}{\prod_{j=1}^k\big(n_j\cdot x-i\epsilon\big)^{\Delta_j-1}}\;\mathcal G(\gamma_{ij})\,,
        \label{eq:Gfact}
    \end{equation}
    where the dynamical dependence enters through
    \begin{equation}
        \mathcal G(\gamma_{ij})=\int[d\delta]\,\widetilde M(\delta_{ij})\,\Gamma(\delta_{0\,k+1})\prod_{j=1}^k\Gamma(\delta_{0j}+\delta_{j\,k+1}-1)\prod_{0<i<j<k+1}\Gamma(\delta_{ij})\,\gamma_{ij}^{\,\delta_{ij}} \, .
    \label{eq:Ggamma}
    \end{equation}
    The arguments of the function $\mathcal{G}$ are the conformally invariant cross-ratios
    \begin{equation}
    \gamma_{ij}=\frac{2\,(n_i\cdot x-i\epsilon)(n_j\cdot x-i\epsilon)}{(x^2-i\epsilon x^0)\,(n_i\cdot n_j)} \quad \text{with} \quad 1 \leq i<j \leq k.
    \label{eq:gamma}
    \end{equation}
    These variables parametrise the angles between the detectors.

    The case of correlations between two detectors (i.e.\ $k=2$) involves only a single relative angle and thus only a single invariant $\gamma_{12}$. For $\Delta_1=\Delta_2=\Delta_O=2$, the case treated in ref.~\cite{Belitsky:2013xxa}, the function $\mathcal{G}$ of eq.~\eqref{eq:Ggamma} is then proportional to $\gamma_{12}$ times the position-space function $\mathcal{G}(\gamma)$ of ref.~\cite{Belitsky:2013xxa}, where the factor $\gamma_{12}$ only reflects a different normalisation, see appendix~\ref{app:disc_two}.

\subsection{Scalar flow correlations from discontinuities} \label{sec:discontinuities}
    Written in terms of the full Mellin amplitude~$M$, as opposed to the reduced $\widetilde M$ defined in eq.~\eqref{eq:MellinToReduced}, equation \eqref{eq:Ggamma} reads
    \begin{equation}
        \mathcal G(\gamma_{ij})=\int[d\delta]\,M(\delta_{ij})\,\mathcal D(\delta_{ij})\prod_{0<i<j<k+1}\gamma_{ij}^{\,\delta_{ij}}\,,\qquad
        \mathcal D(\delta_{ij})=\prod_{j=1}^k\frac{\Gamma(\delta_{0j}+\delta_{j\,k+1}-1)}{\Gamma(\delta_{0j})\,\Gamma(\delta_{j\,k+1})}\,.
        \label{eq:Dkernel}
    \end{equation}

    For $k=2$, it was shown in ref.~\cite{Belitsky:2013xxa} that the two-detector correlator can be written as an integral over the double discontinuity of the local correlator. 
    We now show that a similar formula exists for any number $k$ of detectors. 
    This is essentially achieved by rewriting each factor of $\mathcal D(\delta_{ij})$ above as a discontinuity acting on the local correlator. 
    More concretely, we use the reflection formula and the Euler beta integral to write
    \begin{equation}
        \frac{\Gamma(\alpha+\beta-1)}{\Gamma(\alpha)\Gamma(\beta)}=\frac{\sin(\pi\beta)}{\pi}\int_0^1ds\;s^{\alpha+\beta-2}(1-s)^{-\beta}\,,
    \label{eq:betaid}
    \end{equation}
    which is a valid identity when $\mathrm{Re}(\alpha+\beta-1)>0$ and $\mathrm{Re}\,\beta<1$, and defined by analytic continuation otherwise. 
    To obtain $\mathcal D(\delta_{ij})$, we take $\alpha=\delta_{0j}$ and $\beta=\delta_{j\,k+1}$ in eq.~\eqref{eq:betaid}. 
    The condition $\mathrm{Re}(\alpha+\beta-1)>0$ is the same as the detector conditions~\eqref{eq:t_j_constraint}, while the condition $\mathrm{Re}\,\beta<1$ is more subtle.
    We postpone a discussion of the latter to the end of the derivation. 
    Apart from this caveat, we can use eq.~\eqref{eq:betaid} to rewrite eq.~\eqref{eq:Dkernel} as
    \begin{equation}
        \mathcal G(\gamma_{ij})=\int_0^1\prod_{j=1}^k\frac{ds_j}{s_j^2}\int [d\delta]\,M(\delta_{ij})\prod_{j=1}^k\frac{\sin(\pi\delta_{j\,k+1})}{\pi}\,s_j^{\,\delta_{0j}}\Big(\frac{s_j}{1-s_j}\Big)^{\delta_{j\,k+1}}\prod_{0<i<j<k+1}\gamma_{ij}^{\,\delta_{ij}}\,.
        \label{eq:Gs}
    \end{equation}
    Except for the sines, the integrand above coincides with the integrand of the inverse Mellin transform \eqref{eq:scalar correlator Mellin def}, which expresses a local correlation function in terms of its Mellin amplitude. 
    In this identification, the squared distances $x_{ij}^2$ are taken to be
    \begin{equation}
        x_{0j}^2=\frac1{s_j}\,,\qquad x_{j\,k+1}^2=\frac{1-s_j}{s_j}\,,\qquad x_{ij}^2=\frac1{\gamma_{ij}}\,,\qquad x_{0\,k+1}^2=1\,.
    \label{eq:Xconf}
    \end{equation}
    The extra sines can be produced by taking appropriate discontinuities
    \begin{align}
        \mathrm{Disc}_{ab}\,G=\frac1{2i}\Big[\,G\big|_{x_{ab}^2\to e^{i\pi}x_{ab}^2}-G\big|_{x_{ab}^2\to e^{-i\pi}x_{ab}^2}\Big]\,,
        \label{eq:disc}
    \end{align}
    which act on the factors of~\eqref{eq:scalar correlator Mellin def} as $\mathrm{Disc}_{ab}(x_{ab}^2)^{-\delta_{ab}}=-\sin(\pi\delta_{ab})(x_{ab}^2)^{-\delta_{ab}}$. 
    Thus, assuming $\mathrm{Re}(\delta_{j\, k+1})<1$, the correlator of $k$ scalar detectors can be written as $k$ discontinuities acting on the local correlation function of $k+2$ scalar operators
    \begin{equation}\label{eq:G_disc_naive}
        \mathcal G(\gamma_{ij})=\Big(\!-\frac1\pi\Big)^{k} \int_0^1\prod_{j=1}^k\frac{ds_j}{s_j^2}\,\Big[\prod_{j=1}^k\mathrm{Disc}_{j\,k+1}\Big]G\big(x_{ab}^2\big)\,,
    \end{equation}
    where each detector contributes via a discontinuity of the local correlator $G$ w.r.t.~the source--detector distance $x_{j \, k+1}^2$ across the branch cut $-\infty < x_{j \, k+1}^2 < 0$, and an integral over one parameter $s_j$. 
    When several discontinuities are taken, the phases are rotated together, $x_{j\,k+1}^2\to e^{\pm i\theta}x_{j\,k+1}^2$ with the sign depending on the points and $\theta$ from $0$ to $\pi$. 
    If the local correlator is known in closed form, it has to be continued along this path, keeping track of the branch cuts that it crosses. 
    Evaluating it on the principal branch at the end point is in general not correct. 

    Generically, the assumption $\mathrm{Re}(\delta_{j \, k+1})<1$ that was made in the derivation of eq.~\eqref{eq:G_disc_naive} is not justified. 
    This fact has to be accounted for by a suitable regularisation, i.e.
    \begin{equation}
        \mathcal G(\gamma_{ij})=\Big(\!-\frac1\pi\Big)^{k}\,\mathrm{Reg}\int_0^1\prod_{j=1}^k\frac{ds_j}{s_j^2}\,\Big[\prod_{j=1}^k\mathrm{Disc}_{j\,k+1}\Big]G\big(x_{ab}^2\big)\,.
        \label{eq:Gdisc}
    \end{equation}
    The symbol $\mathrm{Reg}$ stands for analytic regularisation at the end points $s_j\to1$.
    We insert a factor $(1-s_j)^{\epsilon_j}$ in each $s_j$-integral, which makes it converge at $s_j\to1$ for $\mathrm{Re}\,\epsilon_j$ large enough, and $\mathrm{Reg}$ means continuing the result to $\epsilon_j=0$.
    Since $1-s_j=x_{j\,k+1}^2/x_{0j}^2$, this factor has to be included before the discontinuities are taken, so that $\mathrm{Disc}_{j\,k+1}$ also acts on it.
    On each term of the Mellin representation, it replaces \eqref{eq:betaid} by $\Gamma(\alpha+\beta-1)/\big(\Gamma(\alpha+\epsilon_j)\,\Gamma(\beta-\epsilon_j)\big)$, which is analytic at $\epsilon_j=0$.
    This is therefore the same as the analytic continuation in the Mellin variables, but it can be applied without knowing the Mellin amplitude.
    If the $s_j$-integrals already converge, $\mathrm{Reg}$ can be dropped and eq.~\eqref{eq:Gdisc} reduces to eq.~\eqref{eq:G_disc_naive}.
    A term with a pole in $x_{j\,k+1}^2$, as at Born level, has no discontinuity, but it still contributes through the end point $s_j\to1$, where the $s_j$-integral diverges (see appendix~\ref{app:disc_one_loop}).
    For two detectors, appendix~\ref{app:disc_two_three} shows that, for the Mellin contours used in~\cite{Belitsky:2013xxa}, $\mathrm{Reg}$ amounts to subtracting the boundary values of the kernel, which reproduces the subtraction terms of eq.~(2.39) of~\cite{Belitsky:2013xxa}.

    Another subtlety in the derivation of the discontinuity formula is that going from eq.~\eqref{eq:Gs} to eq.~\eqref{eq:Gdisc} requires exchanging the Mellin integral with the discontinuities and with the $s_j$-integrals.
    Changing the order of integration in this manner is only permissible when $\widetilde M$ decays fast enough at large imaginary Mellin variables.\footnote{Consider the directions in which $\delta_{0j}-\delta_{j\,k+1}$ grows at fixed detector--detector variables, and let $y_j=\mathrm{Im}\,\delta_{0j}$. Along them the sines cancel the exponential decay of $\Gamma(\delta_{0j})\Gamma(\delta_{j\,k+1})$, leaving a power $|y_j|^{\mathrm{Re}(\delta_{0j}+\delta_{j\,k+1}-1)}$. A sufficient condition for the exchange is then $\int d^{\,k-1}y\,|\widetilde M|\prod_{j=1}^k|y_j|^{\mathrm{Re}(\delta_{0j}+\delta_{j\,k+1}-1)}<\infty$. 
    This is stronger than what eq.~\eqref{eq:Dkernel} itself needs, namely that $\widetilde M$ be integrable along the same directions.\label{fn:exchange}}

    Let us finally note that, in the above derivation, there is a choice to be made for each individual detector. 
    Exchanging $\alpha$ and $\beta$ in eq.~\eqref{eq:betaid} puts the discontinuity in the sink--detector channel instead of the source--detector channel.
    Through this exchange, we can freely replace $x_{0j}^2$ with $x_{j\,k+1}^2$, independently for each $j$, in eq.~\eqref{eq:Xconf}. 

\subsection{Scalar flow correlations in momentum space} \label{sec:momentum space}
    The discontinuity formula \eqref{eq:Gdisc} computes position-space event shapes from position-space local correlation functions.
    To obtain momentum-space event shapes as defined in eq.~\eqref{eq:momentum event shape definition}, i.e.~detector correlations measured in a state of definite momentum $q$,
    a Fourier transform of the position-space event shape function $\mathcal G(x_0,x_{k+1};n_i)$ w.r.t.~the source--sink separation $x=x_0-x_{k+1}$ has to be performed. 
    If the Mellin amplitude of the underlying local correlator is known, a more direct way to compute the momentum-space detector correlator is to start with eqs.~\eqref{eq:Gfact}--\eqref{eq:gamma}, swap the order of the inverse Mellin transform and the Fourier transform and perform the latter prior to specifying any specific theory dependent Mellin amplitude.

    Computational details of how we Fourier transform \eqref{eq:Gfact} and obtain the momentum-space detector correlator are presented in appendix~\ref{app:multi-detector_derivation}. 
    The key ideas are to first introduce Schwinger parameters, which allows the Fourier transform to be performed explicitly, and to realise that the remaining integral over these parameters can be recast into an Euler-type representation of a multi-variable hypergeometric function. 
    The Euler-type integral representation makes the analytic structure of this hypergeometric function transparent and justifies a series expansion around the collinear limit $z_{ij} = 0$.
    The result is
    \begin{align}\label{eq:multi-point_Energy_Correlator_from_Mellin}
        \langle \mathcal{O}_1(n_1) \dots \mathcal{O}_k(n_k) \rangle_{q} = \sigma_{\text{tot}}^{-1} \int [d \delta] \widetilde{M}(\delta_{ij}) K(\delta_{ij}, z_{ij}) \hspace{-0.5 cm} \prod_{0<i<j<k+1}  \hspace{-0.5 cm} \Gamma(\delta_{ij}) z_{ij}^{-\delta_{ij}} 
    \end{align}
    where, apart from a kinematical prefactor in the kernel, the dependence on the detector directions enters only through the cross-ratios
    \begin{align}
        z_{ij}\equiv\frac{q^2\,(n_i\cdot n_j)}{2\,(q\cdot n_i)(q\cdot n_j)}\,,\qquad 1\le i<j\le k\,,\label{eq:zij}
    \end{align}
    which depend only on the angles between the detectors in the rest frame of the source, see eq.~\eqref{eq:zij-rest}. 
    Moreover, the kernel is the product of two factors
    \begin{align}\label{eq:kernel_K}
        K(\delta_{ij}, z_{ij}) = \mathcal{N}_\Gamma(q;n_j,\delta_{ij}) \cdot \mathcal{K}(\delta_{ij},z_{ij}),
    \end{align}
    the first of these is a simple kinematical prefactor
    \begin{align}\label{eq:general_K}
         \mathcal{N}_\Gamma = \hspace{-0.1 cm} \left( \prod\limits_{j=1}^k  \frac{\pi (q^{2}/4)^{\frac{\Delta_j}{2}-1}\Gamma(\delta_{j \, k+1} + \delta_{0 j}-1) }{(q \cdot n_j)^{\Delta_j-1}} \right)  \frac{2 \pi^3 (q^2/4)^{\frac{\Delta_0+\Delta_{k+1}}{2}-2}}{\Gamma( \Delta_0 + \Delta_{k+1}  - \delta_{0 \, k+1}-1-k)},
    \end{align}
    while the second one is a multi-variable hypergeometric function defined through the following series representation
    \begin{align}\label{eq:def_K}
        \mathcal{K}(\delta_{ij},z_{ij}) = \sum\limits_{\{m_{ij}\} = 0}^{\infty}  \frac{(\delta_{1 \, k+1} + \delta_{0 1}-1)_{m_1} \dots (\delta_{k \, k+1} + \delta_{0 k}-1)_{m_k}}{( \Delta_0 + \Delta_{k+1} - \delta_{0 \, k+1} -1-k)_m} \prod\limits_{i < j} \frac{z_{ij}^{m_{ij}}}{m_{ij}!},
    \end{align}
    where the sum runs over all $m_{ij}$ with $1 \leq i < j \leq k$ and the variables with a single label ($m_s$) and with no label ($m$) denote the following combinations
    \begin{equation}
        m_s = \sum\limits_{i=1}^{s-1} m_{is} + \sum\limits_{j=s+1}^k m_{sj} \qquad \text{and} \qquad m = \frac{1}{2} \sum\limits_{s=1}^k m_s \, .
        \label{eq:n_s and n def}
    \end{equation}
    The expression~\eqref{eq:multi-point_Energy_Correlator_from_Mellin} for momentum-space $k$-detector correlators is one of the main results of this work. 
    It reduces the problem of evaluating multi-detector correlators to performing the remaining contour integrals over the Mellin variables.
    In this formulation, the kinematic nature of the Fourier transform and the detector limits/integrals is cleanly separated from theory specific dynamical data. 
    The former is packaged into the universal function $K(\delta_{ij}, z_{ij})$ while the latter enters through the Mellin amplitude.

    For $k=2$, the function $K(\delta_{ij}, z_{ij})$ reduces to the universal two-scalar detector kernel of \cite{Belitsky:2013xxa},
    see appendix~\ref{app:comparison_to_four_points} for further details. 
    For $k>2$, it provides a powerful new tool for the investigation of the largely unexplored multi-detector correlators, to which this work contributes.
    Before applying eq.~\eqref{eq:multi-point_Energy_Correlator_from_Mellin} in specific examples, let us end this section by commenting on the range of the variables $z_{ij}$, the end-point angles of multi-detector configurations and their relation to singularities of the kernel.

\subsection{Kinematics and singularities of the detector kernel}
\label{sec:kin-general}
    Here we describe the allowed values of the cross-ratios and the configurations where a detector correlator can be singular. 
    The kernel in eq.~\eqref{eq:multi-point_Energy_Correlator_from_Mellin} depends on the detector directions only through the cross-ratios~\eqref{eq:zij}. 
    These are Lorentz invariant and invariant under scalings $n_i\to\lambda_in_i$. 
    In the rest frame of the source, $q^{\mu} = (q^0,\vec{0}\,)$,
    \begin{equation}\label{eq:zij-rest}
        z_{ij}=\frac{1-\cos\theta_{ij}}{2}\,,
    \end{equation}
    where $\theta_{ij}$ is the angle between the $i^{\text{th}}$ and the $j^{\text{th}}$ detector, so that $0\le z_{ij}\le1$, with the end points $z_{ij}=0$ for coincident and $z_{ij}=1$ for back-to-back detectors.
    For two detectors, this is a complete characterisation of the physical kinematics. 
    For three or more detectors, the cross-ratios are more constrained, since the angles between any three directions obey the triangle inequalities
    \begin{equation}
        \theta_{ij}\le\theta_{ik}+\theta_{jk}\,,\qquad \theta_{ij}+\theta_{ik}+\theta_{jk}\le2\pi\,.
        \label{eq:triangle}
    \end{equation}
    These imply simple geometric obstructions. 
    For example, if detectors 1 and 2 are back-to-back (i.e.~$z_{12}=1$), a third one has to satisfy $z_{13}+z_{23}=1$. In particular, it cannot be collinear with both. 
    The matrix $\vec n_a\cdot\vec n_b = 1-2z_{ab}$, with $z_{aa}\equiv0$, is the Gram matrix of the detector directions, so it must be positive semi-definite. 
    For three detectors, this constraint is equivalent to~\eqref{eq:triangle} and, given $0\le z_{ij}\le1$, reduces to the single algebraic condition
    \begin{equation}
        \mathbf z^2\equiv\tfrac14\det\big(1-2z_{ab}\big)=4z_{13}z_{23}(1-z_{12})-(z_{12}-z_{13}-z_{23})^2\;\ge\;0\,,
    \label{eq:z bold squared}
    \end{equation}
    where
    \begin{align}
        \mathbf{z} = \frac{q^2 \epsilon(q,n_1,n_2,n_3)}{2(q \cdot n_1)(q \cdot n_2)(q \cdot n_3)}\xrightarrow[\, n_i = (1,\vec{n}_i)]{\text{rest frame}} \frac{1}{2}  \,  \vec n_1 \cdot (\vec n_2 \times \vec n_3) \, , \label{eq:z bold def}
    \end{align}
    with 
    \begin{align} \label{eq:epsilon q and n_i's def}
         \epsilon(q,n_1,n_2,n_3) \equiv \epsilon_{\mu \nu \rho \sigma} q^{\mu} n_1^\nu n_2^\rho n_3^\sigma \, .
    \end{align}
    Up to the numerical factor of $1/2$, the absolute value of $\mathbf{z}$ gives the volume of the parallelepiped spanned by the three vectors $\vec{n}_i$. 
    In particular, $\mathbf{z}$ vanishes when the three detectors are coplanar.

    In three-dimensional space, four or more detectors cannot have linearly independent directions and the $z_{ij}$ therefore are not independent\footnote{In $d$ spacetime dimensions the same argument applies to any $d$ detectors. The $z_{ij}$ are then independent for $k\le d-1$ and satisfy $(k-d+1)(k-d+2)/2$ relations for $k\ge d$. In particular, for $d=3$ three detectors are always coplanar.}. 
    In fact, starting at four detectors, the constraint~\eqref{eq:triangle} must be supplemented by the condition that the Gram determinant $\det\big(1-2z_{ab}\big)$ of any four of them vanishes, which imposes their linear dependence. For four detectors this is the single condition $\det\big(1-2z_{ab}\big)=0$.

\begin{figure}[t]
        \centering
        \begin{tikzpicture}[scale=0.8,line join=round,line cap=round,>={Stealth[length=2.2mm]}]
        \tikzset{
          det/.style={-{Stealth[length=2.2mm]},thick,shorten >=1.6pt},
          hard/.style={-{Stealth[length=2.4mm]},line width=1.2pt,shorten >=1.6pt},
          soft/.style={-{Stealth[length=1.8mm]},thick,densely dashed,shorten >=1.6pt},
          lab/.style={font=\scriptsize},
        }
        \providecommand{\KinSphere}[1]{%
          \begin{scope}[shift={(#1,0)}]
            \draw[gray!60] (0,0) circle (1.3);
            \draw[gray!60] (-1.3,0) arc (180:360:1.3 and 0.35);
            \draw[gray!60,dashed] (1.3,0) arc (0:180:1.3 and 0.35);
          \end{scope}}
        \providecommand{\Src}[1]{\fill (#1) circle (1.7pt);}
        \providecommand{\Cdet}[1]{\fill[blue!70!black] (#1) circle (2.1pt);}
        \providecommand{\Edet}[1]{\fill[red!70!black] (#1) circle (2.1pt);}
        \providecommand{\Gdet}[1]{\filldraw[draw=gray!70!black,fill=white,line width=0.6pt] (#1) circle (2.1pt);}

        \draw[blue!60!black,line width=0.7pt] (-1.4,2.3) -- (5.6,2.3);
        \node[font=\small,blue!60!black,fill=white,inner xsep=4pt] at (2.1,2.3) {collinear limits};
        \draw[red!65!black,line width=0.7pt] (8.2,2.3) -- (15.2,2.3);
        \node[font=\small,red!65!black,fill=white,inner xsep=4pt] at (11.7,2.3) {exclusive configurations};

        \KinSphere{0}
        \begin{scope}
          \fill[blue!12] (0,0) -- (0.70,1.04) -- (1.22,0.30) -- cycle;
          \draw[blue!60!black,densely dashed,rotate around={34:(0.96,0.67)}] (0.96,0.67) ellipse (0.10 and 0.45);
          \draw[det] (0,0) -- (0.85,0.84) node[above left=-1pt,lab] {$1$};
          \draw[det] (0,0) -- (1.09,0.47) node[below right=-1pt,lab] {$2$};
          \draw[det] (0,0) -- (-1.32,0) node[below left=-1pt,lab] {$3$};
          \Cdet{0.85,0.84}\Cdet{1.09,0.47}\fill (-1.32 ,0) circle (2.1pt);
          \Src{0,0}
          \node[font=\small] at (-1.35,1.55) {(a)};
          \node[lab,blue!60!black] at (0,-1.65) {$z_{12}\to0$};
        \end{scope}

        \KinSphere{4.2}
        \begin{scope}[shift={(4.2,0)}]
          \fill[blue!12] (0,0) -- (-0.15,1.27) -- (0.92,0.89) -- cycle;
          \draw[blue!60!black,densely dashed,rotate around={70:(0.39,1.08)}] (0.39,1.08) ellipse (0.10 and 0.55);
          \draw[det] (0,0) -- (0.70,0.83) node[right=-1pt,lab] {$1$};
          \draw[det] (0,0) -- (0.37,1.03) node[above right=-2pt,lab] {$2$};
          \draw[det] (0,0) -- (0.02,1.09) node[left=-1pt,lab] {$3$};
          \Cdet{0.70,0.83}\Cdet{0.37,1.03}\Cdet{0.02,1.09}
          \Src{0,0}
          \node[font=\small] at (-1.35,1.55) {(b)};
          \node[lab,blue!60!black] at (0,-1.65) {all $z_{ij}\to0$};
        \end{scope}

        \KinSphere{9.6}
        \begin{scope}[shift={(9.6,0)}]
          \begin{scope}[rotate=-8]
            \fill[red!10] (0,0) ellipse (1.3 and 0.5);
            \draw[red!60!black,line width=0.5pt] (0,0) ellipse (1.3 and 0.5);
            \coordinate (C1) at ({1.3*cos(-30)},{0.5*sin(-30)});
            \coordinate (C2) at ({1.3*cos(88)},{0.5*sin(88)});
            \coordinate (C3) at ({1.3*cos(205)},{0.5*sin(205)});
          \end{scope}
          \draw[det] (0,0) -- (C1); \draw[det] (0,0) -- (C2); \draw[det] (0,0) -- (C3);
          \Edet{C1}\Edet{C2}\Edet{C3}
          \node[lab,below right=-1pt] at (C1) {$1$};
          \node[lab,above=0pt] at (C2) {$2$};
          \node[lab,left=1pt] at (C3) {$3$};
          \Src{0,0}
          \node[font=\small] at (-1.35,1.55) {(c)};
          \node[lab,align=center,red!65!black] at (0,-1.85) {$\mathbf z=0$\\ $\theta_{12}+\theta_{13}+\theta_{23}=2\pi$};
        \end{scope}

        \KinSphere{13.8}
        \begin{scope}[shift={(13.8,0)}]
          \draw[hard] (0,0) -- (1.3,0); \draw[hard] (0,0) -- (-1.3,0);
          \Edet{1.3,0}\Edet{-1.3,0}
          \node[lab,above right=-1pt] at (1.3,0) {$1$}; \node[lab,above left=-1pt] at (-1.3,0) {$2$};
          \draw[soft,gray!70!black] (0,0) -- (0.55,1.05);
          \Gdet{0.6,1.15}
          \node[lab,right=1pt] at (0.6,1.15) {$3$};
          \node[lab,gray!50!black] at (-0.45,0.65) {$E_3\to0$};
          \Src{0,0}
          \node[font=\small] at (-1.35,1.55) {(d)};
          \node[lab,red!65!black] at (0,-1.65) {$z_{12}\to1$};
        \end{scope}
        \end{tikzpicture}
        \caption{Singular configurations of three detectors. In blue, collinear limits, where some detectors approach each other; the power is fixed by the poles of the Mellin amplitude in $\delta_C$, eq.~\eqref{eq:collinear}. In red, exclusive configurations, eq.~\eqref{eq:momentum-balance}: the source momentum is carried by massless particles along the detector directions in $S$, three coplanar directions surrounding the source in (c) and a back-to-back pair in (d), where detector~3 (open circle) is a spectator with $E_3\to0$.}
        \label{fig:kin-limits}
    \end{figure}
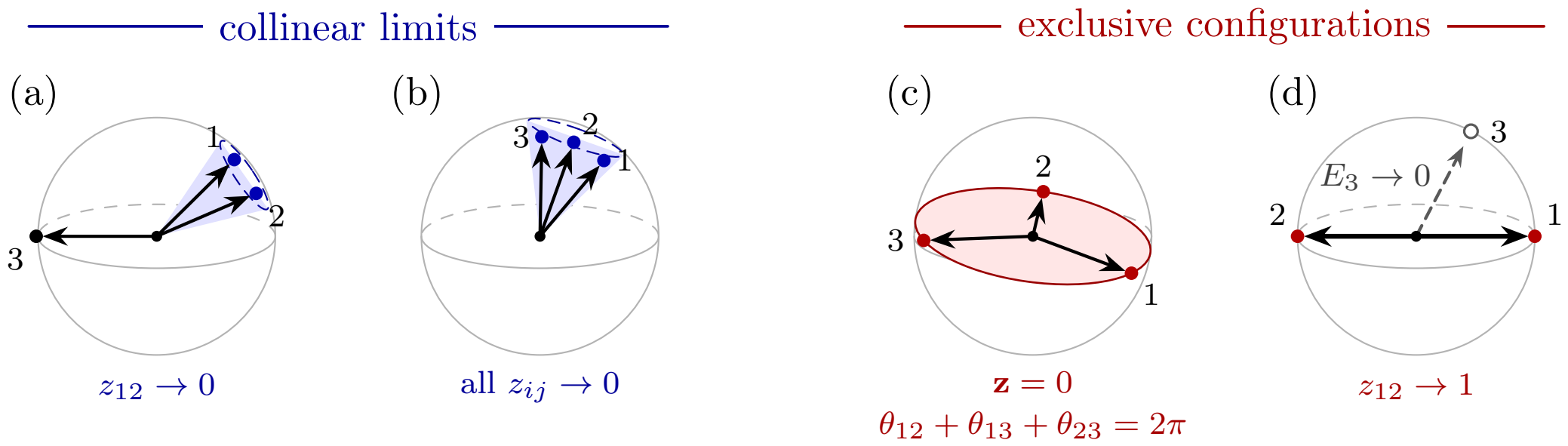

    We divide the possible singularities of the multi-detector correlator into two different cases:  \textit{collinear} and \textit{exclusive} depicted in figure~\ref{fig:kin-limits} and address each one of them below.

\subsubsection{Collinear limits}
    The Mellin amplitude carries all the dynamical information of the multi-detector correlator~\eqref{eq:multi-point_Energy_Correlator_from_Mellin} while the kinematical dependence on the angles enters through the kernel and the explicit factors of $z_{ij}^{-\delta_{ij}}$ in~\eqref{eq:multi-point_Energy_Correlator_from_Mellin}.  

   The kernel is regular when detectors become collinear, unless the configuration is one of the exclusive configurations discussed below\footnote{When all $z_{ij}$ vanish, eq.~\eqref{eq:def_K} gives $\mathcal K=1+O(z_{ij})$. For any $k$, coinciding directions leave the boundary $R^2=0$ of the integration region in eq.~\eqref{eq:kernel-energies} smooth, so by the argument below the kernel can only be singular at exclusive configurations.}. 
    Thus, a singularity can only come from the factors $z_{ij}^{-\delta_{ij}}$. 
    Consider a situation where a subset $C$ of detectors approaches each other, i.e.~$z_{ij}=\lambda\,\hat z_{ij}$ for $i,j\in C$. 
    These factors give $\lambda^{-\delta_C}$ with $\delta_C\equiv\sum_{i<j\in C}\delta_{ij}$, the sum of the Mellin parameters in the $C$ subsector. 
    For every operator of twist $\tau$ in the OPE of the local operators $\prod_{i\in C}{O_i}$, the Mellin amplitude has poles at positions $ \delta_C=\frac12\left(\sum_{i\in C}\Delta_i-\tau\right)-m$, with $m\in\mathbb{N}_{0}$. 
    Closing the contour on these poles and considering the leading residue gives the following behaviour for the multi-detector correlator
    \begin{equation}
        \langle {\mathcal{O}_1(n_1)\cdots\mathcal{O}_k(n_k)}\rangle_q\;\underset{\lambda\to0}{\sim}\;\lambda^{\frac12\left(\tau-\sum_{i\in C}\Delta_i\right)}\,,
    \label{eq:collinear}
    \end{equation}
    which is precisely the power predicted in the OPE of scalar detector operators.

    Part of this analysis is not specific to detectors. 
    By eq.~\eqref{eq: replacements detector detector}, the distances obey $\hat x_{ij}^2\propto z_{ij}$, so the factors $z_{ij}^{-\delta_{ij}}$ are those of the local correlator, a collinear limit of the detectors is a light-cone limit of the underlying correlator, and the poles in $\delta_C$ are those of the same Mellin amplitude. 
    What is specific to detectors is what happens to the remaining Mellin variables. 
    In the local correlator they stay paired with the other cross-ratios, which are held fixed in the light-cone limit, so the residue at the pole in $\delta_C$ is a function of those cross-ratios. 
    All spins of a given twist contribute to it, and the leading power comes from the minimal twist. 
    In the detector correlator these cross-ratios are no longer there, and the remaining Mellin variables are integrated out.

    When the twist depends on the spin, the two limits therefore differ: $\tau$ in eq.~\eqref{eq:collinear} is not simply the minimal twist of the local OPE, but is fixed by the light-ray OPE of the detectors~\cite{Hofman:2008ar,Kologlu:2019mfz}.

\subsubsection{Exclusive configurations}
    The kernel itself can also be singular. 
    This is most transparent in the Schwinger-parameter representation~\eqref{eq:integral_two_thetas}. 
    Up to factors independent of the angles and in the rest frame of the source, with $n_i=(1,\vec n_i)$, the kernel in this parametrisation can be written as 
    \begin{equation}
        \mathcal K(\delta_{ij},z_{ij})\propto
        \int_{E_i>0}\Big(\prod_{i=1}^k dE_i\,E_i^{a_i-1}\Big)\,
        \theta(R^0)\,\theta(R^2)\,(R^2)^{b-2}\,,
        \label{eq:kernel-energies}
    \end{equation}
    where
    \begin{equation}
        a_i=\delta_{0i}+\delta_{i\,k+1}-1\,, \qquad b=\delta_{0\,k+1}\,, \qquad R=q-\sum_i E_i\, n_i\,.
    \end{equation}
    The integral runs over the energies of $k$ massless particles moving along the detector directions, and the step functions require the remaining momentum $R$ to be future directed and causal. 
    The integrand is singular on the cone $R^2=0$, which also bounds the integration region. 
    This boundary is smooth except at its tip $R=0$, so the kernel can only fail to be analytic in the angles where the tip can be reached inside the region,\footnote{A one-dimensional example is $\int_{-1}^{1}dx\,\theta(x^2-\rho)\,(x^2-\rho)^{\alpha}$. Its non-analytic part behaves as $\rho^{\alpha+1/2}$, because at $\rho=0$ the two boundary points $x=\pm\sqrt\rho$ merge.} possibly with some of the $E_i$ equal to zero. 
    If the detectors with non-zero energy form a subset $S$, this requires
    \begin{equation}
        \sum_{i\in S}E_i=q^0\,,\qquad
        \sum_{i\in S}E_i\,\vec n_i=0\,,\qquad E_i>0\quad(i\in S)\,.
        \label{eq:momentum-balance}
    \end{equation}
    The source momentum is then shared among $|S|$ massless quanta moving along the directions of the detectors in $S$, with nothing else in the final state. 
    We call these exclusive configurations. 
    Geometrically, the origin must lie in the relative interior of the convex hull of the directions $\vec n_i$, $i\in S$: the directions must surround the source so that their momenta can cancel.

    For $|S|=2$ the hull is a segment, so~\eqref{eq:momentum-balance} requires opposite directions with equal energies. 
    This is the back-to-back configuration, whose Born-level event shape has a $\delta$-function contribution~\cite{Belitsky:2013xxa}. 
    For $|S|=3$ the hull is a triangle. If the origin lies inside it, the plane of the triangle passes through the origin, so the three directions are coplanar, $\mathbf z=0$, with $\theta_{12}+\theta_{13}+\theta_{23}=2\pi$. 
    This is the three-detector analogue of the back-to-back configuration, and the Born-level triple-scalar correlator of section~\ref{sec:triple-scalar} indeed contains a $\delta$-function supported on it. 
    For three detectors, the faces with $|S|=2$ also contribute: a back-to-back pair, with the third detector as a spectator. 
    For $|S|\ge4$ momentum balance no longer forces the directions into a plane. 
    Four equal-energy particles can, for example, point towards the vertices of a regular tetrahedron, and small changes of the directions keep the origin inside it. 
    Momentum balance can then hold throughout an open region of angles and does not, by itself, identify a singularity. Such cases have to be examined separately.

    Whether an exclusive configuration produces a singularity, and how strong it is, depends on the Mellin amplitude and has to be analysed case by case. 
    For $k=2$ the only exclusive configuration is the back-to-back one at $z=1$, where $\mathcal K={}_2F_1(a_1,a_2;a_1+a_2+\delta_{03}-1;z)$ behaves as $(1-z)^{\delta_{03}-1}$. 
    This limit is controlled by the light-like rectangle formed by the source, the sink and the two detectors~\cite{Korchemsky:2019nzm}. 
    At strong coupling, by contrast, the triple-scalar correlator of section~\ref{sec:strong} is a polynomial in the $z_{ij}$ and is regular at all these configurations.

\section{Triple-scalar detector correlators from correlation functions} \label{sec:triple-scalar}
    In this section, we illustrate the correlation functions approach to multi-detector event shapes outlined in the previous section by computing concrete triple-scalar flow correlators in $\mathcal{N}=4$ SYM.
    Section~\ref{sec:setup} introduces the local correlation functions underlying these observables and discusses their $R$-symmetry structure.
    The rest of the section details the evaluation of the detector correlators at weak (section~\ref{sec:weak}) and strong (section~\ref{sec:strong}) coupling.

\subsection{Overview and conventions} \label{sec:setup}

This section serves two purposes. 
First, in section~\ref{sec:operator_normalisations}, it describes our conventions for the correlation functions of single trace half-BPS operators in $\mathcal{N}=4$ SYM.
Second, in section~\ref{sec:cross-talk}, it specifies which constraints on the $R$-symmetry structure are necessary to ensure the finiteness of the scalar detector event shapes associated to these correlation functions.

\subsubsection{Operator normalisations}\label{sec:operator_normalisations} 
The scalar detectors $\mathcal{O}(n_i)$ that we work with are built out of the $\mathbf{20'}$ scalar half-BPS operator $O_2$, which is the $p=2$ case of 
\begin{align} \label{eq:O_p^I's operador def}
    O_p^{I_1 \dots I_p}(x) = \text{Tr} \left[ \Phi^{(I_1}(x) \dots \Phi^{I_p)}(x) \right] - \text{traces} \, ,
\end{align}
where $I_i=1, \dots, 6$ are the $SO(6)$ indices of the $R$-symmetry group, the parentheses denote symmetrisation over the indices and we subtract all $SO(6)$ traces. To avoid working with several indices it is customary to define the projected operators 
\begin{align} \label{eq:O_p operator def}
    O_p (x,Y) &=Y^{I_1} Y^{I_2} \dots Y^{I_p} \, O_p^{I_1 \dots I_p}(x)  \\ 
    & = Y^{I_1} Y^{I_2} \dots Y^{I_p} \, \text{Tr} \left[ \Phi^{I_1}(x) \Phi^{I_2}(x) \dots \Phi^{I_p}(x) \right] \, , \nonumber
\end{align}
where $Y^I$ is an auxiliary six-dimensional null vector $Y^2 = 0$. 
The scalars are given by $\Phi^I = \Phi^{I a} T^a$, with $T^a$ the generators of the gauge group $SU(N_c)$ satisfying $\text{Tr}\left[ T^a T^b \right] = \frac{1}{2} \delta^{a b}$ (where $a, b = 1, \dots , N_c^2 - 1$).
The two-point functions of the operators $O_p$ are given by\footnote{For $p=2,3$ this is exact. For $p\geq4$, $R_p$ is the norm of the single-particle operators of \cite{Aprile:2018efk}, which differ from the single-trace operators \eqref{eq:O_p operator def} by multi-trace terms suppressed at large $N_c$ \cite{Aprile:2020uxk}. For the operators \eqref{eq:O_p operator def}, eq.~\eqref{eq:two pt function O_p} then holds up to corrections of relative order $1/N_c^2$, which is sufficient for our purposes.}~\cite{Aprile:2020uxk}
\begin{align} \label{eq:two pt function O_p}
    \langle O_p(x,\overline{Y})\,O_p(0,Y)\rangle = R_p\left(\frac{Y\cdot\overline{Y}}{8\pi^2x^2}\right)^{p} \, ,
\end{align}
with
\begin{align} \label{eq:R_p factor two pt function O_p}
    R_p=p^2(p-1)\left[\frac{1}{(N_c-p+1)_{p-1}}-\frac{1}{(N_c+1)_{p-1}}\right]^{-1} \, ,
\end{align}
where $(a)_n=a(a+1)\cdots(a+n-1)$ is the Pochhammer symbol and we use the notation 
\begin{align} \label{eq:dagger O notation}
    O_p(x,\overline{Y}) = \left(O_p(x,Y)\right)^\dagger \, .
\end{align}
For reasons that will be explained in the next subsection, here we consider $\langle \mathcal{O}(n_1) \mathcal{O}(n_2) \mathcal{O}(n_3) \rangle$ in a state created by the operator $O_3$, meaning it plays the role of the source and sink. 
The dynamical input to our correlation function based evaluation of the event shape $\langle \mathcal{O}(n_1) \mathcal{O}(n_2) \mathcal{O}(n_3) \rangle$ probing the state created by $O_3$ is then 
\begin{align} \label{eq:euclidean five pt function 32223}
    G_{\langle 32223 \rangle}^E (x_0,\cdots,x_4) = \langle O_3 (x_0,Y_0) O_2 (x_1,Y_1) O_2 (x_2,Y_2) O_2 (x_3,Y_3) O_3 (x_4,Y_4) \rangle ,
\end{align}
which is a Euclidean five-point correlator.

\subsubsection{Finite scalar event shapes}\label{sec:cross-talk}
As mentioned in the introduction and thoroughly discussed in refs.~\cite{Belitsky:2013bja, Kologlu:2019bco,Kologlu:2019mfz}, unlike non-perturbative energy flux correlations, correlators of scalar detectors are not necessarily IR-safe for arbitrary choices of the polarisations $Y_i$ in the
internal $SO(6)$ space. To see why, consider two scalar detector operators
\begin{equation}\label{eq:scalar detector contracted S def}
    \mathcal{O}(\vec n_1;S_1)=S_1^{IJ}\,\mathcal{O}_2^{IJ}(\vec n_1)\,,\qquad
    \mathcal{O}(\vec n_2;S_2)=S_2^{IJ}\,\mathcal{O}_2^{IJ}(\vec n_2)\,,
\end{equation}
with $S_1$ and $S_2$ symmetric and traceless matrices. Expanded in free scalar fields,
each of them takes the form (see eq.~(2.33) of ref.~\cite{Belitsky:2013bja})
\begin{equation}\label{eq:scalar detector free fields expansion}
\mathcal{O}(\vec n;S)=\int\frac{d^4k}{(2\pi)^3}\, \delta_+(k^2)\frac{\delta^{(2)}(\Omega_{\vec n}-\Omega_{\vec k})}{2 k_0} \,
\;a^{I\dagger}(k)\,S^{IJ}a^{J}(k)\,,
\end{equation}
with $\delta_+(k^2) = \delta(k^2) \theta(k^0)$ and where $a^{I\dagger}(k)$ and $a^{I}(k)$ are the creation and annihilation operators of scalars with definite momentum $k$, normalised as
\begin{align} \label{eq:ladder ops commutation relation}
    [a^{I}(k),a^{J\dagger}(k')]=(2\pi)^3\,2k^0\,\delta^{(3)}(\vec k-\vec k') \, \delta^{IJ}\, .
\end{align}
From eq.~\eqref{eq:scalar detector free fields expansion} we see that a scalar detector registers a scalar excitation moving in the direction $\vec n$, weighs it by
a factor of $1/(2k_0)$ and rotates its $SO(6)$ index under the action of the matrix $S$. By itself this is harmless, since the factor of $k_0^{-1}$ is compensated by the measure, $d^4k\,\delta_+(k^2)\,k_0^{-1}\propto d^2\Omega_{\vec k}\,dk_0$. An event shape with several detectors, however, is the expectation value of their product, see eq.~\eqref{eq: k-point scalar flow correlator from correlation function}, and in a product two detectors can register the same excitation. Considering then the product of the two operators in eq.~\eqref{eq:scalar detector contracted S def}, we get two terms inside the integrals, schematically given by
\begin{align}
    &a^{I_1 \, \dagger}(k_1 \vec{n}_1) a^{I_2 \, \dagger}(k_2 \vec{n}_2) a^{J_1}(k_1 \vec{n}_1) a^{J_2}(k_2 \vec{n}_2)  \, S_1^{I_1 J_1}  S_2^{I_2 J_2} \, , \label{eq:one quantum for each detector}\\
    &a^{I_1 \, \dagger}(k_1 \vec{n}_1) S_1^{I_1 J_1} \left[ a^{J_1}(k_1 \vec{n}_1),  a^{I_2 \, \dagger}(k_2 \vec{n}_2) \right] S_2^{I_2 J_2} a^{J_2}(k_2 \vec{n}_2) \, . \label{eq:same quantum both detectors}
\end{align}
Physically, the first term represents two detectors registering two different particles, one moving along $\vec n_1$ and the other along $\vec n_2$. On the other hand, the commutator in \eqref{eq:same quantum both detectors} gives a factor of $\delta^{(3)}(k_1 \vec{n}_1 - k_2 \vec{n}_2)$ such that the second term represents a single excitation being registered by both detectors. For different directions $\vec{n}_1 \neq \vec{n}_2$, this delta distribution has support at $k_1 = k_2 = 0$, meaning that only zero momentum particles contribute to this term. Indeed, particles of finite momentum $k_0 >0$ have a preferred direction and can only reach one detector so that they could not satisfy the constraint of the delta function for different directions. However, once the delta function sets $k_1\vec n_1=k_2\vec n_2\equiv k$, the two factors of $k_0^{-1}$ from the detectors combine with the measure into $d^4k\,\delta_+(k^2)\,k_0^{-2}\propto d^2\Omega_{\vec k}\,dk_0/k_0$ which diverges logarithmically in the region $k_0\to0$. As such, this term is supported at zero momentum, where it is singular. This contribution from soft particles was referred to as cross-talk in ref.~\cite{Belitsky:2013bja}.

Moreover, the first term \eqref{eq:one quantum for each detector} is symmetric under the exchange of the two detectors since $S_1$ and $S_2$ act on the $SO(6)$ indices of different particles. In contrast, in the second one \eqref{eq:same quantum both detectors} the commutator contracts an index of $S_1$ with an index of $S_2$, which produces either the matrix product $S_1 S_2$ or $S_2S_1$ depending on the order of the detectors. The commutator of the two scalar detectors therefore comes entirely from \eqref{eq:same quantum both detectors}, with $S_1S_2$ replaced by $[S_1,S_2]$ (see (2.36) of~\cite{Belitsky:2013bja}), 
\begin{align}\label{eq:commutator scalar detectors}
[\mathcal{O}(\vec n_1;S_1),\mathcal{O}(\vec n_2;S_2)]\sim
\frac{a^{I\dagger}(0)\,(S_1S_2-S_2S_1)^{IJ}a^{J}(0)}{1-(\vec n_1\cdot\vec n_2)}\,,
\qquad\text{for }\vec n_1\neq\vec n_2\,.
\end{align}
Naively, we would expect the two detectors to commute for different directions since they are at null infinity and therefore space-like separated from each other. However, a zero momentum particle has infinitely large wavelength such that both detectors will register it, giving rise to the non-vanishing commutator \eqref{eq:commutator scalar detectors}. In order to prevent cross-talk between scalar detectors, one then imposes the condition \cite{Belitsky:2013bja}
\begin{align}\label{eq:no cross talk condition S matrices}
     \left[S_1,S_2\right]=0 \, ,
\end{align}
which automatically makes the right-hand side of \eqref{eq:commutator scalar detectors} vanish. The above condition can be expressed in terms of the polarisation vectors $Y_i$ by the identification of \cite{Belitsky:2013bja}. In particular, for the detector $\mathcal{O}(\vec{n}_i;S_i)$ we set $S_i^{I J} \rightarrow Y_i^{I} Y_i^{J}$, such that \eqref{eq:no cross talk condition S matrices} becomes
\begin{equation} \label{eq:no cross talk condition Y vectors}
(Y_1\cdot Y_2)\left(Y_1^IY_2^J-Y_2^IY_1^J\right)=0\,,
\end{equation}
which admits two solutions,
\begin{align}
    & Y_1\cdot Y_2=0 \,\,\, , \quad Y_1 = Y_2 \, , \label{eq:weak and strong no cross talk conditions}
\end{align}
where we are able to write $Y_1 = Y_2$ instead of $Y_1 \propto Y_2$ because the variables $Y_i$ are projective. As stated in \cite{Belitsky:2013bja} the left condition is weaker than the right one because it leaves more independent $R$-symmetry structures.
At weak coupling the weaker condition suffices: up to one loop only the structure in
which every detector is connected to both the source and the sink contributes, and the result is the same for either choice. At strong coupling, in the supergravity
approximation, this no longer holds and the stronger condition is
needed \cite{Belitsky:2013bja}, which is the origin of the restriction \eqref{eq:rholocus} imposed in section~\ref{sec:strong}.

Moreover, because $Y_i^2=0$ both solutions imply $Y_1\cdot Y_2=0$. Since $(S_1S_2)^{IJ}=(Y_1\cdot Y_2)\,Y_1^IY_2^J$, not only does the commutator vanish, but the whole second term \eqref{eq:same quantum both detectors} is zero.  Physically, when the zero momentum quantum arrives at one of the detectors, say detector $i$, it emerges with polarisation $Y_i$ because scalar detectors project its $SO(6)$ polarisation according to \eqref{eq:scalar detector free fields expansion}. Therefore, if we impose \eqref{eq:no cross talk condition Y vectors}, the other detector will not register the same quantum excitation and the singular term \eqref{eq:same quantum both detectors} is absent. Using the notation
\begin{align} \label{eq:relation between y and Y}
    y_{ij}^2=Y_i\cdot Y_j\,,
\end{align}
the no cross-talk condition can also be expressed as
\begin{equation}\label{eq:no cross condition y's}
y_{12}^2=0\,.
\end{equation}
This is easily generalised for any number of scalar detectors,
\begin{equation}\label{eq:no cross talk condition n detectors}
y_{ij}^2=0\,,\qquad\text{for } i,j\in\text{detectors}\,.
\end{equation}
In the correlation function \eqref{eq:euclidean five pt function 32223} this removes all $R$-symmetry structures in which two detectors are directly connected. Unlike scalar detectors, correlation functions of energy flux detectors are IR-safe because they weigh excitations by a factor of $k_0$, such that soft particles do not contribute. In other words, the analogue of the second term \eqref{eq:same quantum both detectors} has $k_0^{2}$ instead of $k_0^{-2}$ and vanishes for $\vec n_1 \neq \vec n_2$. 

While this analysis, based on the expansion of the scalar detectors in terms of free scalar fields, provides an intuitive picture for the divergent behaviour of the event shapes for different transverse directions at null infinity, for unitary CFTs more can be said at the non-perturbative level. In~\cite{Kologlu:2019mfz, Kologlu:2019bco}, generic detectors are described as examples of light-ray operators~\cite{Kravchuk:2018htv}, and a definition of the light-ray operator product expansion is provided in~\cite{Kologlu:2019mfz}. It follows from the discussion of~\cite{Kologlu:2019bco,Kologlu:2019mfz} that the problematic commutator of two generic detectors of spins $J_1$ and $J_2$ at distinct transverse positions, $\vec{n}_1\neq\vec{n}_2$, vanishes if $J_1+J_2>J_0+1$ where $J_0$ is the relevant Regge intercept controlling the high-energy behaviour of the correlator in the ($R$-symmetry) channel under consideration. Moreover,~\cite{Kologlu:2019bco} shows that for unitary non-perturbative CFTs, $J_0\leq 1$. This guarantees that the commutators of energy detectors (with $J_1=J_2=2$) vanish for distinct detector directions and that the same is true for charge detectors (with $J_1=J_2=1$) in case the bound is not saturated.\footnote{For large-$N$ theories in the planar limit, however, the Regge intercept needs only to satisfy $J_0\leq 2$, as follows from the bound on chaos~\cite{Maldacena:2015waa}. The weaker bound $J_0\leq 2$ continues to ensure that energy detectors commute for $\vec{n}_1\neq\vec{n}_2$ non-perturbatively.}

With \eqref{eq:no cross talk condition n detectors} in hand, it is straightforward to understand why in the case considered here, of three scalar detectors, we cannot compute this observable using the $O_2$ operator acting as source/sink but must instead choose $O_p$ with $p \ge 3$. Each detector carries two polarisation vectors $Y_i$, which can only be contracted with those of the source and of the sink since we impose \eqref{eq:no cross talk condition n detectors}. Thus, for a source and sink of weight $p$ and with $k$ detectors, we are left with $p-k$ possible contractions between source and sink. Consequently, in order for the correlator to not vanish we must have $p\geq k$. For three detectors the $\mathbf{20'}$ operator $O_2$ is therefore excluded, and the simplest choice is $O_3$.

\subsection{Weak coupling} \label{sec:weak}
    In this section, we compute the triple-scalar detector correlator $\langle \mathcal{O}(n_1) \mathcal{O}(n_2) \mathcal{O}(n_3) \rangle$ in a state of $\mathcal{N}=4$ SYM prepared by the operator $O_3$ at weak coupling.
    The calculation follows the correlation function based approach discussed in section~\ref{sec:formalism}. 
    For a discussion of the alternative amplitudes path, see section~\ref{sec:triple detector correlators from amplitudes}.
    We evaluate the Born-level (section~\ref{sec:tree}) and one-loop (section~\ref{sec:one-loop}) contributions to the event shape.
    The results of this computation are displayed in eqs.~\eqref{eq:OOO Born level expression through correlators rest frame} and \eqref{eq:OOO 1 loop from correlators final expression}.

\subsubsection{Born level}\label{sec:tree}
    After eliminating cross-talk between the detectors by, as discussed in section~\ref{sec:cross-talk}, imposing $y_{12}^2=y_{13}^2=y_{23}^2=0$, the tree-level correlator depends only on one $R$-symmetry structure,
    \begin{align}
        G^{(0)}_{\langle 3 222 3 \rangle} = c_0 \, \frac{\mathcal{R}}{x_{01}^2 x_{02}^2 x_{03}^2 x_{14}^2 x_{24}^2 x_{34}^2} \,, \label{eq:five pt correlator Born level}
    \end{align}
    where
    \begin{align} \label{eq:c_0 def}
        c_0 = \frac{9}{4} \frac{(N_c^2-1)(N_c^2-4)}{N_c} \frac{1}{(4\pi^2)^6} \, ,
    \end{align}
    and
    \begin{align}
        \mathcal{R} = y_{01}^2 y_{02}^2 y_{03}^2  y_{14}^2 y_{24}^2 y_{34}^2 \, . \label{eq:R_0 structure def}
    \end{align}
    To go from local operators to detectors, we place the source at the origin, $x_4=0$, take the limit $x_{i+} \rightarrow \infty$ and integrate over the three retarded times $x_{i-}$, giving
    \begin{equation}
        \mathcal{G}^{(0)} = \prod\limits_{i=1}^3 \left( (n_i \cdot \bar{n}_i)\, \int\limits_{-\infty}^\infty d x_{i-} \lim_{x_{i+} \rightarrow \infty} x_{i+}^{2} \right) G^{(0)}_{\langle 3 222 3\rangle} \,. \label{eq:five pt correlator Born level detector limit and integrals}
    \end{equation}
    In order to perform the detector limits, we apply (\ref{eq:x0j}) and (\ref{eq:xjk+1}) and observe that, up to the overall factor of (\ref{eq:five pt correlator Born level}), $\mathcal{G}^{(0)}$ factorises as
    \begin{align} \label{eq:G_0 as factorisation of retarded time integrals}
        \mathcal{G}^{(0)} = c_0 \prod\limits_{j=1}^3 (n_j \cdot \bar n_j)\int\limits_{-\infty}^\infty d x_{j-} \frac{y_{0j}^2 \, y_{j4}^2}{4[(n_j \cdot \bar n_j) \, x_{j-} -  (n_j \cdot x_0) + i \epsilon][(n_j \cdot \bar n_j) \, x_{j-} - i \epsilon]}.
    \end{align}
    Closing the contours in the lower half plane, we obtain the Born-level triple-flow correlator in position space,
    \begin{equation}
        \mathcal{G}^{(0)}(x_0) = \frac{i \,  \pi^3}{8}  \frac{ c_0 \, \mathcal{R}}{(x_0 \cdot n_1 - i \epsilon)(x_0 \cdot n_2 - i \epsilon)(x_0 \cdot n_3 - i \epsilon)}  \,. \label{eq:Gtreeresult}
    \end{equation}

    We perform the Fourier transformation with respect to the position of the sink, promoting the position-space detector correlator to its momentum-space analogue, by introducing Schwinger parameters
    \begin{align}
        \frac{1}{(x \cdot n - i \epsilon)^a} = \frac{i^a}{\Gamma(a)} \int\limits_0^\infty d\omega \; \omega^{a-1} \, e^{- i \omega \, (x \cdot n)} \,. \label{eq:Schwinger parametrisation def}
    \end{align}
    These make it straightforward to evaluate
    \begin{align}
        \langle \mathcal{O}(n_1) & \mathcal{O}(n_2)  \mathcal{O}(n_3) \rangle^{(0)}  = \sigma_{\text{tot}}^{-1} \int d^4 x_0 \, e^{i q \cdot x_0} \, \mathcal{G}^{(0)}(x_0) \nonumber \\
        & = \frac{3}{64 \pi^6 q^2} \langle S_1 \rangle \langle S_2 \rangle  \langle S_3 \rangle \, \, \int\limits_0^\infty d\omega_1 d\omega_2 d\omega_3 \int d^4 x_0 \; e^{i \, x_0 \cdot \left( q - \omega_1 n_1 - \omega_2 n_2 - \omega_3 n_3 \right)} \nonumber \\
        & = \frac{3}{4 \pi^2 q^2} \langle S_1 \rangle \langle S_2 \rangle  \langle S_3 \rangle \int\limits_0^\infty d\omega_1 d\omega_2 d\omega_3 \; \delta^{(4)}\!\left( q - \omega_1 n_1 - \omega_2 n_2 - \omega_3 n_3 \right) \, , \label{eq:OOO Born level correlator integral}
    \end{align}
    where we used the expression \eqref{eq:sigma_tot final expression} for the total cross section $\sigma_{\text{tot}}$ given in appendix~\ref{app:three_particle_final}. 
    The remaining integral over Schwinger parameters is evaluated in appendix \ref{app:phase space integrals}, resulting in
    \begin{equation}
        \langle \mathcal{O}(n_1) \mathcal{O}(n_2) \mathcal{O}(n_3) \rangle^{(0)} = \frac{3}{4 \pi^2} \langle S_1 \rangle \langle S_2 \rangle  \langle S_3 \rangle \, \frac{\hat{\Theta}(z_{ij}) \delta(\epsilon(q,n_1,n_2,n_3))}{q^2}
        \,, \label{eq:OOO Born level expression through correlators}
    \end{equation}
    where
    \begin{align} \label{Theta}
        \hat{\Theta}(z_{ij}) := \theta \! \left( z_{12}+z_{13}-z_{23} \right) \theta \! \left( z_{12}+z_{23}-z_{13} \right) \theta \! \left( z_{13}+z_{23}-z_{12} \right) \, .
    \end{align}
    Here it is important to stress that we have used the identification between the $SO(6)$ invariant structures in terms of $y$ and $Y/S$, as explained in \cite{Belitsky:2013bja}. In particular, the five-point correlation function depends on five auxiliary null vectors $Y_i$ ($i=0, \dots, 4$) whereas the detector correlator involves the null vectors of the source and sink, $Y$ and $\bar{Y}$ respectively, plus the projection matrices of the scalar detectors $S_i^{IJ}$ ($i=1,2,3$). To relate both we identify $\bar{Y} \leftrightarrow Y_0$, $Y \leftrightarrow Y_4$ together with the map between the $S_i$ matrices and the $Y_i$ vectors above \eqref{eq:no cross talk condition Y vectors}. As such, the identification with the $y$-structures, following from \eqref{eq:relation between y and Y}, reads
    \begin{align}
        &y_{01}^2 y_{02}^2 y_{03}^2  y_{14}^2 y_{24}^2 y_{34}^2 \rightarrow (Y \cdot S_1 \cdot \overline{Y}) (Y \cdot S_2 \cdot \overline{Y}) (Y \cdot S_3 \cdot \overline{Y}) \, , \\
        &\hspace{3.5cm}y_{04}^2 \rightarrow (Y \cdot \overline{Y}) \, .
    \end{align}
    In the writing of eq.~\eqref{eq:OOO Born level expression through correlators}, we have also defined 
    \begin{align} \label{eq:isotopic factor <S>}
        \langle S \rangle = \frac{Y \cdot S \cdot \overline{Y}}{Y \cdot \overline{Y}} \, ,
    \end{align}
    following the notation of ref.~\cite{Belitsky:2013bja}. In the rest frame of the source $q^{\mu}=(q^0,\vec{0})$ and with $n_i = (1, \vec{n}_i)$, eq.~\eqref{eq:OOO Born level expression through correlators} reduces to 
    \begin{align}
        \langle \mathcal{O}(n_1) \mathcal{O}(n_2) \mathcal{O}(n_3) \rangle^{(0)} = \frac{3}{4 \pi^2} \langle S_1 \rangle \langle S_2 \rangle  \langle S_3 \rangle \, \frac{\hat{\Theta}(z_{ij}) \delta\left(\vec{n}_1 \cdot (\vec{n}_2 \times \vec{n}_3)\right)}{(q^0)^3} \, . \label{eq:OOO Born level expression through correlators rest frame}
    \end{align}
    The support of the delta distribution is $\mathbf{z}=0$, where $\mathbf{z}$ is defined in \eqref{eq:z bold def}. Akin to two-detector correlators in the state created by $O_2$, the Born-level event shape is a pure contact term, with no smooth dependence on the angles at all. It can be interpreted as the exchange of three massless particles between the source and the detectors, each one carrying momentum $p_i = \omega_i n_i$. 
    Momentum conservation $p_1 + p_2 +p_3 = q$ enforces the directions of the detectors to lie in the common plane determined by $\vec{n}_1 \cdot (\vec{n}_2 \times \vec{n}_3)=0$.
    The product $\hat{\Theta}(z_{ij})$ of Heaviside functions further selects those coplanar configurations in which the three directions positively span that plane, i.e.~the three vectors $\vec{n}_1$, $\vec{n}_2$ and $\vec{n}_3$ need to surround the source so that their spatial momenta can cancel. 
    When they all lie within a half-plane no such final state exists and the correlator vanishes.

\subsubsection{One loop}\label{sec:one-loop}
    Perturbative corrections to tree-level correlation functions of half-BPS operators such as~\eqref{eq:five pt correlator Born level} have been worked out e.g.~in refs.~\cite{Drukker:2008pi,Bargheer:2025uai}. 
    After eliminating the cross-talk ($y_{12}^2=y_{13}^2=y_{23}^2=0$), one can write the correlator \eqref{eq:euclidean five pt function 32223} at one loop as the sum of three terms
    \begin{equation}
        G^{(1)}_{\langle 32223\rangle} = c_1 \, \left(  I_{0124}+I_{0134}+I_{0234} \right) \, ,  \qquad \text{where} \qquad I_{ijkl} = 8P_{ijkl} \cdot B_{ijkl}\,.\label{G1Loop}
    \end{equation}
    In this equation, $c_1$ is given by
    \begin{align} \label{eq:c1 def}
        c_1 = -\frac{g^2}{128 \pi^4} \, c_0 \, , \qquad \text{with} \qquad g^2 = g_{\text{YM}}^2 \, N_c \, .
    \end{align}
    $g^2$ is the usual 't Hooft coupling. 
    Since the three contributions to $G^{(1)}_{\langle 32223\rangle}$ are related to each other via permutations of the points, we can restrict our attention to the first term, i.e.~$I_{0124}$. 
    The first factor of the product $I_{0124} = 8P_{0124} \cdot B_{0124}$ is the spacetime prefactor
    \begin{align}
        P_{0124} & = \frac{\mathcal{R} \, x_{04}^2 x_{12}^2}{x_{01}^2 x_{02}^2 x_{03}^2 x_{14}^2 x_{24}^2 x_{34}^2} + \frac{\widehat{\mathcal{R}}_{123}}{x_{01}^2 x_{03}^2 x_{24}^2 x_{34}^2} + \frac{\widehat{\mathcal{R}}_{213}}{x_{02}^2 x_{03}^2 x_{14}^2 x_{34}^2} \, , \label{Pfactor}
    \end{align}
    where $\mathcal{R}$ was defined in eq.~\eqref{eq:R_0 structure def} and $\widehat{\mathcal{R}}_{ijk} = \mathcal{R}_{ijk} - \mathcal{R}$ with
    \begin{align} \label{eq:R_ijk structure def}
        \mathcal{R}_{ijk} = y_{0i}^4 y_{j4}^4 y_{0k}^2 y_{4k}^2 \, .
    \end{align}
    The second factor, i.e.~$B_{0124}$, is the one-loop conformal box integral \cite{Usyukina:1992jd}
    \begin{align}
        B_{ijkl} = \hspace{-0.2em} \int \frac{d^4 x_5}{x_{i5}^2 x_{j5}^2 x_{k5}^2 x_{l5}^2} = \frac{2\pi^2}{x_{ik}^2 x_{jl}^2} \frac{1}{z-\bar{z}} \left[ \text{Li}_2(z) - \text{Li}_2(\bar{z}) + \frac{\log{(z \bar{z})}}{2} \log{\left(\frac{1-z}{1-\bar{z}}\right)}\right]\,,\label{OneLoopBox}
    \end{align}
    which can be expressed in Mellin space as
    \begin{align}
        B_{ijkl} &= \frac{\pi^2}{x_{ik}^2 \, x_{jl}^2} \int\limits_{-\delta -i \infty}^{-\delta + i \infty} \frac{dj_1 \, dj_2}{(2\pi i)^2} [\Gamma(-j_1) \Gamma(-j_2) \Gamma(1+j_1+j_2)]^2 u^{j_1} v^{j_2}\label{BoxMellin},
    \end{align}
    where $0<\delta<1/2$
    and the cross-ratios for generic insertion points are given by
    \begin{equation}
        z\bar{z} = u = \frac{x_{ij}^2 x_{kl}^2}{x_{ik}^2 x_{jl}^2} \qquad  (1-z)(1-\bar{z}) = v = \frac{x_{il}^2 x_{jk}^2}{x_{ik}^2 x_{jl}^2}\,. \label{zzbar}
    \end{equation}

    This makes evident the simplification behind one-loop: at this perturbative order, the Feynman integrals couple only four points at a time via the four-point cross-ratios \eqref{zzbar}. 
    Nonetheless, even at this order, we will show that the triple-detector correlator is a genuine new object and it is not given by the combination of decoupled two-detector correlators as one might expect.

    To go from local operators to detectors we follow eq.~\eqref{eq: k-point scalar flow correlator from correlation function}.
    The first step of the procedure is to compute the integrals over the retarded times. 
    We define
    \begin{equation}
    	\mathcal{G}_{0124} = c_1 \, \left[\prod\limits_{i=1}^3 (n_i \cdot \bar n_i)\int\limits_{-\infty}^\infty d x_{i-} \lim_{x_{i+} \rightarrow \infty} x_{i+}^{2} \right] I_{0124}\,.
    \end{equation}
    For this component of the correlator, the dependence on the point $x_3$ enters only in the spacetime prefactor \eqref{Pfactor}, so one performs the integral in this variable exactly as it was done at Born level \eqref{eq:G_0 as factorisation of retarded time integrals} resulting in
    \begin{align}
        \mathcal{G}_{0124} = - c_1 &\left[\prod\limits_{i=1}^{2} (n_i \cdot \bar n_i)\int\limits_{-\infty}^\infty d x_{i-} \lim_{x_{i+} \rightarrow \infty} x_{i+}^{2} \right] \frac{ 4i \pi \, B_{0124}}{(x_{04} \cdot n_3 - i \epsilon)} \Bigg( \frac{\mathcal{R} \, x_{04}^2 x_{12}^2}{x_{01}^2 x_{02}^2x_{14}^2 x_{24}^2}+\nonumber
        \\ & + \frac{\widehat{\mathcal{R}}_{123}}{x_{01}^2 x_{24}^2} + \frac{\widehat{\mathcal{R}}_{213}}{x_{02}^2 x_{14}^2}\Bigg)\,. \label{GinBox}
    \end{align}

    Using the Mellin-space representation \eqref{BoxMellin} of $B_{0124}$, we can rewrite $\mathcal{G}_{0124}$ as
    \begin{align}\label{eq:G_0124_in_terms_of_G(u,v)}
        \mathcal{G}_{0124} = -\frac{c_1}{(x_{04} \cdot n_3 - i \epsilon)}&\left[\prod\limits_{i=1}^{2} (n_i \cdot \bar n_i)\int\limits_{-\infty}^\infty d x_{i-} \lim_{x_{i+} \rightarrow \infty} x_{i+}^{2} \right] \frac{G(u,v)}{x_{02}^4 x_{14}^4},
    \end{align}
    where 
    \begin{align}\label{eq:G(u,v)_one_loop}
        G(u,v) = \int \frac{d^2j_i}{(2\pi i)^2} \, \left[ \Gamma(-j_1) \,\Gamma(-j_2) \,\Gamma(2+j_1+j_2)\right]^2\, \widetilde{M}(j_1,j_2)\, u^{j_1} v^{j_2}\,,
    \end{align}
    with $\delta_{01}=\delta_{24}=-j_1$, $\delta_{04}=\delta_{12}=-j_2$, $\delta_{02}=\delta_{14}=2+j_1+j_2$, so that the Gamma functions are those of~\eqref{eq:MellinToReduced}, and the reduced Mellin amplitude
    \begin{align}\label{eq:Mellin_amplitude_one_loop}
        \widetilde{M}(j_1,j_2) = 4 \pi^3 i \left[ \frac{j_2^2\,\mathcal{R}}{(1+j_1)^2(1+j_1+j_2)^2} + \frac{\widehat{\mathcal{R}}_{123}}{(1+j_1)^2} + \frac{\widehat{\mathcal{R}}_{213}}{(1+j_1+j_2)^2} \right] .
    \end{align}

    In writing eq.~\eqref{eq:G(u,v)_one_loop}, we purposefully left the integration range for the Mellin variables $j_i$ unspecified.
    This enables us to write down a simple expression that captures all three $R$-symmetry structures simultaneously. 
    In more detail, the integration ranges in  eq.~\eqref{eq:G(u,v)_one_loop} depend on the $R$-symmetry structure, i.e.~writing eq.~\eqref{eq:G(u,v)_one_loop} more explicitly requires writing three distinct integrals for the three terms in eq.~\eqref{eq:Mellin_amplitude_one_loop}.
    Concretely we have, relative to eq.~\eqref{BoxMellin}, shifted the integration parameters as $j_1\to j_1+1$ and $j_2\to j_2-1$ for the term proportional to $\mathcal{R}$. 
    Hence the integral runs over $j_1 \in -\delta-1 + i \mathbb{R}$ and $j_2 \in -\delta+1 + i \mathbb{R}$ in that case.
    For the $\widehat{\mathcal{R}}_{123}$ term, we have only shifted $j_1$. 
    Hence, the integral runs over $j_1 \in -\delta - 1 + i \mathbb{R}$ and $j_2 \in -\delta + i \mathbb{R}$ for this contribution.
    Finally, the $\widehat{\mathcal{R}}_{213}$ term required no shifts and hence the integral runs over $j_1, j_2 \in -\delta + i \mathbb{R}$ for that contribution, as in eq.~\eqref{BoxMellin}.

    Equation \eqref{eq:G_0124_in_terms_of_G(u,v)} effectively expresses $\mathcal{G}_{0124}$ in terms of a detector correlator constructed from a correlation function of \emph{four} scalar operators, all of which (including the source and the sink) have weight $\Delta = 2$.
    Evaluating this auxiliary scalar detector correlator using the $k=2$ special case of eq.~\eqref{eq:Dkernel}, and normalising the result as in \eqref{eq:Gfact} for the three detectors ($k=3$, $\Delta_j=2$, $\Delta_O=3$), gives
    \begin{align}
        \mathcal{G}_{0124}(x_0,x_{4};n_i) = \frac{i \pi^3}{8}\,\frac{\mathcal{G}_{0124}(\gamma_{12})}{(x_{04} \cdot n_1 - i \epsilon)(x_{04} \cdot n_2 - i \epsilon)(x_{04} \cdot n_3 - i \epsilon)}\,,
    \end{align}
    where
    \begin{align} \label{eq:G_0124 sum of Mellin integrals}
        \mathcal{G}_{0124}(\gamma_{12}) = 8\pi^2 c_1\int \frac{d^2j_i}{(2\pi i)^2} \frac{\pi^2 \gamma_{12}^{-j_2}}{\sin(\pi j_2)^2}\!\!\left[ \frac{\mathcal{R} j_2^2}{(1+j_1+j_2)^2(1+j_1)^2}\!+\! \frac{\widehat{\mathcal{R}}_{123}}{(1+j_1)^2} \!+\! \frac{\widehat{\mathcal{R}}_{213}}{(1+j_1+j_2)^2} \right].
    \end{align}
    The terms proportional to $\widehat{\mathcal{R}}_{123}$ and $\widehat{\mathcal{R}}_{213}$ vanish upon integrating over the Mellin variables, as the only poles in the variable $j_1$ that they possess are purely of second order i.e.~have vanishing residue.
    The non-vanishing $\mathcal{R}$ contribution reduces to a dilogarithm.
    Concretely,    
    \begin{align} \label{eq:non vanishing Mellin integral expression}
        \int \frac{d^2j_i}{(2\pi i)^2} \frac{\pi^2 \gamma_{12}^{-j_2}}{\sin(\pi j_2)^2} \frac{\mathcal{R} j_2^2}{(1+j_1+j_2)^2(1+j_1)^2} =  2 \mathcal{R} \left( \zeta_2- \text{Li}_2\!\left(\frac{\gamma_{12}-1}{\gamma_{12}}\right) \right)\,.
    \end{align}
    Putting everything together and setting $x_4$ to zero, we find
    \begin{equation}
        \mathcal{G}_{0124}(x_0,0;n_i) = \frac{2 \, i \, \pi^5 \, c_1 \, \mathcal{R}}{(x_0 \cdot n_1 - i \epsilon)(x_0 \cdot n_2 - i \epsilon){(x_{0} \cdot n_3 - i \epsilon)}}\,\left( \zeta_2-\text{Li}_2\!\left(\frac{\gamma_{12}-1}{\gamma_{12}}\right)\right) . \label{Cresult}
    \end{equation}

    The triple-scalar flow correlator is \eqref{Cresult} plus the results stemming from the other two permutations ($I_{0134}$ and $I_{0234}$) of the correlator \eqref{G1Loop}. 
    Since the structure $\mathcal{R}$ is invariant under permutations of the detectors, and the same is true for the entire overall factor in \eqref{Cresult}, the triple-scalar flow correlator at one loop admits a remarkably simple form
    \begin{align}
        \mathcal{G}^{(1)}(x_0) & = \frac{2 \, i \, \pi^5 \, c_1 \, \mathcal{R}}{(x_{0} \cdot n_1 - i \epsilon)(x_{0} \cdot n_2 - i \epsilon)(x_{0} \cdot n_3 - i \epsilon)} \sum\limits_{1 \leq i < j \leq 3} \left( \zeta_2-\text{Li}_2\!\left(\frac{\gamma_{ij}-1}{\gamma_{ij}}\right)\right) \,, \label{eq:OOO 1-loop position space expression}
    \end{align}
    which is manifestly symmetric under permutations of the three detectors, as it must be. In order to test our discontinuity formula \eqref{eq:Gdisc} we applied it at the level of one loop (see appendix~\ref{app:disc_one_loop} for details) and checked that we obtained the exact same result as \eqref{eq:OOO 1-loop position space expression}.

    To obtain the event shape in momentum space we still have to Fourier transform with respect to the position of the sink, 
    \begin{equation}
        \langle \mathcal{O}(n_1) \mathcal{O}(n_2)  \mathcal{O}(n_3) \rangle^{(1)}  = \sigma_{\text{tot}}^{-1} \int d^4 x_0 \, e^{i q \cdot x_0} \, \mathcal{G}^{(1)}(x_0) \,. \label{eq:OOO Fourier transform from position space function}
    \end{equation} 

    As before, it is enough to follow a single term of \eqref{eq:OOO 1-loop position space expression}, say the one depending on $\gamma_{12}$ written in \eqref{Cresult}. Were it not for the factor $(x_{0} \cdot n_3 - i \epsilon)$, the remaining Fourier integral would be exactly the one encountered for two detectors,
    \begin{align} 
         \int d^4 x_0  \, e^{i q \cdot x_0} \frac{2 i \pi^5 c_1 \mathcal{R} \left( \zeta_2-\text{Li}_2\!\left(\tfrac{\gamma_{12}-1}{\gamma_{12}}\right)\right)}{(x_0 \cdot n_1 - i \epsilon)(x_0 \cdot n_2 - i \epsilon)} = \frac{128 \, i \, \pi^8 \, c_1 \, \mathcal{R}}{q^2 \, (n_1 \cdot n_2)} \, F^{(1)}(z_{12}) \, . \label{eq:FTnoblue}
    \end{align}
    Here $F^{(1)}$ is the one-loop double scalar flow correlation of \cite{Belitsky:2013xxa}, which in the interior of the physical region ($0 < z < 1$) is simply
    \begin{align} \label{F1result}
        F^{(1)}(z) = - \frac{z}{4} \, \frac{\log(1-z)}{1-z}\,.
    \end{align}
    At the end point $z=1$ this expression has to be supplemented by a contact term, and the full distribution is given in eq.~\eqref{eq:ep_F1}.
    The analogue of this end-point region in the case of three-detector correlators is the coplanar limit, as seen already at Born level in \eqref{eq:OOO Born level expression through correlators rest frame}. 
    We postpone the end-point discussion to the end of this section.

    In the presence of the extra $(x_{0} \cdot n_3 - i \epsilon)$ factor in eq.~\eqref{Cresult}, we have 
    \begin{align} 
        \widetilde{\mathcal{G}}^{\, (1)}_{0124}(z_{ij}) = \int d^4 x_0  \frac{2 \, i \pi^5 \, c_1 \, \mathcal{R}\, e^{i q \cdot x_0}}{(x_0 \cdot n_1 - i \epsilon)(x_0 \cdot n_2 - i \epsilon){(x_0 \cdot n_3 - i \epsilon)}}\,\left( \zeta_2-\text{Li}_2\!\left(\tfrac{\gamma_{12}-1}{\gamma_{12}}\right)\right)\,. \label{eq:FTyesblue}
    \end{align}
    The simplest way to deal with this factor  is to introduce a Schwinger parameter for it
    \begin{align} \label{eq:schwinger3}
        \frac{1}{x_0 \cdot n_3 - i \epsilon} = i \int_0^\infty d\omega_3 \, e^{-i \omega_3 (n_3 \cdot x_0)} \,,
    \end{align}
    whose only effect is to shift the momentum $q$ of the two-detector case \eqref{eq:FTnoblue} to  $\tilde{q} = q - \omega_3 n_3$,
    \begin{align}
         \widetilde{\mathcal{G}}^{\, (1)}_{0124}(z_{ij}) = i \int_0^\infty d \omega_3 \; \frac{128 \, i \, \pi^8 \, c_1 \, \mathcal{R}}{\tilde{q}^2 \, (n_1 \cdot n_2)} \, F^{(1)}\big( z_{12}(\tilde{q})\big) \label{shiftedFT} \,,
    \end{align}
    where $z_{12}(\tilde{q})$ is given by eq.~\eqref{eq:zij} for $i,j=1,2$ with $q$ replaced by the shifted momentum~$\tilde{q}$.

    The range of integration over the Schwinger parameter is fixed by the support of $F^{(1)}$. One simple way to understand this range is by evaluating the norm of the shifted momentum $\tilde{q}^2 = (q-\omega_3n_3)^2 = q^2 - 2 \omega_3 (q \cdot n_3)$, which constrains the integral to be evaluated between $ 0 \leq \omega_3 \leq \frac{q^2}{2(q\cdot n_3)}$, in order to ensure that $\tilde{q}$ is not space-like.
    Hence, it is convenient to change variables to $\omega_3 = \frac{q^2}{2 (q\cdot n_3)} \, t$ and after using the explicit expression for $F^{(1)}$ given in eq.~\eqref{F1result}, one can write eq.~\eqref{shiftedFT} as
    \begin{align} \label{eq:G one loop FT in terms of one ingral}
        \widetilde{\mathcal{G}}^{\, (1)}_{0124}(z_{ij}) = \frac{8 \, \pi^8\, q^2 \, c_1 \, \mathcal{R}}{(q \cdot n_1)(q \cdot n_2)(q\cdot n_3)} \int_0^1 dt \; \frac{\log\left[ 1 - \frac{z_{12}(1-t)}{(1-t z_{13})(1-t z_{23})}\right]}{(1-t z_{13})(1-t z_{23}) - z_{12}(1-t)} \,.
    \end{align}
    To rewrite this integral in a way that is simpler to solve, we introduce the variables\footnote{The variables $\mathbf{z}_{ij}^\pm$ are related to $w_k,\bar{w}_k$ with $k \neq i,j$ of \cite{Yan:2022cye} via $\mathbf{z}_{ij}^- = w_k/(1+w_k)$ and $\mathbf{z}_{ij}^+ = \bar{w}_k/(1+\bar{w}_k)$, for the choice of branch $\Delta_1 = i \sqrt{\mathbf{z}^2}$, where $\Delta_1$ is defined in eq. (26) of \cite{Yan:2022cye}.}
    \begin{align}
        \mathbf{z}^\pm_{ij}  = \frac{(z_{ik}+z_{jk}-z_{ij}) \pm i \, \sqrt{\mathbf{z}^2}}{2\, z_{ik} z_{jk}} \,,  \label{eq:complex roots z_ij^pm}
    \end{align}
    with $\mathbf{z}^2$ as given in \eqref{eq:z bold squared} and where the label $k$ refers to the third detector not considered in the pair $(ij)$. These variables correspond to the complex conjugate roots of the denominator of the integrand in eq. \eqref{eq:G one loop FT in terms of one ingral}. When we approach the coplanar configuration they converge to the same real value,
    \begin{align} \label{eq:coplanar limit of z_ij^pm}
        \mathbf{z}^\pm_{ij} \underset{\mathbf{z}\rightarrow 0}{\longrightarrow} \mathbf{z}_{ij} = \frac{(z_{ik}+z_{jk}-z_{ij})}{2\, z_{ik} z_{jk}} \, .
    \end{align}
        Expressed in terms of these new variables, the $t$-integral in eq.~\eqref{eq:G one loop FT in terms of one ingral} is $-T_{12}$, where
    \begin{align}\label{eq:form of integral for 1 loop result}
        &T_{ij} = \int_0^1 dt \, \frac{\log\left( \frac{Q_{ij}}{P_{ij}} \right)}{P_{ij}} \,\, , \quad \text{with} \quad P_{ij}(t) = z_{ik}z_{jk} (t- \mathbf{z}_{ij}^+)(t- \mathbf{z}_{ij}^-) \,\, ,\\
        &Q_{ij} = (1 - t \, z_{ik})(1 - t \, z_{jk}) \,\, , \qquad z_{ik}z_{jk}(\mathbf{z}_{ij}^+ - \mathbf{z}_{ij}^-) = i \, \sqrt{\mathbf{z}^2} \, . \nonumber
    \end{align}
    These are the phase space integrals $I_{ij}$ of appendix \ref{app:phase space integrals}, given in closed form by \eqref{eq:I alpha beta expression},
    \begin{align} \label{eq:relation one-loop integrals and I_ij}
        T_{ij} = I_{ij} \, .
    \end{align}

    Using \eqref{eq:relation one-loop integrals and I_ij} we then find  
    \begin{align} \label{eq:G_0124 1-loop momentum space}
        \widetilde{\mathcal{G}}^{\, (1)}_{0124}(z_{ij}) = - \frac{8 \, \pi^8\, q^2 \, c_1 \, \mathcal{R}}{(q \cdot n_1)(q \cdot n_2)(q\cdot n_3)} \, I_{12} \, .
    \end{align}
    Since the overall factors in \eqref{eq:G_0124 1-loop momentum space} are symmetric under the exchange of the detectors, assembling the full triple-scalar event shape at one loop \eqref{eq:OOO Fourier transform from position space function} is trivial. 
    Dividing by the total cross section \eqref{eq:sigma_tot final expression} and making the same identification of the $y$- and $Y/S$-structures as before, we obtain
    \begin{align} \label{eq:OOO 1 loop from correlators final expression}
        \langle \mathcal{O}(n_1) \mathcal{O}(n_2)  \mathcal{O}(n_3) \rangle^{(1)} &=  \frac{3 g^2}{128 \pi^5}\frac{\langle S_1 \rangle \langle S_2 \rangle \langle S_3 \rangle}{(q \cdot n_1)(q \cdot n_2)(q\cdot n_3)} \sum_{i<j} I_{ij}  \\
        &= \frac{3 g^2}{64 \pi^5}\frac{\langle S_1 \rangle \langle S_2 \rangle \langle S_3 \rangle}{(q \cdot n_1)(q \cdot n_2)(q\cdot n_3)} \frac{\mathcal{A}}{\sqrt{\mathbf{z}^2}} \,, \nonumber
    \end{align}
    where we defined
    \begin{align} \label{eq:curly A def}
    \!\!\!\!\mathcal{A} &\equiv \sum_{i=1}^{3} \left[ \text{Cl}_2(2 \phi_i - E) - \text{Cl}_2(2 \phi_i) \right] - \frac{E}{2} \log \left( \frac{(\mathbf{z}^2)^3}{z_{12}^2 z_{13}^2 z_{23}^2 (1-z_{12})(1-z_{13})(1-z_{23})} \right) \,.
    \end{align}
    The Clausen function $\text{Cl}_2$ as well as the variables $\phi_i$ and $E$, which are functions of $z_{ij}$, are defined at the end of appendix~\ref{app:phase space integrals}. In figure~\ref{fig:one loop equilateral plot} we plot \eqref{eq:OOO 1 loop from correlators final expression} up to normalisation factors, for an equilateral configuration ($z_{12} = z_{13} = z_{23} = z$), for $0 \le z \le 3/4$.
    \begin{figure}[t]
        \centering
        \includegraphics[scale=0.65]{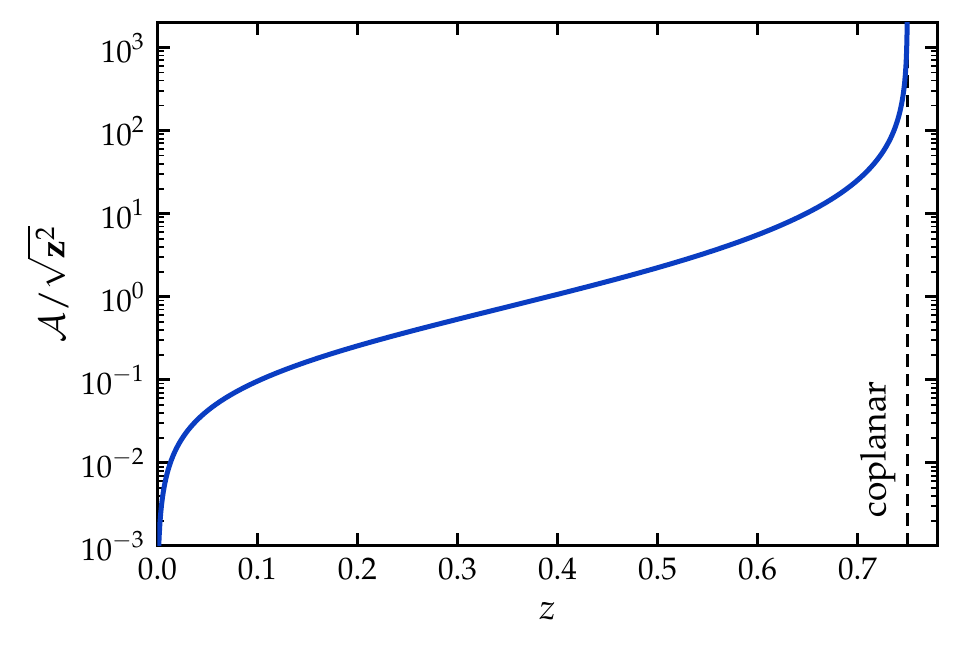}
        \caption{One-loop contribution to the triple-scalar detector correlator $\langle \mathcal{O}(n_1) \mathcal{O}(n_2) \mathcal{O}(n_3) \rangle$ at weak coupling as a function of $z$ in an equilateral configuration ($z_{12} = z_{13} = z_{23} = z$). The coplanar configuration corresponds to $z=3/4$ and is represented by a dashed vertical line.}
        \label{fig:one loop equilateral plot}
    \end{figure}
    In this case $\mathbf{z}^2 = z^2 (3-4z)$, so that the physical range is $0 \le z \le 3/4$, which corresponds to a common angle between the detectors that goes from $0$ to $2\pi/3$. From figure~\ref{fig:one loop equilateral plot} we observe that the one-loop event shape is positive and grows monotonically between the two end points, which are two of the singular configurations of figure~\ref{fig:kin-limits}. 

    For $z \to 0$ the three detectors become collinear, as in figure~\ref{fig:kin-limits}(b), and the one-loop event shape vanishes linearly,
    \begin{align} \label{eq:small z behavior A/z}
        \frac{\mathcal{A}}{\sqrt{\mathbf{z}^2}} = \frac{3}{4}\, z + \frac{7}{4}\, z^2 + O(z^3) \, .
    \end{align}
    More generally, when all the $z_{ij}$ are small we find $\mathcal{A}/\sqrt{\mathbf{z}^2} \simeq (z_{12}+z_{13}+z_{23})/4$, which corresponds to the power $\lambda^1$ in \eqref{eq:collinear}. Physically, three collinear scalars can only be produced if the gluon recoils against them with half of the total energy, and the squared amplitude of this process, which is proportional to $\sum_{i<j} s_{ij}/(s_{i4}\, s_{j4})$ as in \eqref{eq:OOO one loop formula 2}, vanishes when the scalars are collinear.

    At $z = 3/4$ the detectors are coplanar and surround the source, as in figure~\ref{fig:kin-limits}(c). This is the configuration that supports the Born-level result \eqref{eq:OOO Born level expression through correlators rest frame}, and the one-loop event shape diverges there as
    \begin{align}
        \frac{\mathcal{A}}{\sqrt{\mathbf{z}^2}} \simeq - \frac{4\pi}{\sqrt{3-4z}} \, \log\big( 4\,(3-4z) \big) \, .
    \end{align}
    The divergence comes from the region where the gluon is soft or collinear to one of the scalars, so that the whole momentum of the source flows along the directions of the three detectors. For general $z_{ij}$ this divergence follows from \eqref{eq:curly A def} with $E \to 2\pi$,
    \begin{align}
        \frac{\mathcal{A}}{\sqrt{\mathbf{z}^2}} \simeq \frac{\pi}{\sqrt{\mathbf{z}^2}} \, \log \left( \frac{z_{12}^2\, z_{13}^2\, z_{23}^2\, (1-z_{12})(1-z_{13})(1-z_{23})}{(\mathbf{z}^2)^3} \right) ,
    \end{align}
    and it is not integrable at $\mathbf{z}=0$. This is the three-detector analogue of the back-to-back limit of two-detector event shapes. Notice that $\mathbf{z}=0$ alone does not imply a divergence. When the three coplanar directions lie strictly within a half-plane, as is the case for $z \to 0$, we have $E \to 0$ instead and \eqref{eq:OOO 1 loop from correlators final expression} remains finite.

    The analysis of the end-point region detailed in appendix~\ref{app:endPoints} extends \eqref{eq:OOO 1 loop from correlators final expression} to the coplanar configurations, where it becomes a distribution, 
    \begin{align} \label{FtotalPlusEnd}
        \langle \mathcal{O}(n_1) \mathcal{O}(n_2)  \mathcal{O}(n_3) \rangle^{(1)} &= \frac{3 g^2}{128 \pi^5}\frac{\langle S_1 \rangle \langle S_2 \rangle \langle S_3 \rangle}{(q \cdot n_1)(q \cdot n_2)(q\cdot n_3)} \, \times \nonumber \\
        & \times \sum\limits_{1 \leq i < j \leq 3}\left( \left[ I_{ij} \right]_+ - 4 \pi \zeta_2 \, \hat{\Theta}(z_{ij}) \, \delta(\mathbf{z})\right) \,,
    \end{align}
    where $[\dots]_+$ is the plus prescription (see appendix \ref{app:endPoints}) in $\mathbf{z}$ that subtracts the non-integrable part of each term at $\mathbf{z}=0$, over the region $\mathbf z^2<z_{12}z_{13}z_{23}(1-\mathbf z_{ij})$. The contact term is supported on the coplanar configurations of the Born-level result \eqref{eq:OOO Born level expression through correlators rest frame}.

\subsection{Strong coupling} \label{sec:strong}

    Complementary to the weak-coupling analysis of the previous subsection, we now compute correlation functions of three $\mathbf{20'}$ scalar detectors in $\mathcal{N}=4$ SYM at strong coupling.
    The discussion is split into two halves. 

    In section~\ref{sec:strong_coupling_setup}, we write down the Mellin amplitude of the connected part of the correlator $\langle O_p O_2 O_2 O_2 O_p \rangle$ at strong coupling, following results published in ref.~\cite{Goncalves:2023oyx}.
    We then discuss the special case of eq.~\eqref{eq:multi-point_Energy_Correlator_from_Mellin} needed to extract the triple-detector correlator from this Mellin amplitude. 
    Demanding convergence of the inverse Mellin transform that has to be performed puts a constraint on the $R$-symmetry polarisations that goes beyond that which is imposed by removing cross-talk (see eq.~\eqref{eq:rholocus}).

    Imposing this constraint on the polarisations leads to the well-defined observable that we evaluate in section~\ref{sec:strong_coupling_result}.
    The results of the computation are the expressions \eqref{eq:strong_coupling_p=3} and \eqref{eq:general_p_result} for the scalar detector correlator in the $O_3$ and general $O_p$ background, respectively. 
    As in the two-detector case, the strong-coupling event shapes are completely regular functions of the angles $z_{ij}$.
    More specifically, they are quadratic polynomials.
    We end the section with a brief discussion of the heavy source (i.e.~large $p$) limit, in which the angular dependence is washed out and the distribution becomes homogeneous to leading order in $p$.

    \subsubsection{Setup}\label{sec:strong_coupling_setup}

    At strong coupling, the reduced Mellin amplitude \eqref{eq:MellinToReduced} of the correlation function $\langle O_p O_2 O_2 O_2 O_p \rangle$ is given by\footnote{The prefactor in front of the sum
    $\widetilde{M}_{p222p}^{(I)} + \widetilde{M}_{p222p}^{(II)}$ in eq.~\eqref{eq:N=4_example} comes from a combination of three sources. Firstly, it converts from unit normalised operators to the normalisation \eqref{eq:two pt function O_p} that we use, i.e.~$O_p^{\text{ours}} = \sqrt{p} \left( \frac{N_c}{8\pi^2} + \mathcal{O}(1/N_c) \right)^{p/2} O_p^{\text{unit}}$. 
    Secondly, it restores the $1/N_c^3$ scaling of the leading connected contribution to the $p222p$ correlator, which the authors of ref.~\cite{Goncalves:2023oyx} chose to suppress in their expression for the Mellin amplitude.
    Thirdly, the amplitude printed in ref.~\cite{Goncalves:2023oyx} is normalised independently of $p$, and it differs from the reduced Mellin amplitude of unit normalised operators by the factor $2p/\Gamma(p-1)$. We fixed this factor by factorisation on the exchange of $O_2$, using the protected OPE coefficients $C_{p_1 p_2 p_3} = \sqrt{p_1 p_2 p_3}/N_c$  \cite{Lee:1998bxa}. \label{fn:mellin_strong_coupling}} \cite{Goncalves:2023oyx}
\begin{align}\label{eq:N=4_example}
        \widetilde{M}_{p222p} =
        \frac{4 \sqrt{2} \, p^2}{\Gamma(p-1)} \left( \frac{N_c}{8\pi^2} \right)^{p+3} \frac{1}{N_c^3} \left(\widetilde{M}_{p222p}^{(I)} +
        \widetilde{M}_{p222p}^{(II)}\right)
    \end{align}
    where
    \begin{align}
        \widetilde{M}_{p222p}^{(I)} = \sqrt{2} p^2 (p-2) 
        \frac{y_{01}^2 y_{02}^2 y_{03}^2 y_{14}^2 y_{24}^2 y_{34}^2}{\left(y_{04}^2\right)^{3-p}} \, \delta_{04}(\widetilde{M}^{(1;23)}+\widetilde{M}^{(3;12)}+\widetilde{M}^{(2;31)}),
    \end{align}
    with
    \begin{align}
        \widetilde{M}^{(a;ij)} = \frac{1}{(\delta_{0i}-1)(\delta_{a 4}-1)} + \frac{1}{(\delta_{0j}-1)(\delta_{a 4}-1)} + \frac{1/p}{1-\delta_{0i}}+ \frac{1/p}{1-\delta_{0j}}+ \frac{2/p}{1-\delta_{a4}}
    \end{align}
    as well as
    \begin{align}
        \widetilde{M}^{(II)}_{p222p} = - \sqrt{2} p (p-2) \left(y_{04}^2\right)^{p - 3}(\widetilde{M}_{123}+\widetilde{M}_{231}+\widetilde{M}_{312}+\widetilde{M}_{132}+\widetilde{M}_{321}+\widetilde{M}_{213})
    \end{align}
    and
    \begin{align}
        \frac{\widetilde{M}_{ijk}}{ \mathcal{R}_{ijk}} &=   \delta_{04} \hspace{-1 mm}\left[ \frac{\delta_{i4}}{(\delta_{0k}-1)(\delta_{j4}-1)}
        +
        \frac{\delta_{0j}}{(\delta_{k4}-1)(\delta_{0i}-1)} + \frac{1+\delta_{04}-p(\delta_{0i}+\delta_{j4}+\delta_{ij}-2)}{p(\delta_{j4}-1)(\delta_{0i}-1)}
        \right]\hspace{-0.1 cm}.\hspace{-0.1 cm} \label{eq:Mijk}
    \end{align}
    Here, $\mathcal{R}_{ijk} = y_{0i}^4 y_{j4}^4 y_{0k}^2 y_{k4}^2$ is the $R$-symmetry structure defined in eq.~\eqref{eq:R_ijk structure def}.
    Note that in the above we have already chosen $y_{12}^2=y_{13}^2=y_{23}^2=0$ so as to not have cross-talk between detectors. 
    While necessary, this condition is not sufficient to guarantee finiteness of the scalar detector correlator. 

    To understand which restriction on the polarisations renders the scalar detector correlator finite, and furthermore, as a means to extract the concrete value of that finite observable from the Mellin amplitude \eqref{eq:N=4_example}, let us analyse the $k=3$, $\Delta_1 = \Delta_2 = \Delta_3 = 2$ and $\Delta_O = p$ special case of eq.~\eqref{eq:multi-point_Energy_Correlator_from_Mellin}.
    To do so, we use the three-variable hypergeometric function
    \begin{align}\label{eq:def_Fai_c}
         F_3(a_1,a_2,a_3;c;z_{23},z_{13},z_{12}) &=
        \sum\limits_{r,s,t=0}^\infty
        \frac{(a_1)_{r+s} (a_2)_{r+t}(a_3)_{s+t}}
        {(c)_{r+s+t}r! s!t!}z_{12}^{r} z_{23}^{t} z_{13}^{s}
    \end{align}
    as well as the five independent variables 
    \begin{align} \label{eq:a_i vars def}
        a_i := \delta_{0i} + \delta_{i \, 4}-1 \quad \text{with } i \in \{1,2,3\}
    \end{align}
    and
    \begin{align} \label{eq:b_i vars def}
        b_i := \delta_{0i} - \delta_{i \, 4} \quad \text{with } i \in \{1,2\}.
    \end{align}
    Furthermore, it is convenient to introduce the notation
    \begin{align} \label{eq:z_i's and a def}
        z_1 \equiv z_{23} \,\, ,  \quad z_2 \equiv z_{13} \,\, , \quad z_3 \equiv z_{12} \,\, , \quad a \equiv a_1 + a_2 +a_3 \, ,
    \end{align}
    which allows us to express the triple-detector correlator as
    \begin{align}\label{eq:five-point_integration}
        \langle \mathcal{O}(n_1)\mathcal{O}(n_2)\mathcal{O}(n_3) \rangle_{q} = \frac{1}{8}\frac{\mathcal{N}(q^2)}{\sigma_{\text{tot}}} \int \frac{d^3 a_i}{(2\pi i)^3}  K_3(a_i, z_{i})  \int \limits \frac{d^2 b_i}{(2\pi i)^2} \, \widetilde{M}_{p222p}(a_i,b_i).
    \end{align}
    The overall factor of $1/8$ is the Jacobian for changing from the measure \eqref{eq:Mellin integration measure} to $d^3a_i d^2 b_i$. 
    Two further contributions to the overall normalisation come from
    \begin{align}\label{eq:N(q^2)}
        \mathcal{N}(q^2) = 2 \pi^6 (q^2/4)^{p-2} \, ,
    \end{align}
    and
    \begin{align} \label{eq:sigma_tot general p}
        \sigma_{\text{tot}} = \frac{2\pi^3 (q^2/4)^{p-2}}{(8 \pi^2)^p \Gamma(p) \Gamma(p-1)} p N_c^p (Y \cdot \overline{Y})^p  \left[ 1+  O\left(\frac{1}{N_c^2} \right)\right]\,.
    \end{align}
    Finally, the kernel $K_3$ is given by
    \begin{align}\label{eq:five-point_K}
        K_3(a_i,z_i)  = \left(\prod\limits_{i=1}^{3} \frac{\Gamma\left(a_i+\tfrac{1-a}{2}\right)\Gamma(a_i) }{z_{i}^{a_i+\tfrac{1-a}{2}}(q\cdot n_i)} \right)\frac{F_3\big(a_1,a_2,a_3;\tfrac{2p+a-5}{2};z_1,z_2,z_3\big)}{\Gamma\left(\tfrac{2p+a-5}{2}\right)} .
    \end{align}
    Note that this function only depends on the $a$-variables and not on the two $b$-variables. 
    This is analogous to how the kernel for the two-detector case only depends on one of the two independent Mellin variables of a four-point function. 

    In order to obtain a finite detector correlator, we need to make sure that the $b_1$ and $b_2$ integrals in eq.~\eqref{eq:five-point_integration} converge.
    That is, we need to remove the slowly decaying contributions that behave as $\mathcal{O}\left(\tfrac{1}{b_1}\right)$ or $\mathcal{O}\left(\tfrac{1}{b_2}\right)$ at large $|b_i|$.
    This can be achieved if and only if the polarisations are either chosen such that the amplitude \eqref{eq:N=4_example} identically vanishes, or the restriction 
    \begin{align}
        \frac{y_{01}^2}{y_{14}^2} =
        \frac{y_{02}^2}{y_{24}^2} =
        \frac{y_{03}^2}{y_{34}^2} \equiv \rho \, , \label{eq:rholocus}
    \end{align}
    is enforced.
    Since for $y_{ij}^2=0$ ($i,j \in$ detectors) the correlator depends on the detector polarisations only through $y_{0i}^2$ and $y_{i4}^2$, this amounts to the stronger condition $Y_1=Y_2=Y_3$ of section~\ref{sec:cross-talk}, up to normalisation of the $Y_i$.
    After performing this projection, $\widetilde{M}_{p222p}$ significantly simplifies. 
    Concretely, we obtain
    \begin{align}
    &\widetilde{M}_{p222p}^{(I)} +
        \widetilde{M}_{p222p}^{(II)} = 2 \sqrt{2} (2-p) \rho^{-3} y_{01}^4 y_{02}^4 y_{03}^4 \left(y_{04}^2\right)^{p-3} \cdot \nonumber \\
        & \frac{(a-2 p+3) \big((p-1)(a-2p+1)-p \, (\Delta-2)\big)\, P(a_i,b_i)}{(a_1-b_1-1) (a_1+b_1-1) (a_2-b_2-1) (a_2+b_2-1) (b_1+b_2-a_3+1)
        (b_1+b_2+a_3-1)}, \label{eq:Mp222p_ad}
    \end{align}
    where $P$ is the polynomial
    \begin{align}
        P(a_i,b_i) &= b_1^2 (1-a_2)(a -2a_2-1)-b_1 b_2 (2a_1-a+1)
        (2a_2-a+1) \nonumber\\
        &-b_2^2 (1-a_1)  (2a_1-a+1) +(a-3)(a_1-1)(a_2-1)
        (a_3-1).
    \end{align}
    Note that in writing eq.~\eqref{eq:Mp222p_ad}, we have replaced the constrained $\delta$-Mellin variables by the unconstrained $a_i$ and $b_i$ for $\Delta_O = p$ and generic $\Delta_1=\Delta_2=\Delta_3=\Delta$.
    Of course, we should ultimately set $\Delta=2$.
    However, leaving $\Delta$ generic allows us to more conveniently describe the integration contours of the Mellin variables.
    The latter are parallel to the imaginary axis with real parts determined by the constraints
    \begin{align}\label{eq:Mellin_constraints}
        \mathrm{Re}(\delta_{i0}), \mathrm{Re}(\delta_{4i}) > 1 \quad  \mathrm{Re}(\delta_{ij}) > 0 \quad \mathrm{Re}(\delta_{04})>-1.
    \end{align}
    These constraints have no solutions for $\Delta$ strictly equal to 2. 
    However, solutions do exist for $\Delta = 2 + 2\epsilon$ with any $\epsilon>0$.
    A convenient way to describe the $a_i$ and $b_i$ integration contours is hence to formally set $\Delta$ to $2 + 2\epsilon$ and then take the $\epsilon \rightarrow 0 $ limit after performing the integrals.

    \subsubsection{Result}\label{sec:strong_coupling_result}

    Let us now evaluate the inverse Mellin transform \eqref{eq:five-point_integration} with the $\Delta = 2 + 2 \epsilon$ contour prescription described in the previous paragraph.
    To start off, we consider the case $p=3$ that was also the focus of the weak-coupling analysis of section~\ref{sec:weak}.
    With $\Delta = 2 + 2 \epsilon$, a solution to the constraints \eqref{eq:Mellin_constraints} is
    \begin{align}\label{eq:contours}
        \mathrm{Re}(a_i) = 1+ \epsilon \quad \text{and} \quad -\frac{\epsilon}{2}<\mathrm{Re}(b_i)<\frac{\epsilon}{2}.
    \end{align}
    On this contour the kernel~\eqref{eq:five-point_K} is also taken at $\Delta=2+2\epsilon$, i.e.\ with $\Gamma\big(a_i+\tfrac{1+2\epsilon-a}{2}\big)$ and $z_i^{-(a_i+\frac{1+2\epsilon-a}{2})}$, so that $\mathrm{Re}(\delta_{jk})=\epsilon/2>0$ as required by~\eqref{eq:Mellin_constraints}. 
    In the $\epsilon \rightarrow 0$ limit, the $b_i$ contours get pinched between two poles.
    Performing the $b_i$ integral with integrand \eqref{eq:Mp222p_ad} over the contours \eqref{eq:contours} gives the simple answer
    \begin{align}
        \int \frac{d b_1}{2\pi i}
        \frac{d b_2}{2\pi i} \left( \widetilde{M}_{32223}^{(I)} +
        \widetilde{M}_{32223}^{(II)} \right) = 2 \sqrt{2} \rho^{-3} y_{01}^4 y_{02}^4 y_{03}^4 \, (a-3) \, (a-5).
    \end{align}
    We hence find
    \begin{align}\label{eq:five-point_integration_back_to_back}
        \langle \mathcal{O}(n_1)\mathcal{O}(n_2)\mathcal{O}(n_3) \rangle_{q} = \frac{3}{2}\frac{\langle S_1 \rangle \langle S_2 \rangle\langle S_3 \rangle}{64 \pi^3} \int \frac{d^3 a_i}{(2\pi i)^3}  K_3(a_i, z_{i})   (a-3)(a-5) \, ,
    \end{align}
    where $K_3(a_i,z_i)$ is the integral kernel \eqref{eq:five-point_K} and we specified $p=3$ in eqs.~\eqref{eq:N(q^2)} and \eqref{eq:sigma_tot general p} to determine the prefactor 
    \begin{align}
        \frac{1}{8} \cdot \sigma_{\text{tot}}^{-1} \cdot \mathcal{N}(q^2) \cdot  [2 \sqrt{2} \rho^{-3} y_{01}^4 y_{02}^4 y_{03}^4] \cdot 36 \sqrt{2} \left( \frac{N_c}{8\pi^2} \right)^{6} \cdot \frac{1}{N_c^3} = \frac{3}{2} \frac{\langle S_1 \rangle \langle S_2 \rangle\langle S_3 \rangle}{64 \pi^3}.
    \end{align}
    Evaluating the remaining contour integrals over $a_1$, $a_2$ and $a_3$ produces the final result
    \begin{align}\label{eq:strong_coupling_p=3}
        \langle \mathcal{O}(n_1)\mathcal{O}(n_2)\mathcal{O}(n_3) \rangle_{q} = 8 \cdot \left(\prod\limits_{i=1}^3 \frac{\langle S_i \rangle}{4\pi (q \cdot n_i)} \right) \sum\limits_{i\leq j}^3 z_i z_j \, ,
    \end{align}
    for the correlation function of three $\mathbf{20'}$-based scalar detector operators in a background created by a pair of $O_p$ half-BPS scalars with $p=3$. 

    The above result for $p=3$ can be readily extended to general $p$.
    Using the general $p$ expressions for $\sigma_{\text{tot}}$ and $\mathcal{N}(q^2)$ given in eqs.~\eqref{eq:N(q^2)} and \eqref{eq:sigma_tot general p} leads to the $p \geq 3$ generalisation
    \begin{align}
        \langle \mathcal{O}(n_1)\mathcal{O}(n_2)\mathcal{O}(n_3) \rangle_{q} = &\frac{1}{4}\frac{\langle S_1 \rangle \langle S_2 \rangle\langle S_3 \rangle}{64 \pi^3}  p \, (p-2) \, \Gamma(p) \cdot \nonumber \\
        &\int \frac{d^3 a_i}{(2\pi i)^3}  K_3(a_i, z_{i})   \tfrac{p-1}{2} \, (a-2p+3)(a-2p+1)
    \end{align}
    of eq.~\eqref{eq:five-point_integration_back_to_back}.
    Performing the three remaining integrals yields
    \begin{align}\label{eq:general_p_result}
         \langle \mathcal{O}(n_1)\mathcal{O}(n_2)\mathcal{O}(n_3) \rangle_{q} = 2p \, (p-1)(p-2) \cdot \left(\prod\limits_{i=1}^3 \frac{\langle S_i \rangle}{4\pi(q \cdot n_i)} \right) Q_p(z_1,z_2,z_3),
    \end{align}
    where $Q_p$ is the quadratic polynomial
    \begin{align}\label{eq:Q_p}
         Q_p(z_1,z_2,z_3) =  \frac{2}{p}
        \sum\limits_{i\leq j}^3 z_i z_j + (p-3)\sum\limits_{i=1}^3 z_i + \frac{(p-1)(p-2)(p-3)}{2} \, .
    \end{align}

    \begin{figure}[t]
        \centering
        \includegraphics[scale=0.65]{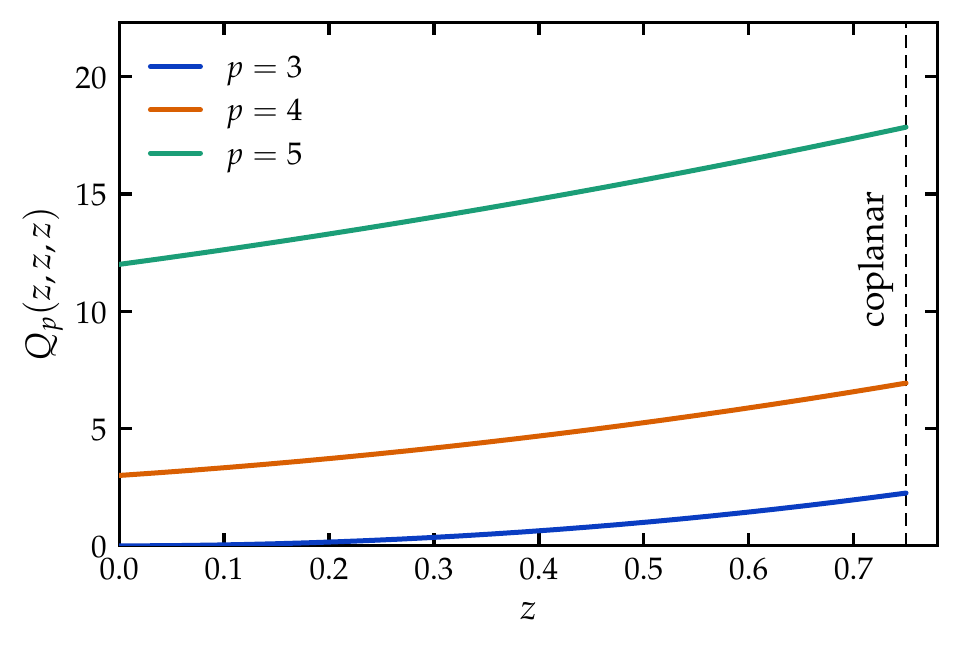}
        \caption{Triple-scalar detector correlator at strong coupling \eqref{eq:general_p_result}, up to normalisation factors, as a function of $z$ in an equilateral configuration ($z_1=z_2=z_3=z$), for $p=3,4,5$. The function plotted is the polynomial $Q_p$ defined in \eqref{eq:Q_p}. The dashed vertical line marks the coplanar configuration $z=3/4$.}
        \label{fig:strong coupling equilateral plot}
    \end{figure}

    Similarly to what we did in section~\ref{sec:one-loop} for the one-loop result at weak coupling, in figure~\ref{fig:strong coupling equilateral plot} we plot the strong-coupling result \eqref{eq:general_p_result} up to normalisation factors, for an equilateral configuration ($z_1=z_2=z_3=z$), for the values $p=3,4,5$.

    Let us first focus on $p=3$, which is the case that we studied at weak coupling, so that we can compare the end-point behaviour of weak and strong coupling. For this value of $p$ the polynomial \eqref{eq:Q_p} reduces to $Q_3(z,z,z)=4z^2$. Thus, when $z\to0$ and the three detectors become collinear, the event shape vanishes quadratically. More generally, \eqref{eq:strong_coupling_p=3} is proportional to $\sum_{i\leq j} z_i z_j$ for all values of the $z_i$. This is one power more than at one loop, where the event shape vanishes linearly, and it corresponds to the power $\lambda^2$ in \eqref{eq:collinear}. At $z=3/4$ the detectors become coplanar and surround the source. However, unlike the one-loop result which diverges here, the strong-coupling event shape is finite, as seen in figure~\ref{fig:strong coupling equilateral plot}. This behaviour is in agreement with what was anticipated in section~\ref{sec:kin-general}.

    For general $p$ the polynomial \eqref{eq:Q_p} in the equilateral configuration reads
    \begin{align}
        Q_p(z,z,z) = \frac{12}{p}\, z^2 + 3\,(p-3)\, z + \frac{(p-1)(p-2)(p-3)}{2} \, .
    \end{align}
    As can be seen in figure~\ref{fig:strong coupling equilateral plot} for $p=4,5$, the event shape is again finite in the coplanar configuration and it grows monotonically with $z$. 
    The main effect of increasing $p$ is on the constant term, which vanishes only for $p=3$. 
    The vanishing in the collinear limit is therefore specific to $p=3$, while for $p>3$ the event shape is finite and different from zero when the three detectors become collinear. 
    Moreover, the constant term grows like $p^3/2$ while the terms that depend on $z$ grow at most like $p$, so that the angular dependence becomes relatively weaker as $p$ increases. 
    This leads to a washing out of the angular dependence in the heavy-source limit as discussed below.

    It was pointed out in ref.~\cite{Chicherin:2023gxt} that the Mellin-space-detector-kernel formulation of detector correlators is particularly useful for investigating the expansion around infinite $p$, i.e.~around a heavy source state.
    This observation directly generalises to higher points.
    Indeed, since the scaling dimensions $\Delta_0$ and $\Delta_{k+1}$ associated to the sink and the source only appear in the Pochhammer symbols of the denominator in the series expansion \eqref{eq:def_K} of the hypergeometric function $\mathcal{K}$ around the collinear limit, the heavy background state expansion effectively coincides with the expansion around $z_{ij}=0$.
    In light of ref.~\cite{Chicherin:2023gxt}, this is to be expected, since both limits probe similar physics.

    On the technical level the implication is that the detector kernel dramatically simplifies at large~$p$.
    For instance, to leading order, the three-detector kernel \eqref{eq:five-point_K} is simply
    \begin{align}\label{eq:large_DeltaO_K3}
        K_3(a_i,z_i) \hspace{-0.1 cm} = \left(\prod\limits_{i=1}^{3} \frac{\Gamma(a_i+\tfrac{1-a}{2})\Gamma(a_i) }{z_{i}^{a_i+\tfrac{1-a}{2}}(q\cdot n_i)} \right) \frac{p^{\frac{5-a}{2}}}{\Gamma(p)} .
    \end{align}
    We can use this expression to obtain an immediate consistency check for the result stated in eq.~\eqref{eq:general_p_result}.
    Expanding eq.~\eqref{eq:general_p_result} around large $p$, we get 
    \begin{align}\label{eq:general_p_result_large_p}
         &\langle \mathcal{O}(n_1)\mathcal{O}(n_2)\mathcal{O}(n_3) \rangle_{q} = 2p \, (p-1)(p-2) \cdot \left(\prod\limits_{i=1}^3 \frac{\langle S_i \rangle}{4\pi(q \cdot n_i)} \right) \cdot \frac{1}{2}\, p^3 \left(1+ O(1/p) \right) \, ,
    \end{align}
    which can easily be reproduced from the leading asymptotics \eqref{eq:large_DeltaO_K3} of the detector kernel.
    Note in particular that due to the suppression by $p^{\frac{5-a}{2}}$ in the rightmost factor of \eqref{eq:large_DeltaO_K3}, only a single pole per Gamma function contributes to this calculation, namely that where the argument of $\Gamma(a_i+\tfrac{1-a}{2})$ vanishes i.e.~$a_1 = a_2 = a_3 = 1$. 
    Since the latter coincides with the power of $z_i$ in the kernel \eqref{eq:large_DeltaO_K3}, one can directly see, before doing any computations, that the independence of the $z_i$ angles in \eqref{eq:general_p_result_large_p} matches the expectation from the large $p$ asymptotics of the kernel. 

    \section{Triple-scalar detector correlators from amplitudes} \label{sec:triple detector correlators from amplitudes}
    In this section, we compute the triple-scalar detector event shape by the standard amplitude approach in order to check the results of section~\ref{sec:triple-scalar}. Readers familiar with these techniques may skip this section without loss of continuity.

    A general correlator of $k$ detector operators $\mathcal{D}_i(n_i)$ evaluated in a state created by $O_3$ can be written as\footnote{Here $|\mathcal{M}_{O_3 \rightarrow X}|^2$ is summed over the colours, $SO(6)$ indices and polarisations of the particles of $X$ and includes a symmetry factor $1/S_X$ to account for identical particles (see appendix~\ref{app:amplitudes for triple detectors correlators at weak coupling}).}
    \begin{align} \label{eq:k pt detector correlator by amplitudes}
        \langle \mathcal{D}_1(n_1) \dots \mathcal{D}_{k}(n_k) \rangle_q = \sigma_{\text{tot}}^{-1} \sum_X \int d \text{LIPS}_X \left( \prod_{i=1}^{k} w_{\mathcal{D}_i}(X) \right) |\mathcal{M}_{O_3 \rightarrow X}|^2 \, ,
    \end{align}
    where we sum over all the possible final states $X$, integrate the squared amplitudes against detector-dependent weight factors $w_{\mathcal{D}_i}$ and the total cross section $\sigma_{\text{tot}}$ is given in (\ref{eq:sigma_tot final expression}). The notation $d\text{LIPS}_X$ stands for the Lorentz invariant phase space integration measure of the final state $X$. In this work we will only deal with final states of $\ell$ massless particles with total momentum $q^\mu$, in which case
    \begin{align} \label{eq:dPS def}
        \int d\text{LIPS}_\ell = \int \left( \prod_{i=1}^{\ell} \frac{d^4 k_i}{(2\pi)^4} 2 \pi \delta_+ (k_i^2) \right) (2\pi)^4 \delta^{(4)}(q - \sum_{i=1}^{\ell} k_i) \, .
    \end{align}
    For the detectors considered here, the weights have been introduced and studied in \cite{Belitsky:2013bja}. As we have already seen in \eqref{eq:scalar detector free fields expansion}, the scalar detector $\mathcal{O}(\vec{n};S)$ has the interesting property of being non-diagonal in the basis of on-shell massless states $| k \rangle ^I = a^{\dagger \, I} (k) | 0 \rangle$. Namely, it rotates the $SO(6)$ indices of the detected scalars according to (see \cite{Belitsky:2013bja})
    \begin{align} \label{eq:non-diagonal action of scalar detector on massless on-shell states}
        \mathcal{O} (\vec{n};S) \sum_{I=1}^{6} | k \rangle ^I \langle k | ^I = \frac{\delta^{(2)}(\Omega_{\vec{k}}-\Omega_{\vec{n}})}{2 k^0} \sum_{I,J=1}^{6} S^{IJ} \, | k \rangle ^J \langle k |^I \, .
    \end{align}
    Consequently, the insertion of the scalar detector replaces, for the detected scalar $i$, the identification $\delta^{I_i J_i}$ of its $SO(6)$ index between the amplitude and its conjugate by $S^{I_i J_i}$ together with the kinematic factor. Up to one-loop order, all final states have the index of every scalar being carried by $Y$ in the amplitude and by $\overline{Y}$ in its conjugate (see appendix~\ref{app:amplitudes for triple detectors correlators at weak coupling}), so that the contraction is transformed according to 
    \begin{equation} \label{eq:Y Ybar transformation scalar weight factor}
        Y^{I_i} \delta^{I_i J_i} \overline{Y}^{J_i} \longrightarrow Y^{I_i} S^{I_i J_i} \overline{Y}^{J_i} = \langle S \rangle \, Y \cdot \overline{Y} \, ,
    \end{equation}
    where $\langle S \rangle$ was defined back in \eqref{eq:isotopic factor <S>}. The remaining $SO(6)$ contractions are left untouched. In these cases, the associated weight factor $w_{\mathcal{O}}$ is schematically\footnote{Unlike the energy flux weight factor, which is a true equality, this equation is schematic, hence the $\sim$, because of the non-diagonal action of $\mathcal{O}(n)$ and the inclusion of the factor $\langle S \rangle$ from (\ref{eq:Y Ybar transformation scalar weight factor}) which is the only $SO(6)$ structure allowed up to one-loop.}
    \begin{align} \label{eq:scalar detector weight factor}
        w_{\mathcal{O}} (k_1, \dots , k_\ell) \sim \sum_{i\in \text{scalars}} \frac{\langle S \rangle}{2k_i^0} \delta^{(2)}(\Omega_{\vec{k}_i}-\Omega_{\vec{n}}) \, .
    \end{align}
    At higher orders, (\ref{eq:scalar detector weight factor}) no longer holds as the factor $\langle S \rangle$ does not factor out in general. This stems from the fact that different $SO(6)$ structures multiplying the $\delta^{(2)}/(2k_i^0)$ factor can appear. Instead one has to apply $\delta^{I_i J_i} \rightarrow S^{I_i J_i}$ directly.

    On the other hand, the energy flux operator \eqref{eq:energy flux operator covariant def} acts on the final states $|X\rangle = | k_1 \dots k_\ell \rangle$ of $\ell$ massless particles according to
    \begin{align}
        \mathcal{E}(\vec{n}) | X \rangle = w_{\mathcal{E}} (X) | X \rangle \, ,
    \end{align}
    such that the weight factor $w_{\mathcal{E}}$ is given by
    \begin{align} \label{eq:energy flux detector weight factor}
        w_{\mathcal{E}} (k_1, \dots , k_\ell) = \sum_{i=1}^{\ell} k_i^0 \, \delta^{(2)}(\Omega_{\vec{k}_i}-\Omega_{\vec{n}}) \, .
    \end{align}

    With (\ref{eq:scalar detector weight factor}) and (\ref{eq:energy flux detector weight factor}) in hand, the correlator $\langle \mathcal{O} \mathcal{O} \mathcal{O}\rangle$ follows from  (\ref{eq:k pt detector correlator by amplitudes}) once the relevant squared amplitudes $|\mathcal{M}_{O_3 \rightarrow X}|^2$ are known. Since we will only consider scalar detectors, the only final states we need to take into account up to order $g^2$ are $|X\rangle = |sss\rangle$ and $|X\rangle = |sssg\rangle$. The computation of the associated squared amplitudes is presented in detail in appendix~\ref{app:amplitudes for triple detectors correlators at weak coupling}. We would like to point out, however, that had we wished to compute correlations involving the energy flux detector $\mathcal{E}(n)$, we would also have to consider other states such as $|X\rangle = |s s \lambda \lambda \rangle$ at order $g^2$, involving two scalars and two gluinos. 

    We now proceed to compute the triple-scalar detector correlator at Born level and at one loop.

    \subsection{Born level} \label{subsec: Born level by amplitudes}
    As stated above, the only final state we need to consider at tree level is the one consisting of three scalars $| X \rangle = | s(k_1)s(k_2)s(k_3) \rangle$. The associated squared amplitude $|\mathcal{M}_{O_3 \rightarrow sss}|^2 \equiv \sigma_0$ is given in (\ref{eq:sigma_0 final expression}), and involves the structure $(Y \cdot \overline{Y})^3$. Following (\ref{eq:Y Ybar transformation scalar weight factor}), each scalar detector will rotate one of the three contractions between $Y$ and $\overline{Y}$ such that
    \begin{align}\label{eq:(Y Ybar)^3 transformation}
        &(Y \cdot \overline{Y})^3 = \prod_{i=1}^{3} Y^{I_i} \delta^{I_i J_i} \overline{Y}^{J_i} \longrightarrow \\
        & \prod_{i=1}^{3} Y^{I_i} S_i^{I_i J_i} \overline{Y}^{J_i} \sum_{\sigma \in S_3} \frac{\delta^{(2)}\left(\Omega_{\vec{k}_{\sigma(1)}} - \Omega_{\vec{n}_1}  \right) \delta^{(2)}\left(\Omega_{\vec{k}_{\sigma(2)}} - \Omega_{\vec{n}_2}  \right) \delta^{(2)}\left(\Omega_{\vec{k}_{\sigma(3)}} - \Omega_{\vec{n}_3}  \right)}{8 \, k_{\sigma(1)}^0  k_{\sigma(2)}^0  k_{\sigma(3)}^0} \nonumber \\
        & = \prod_{i=1}^{3} \langle S_i \rangle \left( Y \cdot \overline{Y} \right)^3 \sum_{\sigma \in S_3} \frac{\delta^{(2)}\left(\Omega_{\vec{k}_{\sigma(1)}} - \Omega_{\vec{n}_1}  \right) \delta^{(2)}\left(\Omega_{\vec{k}_{\sigma(2)}} - \Omega_{\vec{n}_2}  \right) \delta^{(2)}\left(\Omega_{\vec{k}_{\sigma(3)}} - \Omega_{\vec{n}_3}  \right)}{8 \, k_{\sigma(1)}^0  k_{\sigma(2)}^0  k_{\sigma(3)}^0} \nonumber \nonumber
    \end{align}
    where $S_i^{I J}$ are the projection matrices for each scalar detector and we are summing over all six permutations of the scalars going through the detectors. Due to the symmetry of $|\mathcal{M}_{O_3 \rightarrow sss}|^2$ under the exchange of identical particles, swapping two detectors maps each term into another such that all six are equivalent. As such we can write
    \begin{align} \label{eq:OOO Born level formula}
        \langle \mathcal{O}(n_1) \mathcal{O}(n_2) \mathcal{O}(n_3) \rangle^{(0)} & = \sigma_{\text{tot}}^{-1}   \int d\text{LIPS}_3 \, \frac{\langle S_1 \rangle \langle S_2\rangle \langle S_3 \rangle}{8 k_1^0 k_2^0 k_3^0} \, 6 \, \delta^{(2)}\left(\Omega_{\vec{k}_{1}} - \Omega_{\vec{n}_1}  \right)\times \nonumber \\
        & \times \delta^{(2)}\left(\Omega_{\vec{k}_{2}} - \Omega_{\vec{n}_2}  \right) \delta^{(2)}\left(\Omega_{\vec{k}_{3}} - \Omega_{\vec{n}_3}  \right)  |\mathcal{M}_{O_3 \rightarrow sss}|^2 \, .
    \end{align}
    Performing the integration over the phase space of three massless particles yields in the rest frame of the source $q=(q^0,\vec{0})$ (see appendix~\ref{app:phase space integrals})
    \begin{align} \label{eq:OOO Born level expression rest frame}
        \langle \mathcal{O}(n_1) \mathcal{O}(n_2) \mathcal{O}(n_3) \rangle^{(0)} = \frac{3}{4 \pi^2} \langle S_1 \rangle \langle S_2 \rangle \langle S_3 \rangle \frac{\hat{\Theta}(z_{ij}) \, \delta(\vec{n}_1 \cdot (\vec{n}_2 \times \vec{n}_3))}{(q^0)^3} \, ,
    \end{align}
    where $\hat{\Theta}(z_{ij})$ was defined in \eqref{Theta}. This result can also be written in a covariant way,
    \begin{align} \label{eq:OOO Born level expression covariant way}
        \langle \mathcal{O}(n_1) \mathcal{O}(n_2) \mathcal{O}(n_3) \rangle^{(0)} = \frac{3}{4 \pi^2} \langle S_1 \rangle \langle S_2 \rangle \langle S_3 \rangle \frac{\hat{\Theta}(z_{ij}) \, \delta(\epsilon(q,n_1,n_2,n_3))}{q^2} \, ,
    \end{align}
    which reduces back to (\ref{eq:OOO Born level expression rest frame}) once in the rest frame of the source and using \eqref{eq:n's choice}. Both results agree exactly with what was obtained through the correlation functions approach in section~\ref{sec:tree}, namely (\ref{eq:OOO Born level expression through correlators}) and (\ref{eq:OOO Born level expression through correlators rest frame}).

    \subsection{One loop} \label{subsec: one loop from amplitudes}
\begin{figure}[t]
        \centering
        \includegraphics[scale=1]{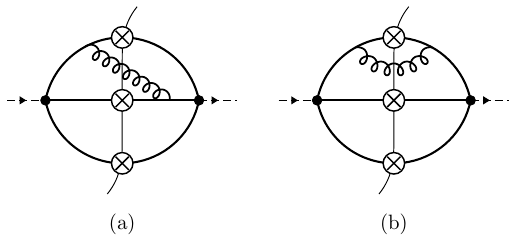}
        \caption{One-loop correction to the triple-scalar correlation. Crossed circles denote the detectors and the thin line represents the unitarity cut. Only one diagram of each type is shown. The others are obtained by attaching the gluon to the other scalar lines.}
        \label{fig:OOO one loop cut diagrams}
    \end{figure}

    We now move on to compute the one-loop term of $\langle \mathcal{O}(n_1) \mathcal{O}(n_2) \mathcal{O}(n_3) \rangle$. At this order, the only final state contributing is $|X\rangle = | s(k_1) s(k_2) s(k_3) g(k_4) \rangle$ since only scalar particles are seen by the scalar detectors. For this state we can have two different types of cut diagrams, as shown in figure~\ref{fig:OOO one loop cut diagrams}. In both, each scalar goes through one of the detectors while the gluon crosses the cut undetected. However, in the diagrams of type (a) the gluon is emitted by one of the scalars in the amplitude and absorbed by a different one in its conjugate, whereas in those of type (b) it is emitted and absorbed by the same scalar. As explained in appendix~\ref{app:amplitudes for triple detectors correlators at weak coupling}, the latter are proportional to $k_i^2$ and as such give a vanishing contribution. On the other hand, the type (a) diagrams give one term for each pair of scalars. 
    The resulting squared amplitude $|\mathcal{M}_{O_3 \rightarrow sssg}|^2$ is given by (\ref{eq:squared M_O3_sssg expression 2}) and in particular involves the same $(Y \cdot \overline{Y})^3$ structure as $|\mathcal{M}_{O_3 \rightarrow sss}|^2$. As such, it will transform in the same way as the one we have seen in (\ref{eq:(Y Ybar)^3 transformation}). Since $|\mathcal{M}_{O_3 \rightarrow sssg}|^2$ is again symmetric under permutations of the three scalar momenta (the gluon can be viewed as a spectator), each of the six terms of \eqref{eq:(Y Ybar)^3 transformation} contributes the same. Hence, for generic $n_i$ we can write\footnote{This expression is only valid for generic detector orientations $n_i$. Should we want to compute this observable in the coplanar configuration defined by $\vec{n}_1 \cdot (\vec{n}_2 \times \vec{n}_3) = 0$ we would need to consider other contributions such as a virtual correction to $\mathcal{M}_{O_3 \rightarrow sss}$.}
    \begin{align} \label{eq:OOO one loop formula 1}
        \langle \mathcal{O}(n_1) \mathcal{O}(n_2) \mathcal{O}(n_3) \rangle^{(1)}  &= \sigma_{\text{tot}}^{-1} \int d\text{LIPS}_4 \, \frac{\langle S_1 \rangle \langle S_2 \rangle \langle S_3 \rangle}{8 k_1^0 k_2^0 k_3^0} \, 6 \, \delta^{(2)}\left(\Omega_{\vec{k}_{1}} - \Omega_{\vec{n}_1}  \right) \times \nonumber \\
        & \times \delta^{(2)}\left(\Omega_{\vec{k}_{2}} - \Omega_{\vec{n}_2}  \right) \delta^{(2)}\left(\Omega_{\vec{k}_{3}} - \Omega_{\vec{n}_3}  \right) |\mathcal{M}_{O_3 \rightarrow sssg}|^2 \, .
    \end{align}
    After solving the phase space integral (see appendix~\ref{app:phase space integrals}) we arrive at
    \begin{align} \label{eq:OOO one loop final expression}
        \langle \mathcal{O}(n_1) \mathcal{O}(n_2) \mathcal{O}(n_3) \rangle^{(1)} = \frac{3 g^2}{64 \pi^5} \frac{\langle S_1 \rangle \langle S_2 \rangle \langle S_3 \rangle}{(q^0)^3} \frac{\mathcal{A}}{\sqrt{\mathbf{z}^2}} \, ,
    \end{align}
    where $\mathcal{A}$ is defined in \eqref{eq:curly A def}.
    To write (\ref{eq:OOO one loop final expression}) covariantly we must make the following replacement $(q^0)^3 \rightarrow (q \cdot n_1)  (q \cdot n_2)  (q \cdot n_3)$. Once this is done, we obtain exactly the same result as the one obtained by the correlation functions approach \eqref{eq:OOO 1 loop from correlators final expression}, such that as expected, both methods yield the same expressions.

    \section{Non-Gaussianities in scalar detector correlations} \label{sec:non-gaussianities}

\begin{figure}
        \centering
        \begin{subfigure}[b]{0.49\textwidth}
            \centering
            \includegraphics[width=\textwidth]{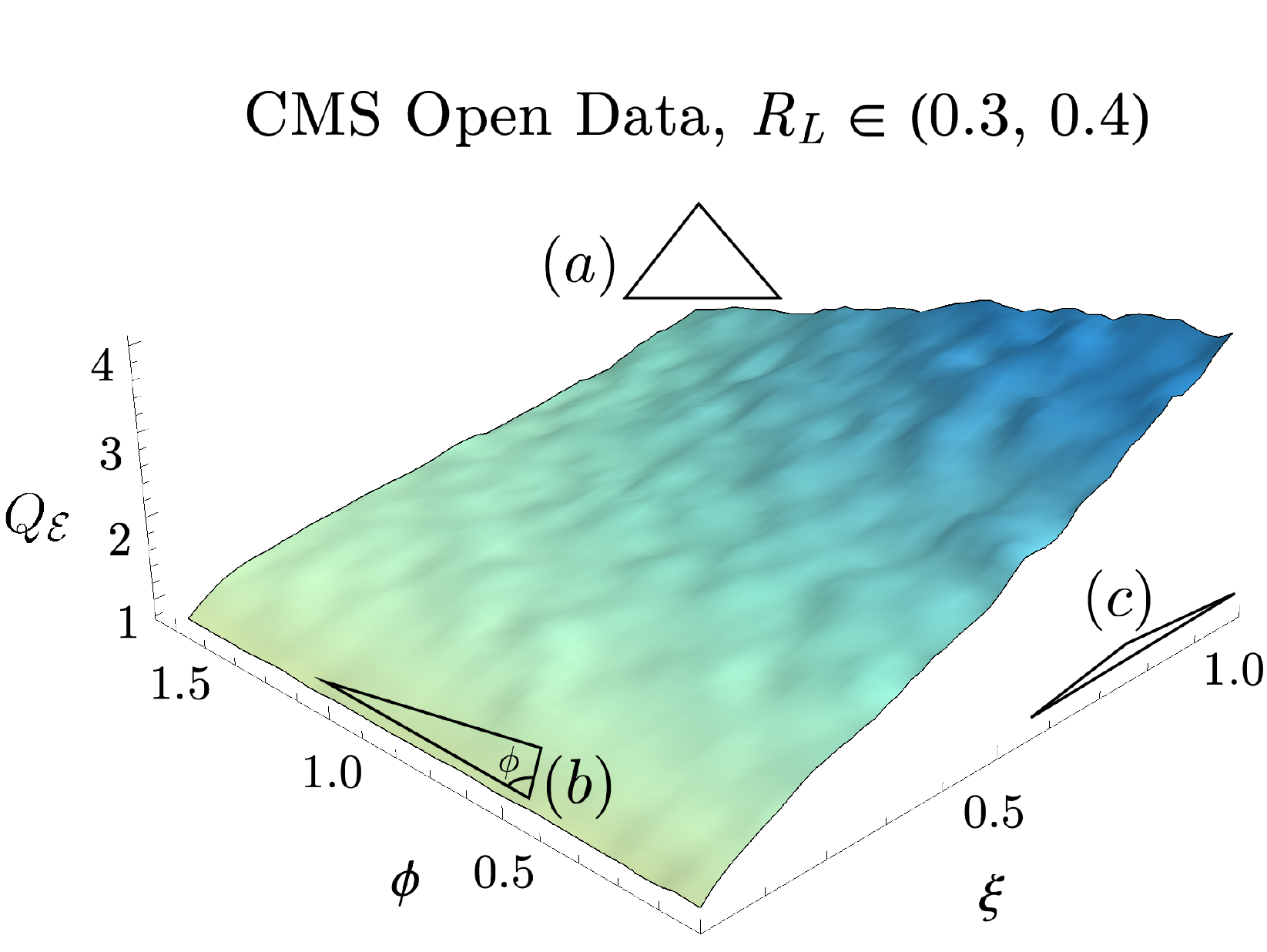}
            \caption{Measurement of $Q_\mathcal{E}$ extracted from CMS data.}
        \end{subfigure}
        \hfill
        \begin{subfigure}[b]{0.49\textwidth}
            \centering
            \includegraphics[width=\textwidth]{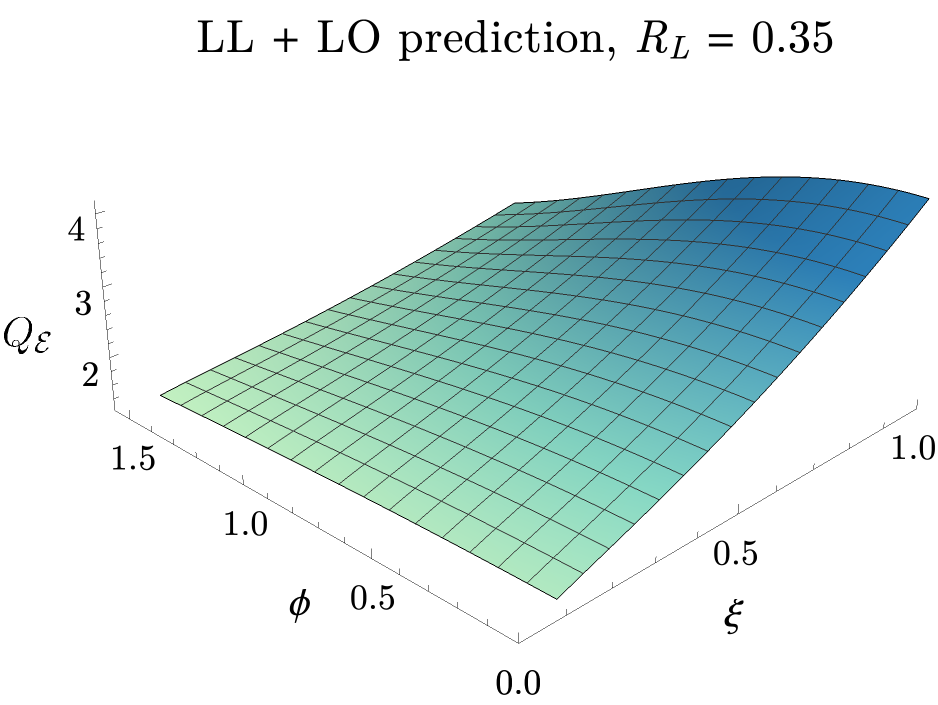}
            \caption{Prediction for $Q_\mathcal{E}$ from pQCD.}
        \end{subfigure}
        \caption{Non-Gaussianity in EEEC. Figures taken from ref.~\cite{Chen:2022swd}.}
        \label{fig:Chen_Moult_Thaler_Zhu}
    \end{figure}

    The non-Gaussianity of energy correlators,
    \begin{align}\label{eq:non-Gaussianity}
        Q_{\mathcal{E}}(n_1,n_2,n_3) = \frac{\langle \mathcal{E}(n_1) \mathcal{E}(n_2) \mathcal{E}(n_3) \rangle  \langle \mathcal{E}^2(n_1) \rangle }{\langle \mathcal{E}(n_1) \mathcal{E}(n_2) \rangle  \langle \mathcal{E}^2(n_1) \mathcal{E}(n_3) \rangle } \, ,
    \end{align}
    was introduced in ref.~\cite{Chen:2022swd} as a probe of jet substructure at the LHC.
    Figure~\ref{fig:Chen_Moult_Thaler_Zhu} shows two plots taken from that work.
    The figure on the l.h.s.~visualises the triple-energy non-Gaussianity as extracted by Chen, Moult, Thaler and Zhu from CMS data. 
    For comparison, the r.h.s.~shows a theoretical prediction for this observable from perturbative QCD. 

    The parametrisation of triple-detector kinematics by the three numbers $\phi$, $\xi$ and $R_L$ in these plots is related to the three rest-frame angles $\theta_{12}$, $\theta_{23}$ and $\theta_{13}$ as follows. 
    Without loss of generality, we focus on kinematics with $\theta_{12} \leq \theta_{23} \leq \theta_{13}$.
    The longest side $R_L$ of the triangle spanned by the three detectors on the unit sphere is then given by the angle~$\theta_{13}$, and the shape of the triangle is described by
    \begin{align}\label{eq:def_xi}
        \xi = \frac{\theta_{12}}{\theta_{23}} \, ,
    \end{align}
    and
    \begin{align}\label{eq:def_phi}
        \phi = \text{sign}[\vec{n}_1 \cdot ( \vec{n}_2 \times \vec{n}_3)] \arcsin\sqrt{ 1 - \frac{(\theta_{13}-\theta_{23})^2}{\theta_{12}^2}}.
    \end{align}
    The parameters $\xi$ and $\phi$ can be thought of as radial and azimuthal coordinates, respectively, around the squeezed limit $\xi\to0$, where $\phi$ reduces to the angle between the shortest and the longest side of the triangle. Since $\theta_{23}\le\theta_{13}\le\theta_{12}+\theta_{23}$, one has $0<\xi\le1$ and $|\phi|\le\pi/2$. The sign in \eqref{eq:def_phi} only fixes the orientation of the triangle, to which the correlators below are insensitive, so we take $0\le\phi\le\pi/2$. Inverting, $\theta_{23}=R_L/(1+\xi\cos\phi)$ and $\theta_{12}=\xi\,\theta_{23}$.
    As illustrated on the l.h.s.~of figure~\ref{fig:Chen_Moult_Thaler_Zhu}, the $\xi \sim 1$ and $\phi \sim \pi/2$ region (a) is the regime where the triangle becomes equilateral. 
    The small $\xi$ region is the squeezed/OPE regime (b) where detectors 1 and 2 approach each other. 
    On the other hand, small $\phi$ is the kinematical region (c) where the triangle flattens not necessarily because two detectors approach each other, but because detector 2 approaches the common great circle of detectors 1 and 3.

    The ratio \eqref{eq:non-Gaussianity} is both a phenomenologically and a theoretically appealing quantity.
    From the phenomenological perspective, one reason for its attractiveness is that non-perturbative contributions to its numerator and its denominator cancel in such a fashion that the overall ratio can be understood to reasonable accuracy using perturbative QCD. 
    Comparing the two plots in figure~\ref{fig:Chen_Moult_Thaler_Zhu} qualitatively underlines this point. 
    For a more in-depth discussion of this and other aspects of EEEC non-Gaussianity related to collider experiments and hadronic physics, we refer the reader to the original work \cite{Chen:2022swd}.

    From a theoretical perspective, a merit of ratios such as \eqref{eq:non-Gaussianity}, capturing the shape of correlations, while discarding e.g.~information that depends on the normalisation of the operators that are involved, is that they allow us to make quantitative comparisons between a priori fundamentally different physical systems and observables thereof. 
    Given an arbitrary detector operator $\mathcal{D}$ whose light-ray OPE~\cite{Hofman:2008ar,Kologlu:2019mfz} $\mathcal{D}(n_1) \mathcal{D}(n_2) = C(n_1,n_2) \mathcal{D}_*(n_1) + \dots$ is dominated by a single operator $\mathcal{D}_*$, we can define the non-Gaussianity
    \begin{align}\label{eq:non-Gaussianity general detector}
        Q_{\mathcal{D}}(n_1,n_2,n_3) = \frac{\langle \mathcal{D}(n_1) \mathcal{D}(n_2) \mathcal{D}(n_3) \rangle  \langle \mathcal{D}_*(n_1) \rangle }{\langle \mathcal{D}(n_1) \mathcal{D}(n_2) \rangle  \langle \mathcal{D}_*(n_1) \mathcal{D}(n_3) \rangle }.
    \end{align}
    In the case of the scalar detector correlators $\mathcal{D}(n) = \mathcal{O}(n)$ with the strong cross-talk condition $Y_i = Y_j$ (see eq.~\eqref{eq:weak and strong no cross talk conditions}), which we can impose both at weak coupling (section~\ref{sec:weak}) and at strong coupling (section~\ref{sec:strong}), the squeezed limit of two detectors is finite and the operator $\mathcal{D}_*$ is simply a product of two detectors that sit on top of each other, 
    \begin{align}\label{eq:def_D_star}
        \mathcal{D}_*(n_1) = \lim\limits_{n_2 \rightarrow n_1} \mathcal{O}(n_1)\mathcal{O}(n_2) = \mathcal{O}(n_1)^2 \,.
    \end{align}
    Hence, if we define $k$-detector event-shape functions $\mathcal{F}_k$ by
    \begin{align}\label{eq:def_F_k}
        \langle \mathcal{O}(n_1) \dots \mathcal{O}(n_k) \rangle_{q} = \left( \prod\limits_{i=1}^k \frac{\langle S_i \rangle}{4 \pi (q \cdot n_i)} \right) \mathcal{F}_k(z_{ij}), 
    \end{align}
    then 
    \begin{align}\label{eq:def_Q_O}
        Q_{\mathcal{O}}(z_1,z_2,z_3) = \frac{\mathcal{F}_3(z_1,z_2,z_3) \mathcal{F}_2(0)}{\mathcal{F}_2(z_3) \mathcal{F}_3(z_2,z_2,0)} \, ,
    \end{align}
    where $z_1\equiv z_{23}$, $z_2\equiv z_{13}$ and $z_3\equiv z_{12}$, as in eq.~\eqref{eq:z_i's and a def}. In terms of the shape variables, $z_{ij}=\sin^2(\theta_{ij}/2)$ gives
    \begin{align}\label{eq:z_i_xi_phi}
        z_1 = \sin^2\left(\frac{R_L}{2(1+\xi\cos\phi)}\right)\,, \quad z_2 = \sin^2\left(\frac{R_L}{2}\right)\,, \quad z_3 = \sin^2\left(\frac{\xi R_L}{2(1+\xi\cos\phi)}\right)\,.
    \end{align}

    In the remainder of this section, we evaluate eq.~\eqref{eq:def_Q_O}, first at weak and then at strong coupling, study it as a function of the two shape parameters $\xi$ and $\phi$ introduced in eqs.~\eqref{eq:def_xi} and \eqref{eq:def_phi} at fixed $R_L$, and finally compare the two regimes in section~\ref{sec:non-Gaussianity_comparison}.
    Before doing so, let us point out a feature of this parametrisation that is independent of the dynamics.
    The large $\phi$, large $\xi$ corner is kinematically inaccessible for large $R_L$, as a consequence of the triangle inequality \eqref{eq:triangle}. Inserting the angles above into $\theta_{12}+\theta_{23}+\theta_{13}\le2\pi$ gives
    \begin{align}\label{eq:phi_max}
        \cos\phi \geq \cos\phi_{\rm max} \equiv \frac{1}{\xi}\left[\frac{(1+\xi)R_L}{2\pi-R_L}-1\right],
    \end{align}
    which restricts $\phi$ only for $\xi>\xi_c\equiv 2\pi/R_L-2$. Since $\xi\le1$, this happens only if $\xi_c<1$, which translates into the condition $R_L>2\pi/3\approx2.1$. For smaller $R_L$ the whole range $0\le\phi\le\pi/2$ is accessible for every $\xi$. For larger $R_L$, at $\xi=1$ the range shrinks to
    \begin{align}\label{eq:phi_max_xi1}
        \phi \leq \arcsin\left( \frac{2 \sqrt{2 R_L (\pi - R_L)}}{(2\pi-R_L) }\right) \, .
    \end{align}
    On the boundary of the accessible region $\theta_{12}+\theta_{23}+\theta_{13}=2\pi$, i.e.~the three detectors are coplanar and surround the source.
    Besides $Q_\mathcal{O}$ itself, we will consider the azimuthally averaged non-Gaussianity, 
    \begin{align}\label{eq:def_azimuthal_average}
        \langle Q_\mathcal{O} \rangle_\phi(\xi) = \frac{\int d\Omega_\xi\,\langle \mathcal{O}(n_1) \mathcal{O}(n_2) \mathcal{O}(n_3) \rangle  \langle \mathcal{D}_*(n_1) \rangle }{\int d\Omega_\xi\,\langle \mathcal{O}(n_1) \mathcal{O}(n_2) \rangle  \langle \mathcal{D}_*(n_1) \mathcal{O}(n_3) \rangle } \, ,
    \end{align}
    with $d\Omega_\xi \equiv dn_1dn_2dn_3\,\delta(\xi-\theta_{12}/\theta_{23})\,\delta(\theta_{13}-R_L)$ restricted to $\theta_{12}\le\theta_{23}\le\theta_{13}$.
    The analogous observable $\langle Q_\mathcal{E} \rangle_\phi$ was introduced in ref.~\cite{Chen:2022swd} as a coarse-grained version of $Q_\mathcal{E}$ that captures some of its important features, while depending on fewer parameters and hence being easier to visualise.
    Since the correlators depend on the detector directions only through the three angles $\theta_{ij}$, and $R_L$ and $\xi$ are fixed, the integrals in eq.~\eqref{eq:def_azimuthal_average} reduce to integrals over the remaining variable $\phi$, which in the squeezed limit is the azimuthal angle of detector 2 around detector 1,
    \begin{align}\label{eq:azimuthal_average_phi}
        \langle Q_\mathcal{O} \rangle_\phi(\xi) = \frac{\mathcal{F}_2(0)}{\mathcal{F}_3(z_2,z_2,0)} \, \frac{\int_0^{\phi_{\rm max}} d\phi \, \mu(\phi) \, \mathcal{F}_3(z_1,z_2,z_3)}{\int_0^{\phi_{\rm max}} d\phi \, \mu(\phi) \, \mathcal{F}_2(z_3)} \,, \qquad
        \mu(\phi) = \frac{\sin\theta_{12} \, \sin\theta_{23} \, \sin\phi}{(1+\xi\cos\phi)^3 \sqrt{\mathbf{z}^2}} \,.
    \end{align}
    Here, $\mu$ is the solid-angle measure of detector 2 in the variables $(\xi,\phi)$, and $\phi_{\rm max}$ is given by \eqref{eq:phi_max} for $\xi>\xi_c$ and equals $\pi/2$ otherwise.
    This is where the kinematic constraint on $\phi$ has a striking effect.
    For $\xi \leq \xi_c$ the average extends over the full range of $\phi$, whereas for $\xi > \xi_c$ it ends on the coplanar configurations, where $\mathbf{z}^2 = 0$ and the measure is singular.
    For $R_L > 2\pi/3$ the function $\langle Q_\mathcal{O} \rangle_\phi(\xi)$ is therefore not smooth at $\xi = \xi_c$. In fact, we will find a divergence at weak coupling and a kink at strong coupling (see figures~\ref{fig:weak_azimuthal_average} and \ref{fig:azimuthal_average}).
    In ref.~\cite{Chen:2022swd}, this aspect of the $(\xi,\phi)$-parametrisation was not relevant, since the focus of that work was on relatively small values of $R_L$, as appropriate for a study of jet substructure.

    \subsection{Weak coupling}\label{sec:non-Gaussianity_weak}
    At weak coupling, we can evaluate the non-Gaussianity \eqref{eq:def_Q_O} for the source $O_3$ with the results of section~\ref{sec:weak}.
    The Born-level triple correlator \eqref{eq:OOO Born level expression through correlators rest frame} is supported on coplanar configurations only, so that for generic detector directions the numerator of eq.~\eqref{eq:def_Q_O} starts at order $g^2$, where it is given by the one-loop result \eqref{eq:OOO 1 loop from correlators final expression}, $\mathcal{F}_3 \propto g^2 \, \mathcal{A}/\sqrt{\mathbf{z}^2}$.
    The same is true for the correlator $\langle \mathcal{O}(n_1)^2 \, \mathcal{O}(n_3) \rangle$ in the denominator, which we obtain from \eqref{eq:OOO 1 loop from correlators final expression} in the limit $n_2 \rightarrow n_1$.
    This limit is finite and does not depend on the direction from which $n_2$ approaches $n_1$,
    \begin{align}\label{eq:weak_squeezed_limit}
        \lim\limits_{z_3 \rightarrow 0} \frac{\mathcal{A}}{\sqrt{\mathbf{z}^2}} = - \frac{z_2 + \log(1-z_2)}{z_2 \, (1-z_2)} \,, \qquad z_1 = z_2 \,,
    \end{align}
     \begin{figure}[t]
        \centering
        \begin{subfigure}[b]{0.49\textwidth}
            \centering
            \includegraphics[width=\textwidth]{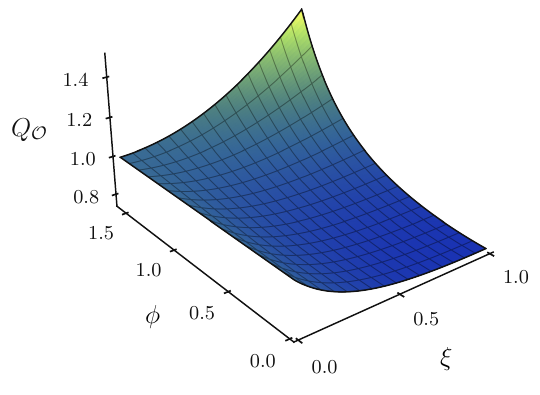}
            \caption{$R_L \ll 1$.}
            \label{fig:weak_p3_coll}
        \end{subfigure}
        \hfill
        \begin{subfigure}[b]{0.49\textwidth}
            \centering
            \includegraphics[width=\textwidth]{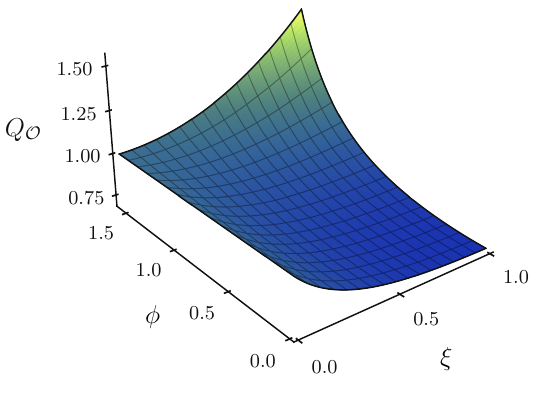}
            \caption{$R_L = \pi/4$.}
        \end{subfigure}
        \begin{subfigure}[b]{0.49\textwidth}
            \centering
            \includegraphics[width=\textwidth]{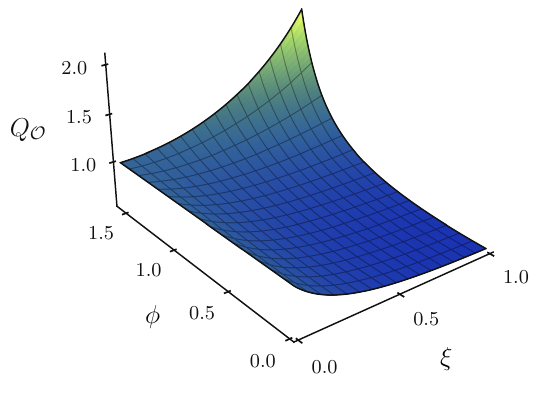}
            \caption{$R_L = \pi/2$.}
        \end{subfigure}
        \hfill
        \begin{subfigure}[b]{0.49\textwidth}
            \centering
            \includegraphics[width=\textwidth]{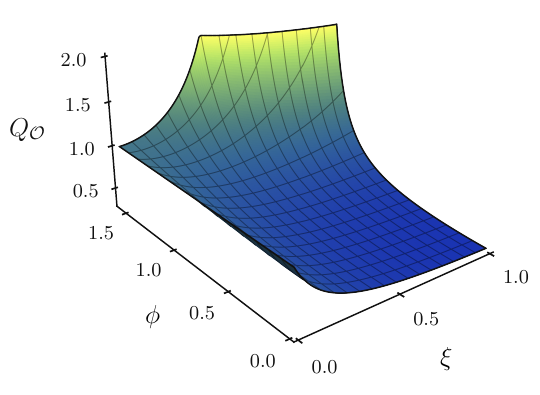}
            \caption{$R_L = 3\pi/4$.}
            \label{fig:weak_p3_3pi4}
        \end{subfigure}
        \caption{Triple-scalar non-Gaussianity $Q_\mathcal{O}$ in planar $\mathcal{N}=4$ SYM at weak coupling, eq.~\eqref{eq:weak_QO}, at various values of $R_L$.
        The scaling dimension of the source and sink is $p=3$.
        In panel (iv) the surface ends on the boundary \eqref{eq:phi_max} of the accessible region, where it diverges. For displaying purposes we introduced a cutoff at $Q_\mathcal{O} = 2$.}
        \label{fig:weak_non-Gaussianity_p=3}
    \end{figure}
    in agreement with eq.~\eqref{eq:def_D_star}. The two-detector functions in \eqref{eq:def_Q_O}, on the other hand, are only needed at Born level. 
    In the state created by $O_3$, three scalars are produced, two of which are detected, and their correlator is a smooth function of the angle,\footnote{In the rest frame of the source, let $\eta_i = 2\omega_i/q^0$ be the energy fractions of the two detected scalars, whose directions are fixed by the detectors. Since scalar detectors weigh a particle by the inverse of its energy, the factor $\omega_i$ in the phase-space measure $\omega_i \, d\omega_i$ gets cancelled for each detected scalar. The on-shell condition of the third, undetected scalar then gives $\mathcal{F}_2(z) \propto \int_0^1 d\eta_1 \int_0^1 d\eta_2 \, \delta(1 - \eta_1 - \eta_2 + z \, \eta_1 \eta_2)$.}
    \begin{align}\label{eq:weak_F2}
        \frac{\mathcal{F}_2(z)}{\mathcal{F}_2(0)} = - \frac{\log(1-z)}{z} + O(g^2) \,.
    \end{align}
    The coupling therefore drops out of the ratio \eqref{eq:def_Q_O} at leading order and, using eq.~\eqref{eq:weak_F2} with $z=z_3$, we find
    \begin{align}\label{eq:weak_QO}
        Q_{\mathcal{O}}(z_1,z_2,z_3) = \frac{\mathcal{A}}{\sqrt{\mathbf{z}^2}} \cdot \frac{z_2 \, (1-z_2)}{-z_2 - \log(1-z_2)} \cdot \frac{z_3}{-\log(1-z_3)} + O(g^2) \,,
    \end{align}
    where $\mathcal{A}/\sqrt{\mathbf{z}^2}$, given in section~\ref{sec:one-loop} in terms of the $z_{ij}$, is evaluated at $z_{12} = z_3$, $z_{13} = z_2$ and $z_{23} = z_1$.
    This result is plotted in figure~\ref{fig:weak_non-Gaussianity_p=3} for various values of $R_L$, as a function of $\xi$ and $\phi$, and its azimuthal average \eqref{eq:def_azimuthal_average} is shown in figure~\ref{fig:weak_azimuthal_average}. 
    \begin{figure}
        \centering
        \begin{subfigure}[b]{0.49\textwidth}
            \centering
            \includegraphics[width=\textwidth]{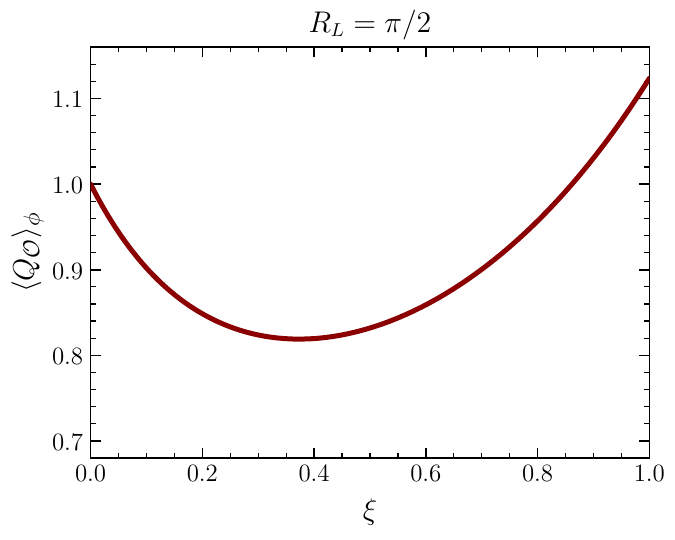}
            \caption{$\langle Q_\mathcal{O}\rangle_\phi$ for $R_L = \pi/2$, a smooth function.}
            \label{fig:weak_RL=pi2}
        \end{subfigure}
        \hfill
        \begin{subfigure}[b]{0.49\textwidth}
            \centering
            \includegraphics[width=\textwidth]{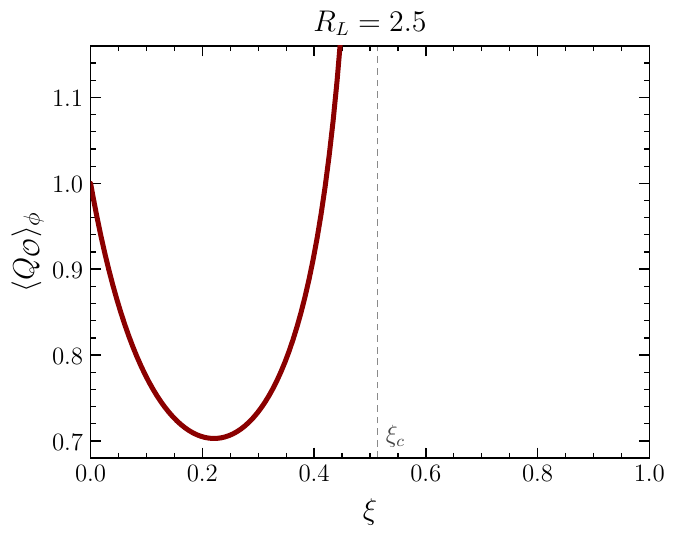}
            \caption{$\langle Q_\mathcal{O}\rangle_\phi$ for $R_L = 2.5$, singular at $\xi_c$.}
            \label{fig:weak_RL=2.5}
        \end{subfigure}
        \caption{Azimuthally averaged triple-scalar non-Gaussianity $\langle Q_\mathcal{O} \rangle_\phi$ at weak coupling for $p=3$.
        For $R_L = 2.5$ the average diverges at $\xi_c = 2\pi/R_L - 2$ (dashed line) and is not defined at this order beyond that point.}
        \label{fig:weak_azimuthal_average}
    \end{figure}

    Let us highlight some features of these plots.
    In the collinear limit $R_L \ll 1$, the one-loop correlator behaves as $\mathcal{A}/\sqrt{\mathbf{z}^2} \simeq (z_{1}+z_{2}+z_{3})/4$, see section~\ref{sec:one-loop}, and eq.~\eqref{eq:weak_QO} reduces to
    \begin{align}\label{eq:weak_QO_collinear}
        Q_\mathcal{O} = \frac{z_1 + z_2 + z_3}{2 z_2} + O(z_i) = \frac{1}{2} \left[ 1 + \frac{1+\xi^2}{(1+\xi\cos\phi)^2} \right] + O(R_L^2) \,,
    \end{align}
    where in the second equality we have used \eqref{eq:z_i_xi_phi} for small $R_L$. The above expression is the function shown in figure~\ref{fig:weak_p3_coll}.
    It approaches one in the squeezed limit $\xi \rightarrow 0$ and interpolates between $3/4$ in the flattened configuration $\xi = 1$, $\phi = 0$ and $3/2$ in the equilateral configuration $\xi = 1$, $\phi = \pi/2$.
    As $R_L$ increases, the non-Gaussianity becomes more pronounced: it grows at the equilateral corner and decreases at the flattened one, see figure~\ref{fig:weak_non-Gaussianity_p=3}.

    For $R_L > 2\pi/3$ the boundary \eqref{eq:phi_max} of the accessible region is reached.
    There, the three detectors are coplanar and surround the source, which is the configuration that supports the Born-level correlator \eqref{eq:OOO Born level expression through correlators rest frame} and in which the one-loop correlator diverges (see section~\ref{sec:one-loop}).
    The non-Gaussianity \eqref{eq:weak_QO} therefore diverges on this boundary, which is why the surface in figure~\ref{fig:weak_p3_3pi4} is cut off.
    The divergence signals that close to coplanar configurations the fixed-order result is not reliable.
    It also restricts the range in which the azimuthal average \eqref{eq:def_azimuthal_average} can be evaluated: for $\xi > \xi_c$ the integration over $\phi$ reaches the coplanar configurations, where the one-loop correlator is not integrable and where, moreover, the contact term \eqref{eq:OOO Born level expression through correlators rest frame} contributes to the numerator at order $g^0$, while the denominator is of order $g^2$, so that the ratio would instead start at order $1/g^2$.
    At this order $\langle Q_\mathcal{O} \rangle_\phi$ is therefore defined only for $\xi < \xi_c$, and it grows like $\log^2(\xi_c - \xi)$ as $\xi \rightarrow \xi_c$, see figure~\ref{fig:weak_RL=2.5}.
    For $R_L < 2\pi/3$ the average is a smooth function of $\xi$, as shown in figure~\ref{fig:weak_RL=pi2}.
    In particular, for that plot where $R_L = \pi/2$, $\langle Q_\mathcal{O} \rangle_\phi$ dips below 1 at intermediate $\xi$ and rises above 1 close to the equilateral end $\xi=1$.

    \subsection{Strong coupling}\label{sec:non-Gaussianity_strong}
\begin{figure}
        \centering
        \begin{subfigure}[b]{0.49\textwidth}
            \centering
            \includegraphics[width=\textwidth]{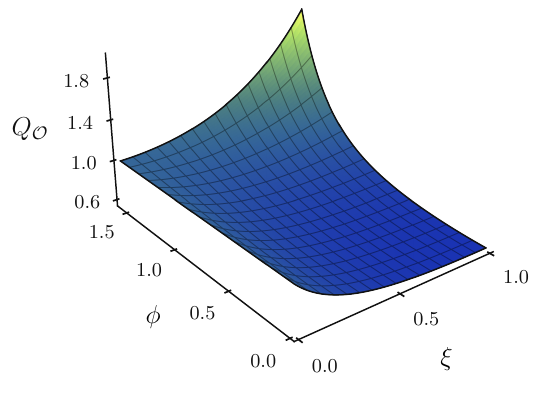}
            \caption{$R_L \ll 1$.}
            \label{fig:p3_coll}
        \end{subfigure}
        \hfill
        \begin{subfigure}[b]{0.49\textwidth}
            \centering
            \includegraphics[width=\textwidth]{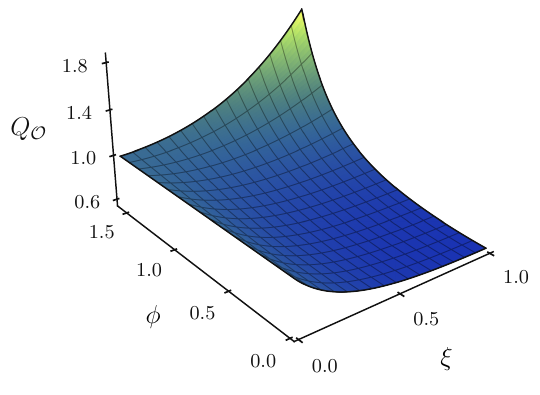}
            \caption{$R_L = \pi/4$.}
        \end{subfigure}
        \begin{subfigure}[b]{0.49\textwidth}
            \centering
            \includegraphics[width=\textwidth]{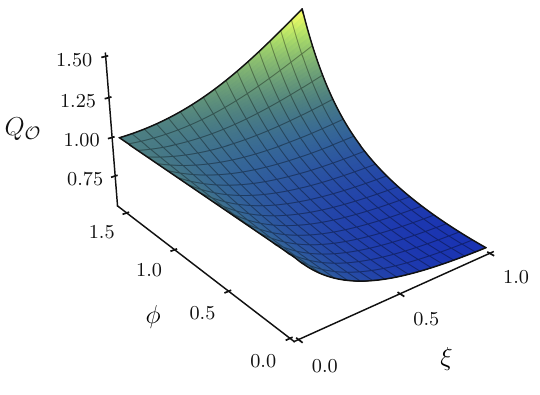}
            \caption{$R_L = \pi/2$.}
        \end{subfigure}
        \hfill
        \begin{subfigure}[b]{0.49\textwidth}
            \centering
            \includegraphics[width=\textwidth]{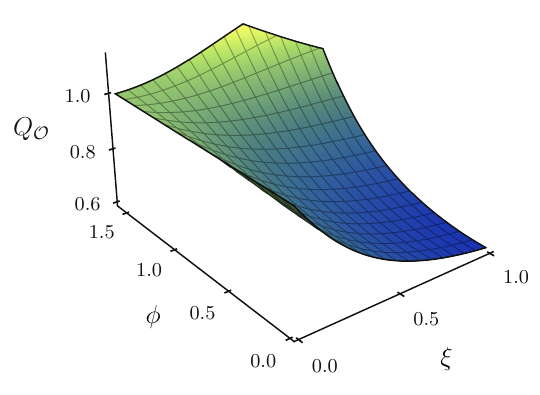}
            \caption{$R_L = 3\pi/4$.}
            \label{fig:p3_3pi4}
        \end{subfigure}
        \caption{Triple-scalar non-Gaussianity $Q_\mathcal{O}$ in planar $\mathcal{N}=4$ SYM at strong coupling at various values of $R_L$. 
        The scaling dimension of the source and sink is fixed to $p=3$ for all four plots.}
        \label{fig:triple-scalar_non-Gaussianity_p=3}
    \end{figure}

\begin{figure}
        \centering
        \begin{subfigure}[b]{0.49\textwidth}
            \centering
            \includegraphics[width=\textwidth]{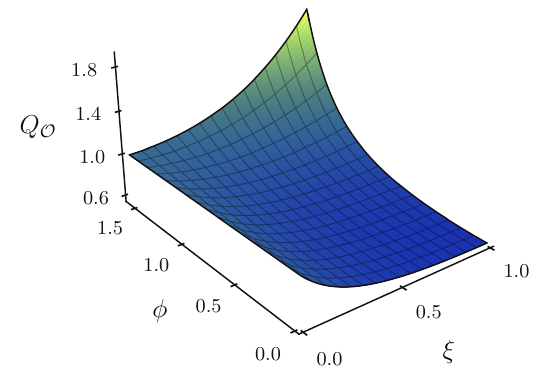}
            \caption{$p = 3$.}
        \end{subfigure}
        \hfill
        \begin{subfigure}[b]{0.49\textwidth}
            \centering
            \includegraphics[width=\textwidth]{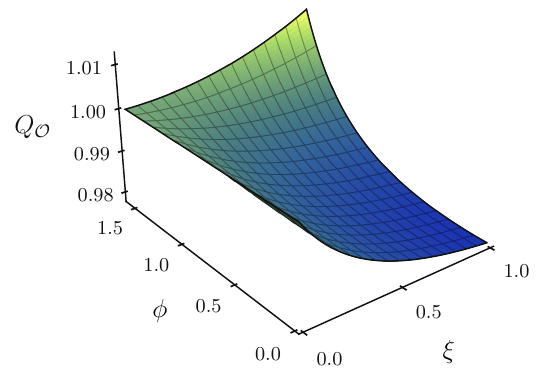}
            \caption{$p = 4$.}
        \end{subfigure}
        \begin{subfigure}[b]{0.49\textwidth}
            \centering
            \includegraphics[width=\textwidth]{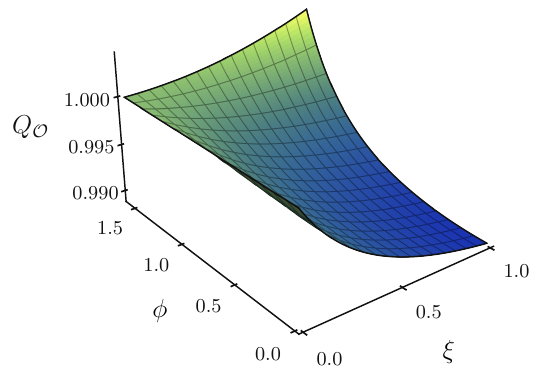}
            \caption{$p = 5$.}
        \end{subfigure}
        \hfill
        \begin{subfigure}[b]{0.49\textwidth}
            \centering
            \includegraphics[width=\textwidth]{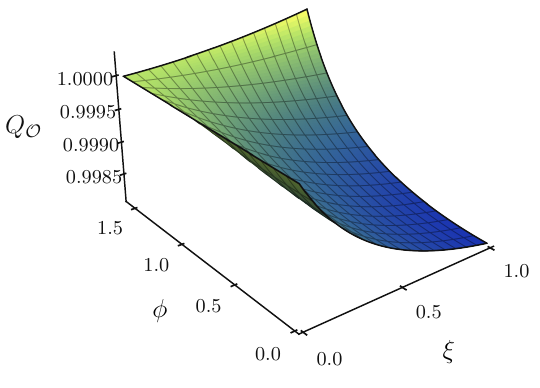}
            \caption{$p = 10$.}
        \end{subfigure}
        \caption{Triple-scalar non-Gaussianity $Q_\mathcal{O}$ in planar $\mathcal{N}=4$ SYM at strong coupling at various values of the source/sink weight $p$. 
        The scale of detector separations is fixed to $R_L = \pi/5$ for all four plots.}
        \label{fig:triple-scalar_RL=pi5}
    \end{figure}

    At strong coupling, the function $\mathcal{F}_3$ can be read off from eq.~\eqref{eq:general_p_result} for any weight $p \geq 3$ of the source. 
    The scalar--scalar detector correlator, 
    \begin{align}\label{eq:scalar_scalar_result}
        \mathcal{F}_2(z_{3}) = p(p-1)^2(p-2)+2p(p-2)z_{3}+4z_{3}^2 \, ,
    \end{align} 
    is computed in appendix~\ref{app:scalar-scalar-strong}.
    In terms of the polynomial $Q_p$ defined in eq.~\eqref{eq:Q_p}, we find
    \begin{align}
        Q_{\mathcal{O}}(z_1,z_2,z_3) = \frac{Q_p(z_1,z_2,z_3)}{Q_p(0,z_2,z_2)} \cdot \frac{p(p-1)^2(p-2)}{p(p-1)^2(p-2) + 2p(p-2)z_3 + 4 z_3^2} .
    \end{align}
    This result is plotted in figure~\ref{fig:triple-scalar_non-Gaussianity_p=3} for various values of $z_{2}$ (i.e.~various values of $R_L = \theta_{13}$) at fixed $p=3$ and in figure~\ref{fig:triple-scalar_RL=pi5} for various $p$ at fixed $R_L = \pi/5$, as a function of the two parameters $\xi$ and $\phi$ introduced in eqs.~\eqref{eq:def_xi} and \eqref{eq:def_phi}.

\begin{figure}
        \centering
        \begin{subfigure}[b]{0.49\textwidth}
            \centering
            \includegraphics[width=\textwidth]{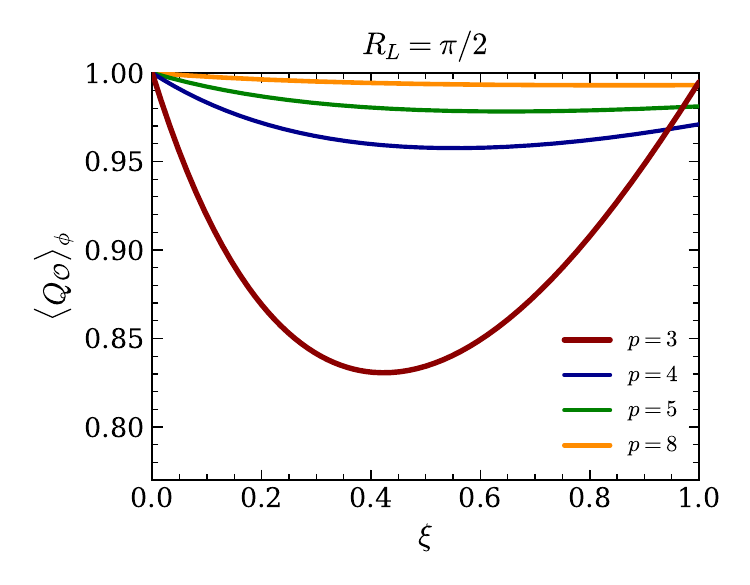}
            \caption{$\langle Q_\mathcal{O}\rangle_\phi$ for $R_L = \pi/2$, a smooth function.}
            \label{fig:RL=pi2}
        \end{subfigure}
        \hfill
        \begin{subfigure}[b]{0.49\textwidth}
            \centering
            \includegraphics[width=\textwidth]{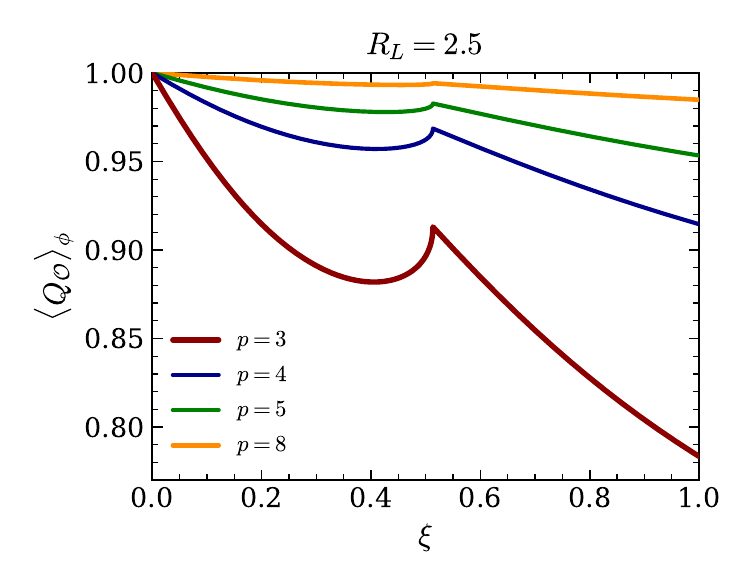}
            \caption{$\langle Q_\mathcal{O}\rangle_\phi$ for $R_L = 2.5$ with kinematic kink.}
            \label{fig:RL=2.5}
        \end{subfigure}
        \caption{Azimuthally averaged triple-scalar non-Gaussianity $\langle Q_\mathcal{O} \rangle_\phi$ at strong coupling for various values of $p$.}
        \label{fig:azimuthal_average}
    \end{figure}

    Let us highlight and physically interpret some features of these plots.
    First, the kinematically inaccessible corner discussed around eq.~\eqref{eq:phi_max} is only visible in figure~\ref{fig:p3_3pi4}, as this is the only plot in figures~\ref{fig:triple-scalar_non-Gaussianity_p=3} and \ref{fig:triple-scalar_RL=pi5} with $R_L > 2 \pi /3$.
    In contrast to weak coupling, the non-Gaussianity remains finite on the boundary of the accessible region.
    The azimuthal average \eqref{eq:def_azimuthal_average}, shown in figure~\ref{fig:azimuthal_average}, is therefore defined for all $\xi$.
    However, for $R_L > 2\pi/3$ it has a kink at $\xi=\xi_c$, where the constraint on $\phi$ becomes non-trivial, as visible in figure~\ref{fig:RL=2.5}.

    Apart from the kinematic constraints that arise at large $R_L$, the qualitative shape of the non-Gaussianity changes in two ways as we vary the two parameters that are available, i.e.~$R_L$ and $p$.
    On the one hand, increasing $p$, or increasing $R_L$ at $p=3$, makes the plot more symmetric w.r.t.~reflections along the diagonal $\phi = (1-\xi)\pi/2$, which exchanges the equilateral corner $\xi = 1$, $\phi = \pi/2$ with the corner $\xi = \phi = 0$.\footnote{For $p\geq4$ this is not the case, since the plots are nearly symmetric already at small $R_L$ and increasing $R_L$ makes them slightly less so.} On the other hand, increasing $p$ reduces the overall amplitude of the non-Gaussianity, i.e.~the deviation of $Q_\mathcal{O}$ from its factorised value $Q_\mathcal{O} = 1$ (the analogue of the Gaussian value of a standard non-Gaussianity), in line with the general expectation that the dynamics in a heavy state is effectively Gaussian. Increasing $R_L$ has the same effect for $p=3$ (figure~\ref{fig:triple-scalar_non-Gaussianity_p=3}), whereas for $p\geq 4$ the deviation vanishes as $R_L \to 0$, see eq.~\eqref{eq:small_angles_QO}, and grows with $R_L$ over most of the range. 
    More quantitatively, the large $p$ expansion of $Q_\mathcal{O}$ takes the form
    \begin{align}
        Q_\mathcal{O} = 1 + \frac{2}{p^2}(z_1-z_2) + \frac{1}{p^3}\big[6(z_1-z_2)+2z_3\big] + O(p^{-4})\, ,
    \end{align}  
    so the angular dependence of $Q_\mathcal{O}$ is washed out at a quadratic rate as $p$ increases.
    Similarly, for small $R_L$ and fixed $p \geq 4$ (we discuss the special case $p=3$ separately in section~\ref{sec:non-Gaussianity_comparison})
    \begin{equation}\label{eq:small_angles_QO}
        Q_\mathcal{O}^{(p\ge4)}  = 1 +\frac{2}{(p-1)(p-2)}\left[(z_1-z_2)+\frac{z_3}{p-1} \right]+O(z^2_i),
    \end{equation}
    and thus, small $R_L$ generically washes out non-Gaussianities in a similar fashion as the heavy-source limit does. 
    This is consistent with the discussion of the heavy-source limit and the small-angle limit at the end of section~\ref{sec:strong_coupling_result}.

    \subsection{Comparing weak and strong coupling}\label{sec:non-Gaussianity_comparison}
    We now compare the non-Gaussianities at weak and strong coupling for the source $O_3$.
    First, let us note the amusing fact that, up to an overall normalisation factor, our plot of the $p=3$ triple-scalar non-Gaussianity at weak coupling in the collinear limit (figure~\ref{fig:weak_p3_coll}) already appeared in ref.~\cite{Chen:2022swd}, see figure 10a of that paper.
    In that particular figure, the authors of ref.~\cite{Chen:2022swd} plotted the toy function $s_{123} \equiv z_{1}+z_{2}+z_{3}$ in their $(\phi,\xi)$-variables.
    For $p=3$ and small $R_L$, this is precisely the shape of the triple-scalar non-Gaussianity of $\mathcal{N}=4$ SYM at weak coupling, since eq.~\eqref{eq:weak_QO_collinear} reads $Q_\mathcal{O} = \frac{2}{R_L^2} \, s_{123} + \dots$.
    We find it pleasing that our analysis has hence given a physical meaning to the a priori arbitrarily chosen function $s_{123}$ of ref.~\cite{Chen:2022swd}.

    At strong coupling, the collinear limit for $p=3$ has to be treated separately, as it is described by a different function than eq.~\eqref{eq:small_angles_QO}. Indeed, for $p=3$ the terms of order $z_i^0$ and $z_i^1$ of $Q_3(z_i)$ vanish, so that eq.~\eqref{eq:small_angles_QO}, although finite at $p=3$, does not apply, and we find
    \begin{align}\label{eq:strong_QO_collinear}
        Q_\mathcal{O}^{(p=3)} = \frac{\sum_{i\leq j} z_i z_j}{3 z_2^2} + O(z_i) = \frac{1}{3} \left[ 1 + \frac{1+\xi^2}{(1+\xi\cos\phi)^2} + \frac{1+\xi^2+\xi^4}{(1+\xi\cos\phi)^4} \right] + O(R_L^2) \,,
    \end{align}
    which is the function shown in figure~\ref{fig:p3_coll}.
    It approaches 1 in the squeezed limit $\xi \rightarrow 0$ and interpolates between $9/16$ in the flattened configuration ($\xi = 1$, $\phi = 0$) and $2$ in the equilateral one ($\xi = 1$, $\phi = \pi/2$), to be compared with $3/4$ and $3/2$ at weak coupling.
    The two regimes differ because, when the detectors become collinear, the triple correlator in the state created by $O_3$ vanishes linearly in the $z_i$ at weak coupling, eq.~\eqref{eq:small z behavior A/z}, and quadratically at strong coupling, eq.~\eqref{eq:strong_coupling_p=3}.

     To see how the two regimes evolve away from the collinear limit, consider the equilateral point $\xi = 1$, $\phi = \pi/2$. For $p=3$ we find
    \begin{align}\label{eq:QO_equilateral}
        Q_\mathcal{O}^{\rm weak} = \frac{3}{2}\left(1 + \frac{z}{6} + O(z^2)\right), \qquad
        Q_\mathcal{O}^{\rm strong} = \frac{2}{1+\frac{z}{2}+\frac{z^2}{3}} = 2\left(1 - \frac{z}{2} + O(z^2)\right),
    \end{align}
    with $z = \sin^2\frac{R_L}{2}$, so that, as $R_L$ grows from zero, the non-Gaussianity increases at weak coupling and decreases at strong coupling.

    After averaging over $\phi$, at $R_L = \pi/2$ both averages first drop below 1 as $\xi$ grows, but towards $\xi = 1$ the weak-coupling average rises above 1 while the strong-coupling one stays below (figures~\ref{fig:weak_RL=pi2} and \ref{fig:RL=pi2}).
    The most striking difference, however, concerns the coplanar configurations, on which the weak-coupling non-Gaussianity diverges while the strong-coupling one is finite (figures~\ref{fig:weak_p3_3pi4} and \ref{fig:p3_3pi4}). Indeed, as we have seen above, the singularity of $\langle Q_\mathcal{O} \rangle_\phi$ at $\xi_c$ in figure~\ref{fig:weak_RL=2.5} is reduced to the kink of figure~\ref{fig:RL=2.5}.

\section{Mixed energy--scalar correlators at strong coupling}\label{sec: EOO strong coupling}

In this section, we construct the strong-coupling three-detector correlator with one energy detector and two scalar detectors, using the five-point correlation functions derived in appendix~\ref{ap: Strong-coupling correlation functions with one spinning operator}. The required dynamical input is obtained from the known six-point strong-coupling correlator of $\mathbf{20'}$ operators $O_2$ \cite{Goncalves:2025jcg}. By performing a light-cone OPE on a pair of external scalar operators, we isolate the exchange of the protected operators in that channel and extract the five-point correlator involving four $\mathbf{20'}$ operators and one spinning operator. Two of the $\mathbf{20'}$ operators are then cast as the localised source and sink, while the remaining two scalar and spinning insertions are sent to null infinity and interpreted as two scalar detectors in the directions $n_2$ and $n_3$, and one spinning detector in the direction $n_1$. We keep the spin $J$ arbitrary in the derivation of the detector kernel, which therefore applies to both current and energy detectors, and later specialise to $J=2$ for the Mellin integrals, since for $J=1$ we did not find  a choice of polarisations for which these converge. This issue is further discussed in section \ref{sec:discussion}. Note moreover that in the case with a stress-tensor insertion ($J=2$) only the two scalar detectors carry $R$-charge, so the counting of section~\ref{sec:cross-talk} allows the source and sink to be $O_2$.

The derivation closely parallels the strong-coupling three-scalar detector calculation of section~\ref{sec:strong}. As in that case, we perform the detector transformation, the retarded-time integrations and the Fourier transform at fixed Mellin variables, which leads to the same class of three-variable hypergeometric functions. The main difference is that the five-point correlator decomposes into several tensor structures, labelled by $(i_1,i_2)$, each with its own Mellin amplitude.

Starting from \eqref{OOJOOO strong}, the strong-coupling correlator can be written up to an overall constant $C_J$ as
\begin{align}\label{eq: strong J Mellin}
\langle O_2(x_0,Y_0)O_J(x_1,\xi_1)O_2(x_2,Y_2)&O_2(x_3,Y_3)O_2(x_4,Y_4)\rangle^{(\textrm{strong})}=\nonumber\\
&=C_J \sum_{\substack{i_1,i_2\geq 0\\ i_1+i_2\leq J}}\int[d \,\nu_i]\,K_{J,i_1,i_2}(-1)^{i_2}  M^{i_1,i_2}_{5,J}(\nu_i)\,,
\end{align}
where
\begin{align}
    K_{J,i_1,i_2}\equiv \mathcal P_{O_2O_JO_2O_2O_2} V^{i_2}_{104}V^{J-i_1-i_2}_{124}V^{i_1}_{134}\prod^5_{i=1}u^{\nu_i}_i\,,\quad
    \mathcal P_{O_2O_JO_2O_2O_2}\equiv\frac{(x^2_{02})^J}{(x^2_{01})^Jx^2_{04}(x^2_{12})^{J+2}x^2_{03}x^2_{34}},
\end{align}
is the complete position-space kinematic factor multiplying the Mellin amplitude in which the $V$-structures are given in~\eqref{eq:tensorstructures} and the cross-ratios $u_i$ in \eqref{eq: 5pt cross ratios} with $x_i\to x_{i-1}$. Here $O_J$ represents a spin-$J$ operator with a null polarisation vector $\xi_\mu$ as in appendix~\ref{ap: Spinning detector correlators} which is set to $\bar n_1$ for detectors.

For each tensor structure in \eqref{eq: strong J Mellin}, we define its detector-space counterpart as
\begin{align}
    \mathcal{K}_{J,i_1,i_2}\equiv \frac{(n_1\cdot \bar n_1)^{1-J}(n_2\cdot \bar n_2)(n_3\cdot \bar n_3)}{\sigma_{\rm tot}}\int d^4x_0 e^{iq\cdot x_0}\prod^3_{r=1}\left[\int ^\infty_{-\infty}dx_{r-}\lim_{x_{r+}\to \infty} x^2_{r+}\right]K_{J,i_1,i_2}\,,
\end{align}
with the normalisation by the total cross section $\sigma_{\rm tot}$ as required by \eqref{eq:momentum event shape definition}. The prefactors $(n_r\cdot \bar n_r)$ are those of the detector definition \eqref{eq: spinning detector definition}. As there is only one spinning operator and our basis is built entirely from $V$-structures at that point, every tensor structure in \eqref{eq: strong J Mellin} has the required large $x_+$ scaling to survive the detector limit according to appendix~\ref{ap: Spinning detector correlators}. Using the detector limits (\ref{eq: replacements detector detector}--\ref{eq:xjk+1}), setting $x_4=0$, and carrying out the three retarded-time integrations gives
\begin{align}\label{eq: after retarded time integrations}
\begin{split}
   (n_1\cdot \bar n_1)^{1-J}&(n_2\cdot \bar n_2)(n_3\cdot \bar n_3)\prod^3_{r=1}\left[\int ^\infty_{-\infty}dx_{r-}\lim_{x_{r+}\to \infty} x^2_{r+}\right]K_{J,i_1,i_2}=\\
   &e^{-i\pi(1+\nu_5-i_2)}2^{i_2-\nu_5-J-4}(2\pi i)^3\frac{\Gamma(\chi_1)\Gamma(\chi_2)\Gamma(\chi_3)}{D_{J,i_1,i_2}}\times\\
   &\times\frac{\mathcal{A}_{J,i_1,i_2}(n_1\cdot x_0)^{i_2}}{(\hat x^2_{04})^{\alpha}(n_1\cdot x_0-i\epsilon)^{\chi_1}(n_2\cdot x_0-i\epsilon)^{\chi_2}(n_3\cdot x_0-i\epsilon)^{\chi_3}}\,,
\end{split}
\end{align}
where, for compactness, we define
\begin{align}
    \chi_1&\equiv J-1-\nu_3+\nu_5, \ \
    \chi_2\equiv \nu_2+\nu_3-i_1-i_2-1, \\
    \chi_3&\equiv 1-\nu_2+\nu_5+i_1, \ \
    \alpha\equiv 1+i_2-\nu_5\,,\nonumber
\end{align}
and collect the Gamma functions that depend on $\nu_1$ and $\nu_4$ into the factor
\begin{align}
\begin{split}
    D_{J,i_1,i_2}\equiv \Gamma(J-\nu_1)\Gamma(\nu_1-\nu_3+\nu_5)\Gamma(\nu_1+\nu_2-\nu_4-J)\times\\
    \times\Gamma(J-i_1-i_2-\nu_1+\nu_3+\nu_4)\Gamma(1-\nu_2+\nu_4+\nu_5)\Gamma(1+i_1-\nu_4)\,,
\end{split}
\end{align}
while the detector scalar products are gathered into
\begin{align}
    \mathcal{A}_{J,i_1,i_2}\equiv (n_1\cdot n_2)^{\nu_2-i_1-i_2-2}(n_1\cdot n_3)^{-\nu_2-\nu_3+\nu_5+i_1}(n_2\cdot n_3)^{\nu_3}.
\end{align}
This includes the factors of $n_1\cdot n_2$ and $n_1\cdot n_3$ that $V_{124}$ and $V_{134}$ produce in the detector limit \eqref{eq: Vijk 2}. The only new ingredient relative to the scalar master integral is the numerator $(n_1\cdot x_0)^{i_2}$ inherited from the spinning structure \eqref{eq: Vijk 1}. Since $i_2$ is a non-negative integer, it can be absorbed into the corresponding denominator, 
\begin{equation}
  \frac{(n_1\cdot x_0)^{i_2}}{(n_1\cdot x_0-i\epsilon)^{\chi_1}}
  \;\longrightarrow\;
  \frac{1}{(n_1\cdot x_0-i\epsilon)^{\chi_1-i_2}}\,,
  \label{eq:absorb-numerator}
\end{equation}
up to terms that vanish as distributions when $\epsilon\to0$. The remaining spacetime integral is therefore the three-detector master integral of appendix~\ref{app:multi-detector_derivation}, with the exponent of the first detector shifted, $\chi_1\to \chi_1-i_2$. Following the steps of
appendices~\ref{app:fourier-trafo}--\ref{app:schwinger_params}, we find
\begin{equation}
  \mathcal{K}_{J,i_1,i_2}
  = \mathcal{N}_{J,i_2}\,
  \frac{\mathcal{A}_{J,i_1,i_2}\,\Gamma(\chi_1)\Gamma(\chi_2)\Gamma(\chi_3)}
       {D_{J,i_1,i_2}\,\Gamma(c-i_2)\,\Gamma(\alpha)}\,
  \frac{(q^2)^{c-i_2-1}F_3\big(\chi_1-i_2,\chi_2,\chi_3;\,c-i_2;\,z_{23},z_{13},z_{12}\big)}
       {(q\cdot n_1)^{\chi_1-i_2}(q\cdot n_2)^{\chi_2}(q\cdot n_3)^{\chi_3}}\,
  \,,
  \label{eq:spinning-kernel}
\end{equation}
with $c$ and the numerical constant $\mathcal{N}_{J,i_2}$  defined as
\begin{align}
    c&\equiv \chi_1+\chi_2+\chi_3+\alpha-1=J+\nu_5-1,\label{eq:c-def}\\
    \mathcal{N}_{J,i_2}&\equiv \frac{i^J2^{3-2J-\nu_5+i_2}\pi^6}{\sigma_{\rm tot}}\,.
\end{align}
For $i_2=0$, the remaining spacetime integral has the same form as the scalar master integral in \eqref{eq:five-point_K}, while for $i_2>0$ the spinning structure simply lowers the first and the last parameters of $F_3$ by $i_2$. The full scalar kernel is recovered by setting $J=0$.

As in the three-scalar calculation, the five Mellin integrations naturally separate into two variables which do not enter the angular part of the detector kernel and three variables which do. Indeed, after combining the $(\nu_1,\nu_4)$-dependent factor $D_{J,i_1,i_2}$ with the five-point Mellin measure, the correlator can be written as
\begin{equation}
\begin{aligned}
    \expval{\mathcal{O}_J\mathcal{O}\mathcal{O}}=C_J \sum_{\substack{i_1,i_2\geq 0\\ i_1+i_2\leq J}} &\int [d\,\nu_2][d\,\nu_3][d\,\nu_5] \mathcal{K}'_{J,i_1,i_2}(\nu_2,\nu_3,\nu_5,z_{ij})\\
    \times & \int [d\,\nu_1][d\,\nu_4]p(\nu_i)(-1)^{i_2} M^{i_1,i_2}_{5,J}(\nu_i),
\end{aligned}
\end{equation}
where
\begin{align}
    p(\nu_i)\equiv \frac{\Gamma(\chi_1)\Gamma(\chi_2)\Gamma(\chi_3)}{D_{J,i_1,i_2}\Gamma(c-i_2)\Gamma(\alpha)},
\end{align}
and the primed object denotes the removal of these Gamma terms. 

In order to obtain a finite correlator, $\rho_{J,i_1,i_2}(\nu_i)=p(\nu_i)(-1)^{i_2} M^{i_1,i_2}_{5,J}(\nu_i)$ must decay fast enough at large $|\nu_1|$ and $|\nu_4|$ for the two-dimensional integral over $\nu_1$ and $\nu_4$ to converge. After imposing the no cross-talk restriction $y^2_{23}=0$ between scalar detectors, the Mellin amplitudes with one stress-tensor have the required falloff when we restrict to polarisations
\begin{align}\label{eq: asymptotic restriction}
  y^2_{34}=\frac{y^2_{03}y^2_{24}}{y^2_{02}}\,,
\end{align}
which is the condition \eqref{eq:rholocus} for the two scalar detectors. For the spin-one current, we did not find a non-zero polarisation projection satisfying the required asymptotic behaviour.\footnote{The divergence encountered here may result from taking the strong-coupling limit before performing the detector integrations. As discussed in section 4.2 of \cite{Belitsky:2013xxa}, prematurely discarding massive string modes can produce spurious divergences in $R$-charge detector correlators.} Therefore, we will continue with $J=2$, for which the spinning detector is the energy-flow operator. The remaining problem is to perform the five Mellin integrations for the six tensor structures. 

We choose straight contours that can be used for all six stress-tensor structures and evaluate the integrals by residues. The details are given in appendix~\ref{ap: Strong-coupling correlation functions with one spinning operator}. The individual tensor structures produce non-polynomial terms, involving Appell functions, which cancel in the sum, yielding
\begin{align}\label{eq: EOO result}
    \expval{\mathcal{E}\mathcal{O}\mathcal{O}}^{(\textrm{strong})}\propto \frac{y^4_{03}y^4_{24}}{y^4_{04}}\frac{(q^2)^2z^2_{23}}{(q\cdot n_1)^3(q\cdot n_2)(q\cdot n_3)}.
\end{align}
Note the absence of $z_{12}$ and $z_{13}$ factors. The energy detector is not angularly correlated with the two scalar detectors at this order. This is consistent with the homogeneous energy distribution characteristic of the strong-coupling regime \cite{Hofman:2008ar}.

Because the energy detector operator measures a conserved quantity, its integral over the detector directions $\vec{n}_1$ with $n_1 = (1,\vec{n}_1)$ gives the total energy operator $P^0$,
\begin{align}
    \int d\Omega_{n_1}\mathcal{E}(n_1) = P^0,
\end{align}
whose eigenvalue on the state created by the source is $q^0$. Therefore our result should satisfy
\begin{align}\label{eq: non trivial test}
    \int d\Omega_{n_1}\expval{\mathcal{E}(n_1)\mathcal{O}(n_2)\mathcal{O}(n_3)}^{(\textrm{strong})}=q^0\expval{\mathcal{O}(n_2)\mathcal{O}(n_3)}^{(\textrm{strong})}.
\end{align}
For a spatial momentum along the $z$-axis $q^\mu=(q^0,0,0,p)$ one finds
\begin{align}
     \int d\Omega_{n_1} \frac{1}{(q\cdot n_1)^3}=2\pi\int^\pi_0 d\theta \frac{\sin \theta}{(q^0-p\cos \theta)^3}=\frac{4\pi q^0}{(q^2)^2}. 
\end{align}
Since the two-scalar detector correlator is given at strong coupling by \cite{Belitsky:2013bja,Belitsky:2013xxa}
\begin{align}
    \expval{\mathcal{O}(n_2)\mathcal{O}(n_3)}^{(\textrm{strong})}=\frac{\expval{S_2}\expval{S_3}}{4\pi^2} \frac{z^2_{23}}{(q\cdot n_2)(q\cdot n_3)},
\end{align}
with $\expval{S_i}=y^2_{0i}y^2_{i4}/y^2_{04}$ as in \eqref{eq:isotopic factor <S>}, \eqref{eq: non trivial test} is satisfied. The sum rule \eqref{eq: non trivial test} also fixes the overall coefficient resulting in
\begin{align}\label{eq: EOO complete result}
\expval{\mathcal{E}\mathcal{O}\mathcal{O}}^{(\textrm{strong})}= \frac{\expval{S_2}\expval{S_3}}{16\pi^3}\frac{(q^2)^2z^2_{23}}{(q\cdot n_1)^3(q\cdot n_2)(q\cdot n_3)}.
\end{align}
In other words, the result \eqref{eq: EOO complete result} factorises into the product $\expval{\mathcal{E}(n_1)}\expval{\mathcal{O}(n_2)\mathcal{O}(n_3)}^{(\rm strong)}$, where $\expval{\mathcal{E}(n)}=(q^2)^2/(4\pi(q\cdot n)^3)$ is the energy flux in the state created by the source. It would be interesting to verify if this factorisation extends to detector correlators of the type $\expval{\mathcal{E}^n\mathcal{O}^k}$. Since the sum rule fixes the overall coefficient, it does not test the normalisation of \eqref{eq: EOO complete result}. That the dependence on the three detector directions and on the polarisations comes out as required is, however, a non-trivial check of \eqref{eq: EOO result}, provided that nothing is localised at $n_1=n_2$ or $n_1=n_3$. No such check is available for three scalar detectors, since the $\mathbf{20'}$ detector does not measure a conserved charge.

Together with $y_{23}^{2}=0$, the restriction \eqref{eq: asymptotic restriction} selects the $\mathbf{105}$ channel of the scalar-detector pair, the only channel giving a finite, non-vanishing contribution to the two-scalar detector correlator at leading strong coupling \cite{Belitsky:2013xxa,Belitsky:2013bja}. Since the energy detector is an $R$-symmetry singlet, the sum rule relates the two correlators in the same channel.

\section{Multi-detector correlators}\label{sec:multi-detectors}

This short section extends the weak-coupling results discussed in section \ref{sec:weak} to arbitrary $k$-scalar-detector correlators. 
Subsection \ref{sec:multi-detectors-born} discusses the Born-level result (eq.~\eqref{eq:n scalar Born momentum space}), while subsection \ref{sec:multi-detectors-one-loop} is dedicated to the one-loop correction (eq.~\eqref{eq:n scalar one-loop Fourier definition}).

\subsection{Born level}\label{sec:multi-detectors-born}
    The Born-level analysis of section~\ref{sec:tree} extends directly to an arbitrary number $k$ of scalar detectors, and, at this order, the $k$-detector event shape can be obtained in closed form.
    As in the triple-detector case, we impose the no cross-talk condition~\eqref{eq:no cross talk condition n detectors} and take the source and sink to be the minimal operator $O_k$, which is the lightest choice allowed by the counting at the end of section~\ref{sec:cross-talk}.
    The dynamical input is the tree-level $(k+2)$-point function $\langle O_k\,O_2\cdots O_2\,O_k\rangle$.
    In every free-field contraction that contributes to the event shape, each detector is connected once to the source and once to the sink.
    Contractions in which a detector is attached twice to the source, or twice to the sink, are also compatible with~\eqref{eq:no cross talk condition n detectors}, but they drop out: the corresponding retarded-time integral has a double pole on one side of the real axis only and vanishes, as does the ratio of Gamma functions in~\eqref{eq:tint} when one of its exponents is zero. 
    Up to such terms that do not contribute to the detector correlator, the Born-level correlator has a single $R$-symmetry structure,
    \begin{align}\label{eq:n scalar Born local correlator}
        G^{(0)}_{\langle k\,2\cdots2\,k\rangle}=c_{0,k}\,\frac{\mathcal R_k}{\prod_{a=1}^k x_{0a}^2\,x_{a\,k+1}^2}\,,\qquad
        \mathcal R_k=\prod_{a=1}^k y_{0a}^2\,y_{a\,k+1}^2\,.
    \end{align}
    Removing the detectors from such a contraction leaves a free-field contraction of the two-point function $\langle O_k O_k\rangle$, with each detector inserted on a different one of its $k$ source--sink propagators.
    Since such an insertion does not change the colour factor, the normalisation follows from~\eqref{eq:two pt function O_p} by counting the $k!$ ways of distributing the detectors over the propagators,
    \begin{align}\label{eq:n scalar Born c0k}
        c_{0,k}=\frac{k!\,R_k}{2^k\,(4\pi^2)^{2k}}\,,
    \end{align}
    with $R_k$ given in eq.~\eqref{eq:R_p factor two pt function O_p}.
    For $k=3$ this is eq.~\eqref{eq:c_0 def}, and at large $N_c$ one has $R_k\simeq k\,N_c^k$.

    The retarded-time integrals factorise exactly as in eq.~\eqref{eq:G_0 as factorisation of retarded time integrals}. Setting the source to be at the origin, the position-space event shape is therefore
    \begin{align}\label{eq:n scalar Born position space}
        \mathcal G_k^{(0)}(x_0)=\left(-\frac{i\pi}{2}\right)^{k}\frac{c_{0,k}\,\mathcal R_k}{\prod_{a=1}^k(x_0\cdot n_a-i\epsilon)}\,,
    \end{align}
    which for $k=3$ is eq.~\eqref{eq:Gtreeresult}.
    The same result follows from the general formula~\eqref{eq:Gfact}: for $\Delta_j=2$ and $\Delta_O=k$ the power of $x^2-i\epsilon x^0$ drops out, and $\mathcal G(\gamma_{ij})=c_{0,k}\mathcal R_k$ is a constant (see also appendix~\ref{app:disc_one_loop}).
    The Born-level correlator does not depend on the relative angles $\gamma_{ij}$ at all, i.e.~in position space the $k$ detectors are uncorrelated.

    To normalise the momentum-space event shape we need the total cross section for the $O_k$ source.
    Since the two-point function~\eqref{eq:two pt function O_p} is protected, $\sigma_{\mathrm{tot},k}$ is given exactly by its Fourier transform, which follows from~\eqref{eq: general Fourier/normalisation},
    \begin{align}\label{eq:sigma tot k}
        \sigma_{\mathrm{tot},k}=\frac{R_k\,(Y\cdot\overline Y)^k}{(8\pi^2)^k}\,\frac{2\pi^3\,(q^2/4)^{k-2}}{(k-1)!\,(k-2)!}\,\theta(q^0)\,\theta(q^2)\,.
    \end{align}
    For $k=3$ this is~\eqref{eq:sigma_tot final expression}. Fourier transforming eq.~\eqref{eq:n scalar Born position space} with the Schwinger parametrisation~\eqref{eq:Schwinger parametrisation def}, exactly as in eq.~\eqref{eq:OOO Born level correlator integral}, and identifying $\mathcal R_k/(y_{0\,k+1}^2)^k\to\prod_a\langle S_a\rangle$ as before, we find
    \begin{align}\label{eq:n scalar Born momentum space}
        \langle\mathcal O(n_1)\cdots\mathcal O(n_k)\rangle^{(0)}_q
        =\sigma_{\mathrm{tot},k}^{-1}\int d^4x_0\,e^{iq\cdot x_0}\,\mathcal G^{(0)}_k(x_0)
        =\frac{k!\,(k-1)!\,(k-2)!}{2^{k+1}\,\pi^{k-1}\,(q^2)^{k-2}}\,\prod_{a=1}^k\langle S_a\rangle\;\mathcal V_k(q)\,,
    \end{align}
    where
    \begin{align}\label{eq:V_k def}
        \mathcal V_k(q)=\int_0^\infty d\omega_1\cdots d\omega_k\;\delta^{(4)}\Big(q-\sum_{a=1}^k\omega_a\, n_a\Big)\,.
    \end{align}

    The Schwinger parameters $\omega_a$ are the energies of $k$ massless scalars moving along the detector directions, and~\eqref{eq:n scalar Born momentum space} is the $k$-body massless phase-space integral of a constant squared amplitude, as expected for a final state of $k$ free scalars.
    Geometrically, $\mathcal V_k(q)$ is the volume of the polytope $\{\omega\in\mathbb R^k_{\geq0}:\sum_a\omega_a n_a=q\}$ of energies compatible with momentum conservation, which has dimension $k-4$.
    It is Lorentz covariant, homogeneous of degree $k-4$ in $q$ and of degree $-1$ in each $n_a$, so that in the rest frame of the source the event shape scales as $(q^0)^{-k}$ and otherwise depends only on the detector directions.
    It is non-zero only when $q$ lies in the cone generated by the $n_a$. In the rest frame, $\sum_a\omega_a=q^0$ and $\sum_a\omega_a\vec n_a=0$, which is the momentum balance condition~\eqref{eq:momentum-balance} where the subset $S$ now is the full set of $k$ detectors.

    For $k\leq3$ the polytope has negative dimension, and the event shape is a contact term:
    \begin{align}\label{eq:OO Born}
        \mathcal V_2(q)=\frac{\delta(1-z_{12})}{2\pi\,(q\cdot n_1)(q\cdot n_2)}\,,\qquad \mathcal V_3=\hat\Theta(z_{ij})\,\delta(\epsilon(q,n_1,n_2,n_3))\,,
    \end{align}
    with $\epsilon(q,n_1,n_2,n_3)$ as in eq.~\eqref{eq:epsilon q and n_i's def}. Four detectors is the first case in which the polytope is a point.
    For directions in general position, $\epsilon(n_1,n_2,n_3,n_4)\equiv\epsilon_{\mu\nu\rho\sigma}n_1^\mu n_2^\nu n_3^\rho n_4^\sigma\neq0$, the $\delta$-function fixes all four energies, and
    \begin{align}\label{eq:V_4}
        \mathcal V_4(q)=\frac{\hat\Theta_4(q)}{|\epsilon(n_1,n_2,n_3,n_4)|}\,,\qquad
        \hat\Theta_4(q)=\prod_{a=1}^4\theta\!\left(\frac{\epsilon(n_1,\dots,q,\dots,n_4)}{\epsilon(n_1,n_2,n_3,n_4)}\right),
    \end{align}
    where $q$ sits in the $a$-th slot of the numerator. The arguments of the step functions are the four energies $\omega_a$ fixed by the $\delta$-function in~\eqref{eq:V_k def}, so that $\hat\Theta_4(q)$ is the direct analogue of $\hat\Theta(z_{ij})$ in eq.~\eqref{Theta}, which expresses the same condition for three detectors on the support of $\delta(\epsilon(q,n_1,n_2,n_3))$.
    To write the result in terms of the cross-ratios~\eqref{eq:zij}, we define, in analogy with eq.~\eqref{eq:z bold def},
    \begin{align}\label{eq:z4 bold def}
        \mathbf z_4=\frac{(q^2)^2\,\epsilon(n_1,n_2,n_3,n_4)}{4\,(q\cdot n_1)(q\cdot n_2)(q\cdot n_3)(q\cdot n_4)}\,.
    \end{align}
    Since $\det(n_a\cdot n_b)=-\epsilon(n_1,n_2,n_3,n_4)^2$, its square is a polynomial in the $z_{ij}$,
    \begin{align}\label{eq:z4 bold squared}
        \mathbf z_4^2=2\left(z_{12}z_{34}\,z_{13}z_{24}+z_{12}z_{34}\,z_{14}z_{23}+z_{13}z_{24}\,z_{14}z_{23}\right)-z_{12}^2z_{34}^2-z_{13}^2z_{24}^2-z_{14}^2z_{23}^2\,,
    \end{align}
    and the four-detector Born-level event shape reads
    \begin{align}\label{eq:OOOO Born}
        \langle\mathcal O(n_1)\cdots\mathcal O(n_4)\rangle^{(0)}
        =\frac{9}{4\pi^3}\,\frac{\prod_{a=1}^4\langle S_a\rangle}{\prod_{a=1}^4(q\cdot n_a)}\,\frac{\hat\Theta_4(q)}{|\mathbf z_4|}
        \;\xrightarrow[\;n_a=(1,\vec n_a)\;]{\text{rest frame}}\;
        \frac{3}{2\pi^3(q^0)^4}\,\prod_{a=1}^4\langle S_a\rangle\,\frac{\hat\Theta_4(q)}{\mathrm{Vol}(T_{1234})}\,.
    \end{align}
    Here $T_{1234}$ is the tetrahedron with vertices $\vec n_a$, whose volume in the rest frame satisfies $|\mathbf z_4|=\tfrac32\,\mathrm{Vol}(T_{1234})$ and $\hat\Theta_4(q)=1$ precisely when the source lies inside it.

\begin{figure}[t]
        \centering
        \begin{tikzpicture}[scale=1,line join=round,line cap=round,
          bdet/.style={-{Stealth[length=2.2mm]},thick,shorten >=1.6pt},
          bsoft/.style={-{Stealth[length=1.8mm]},thick,densely dashed,gray!70!black,shorten >=1.6pt},
          bedge/.style={red!60!black,line width=0.5pt},
          bhidden/.style={red!60!black,line width=0.5pt,densely dashed},
          bface/.style={fill=red!25,fill opacity=0.45,draw=none},
          blab/.style={font=\scriptsize}]
        \providecommand{\BornSphere}{%
            \draw[gray!60] (0,0) circle (1.3);
            \draw[gray!60] (-1.3,0) arc (180:360:1.3 and 0.35);
            \draw[gray!60,dashed] (1.3,0) arc (0:180:1.3 and 0.35);}
        \providecommand{\BornGreatCircle}{%
            \draw[red!60!black,line width=0.7pt] (-1.3,0) arc (180:360:1.3 and 0.35);
            \draw[red!60!black,line width=0.7pt,dashed] (1.3,0) arc (0:180:1.3 and 0.35);}
        \providecommand{\BSrc}[1]{\fill (#1) circle (1.7pt);}
        \providecommand{\BDet}[1]{\fill[red!70!black] (#1) circle (2.1pt);}
        \providecommand{\BGdet}[1]{\filldraw[draw=gray!70!black,fill=white,line width=0.6pt] (#1) circle (2.1pt);}

        \begin{scope}
          \BornSphere
          \coordinate (a1) at (0.33,1.05); \coordinate (a2) at (0.94,-0.36);
          \coordinate (a3) at (-1.16,-0.25); \coordinate (a4) at (0.06,-0.87);
          \fill[bface] (a1)--(a3)--(a4)--cycle;
          \fill[bface] (a1)--(a2)--(a4)--cycle;
          \draw[bedge] (a1)--(a2)--(a4)--(a3)--cycle (a1)--(a4);
          \draw[bhidden] (a2)--(a3);
          \foreach \p in {a1,a2,a3,a4} {\draw[bdet] (0,0)--(\p);}
          \BDet{a1}\BDet{a2}\BDet{a3}\BDet{a4}
          \node[blab,above right=-1pt] at (a1) {$1$};
          \node[blab,right=1pt] at (a2) {$2$};
          \node[blab,left=1pt] at (a3) {$3$};
          \node[blab,below=1pt] at (a4) {$4$};
          \BSrc{0,0}
          \node[font=\small] at (-1.35,1.55) {(a)};
          \node[blab,red!65!black] at (0,-1.65) {$\hat\Theta_4(q)=1$};
        \end{scope}

        \begin{scope}[shift={(3.7,0)}]
          \BornSphere
          \BornGreatCircle
          \coordinate (b1) at (0.20,1.11); \coordinate (b2) at (0.65,-0.30);
          \coordinate (b3) at (0.65,0.30); \coordinate (b4) at (-1.30,0);
          \fill[bface] (b2)--(b3)--(b4)--cycle;
          \draw[bedge] (b2)--(b3) (b2)--(b4);
          \draw[bhidden] (b3)--(b4);
          \draw[gray!60,line width=0.4pt] (b1)--(b2) (b1)--(b4);
          \draw[gray!60,line width=0.4pt,densely dashed] (b1)--(b3);
          \foreach \p in {b2,b3,b4} {\draw[bdet] (0,0)--(\p);}
          \draw[bsoft] (0,0)--(0.19,1.03);
          \BDet{b2}\BDet{b3}\BDet{b4}\BGdet{b1}
          \node[blab,right=1pt] at (b1) {$1$};
          \node[blab,below right=-1pt] at (b2) {$2$};
          \node[blab,right=1pt] at (b3) {$3$};
          \node[blab,left=1pt] at (b4) {$4$};
          \node[blab,gray!50!black] at (-0.62,0.85) {$\omega_1\to0$};
          \BSrc{0,0}
          \node[font=\small] at (-1.35,1.55) {(b)};
          \node[blab,red!65!black] at (0,-1.65) {$\epsilon(q,n_2,n_3,n_4)=0$};
        \end{scope}

        \begin{scope}[shift={(7.4,0)}]
          \BornSphere
          \BornGreatCircle
          \coordinate (c1) at (0.84,-0.27); \coordinate (c2) at (1.13,0.18);
          \coordinate (c3) at (-0.75,0.29); \coordinate (c4) at (-1.06,-0.20);
          \fill[bface] (c1)--(c2)--(c3)--(c4)--cycle;
          \draw[bedge] (c4)--(c1)--(c2);
          \draw[bhidden] (c2)--(c3)--(c4);
          \foreach \p in {c1,c2,c3,c4} {\draw[bdet] (0,0)--(\p);}
          \BDet{c1}\BDet{c2}\BDet{c3}\BDet{c4}
          \node[blab,below=1pt] at (c1) {$1$};
          \node[blab,above right=-1pt] at (c2) {$2$};
          \node[blab,above left=-1pt] at (c3) {$3$};
          \node[blab,below left=-1pt] at (c4) {$4$};
          \BSrc{0,0}
          \node[font=\small] at (-1.35,1.55) {(c)};
          \node[blab,red!65!black] at (0,-1.65) {$\mathbf z_4\to0$};
        \end{scope}

        \begin{scope}[shift={(11.1,0)}]
          \BornSphere
          \draw[gray!60,densely dotted] (0,-1.3)--(0,1.3);
          \coordinate (d1) at (0.83,0.99); \coordinate (d2) at (-0.83,0.78);
          \coordinate (d3) at (-0.39,-0.66); \coordinate (d4) at (0.39,-1.11);
          \fill[bface] (d1)--(d2)--(d4)--cycle;
          \fill[bface] (d2)--(d3)--(d4)--cycle;
          \draw[bedge] (d1)--(d2)--(d3)--(d4)--cycle (d2)--(d4);
          \draw[bhidden] (d1)--(d3);
          \foreach \p in {d1,d2,d3,d4} {\draw[bdet] (0,0)--(\p);}
          \draw (90:0.55) arc (90:50:0.55);
          \node[blab] at (70:0.78) {$\alpha$};
          \BDet{d1}\BDet{d2}\BDet{d3}\BDet{d4}
          \node[blab,above right=-1pt] at (d1) {$1$};
          \node[blab,above left=-1pt] at (d2) {$2$};
          \node[blab,left=1pt] at (d3) {$3$};
          \node[blab,below right=-1pt] at (d4) {$4$};
          \BSrc{0,0}
          \node[font=\small] at (-1.35,1.55) {(d)};
          \node[blab,red!65!black] at (0,-1.65) {$0<\alpha<\pi/2$};
        \end{scope}
        \end{tikzpicture}
        \caption{Four-detector configurations at Born level, eq.~\eqref{eq:OOOO Born}. The red tetrahedron $T_{1234}$ has the detector directions as vertices, and the dot at the centre is the source. (a) A configuration inside the support: the source lies inside $T_{1234}$ and the event shape is proportional to $1/\mathrm{Vol}(T_{1234})$. (b) The boundary of the support: detectors $2,3,4$ lie on a great circle (red) and surround the source, which now sits on a face of $T_{1234}$, while detector~$1$ (open circle) carries zero energy. The event shape jumps across this configuration. (c) All four detectors on a great circle surrounding the source, where $T_{1234}$ is flat and the event shape has an integrable divergence. (d) The one-parameter family of eq.~\eqref{eq:OOOO Born family}, with the source at the centroid of $T_{1234}$; $\alpha\to\pi/2$ approaches (c), and the regular tetrahedron is $\tan^2\alpha=2$.}
        \label{fig:four-detector-born}
    \end{figure}
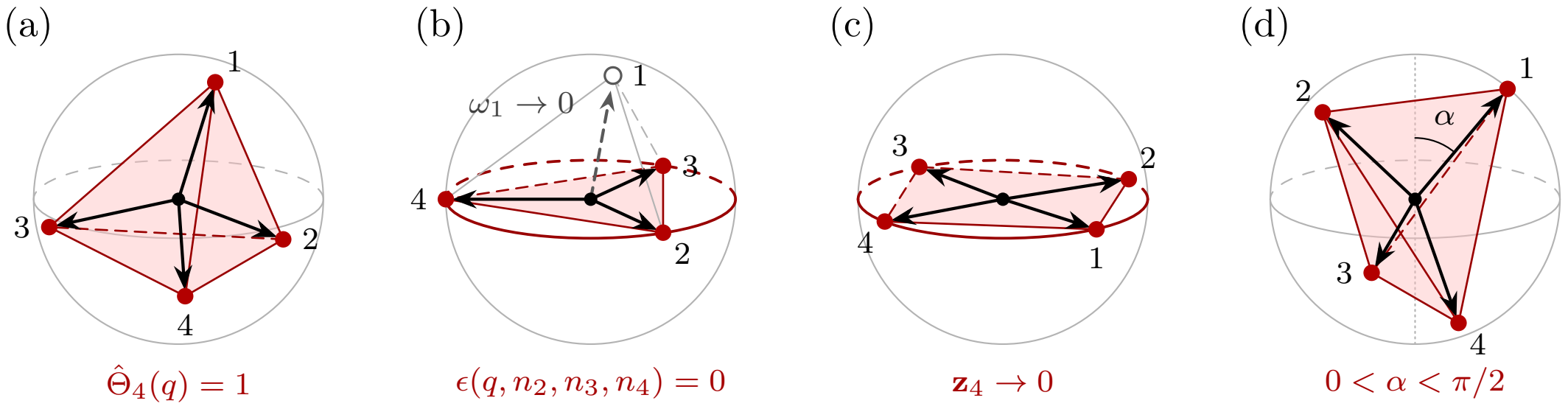

    Unlike its two- and three-detector counterparts, the four-detector Born-level event shape is an ordinary function.
    It is non-zero in an open region of angles, figure~\ref{fig:four-detector-born}(a), where it is real-analytic, as anticipated in section~\ref{sec:kin-general} for exclusive configurations with $|S|\geq4$.
    It is not analytic on the boundary of its support, where one of the energies, say $\omega_a$, vanishes.
    There $\epsilon(q,n_b,n_c,n_d)=0$ and the other three detectors are coplanar and surround the source, which is the three-particle exclusive configuration of section~\ref{sec:kin-general} with detector $a$ as a zero-energy spectator, figure~\ref{fig:four-detector-born}(b).
    Across this boundary the event shape jumps by a finite amount.
    It is finite inside its support and diverges only on approaching configurations with $\mathbf z_4=0$, i.e.~where the four null vectors $n_a$ become linearly dependent.
    Since $|\mathbf z_4|=\tfrac32\,\mathrm{Vol}(T_{1234})$ in the rest frame, this happens when the tetrahedron $T_{1234}$ becomes flat, i.e.~when the four points $\vec n_a$ lie on a common plane and therefore on a common circle of the celestial sphere.
    The support can only reach such configurations if the circle is a great circle, so that the four detectors are coplanar with the source and surround it, figure~\ref{fig:four-detector-born}(c).
    These configurations lie on the boundary of the support and have codimension two. The event shape generically diverges like the inverse distance to them, so the divergence is integrable.
    As an illustration, for $\vec n_{1,2}=(\pm\sin\alpha,0,\cos\alpha)$ and $\vec n_{3,4}=(0,\pm\sin\alpha,-\cos\alpha)$, figure~\ref{fig:four-detector-born}(d), the source is at the centroid of $T_{1234}$ for all $0<\alpha<\pi/2$, and~\eqref{eq:OOOO Born} gives
    \begin{align}\label{eq:OOOO Born family}
        \langle\mathcal O(n_1)\cdots\mathcal O(n_4)\rangle^{(0)}=\frac{9}{8\pi^3(q^0)^4}\,\frac{\prod_{a=1}^4\langle S_a\rangle}{\sin^2\alpha\,\cos\alpha}\,.
    \end{align}
    It diverges as $\alpha\to\pi/2$, where the four detectors approach a great circle, and as $\alpha\to0$, where they approach two back-to-back pairs of collinear detectors, and it is smallest for the regular tetrahedron, $\tan^2\alpha=2$.

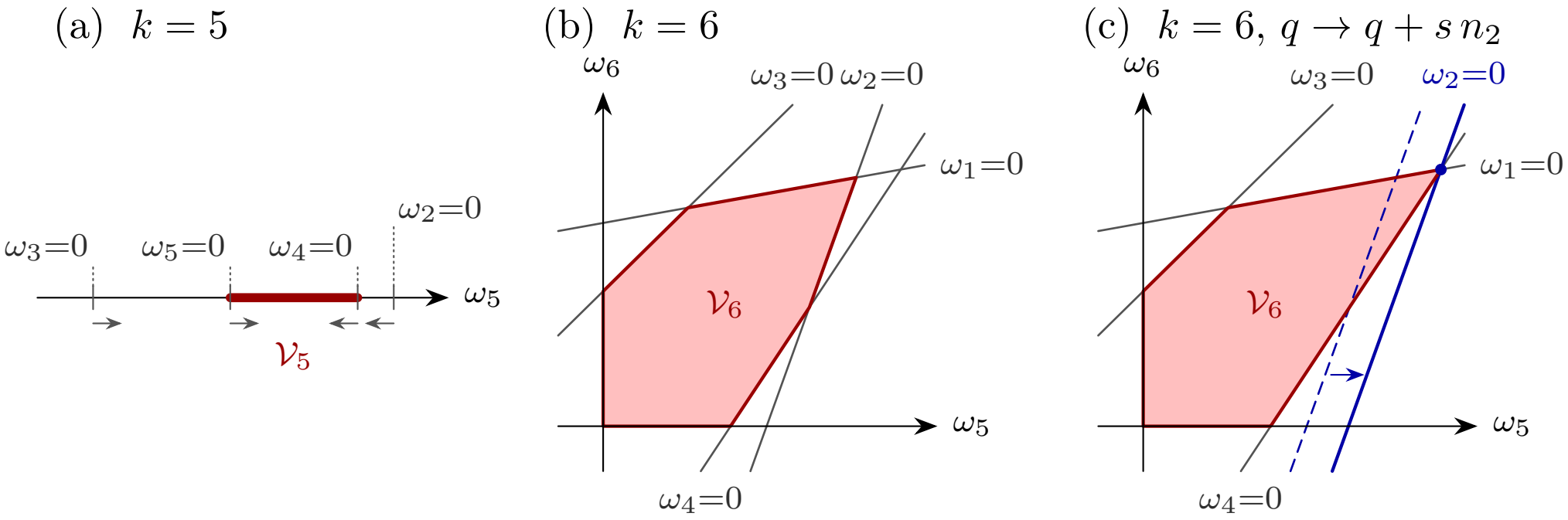
\begin{figure}[t]
        \centering
        \begin{tikzpicture}[x=5.5cm,y=5.5cm,line join=round,line cap=round,
          pax/.style={-{Stealth[length=2mm]},thin,black},
          pline/.style={gray!65!black,line width=0.5pt},
          pmove/.style={blue!65!black,line width=0.8pt},
          pold/.style={blue!65!black,line width=0.5pt,densely dashed},
          pedge/.style={red!60!black,line width=0.8pt},
          plab/.style={font=\scriptsize},
          pllab/.style={font=\scriptsize,gray!35!black}]

        \begin{scope}[shift={(0,0.20)}]
          \draw[pax] (-0.30,0)--(0.34,0) node[right,plab] {$\omega_5$};
          \draw[red!60!black,line width=2.2pt] (0,0)--(0.1982,0);
          \foreach \x/\l/\h/\a in {-0.2133/3/0.05/south east, 0/5/0.05/south east, 0.1982/4/0.05/south east, 0.2543/2/0.11/south west} {
            \draw[gray!65!black] (\x,-0.018)--(\x,0.018);
            \draw[gray!65!black,densely dotted] (\x,0.018)--(\x,\h);
            \node[pllab,anchor=\a,inner sep=1pt] at (\x,\h) {$\omega_{\l}{=}0$};
          }
          \foreach \x/\d in {-0.2133/1, 0/1, 0.1982/-1, 0.2543/-1} {
            \draw[-{Stealth[length=1.4mm]},gray!65!black] (\x,-0.04)--++(\d*0.045,0);
          }
          \node[plab,red!60!black] at (0.099,-0.09) {$\mathcal V_5$};
          \node[font=\small,anchor=west] at (-0.30,0.42) {(a)\; $k=5$};
        \end{scope}

        \begin{scope}[shift={(0.58,0)}]
          \fill[red!25] (0.1982,0)--(0.3208,0.1850)--(0.3935,0.3869)--(0.1320,0.3400)--(0,0.2100)--(0,0)--cycle;
          \draw[pline] (-0.07,0.3037)--(0.5,0.4061) node[right,pllab] {$\omega_1{=}0$};
          \draw[pline] (0.2291,-0.07)--(0.4342,0.5) node[above,pllab] {$\omega_2{=}0$};
          \draw[pline] (-0.07,0.1411)--(0.2946,0.5) node[above,pllab] {$\omega_3{=}0$};
          \draw[pline] (0.5,0.4553)--(0.1519,-0.07) node[below,pllab] {$\omega_4{=}0$};
          \draw[pedge] (0.1982,0)--(0.3208,0.1850)--(0.3935,0.3869)--(0.1320,0.3400)--(0,0.2100)--(0,0)--cycle;
          \draw[pax] (-0.07,0)--(0.52,0) node[right,plab] {$\omega_5$};
          \draw[pax] (0,-0.07)--(0,0.52) node[above,plab] {$\omega_6$};
          \node[plab,red!60!black] at (0.19,0.19) {$\mathcal V_6$};
          \node[font=\small,anchor=west] at (-0.12,0.62) {(b)\; $k=6$};
        \end{scope}

        \begin{scope}[shift={(1.42,0)}]
          \fill[red!25] (0.1982,0)--(0.4630,0.3994)--(0.1320,0.3400)--(0,0.2100)--(0,0)--cycle;
          \draw[pline] (-0.07,0.3037)--(0.5,0.4061) node[right,pllab] {$\omega_1{=}0$};
          \draw[pold] (0.2291,-0.07)--(0.4342,0.5);
          \draw[pline] (-0.07,0.1411)--(0.2946,0.5) node[above,pllab] {$\omega_3{=}0$};
          \draw[pline] (0.5,0.4553)--(0.1519,-0.07) node[below,pllab] {$\omega_4{=}0$};
          \draw[pmove] (0.2940,-0.07)--(0.4992,0.5) node[above,plab,blue!65!black] {$\omega_2{=}0$};
          \draw[-{Stealth[length=1.6mm]},blue!65!black] (0.292,0.08)--(0.344,0.08);
          \draw[pedge] (0.1982,0)--(0.4630,0.3994)--(0.1320,0.3400)--(0,0.2100)--(0,0)--cycle;
          \fill[blue!65!black] (0.4630,0.3994) circle (0.009);
          \draw[pax] (-0.07,0)--(0.52,0) node[right,plab] {$\omega_5$};
          \draw[pax] (0,-0.07)--(0,0.52) node[above,plab] {$\omega_6$};
          \node[plab,red!60!black] at (0.19,0.19) {$\mathcal V_6$};
          \node[font=\small,anchor=west] at (-0.12,0.62) {(c)\; $k=6$, $q\to q+s\,n_2$};
        \end{scope}
        \end{tikzpicture}
        \caption{Energy polytopes of~\eqref{eq:n scalar Born iterated} for $k=5$ and $k=6$ detectors at Born level, for a generic choice of detector directions and $q$ in the rest frame. The energies $\omega_1,\dots,\omega_4$ are fixed by momentum conservation in terms of $\omega_5,\dots,\omega_k$, and each grey line (point) is a hyperplane $\omega_a=0$. (b) For $k=6$ the polytope is the red polygon in the $(\omega_5,\omega_6)$ plane bounded by the six lines $\omega_a=0$, and $\mathcal V_6$ is its area divided by $|\epsilon(n_1,n_2,n_3,n_4)|$. (a) For $k=5$ it is the red interval obtained by setting $\omega_6=0$ in (b). The arrows show the side on which each energy is positive, and the zero of $\omega_1$ lies outside the range shown. (c) Shifting $q$ along $n_2$ moves only the line $\omega_2=0$ (dashed: its position in (b)). When it reaches the vertex where $\omega_1=\omega_4=0$ (blue dot), three energies vanish simultaneously and $q$ lies on the cone generated by $n_3,n_5,n_6$, which is a three-particle exclusive configuration. Beyond this point the line no longer bounds the polygon, and $\mathcal V_6$ changes from one polynomial in $q$ to another. In (a) the analogous transition occurs when the points $\omega_4=0$ and $\omega_2=0$ cross, where the length of the interval, and hence $\mathcal V_5$, has a kink.}
        \label{fig:born-polytope}
    \end{figure}

    For $k\geq5$ the polytope has dimension $k-4>0$.
    Performing the integral over a single energy $\omega_a$ in~\eqref{eq:V_k def} last gives a recursion in the number of detectors,
    \begin{align}\label{eq:n scalar Born recursion}
        \mathcal V_k(q)=\int_0^{q^2/[2(q\cdot n_a)]}d\omega_a\;\mathcal V_{k-1}(q-\omega_a n_a)\,,
    \end{align}
    where $\mathcal V_{k-1}$ depends on the directions $n_b$ with $b\neq a$, and the upper limit follows from its support in the forward light cone, $(q-\omega_a n_a)^2\geq0$.
    Since all detectors enter on an equal footing at Born level, this holds for any choice of $a$.
    Applied once to $\mathcal V_3$, it reproduces~\eqref{eq:V_4}.
    Iterating it down to four detectors gives
    \begin{align}\label{eq:n scalar Born iterated}
        \mathcal V_k(q)=\frac{1}{|\epsilon(n_1,n_2,n_3,n_4)|}\int_0^\infty\prod_{a=5}^k d\omega_a\;\hat\Theta_4(p)\,,\qquad
        p=q-\sum_{a=5}^k\omega_a n_a\,,
    \end{align}
    where $p$ is the momentum left for detectors $1,\dots,4$ once the energies $\omega_5,\dots,\omega_k$ are all fixed.
    Momentum conservation sets $p=\sum_{b=1}^4\omega_b n_b$, then fixes the remaining energies to $\omega_b=\epsilon(n_1,\dots,p,\dots,n_4)/\epsilon(n_1,n_2,n_3,n_4)$, with $p$ in the $b$-th slot, and $\hat\Theta_4(p)$ requires them to be positive, as in eq.~\eqref{eq:V_4}.
    These energies are linear in $q$ and in $\omega_5,\dots,\omega_k$, so $|\epsilon(n_1,n_2,n_3,n_4)|\,\mathcal V_k$ is the volume of a polytope in the $(k-4)$-dimensional space of $(\omega_5,\dots,\omega_k)$.
    It is bounded by the $k$ codimension-one hyperplanes $\omega_a=0$, of which the four with $a\leq4$ move linearly as one varies the momentum $q$, see figure~\ref{fig:born-polytope}.

    Consequently $\mathcal V_k$ is a piecewise polynomial of degree $k-4$ in $q$, i.e.~a piecewise rational function of the detector directions.
    The polynomial changes only when one of the moving hyperplanes crosses a vertex of the polytope, figure~\ref{fig:born-polytope}(c).
    There $k-3$ of the energies vanish simultaneously, so $q$ lies on a cone generated by the remaining three $n_a$, which is again a three-particle exclusive configuration, now with the other $k-3$ detectors as zero-energy spectators.
    Each additional integration in~\eqref{eq:n scalar Born recursion} smooths the result by one order.
    For directions in general position (no four of the $n_a$ linearly dependent), $\mathcal V_k$ is continuous for $k=5$, with discontinuous first derivatives across these configurations, figure~\ref{fig:born-polytope}(a), and it has $k-5$ continuous derivatives in general.

    The Born-level results illustrate a sharp contrast between position and momentum space.
    In position space, the detector correlator is a product of $k$ single-detector factors without any angular correlation~\eqref{eq:n scalar Born position space}, while in momentum space it is a $k$-fold convolution of single-particle distributions~\eqref{eq:n scalar Born momentum space}. A similar contrast between position- and momentum-space correlators also happens at one loop which we turn to next.

\subsection{Multi-detectors at one loop}\label{sec:multi-detectors-one-loop}
    For $k\geq4$ the Born-level event shape~\eqref{eq:n scalar Born momentum space} is non-zero in an open region of angles, so the one-loop result is a genuine correction there, whereas for $k=3$ it is the leading contribution at all non-coplanar configurations.
    As in section~\ref{sec:multi-detectors-born}, we impose the no cross-talk condition~\eqref{eq:no cross talk condition n detectors} and choose the minimal source and sink $O_k$, so that there are no additional source--sink propagators. At one loop, a single box involves the source, the sink and a pair of detectors while the remaining $k-2$ detectors contribute the same free factors as at Born level, see~\eqref{eq:n scalar Born position space}. Thus, the same argument leading to~\eqref{eq:OOO 1-loop position space expression} also allows us to write the general $k$-detector event shape at one loop as
    \begin{align}\label{eq:n scalar one-loop position space}
        \mathcal G_k^{(1)}(x_0)
        = \frac{\mathcal C_k^{(1)}\,\mathcal R_k}
        {\prod_{a=1}^k(x_0\cdot n_a-i\epsilon)}
        \sum_{1\leq i<j\leq k}
        \left[\zeta_2-\text{Li}_2\!\left(\frac{\gamma_{ij}-1}{\gamma_{ij}}\right)\right]\,,
    \end{align}
    with $\gamma_{ij}$ as in~\eqref{eq:gamma} and $\mathcal R_k=\prod_{a=1}^k y_{0a}^2y_{a\,k+1}^2$. The overall coefficient is
    \begin{align}\label{eq:n scalar one-loop normalisation}
        \mathcal C_k^{(1)}
        &=\frac{g^2}{16(k-1)}
        \left(-\frac{i\pi}{2}\right)^{k-2}c_{0,k}\,, \qquad
        c_{0,k}\simeq \frac{k\,k!\,N_c^k}{2^k(4\pi^2)^{2k}}\,,
    \end{align}
    where $c_{0,k}$ is the Born local-correlator normalisation~\eqref{eq:n scalar Born c0k}, written explicitly at large $N_c$. In the triple-detector case one has $\mathcal C_3^{(1)}=-ig^2\pi c_0/64$, recovering~\eqref{eq:OOO 1-loop position space expression}.

    To obtain the normalised momentum-space event shape, we Fourier transform~\eqref{eq:n scalar one-loop position space},
    \begin{align}\label{eq:n scalar one-loop Fourier definition}
        \left\langle \mathcal{O}(n_1) \dots \mathcal{O}(n_k)\right\rangle_q^{(1)}
        &=\sigma_{\mathrm{tot},k}^{-1}
        \int d^4x_0\,e^{iq\cdot x_0}\,\mathcal G_k^{(1)}(x_0)
        \nonumber\\
        &=\frac{\mathcal C_k^{(1)}\mathcal R_k}{\sigma_{\mathrm{tot},k}}
        \sum_{1\leq i<j\leq k}\int d^4x_0\,e^{iq\cdot x_0}
        \frac{\zeta_2-\text{Li}_2\!\left(\frac{\gamma_{ij}-1}{\gamma_{ij}}\right)}
        {\prod_{a=1}^k(x_0\cdot n_a-i\epsilon)}
        \nonumber\\
        &\equiv\frac{\mathcal C_k^{(1)}\mathcal R_k}{\sigma_{\mathrm{tot},k}}\,
        \mathcal{J}_{k}(q)\,.
    \end{align}
    Here $\sigma_{\mathrm{tot},k}$ is the total cross section~\eqref{eq:sigma tot k} for the $O_k$ source and the $R$-symmetry factors are identified with detector polarisations as above. We denote the sum of Fourier integrals by $\mathcal{J}_{k}(q)$\footnote{Comparing with~\eqref{eq:def_F_k}, $\mathcal J_k(q)$ is, up to a prefactor, the one-loop term $\mathcal F_k^{(1)}$ of the event-shape function $\mathcal F_k$ for the source $O_k$.}, leaving its dependence on the $k$ detector directions implicit.

    We proceed in the same way as the triple-detector case and introduce a Schwinger parameter for a spectator detector $a$, which appears only via the ratio
    \begin{align}\label{eq:k scalar spectator Schwinger}
        \frac{1}{x_0\cdot n_a-i\epsilon}
        =i\int_0^\infty d\omega_a\,
        e^{-i\omega_a(x_0\cdot n_a-i\epsilon)}\,,
    \end{align}
    which allows us to write the following recursion relation that gives the $k$-detector correlator in terms of an integral of the $(k-1)$-detector correlator
    \begin{align}\label{eq:n scalar Fourier recursion}
        \mathcal{J}_k(q)
        &=\frac{i}{k-2}\sum_{a=1}^k
        \int_0^{q^2/[2(q\cdot n_a)]}d\omega_a\,
        \mathcal{J}_{k-1}(q-\omega_a n_a)\,,
    \end{align}    
    where the Schwinger exponential combines with the Fourier exponential to shift the momentum to $q-\omega_a n_a$, and the lower-point function does not depend on the direction $n_a$.
    This is the one-loop analogue of the Born-level recursion~\eqref{eq:n scalar Born recursion}, with the difference that the detectors are no longer on an equal footing: in each term of~\eqref{eq:n scalar one-loop position space} the pair $i,j$ is special, and only the $k-2$ spectators $a\neq i,j$ can be singled out in this way. Doing so in each term and averaging over the choice of spectator gives the sum over $a$ and the factor $1/(k-2)$.
    As at Born level, the upper limit follows from the support in the future light cone and can be made more transparent in the variables $\omega_a=\frac{q^2}{2(q\cdot n_a)}t_a$ considered also in the triple-detector case,
    \begin{equation}
    \mathcal{J}_k(q)
        =\frac{iq^2}{2(k-2)}\sum_{a=1}^k\frac{1}{q\cdot n_a}
        \int_0^1dt_a\,
        \mathcal{J}_{k-1}\!\left(q-\frac{q^2t_a}{2(q\cdot n_a)}n_a\right)\,.
    \end{equation} 
    The recursion terminates at the known two-detector result~\eqref{eq:FTnoblue},
    \begin{align}\label{eq:n scalar two detector seed}
        \mathcal{J}_2(q;n_1,n_2)
        =\frac{64\pi^3}{q^2(n_1\cdot n_2)}
        F^{(1)}\!\big(z_{12}(q)\big)\,.
    \end{align}
    For three detectors, the recursion gives the shifted two-detector integral discussed in~\eqref{shiftedFT}. For general number of detectors $k$ one can write it in terms of $k-2$ integrations acting on the two-detector result
    \begin{equation}\label{eq:n scalar iterated Fourier integral}
        \mathcal{J}_k(q)
        =64\pi^3\left(\frac{iq^2}{2}\right)^{k-2}
        \sum_{i<j}^k\frac{1}{n_i\cdot n_j}
        \int_0^1\prod_{a\neq i,j}^k\frac{dt_a}{q\cdot n_a}\,
        \frac{F^{(1)}\!\big(z_{ij}(p)\big)}{p^2} \, \theta(p^2) \theta (p^0)    \,,
    \end{equation}
    where the total shifted momentum is
    \begin{equation}
        p=q-\frac{q^2}{2}\sum_{a\neq i,j}\frac{t_a n_a}{q\cdot n_a}\,.
    \end{equation}
    The step functions in \eqref{eq:n scalar iterated Fourier integral} restrict $p$ to the forward light cone, where the two-detector event shape is supported. For $k=3$ this is the whole range $0\le t\le1$, whereas for $k\geq4$ it is only part of the integration domain.

    It is also worth pointing out that, whenever the integration domain in \eqref{eq:n scalar Fourier recursion} and \eqref{eq:n scalar iterated Fourier integral} contains the end points of the event shapes being integrated, these must be taken as distributions, with their contact terms included (for instance, \eqref{eq:ep_F1} for $F^{(1)}$ and \eqref{FtotalPlusEnd} for three detectors). For $k=3$ this happens only at coplanar configurations, but for $k\geq4$ it happens throughout the open region of angles where the Born-level event shape \eqref{eq:n scalar Born momentum space} is non-zero. We leave a detailed analysis of this region to future work.

    Together with \eqref{eq:n scalar one-loop Fourier definition}, this gives the one-loop term of the $k$-detector event shape through iterated integrals of the two-detector result, or equivalently through a recursion relation between the $k$- and $(k-1)$-detector event shapes at one loop.

    The integrated form of the momentum-space result makes it very different from its position-space counterpart, as already seen at Born level. In position space, the event shape is a sum of products of lower-point contributions. In momentum space, each additional detector introduces an integration over a lower-point event shape, which, unlike at Born level, can increase the transcendental weight. The two-detector result involves only logarithms, dilogarithms appear for three detectors, and for four detectors functions of weight up to three show up. This growth, however, does not continue. Away from the support of the Born-level event shape, the one-loop term comes from real gluon emission, and for any $k$ it is a three-fold integral over the gluon momentum of the eikonal factor times the Born-level volume $\mathcal V_k$ of section~\ref{sec:multi-detectors-born}, which for $k\geq5$ is piecewise polynomial. We therefore expect the weight to remain at most three for any number of detectors. Together with section~\ref{sec:multi-detectors-born}, this concludes our discussion of multi-detector correlators.

\section{Discussion and outlook} \label{sec:discussion}

    In this paper, we studied correlation functions of several detectors in conformal field theories, starting from the Euclidean correlation functions of local operators. 
    The paper is naturally split into two parts: the derivation of formulas valid in any conformal field theory, in section~\ref{sec:formalism}, and their application to $\mathcal N=4$ SYM in the subsequent sections.

    In section~\ref{sec:formalism}, we obtained three representations of the detector correlator. 
    In position space, it is an integral of the Mellin amplitude of the local correlator, eq.~\eqref{eq:Dkernel}, or an integral of nested discontinuities of the local correlator, eq.~\eqref{eq:Gdisc}. 
    For two detectors, the latter reduces to eq.~(2.39) of~\cite{Belitsky:2013xxa} (appendix~\ref{app:disc_two_three}), and in appendix~\ref{app:disc_one_loop} we used it to rederive the one-loop triple-scalar correlator. 
    In momentum space it is an integral of the Mellin amplitude against a universal kernel, eq.~\eqref{eq:multi-point_Energy_Correlator_from_Mellin}, a multi-variable hypergeometric function of the cross-ratios $z_{ij}$ that does not depend on the theory and that for two detectors reduces to the result of~\cite{Belitsky:2013xxa} (appendix~\ref{app:comparison_to_four_points}). 
    This Mellin-space representation makes the singularities of the detector correlator transparent (section~\ref{sec:kin-general}). 
    Collinear limits are controlled by the poles of the Mellin amplitude, with the twist selected by the light-ray OPE of the detectors, while the kernel itself can only be singular at exclusive configurations, where the source momentum is carried by massless particles moving along some of the detector directions. 
    For three detectors these are the back-to-back and the coplanar configurations.

    In $\mathcal N=4$ SYM, we considered three scalar detectors built from the $\mathbf{20'}$ operator. 
    The absence of cross-talk requires $y_{ij}^2=0$ between the detectors, which for three detectors forces the source and the sink to be $O_p$ with $p\geq3$ (section~\ref{sec:cross-talk}). 
    At weak coupling, the Born-level correlator is supported on the coplanar configurations, and the one-loop correction is given by Clausen functions of the angles of the spherical triangle formed by the detectors. 
    The latter diverges on the coplanar configurations where the Born-level correlator is supported. In appendix~\ref{app:endPoints}, we wrote it as a distribution with a contact term there.
    We checked these results with the discontinuity formula (appendix \ref{app:disc_two_three}) and with amplitudes (section~\ref{sec:triple detector correlators from amplitudes}). In addition, we find that, at Born level, the correlator of $k$ detectors is the volume of the polytope of energies allowed by momentum conservation, and from four detectors on it is a function of the angles rather than a contact term (section~\ref{sec:multi-detectors-born}).
    At one loop, the correlator of $k$ detectors follows from the two-detector one by a recursion, in which each additional detector introduces an integral over a lower-point event shape (section~\ref{sec:multi-detectors-one-loop}).

    At strong coupling the correlator with three scalar detectors is a quadratic polynomial in the $z_{ij}$, finite only for the polarisations \eqref{eq:rholocus}, and its non-Gaussianity decreases at large $p$, as expected for a heavy state (section~\ref{sec:non-gaussianities}).
    Finally, at strong coupling, the correlator of one energy and two scalar detectors factorises into the energy flux times the two-scalar correlator, and its dependence on the detector directions and polarisations is the one required by the energy sum rule (section~\ref{sec: EOO strong coupling}).

    There are several directions left open. 
    The first concerns the kinematic limits of section~\ref{sec:kin-general}. 
    For two detectors, the back-to-back limit of the energy--energy correlator is controlled by the light-like limit of the four-point function in which the source, the sink and the two detectors form a null rectangle~\cite{Korchemsky:2019nzm}. 
    For three detectors the coplanar configuration plays a similar role. 
    The Born-level correlator is supported there, and at one loop the singular behaviour is $(\mathbf z^2)^{-1/2}\log\mathbf z^2$ together with a contact term.
    At higher loops, we expect higher powers of logarithms, which would have to be resummed. 
    In terms of the five-point function, we expect the coplanar limit to be controlled by configurations in which each detector is light-like separated from both the source and the sink, the analogue of the null rectangle. 
    It would be interesting to see whether the light-cone bootstrap of higher-point functions~\cite{Bercini:2020msp,Antunes:2021kmm,Kaviraj:2022wbw,Harris:2024nmr} can be used in this region, as the null rectangle was used for two detectors in~\cite{Korchemsky:2019nzm}. 
    For four or more detectors, momentum balance can hold in a codimension-zero region of angles, and the analysis of section~\ref{sec:kin-general} does not by itself identify the singularities. 
    The one-loop recursion of section~\ref{sec:multi-detectors-one-loop} already shows this: for $k\geq4$ the end point of the two-detector event shape lies inside the integration region, and the distribution of appendix~\ref{app:endPoints} is needed there.

    A second direction is to go to higher loops. The two-loop integrand of the five-point function is known, see e.g.~ref.~\cite{Bargheer:2022sfd}, and the corresponding integrals were studied in ref.~\cite{Bercini:2024pya}. 
    The discontinuity formula of section~\ref{sec:discontinuities} gives a direct route from them to the position-space detector correlator. As discussed at the end of appendix~\ref{app:disc_one_loop},
    a new feature at two loops is that the integrals depend on all five points, so the third detector no longer enters only through rational factors. The analytic continuation then has to follow all the five-point cross-ratios (appendix~\ref{app:disc_two_three}). 
    Moreover, some of the two-loop integrals have no Mellin representation on a single contour and have to be split into pieces with their own contours (appendix~\ref{app:two-loop-mellin}). 
    Whether the combinations that appear in the correlator admit a common contour is still an open question.

    It would also be natural to apply the formalism to energy detectors at weak coupling, where the three-point energy correlator is known from amplitudes~\cite{Yan:2022cye}. 
    This requires the five-point function with three stress tensors. 
    At four points, the superconformal Ward identities fix all components of the stress-tensor super-correlator in terms of the correlator of its superconformal primaries~\cite{Belitsky:2014zha}, which is why the scalar event shape determines the energy--energy correlation~\cite{Belitsky:2013bja,Belitsky:2014zha,Korchemsky:2015ssa}. 
    From five points on this is no longer the case: the super-correlator contains nilpotent superconformal invariants with independent coefficient functions, so the component with three stress tensors is not fixed by $\langle O_2O_2O_2O_2O_2\rangle$ alone. 
    It has to be obtained by other means, for instance from the full super-correlator or from a light-cone OPE of a higher-point function, as we did for one stress tensor in appendix~\ref{ap: Strong-coupling correlation functions with one spinning operator}, and then combined with the tensor structures of appendix~\ref{ap: Spinning detector correlators}. 
    The mixed correlator of section~\ref{sec: EOO strong coupling} is a first step in this direction, at strong coupling.

    At strong coupling, we only considered the supergravity approximation. 
    For the R-current detector, we did not find polarisations for which the Mellin integrals converge.
    Physically, this might be considered slightly surprising. 
    Indeed while, for instance, there is no a priori reason for expecting a generic scalar detector correlator to be finite, which is why it is also no surprise that only specific choices of R-symmetry polarisations lead to finite scalar-detector correlators, the R-current detectors measure a conserved quantity and should hence be finite.
    As discussed in ref.~\cite{Belitsky:2013xxa}, divergences of this type may come from taking the strong-coupling limit before the detector limit, and are expected to disappear once the massive string states are included.
    Testing this requires the Mellin amplitude beyond the supergravity approximation at large values of the Mellin variables, since each term of the strong-coupling expansion is polynomial in the Mellin variables and does not improve the convergence. 
    Conversely, the stringy corrections to energy correlators computed in ref.~\cite{Hofman:2008ar} are integrals of the Mellin amplitudes of stress tensors in $AdS_5\times S^5$ against a kernel of the type derived in section~\ref{sec: EOO strong coupling}, and could be used as constraints on these amplitudes.

    The heavy-source limit also deserves more attention. Since the scaling dimensions of the source and the sink only enter the Pochhammer symbols in the series expansion of the kernel, the expansion in $1/p$ is closely related to the expansion around $z_{ij}=0$~\cite{Chicherin:2023gxt}. 
    It would be interesting to compute these corrections systematically, and to compare the scalar non-Gaussianity of section~\ref{sec:non-gaussianities}
    with that of energy detectors, for which both data and perturbative predictions are available in QCD~\cite{Chen:2022swd}.

    Finally, multi-detector correlators satisfy constraints that could be used in the conformal bootstrap \cite{Poland:2018epd,Rychkov:2023wsd}. 
    Energy correlators are positive in any unitary theory, and the positivity of the one-point function already constrains the three-point function of the stress tensor~\cite{Hofman:2008ar}. 
    Positivity and finiteness of multi-detector correlators could lead to similar constraints on higher-point data, now expressed directly on the Mellin amplitude through the kernel.
    For recent numerical work on the constraining power of positivity constraints on multi-energy correlators, see ref.~\cite{Ricci:2026kst}.

\section*{Acknowledgements}
    The authors are grateful to Gregory Korchemsky, Alexander Zhiboedov, Murat Kolo\u{g}lu, Cristoforo Iossa, Jeremy Mann, Ian Moult and Henrique Veiga for helpful discussions. 
    C.B.~and S.H.~would particularly like to acknowledge Aditya Pathak for inspiring regular discussions on detector correlators and related issues at early stages of the project. R.R. thanks \'Ecole Normale Sup\'erieure, Perimeter Institute and EPFL for the kind hospitality while this work was being completed.

    R.R.~is supported by Funda\c{c}\~ao para a Ci\^encia e a Tecnologia (FCT) through the doctoral grant 2024.04788.BD with DOI identifier https://doi.org/10.54499/2024.04788.BD. V.G. is supported by FCT under the grant CEECIND/03356/2022. V.G. and J.V.B are supported by the FCT grants 2024.00230.CERN and 2023.17511.ICDT. This project has received funding from the European Union's Horizon Europe research and innovation programme under the Marie Sk\l{}odowska-Curie grant agreement No.~101182937 (HeI). J.V.B was also supported by the UK EPSRC grant "CFT and Gravity: Heavy States and Black Holes" EP/W019663/1. The work of C.B.
    was supported by the Science and Technology Facilities Council (STFC) under the grant
    ST/X000753/1. The work of C.B. was partially supported by the European Research Council (ERC) under the European Union's Horizon 2020 research and innovation programme (grant agreement No. 865075) EXACTC. The work of C.B. is funded by UK Research and Innovation (UKRI) under the UK government's Horizon Europe funding Guarantee [grant number EP/X042618/1]. 

    AI tools (Claude Opus 5.5, Fable 5.2 and ChatGPT Astra 6.2) were used to assist with computations and with the writing of the manuscript. All results were verified by the authors, who take full responsibility for the content of this paper.

\appendix

\section{Momentum space multi-detector correlators from Mellin amplitudes}\label{app:multi-detector_derivation}

    This appendix provides details on the derivation of eq.~\eqref{eq:multi-point_Energy_Correlator_from_Mellin}.
    We start by introducing Schwinger parameters and performing the Fourier-transform in Appendix \ref{app:fourier-trafo}. 
    The integrals over the Schwinger parameters are subsequently performed in Appendix \ref{app:schwinger_params} by expanding around $z_{ij}=0$.
    To justify this expansion, Appendix \ref{app:change_of_variables} describes a change of variables that brings the Schwinger integrals into a form that makes analyticity around $z_{ij}=0$ manifest. 
    Finally, Appendix \ref{app:comparison_to_four_points} connects a special case of our eq.~\eqref{eq:multi-point_Energy_Correlator_from_Mellin} to known results in the literature for detector-detector correlators.

    \subsection{Evaluating the Fourier-transform}\label{app:fourier-trafo}
         Our starting point is eq.~\eqref{eq:C_position_space}.
         Setting $x_0 = x$ as well as $x_{k+1}= 0$ and mimicking the strategy used in Appendix E of Ref.~\cite{Belitsky:2013bja} to simplify the expression by replacing the $t_j$ integrals by integrals over Schwinger parameters $\omega_j$ leads to
        \begin{align}\label{eq:C(x;0;n_i)}
           &\mathcal{G}(x,0;n_i) = \lim_{\epsilon \rightarrow 0} 2^{- \sum\limits_{j=1}^{k} \Delta_j} \int [d \delta]
            \widetilde{M}(\delta_{ij}) \Gamma(\delta_{0 \,  k+1}) (-x^2 + i \epsilon x^0)^{-\delta_{0 \, k+1}}  \times \nonumber \\
            &\times \prod_{0<i<j<k+1} \Gamma(\delta_{ij}) \left(\frac{n_i \cdot n_j}{2}\right)^{- \delta_{ij}} \prod\limits_{j=1}^k \left[2 \pi  i^{\, \delta_{0 j} - \delta_{j \, k+1}}\int\limits_{0}^\infty d\omega_j \, \omega_j^{\delta_{j \, k+1} + \delta_{0 j}-2} e^{- i \omega_j (n_j \cdot x)}\right].
        \end{align}
        For $\Delta_0 = \Delta_{k+1} = \Delta_O$, we have
        \begin{align}
            \sum\limits_{j=1}^k (\delta_{0j}- \delta_{j \, k+1}) = 0 
        \end{align}
        and thus the product of powers of $i$ in the second line of eq.~\eqref{eq:C(x;0;n_i)} is simply $1$.
        The formulation in terms of Schwinger parameters furthermore allows us to directly evaluate the Fourier transform w.r.t.~$x$ via
        \begin{align}\label{eq: general Fourier/normalisation}
            D_a(q) = \int  \frac{ d^4x e^{iqx}}{(-x^2+i\epsilon x^0)^{a}}  = 
            2\pi^3 \frac{(q^2/4)^{a-2} \theta(q^0)\theta(q^2)}{\Gamma(a)\Gamma(a-1)}
        \end{align}
        Denoting the Fourier transform by
        \begin{align} \label{eq:event shape function as FT def}
            \mathcal F(q;n_i)\equiv\int d^4x\,e^{iq\cdot x}\,\mathcal G(x,0;n_i)=\sigma_{\rm tot}\,\langle\mathcal O_1(n_1)\cdots\mathcal O_k(n_k)\rangle_q \, ,
        \end{align}
        we then have
        \begin{align}\label{eq:Ctilde}
           \mathcal{F}(q;n_i) =& 2^{- \sum\limits_{j=1}^{k} \Delta_j} \int [d \delta] 
            \widetilde{M}(\delta_{ij}) \Gamma(\delta_{0 \,  k+1}) \prod_{0<i<j<k+1} \Gamma(\delta_{ij}) ( n_i \cdot n_j/2)^{- \delta_{ij}} \cdot \nonumber\\ 
             &\prod\limits_{j=1}^k \left[ 2 \pi\int\limits_{0}^\infty d\omega_j \omega_j^{\delta_{j \, k+1} + \delta_{0 j}-2}\right] D_{\delta_{0 \, k+1}}(q- \sum\limits_{j=1}^k \omega_j n_j).
        \end{align}
        Before we continue with the calculation, a comment about this intermediate result is in order.
        The only dependence of the integrand of \eqref{eq:Ctilde} on the differences $\delta_{0j} - \delta_{j \, k+1}$ is in the reduced Mellin amplitude $\widetilde{M}$ itself.
        The  $\delta_{0j} - \delta_{j \, k+1}$ dependent gamma functions in the expression for the underlying local correlator have been cancelled by gamma functions from the $t_j$ integrals.
        Thus, our integral expression for the detector correlator only converges if the reduced Mellin amplitude is integrable on its own (see also footnote \ref{fn:exchange}). 
        A sufficient condition for this is pointwise finiteness and $O(|\delta_{0j} - \delta_{j \, k+1}|^{-1-\epsilon})$ decay of $|\widetilde{M}|$ at large $|\delta_{0j} - \delta_{j \, k+1}|$.
        This condition shows up completely analogously in the four-point case, see e.g.~eq.~(2.30) in Ref.~\cite{Belitsky:2013xxa}.

        With this comment about convergence aside, let us isolate the remaining integral over the Schwinger parameters to obtain
        \begin{align}\label{eq:Fq_in_terms_of_I}
            \mathcal{F}(q;n_i) = &2^{- \sum\limits_{j=1}^{k} \Delta_j} \int [d \delta] 
            \widetilde{M}(\delta_{ij})\hspace{-0.1 cm}  \left[\prod_{0<i<j<k+1} \hspace{-0.1 cm} \frac{\Gamma(\delta_{ij})} {( n_i \cdot n_j/2)^{ \delta_{ij}}} \right]  
            \frac{(2\pi)^k 2\pi^3 4^{2}}{\Gamma(\delta_{0 \, k+1}-1)} I \, ,
        \end{align}
        where
        \begin{align}
            I = \frac{1}{2^{2\delta_{0 \, k+1}}}&\int\limits_0^\infty \left(\prod\limits_{j=1}^k \frac{d \omega_j}{\omega_j^{2 - \delta_{j \, k+1} - \delta_{0 j}}} \right) \theta(q^0 -  \sum\limits_{j=1}^k \omega_j) \theta(q^2 - 2 \sum\limits_{j=1}^k \omega_j (n_j \cdot q) + 2\sum\limits_{i<j} \omega_i \omega_j (n_i \cdot n_j)) \cdot \nonumber \\ 
            &\Big(q^2 - 2 \sum\limits_{j=1}^k \omega_j (n_j \cdot q) + 2\sum\limits_{i<j} \omega_i \omega_j (n_i \cdot n_j) \Big)^{\delta_{0 \, k+1}-2} 
        \end{align}
        Rescaling $\omega_j \rightarrow \frac{q^2 \omega_j}{2 q \cdot n_j}$ gives
        \begin{align}\label{eq:I}
            I = &\left(\frac{(q^2)^{\delta_{0 \, k+1} -2}}{2^{2\Delta_O-k}}\prod\limits_{j=1}^k \left(\frac{q^2}{ q \cdot n_j}\right)^{ \delta_{j \, k+1} + \delta_{0 \, j}-1}\right)\int\limits_0^\infty \left(\prod\limits_{j=1}^k \frac{d \omega_j}{\omega_j^{2 - \delta_{j \, k+1} - \delta_{0 j}}} \right) \theta\left(q^0 - \frac{q^2}{2} \sum\limits_{j=1}^k \frac{\omega_j}{q \cdot n_j}\right) \cdot \nonumber \\ 
            &\theta(q^2(1 - \sum\limits_{j=1}^k \omega_j + \sum\limits_{i<j} \omega_i z_{ij} \omega_j ))  \Big(1 - \sum\limits_{j=1}^k \omega_j + \sum\limits_{i<j} \omega_i z_{ij} \omega_j  \Big)^{\delta_{0 \, k+1}-2} .
        \end{align}

    \subsection{Integrating the Schwinger parameters}\label{app:schwinger_params}
        We now perform the remaining integrals over the Schwinger parameters in eq.~\eqref{eq:I}.
        We proceed in two steps. 
        First, the special case $q=(q^0,\vec 0 \,)$ is treated. 
        Then, the result is generalised to generic kinematics.
        \subsubsection{Integrating the Schwinger parameters in COM frame} 
        Let us first focus on the special case $q=(q^0,\vec 0 \,)$, where the integral that has to be performed reduces to   
        \begin{align}\label{eq:integral_two_thetas}
            \mathcal{I}(z_{ij}):=\int\limits_0^\infty \left(\prod\limits_{j=1}^k \frac{d \omega_j}{\omega_j^{2 - \delta_{j \, k+1} - \delta_{0 j}}} \right) \theta\left(1 - \frac{1}{2} \sum\limits_{j=1}^k \omega_j\right)  \theta(1 - \sum\limits_{j=1}^k \omega_j + \sum\limits_{i<j} \omega_i z_{ij} \omega_j )  \cdot \nonumber \\ \Big(1 - \sum\limits_{j=1}^k \omega_j + \sum\limits_{i<j} \omega_i z_{ij} \omega_j  \Big)^{\delta_{0 \, k+1}-2} .
        \end{align}
        In terms of the class of integrals
        \begin{align}
            &I[\Delta_0,\Delta_1, \dots, \Delta_k]:=\int\limits_0^\infty \left(\prod\limits_{j=1}^k d \omega_j \omega_j^{\Delta_j}\right)  \theta(1 - \sum\limits_{j=1}^k \omega_j )  \Big(1 - \sum\limits_{j=1}^k \omega_j \Big)^{\Delta_0}
        \end{align}
        the case $z_{ij} = 0$ reduces to $I[\delta_{0 \, k+1}-2,\delta_{1 \, k+1} + \delta_{0 1} -2, \dots, \delta_{k \, k+1} + \delta_{0 k} -2]$, which is simply given by the following product 
        \begin{align}
            I[\Delta_0,\Delta_1, \dots, \Delta_k] 
            &= \frac{\Gamma(1+ \Delta_0)\Gamma(1+ \Delta_1) \dots \Gamma(1+ \Delta_k)}{\Gamma(1+k + \Delta_0 + \Delta_1 + \dots + \Delta_k)}
        \end{align}
        of gamma functions.
        The full $z_{ij} \neq 0$ answer can be obtained from a series expansion around $z_{ij}=0$.
        For such an expansion to make sense, we need to guarantee that the function is analytic in a neighbourhood of~$0$. 
        The analyticity structure is somewhat obscure in the expression \eqref{eq:integral_two_thetas}. 
        We address this problem in Appendix \ref{app:change_of_variables} by recasting the integral into a standard Euler-type form that makes the branching structure more manifest (and in particular shows clearly that the function is analytic around the origin).

        To determine the coefficients of the series expansion, we separately consider the derivatives of each order w.r.t.~$z$ at $z_{ij}=0$.
        At a fixed total order $m = \sum_{i < j} m_{ij}$, we compute the derivatives under the assumption $\text{Re}(\delta_{0 \, k+1}) > 2 + m$ and then extend the derived expression to a much larger domain by analytic continuation.
        We justify this procedure in App.~\ref{app:change_of_variables}.
        The upshot is that we can directly evaluate arbitrarily high degree derivatives above some finite value of $\text{Re}(\delta_{0 \, k+1})$.
        The purpose of the initial restriction to $\text{Re}(\delta_{0 \, k+1}) > 2 + m$ is that it allows us to neglect the distributional derivatives of the integrand's theta function factor in our analysis. 
        Indeed, derivatives of the theta function vanish since they are localised to $\sum \omega_j = 1$, which by our assumption enters the integrand with a power that has a positive real part. 
        Hence,
        \begin{align}
            \frac{\left(\prod\limits_{i < j} \partial_{z_{ij}}^{m_{ij}} \right)\mathcal{I}(z_{ij})|_{z = 0}}{(-1)^{m} (2-\delta_{0 \, k+1})_{m}}  &= I[\delta_{0 \, k+1}-2-m, \delta_{1 \, k+1} + \delta_{0 1} + m_1- 2 , \dots, \delta_{k \, k+1} + \delta_{0 k} + m_k - 2 ],
        \end{align}
        where $m_s$ and $m$ are defined as in eq.~\eqref{eq:n_s and n def}. We thus learn that 
        \begin{align}
            \mathcal{I}(z_{ij}) &= \sum\limits_{\{m_{ij}\}}  (-1)^{m} (2-\delta_{0 \, k+1})_{m}I[\delta_{0 \, k+1}-2-m, \delta_{1 \, k+1} + \delta_{0 1} + m_1- 2 , \dots] \prod\limits_{i < j} \frac{z_{ij}^{m_{ij}}}{m_{ij}!} \nonumber \\
            &= \Gamma(\delta_{0\,k+1}-1)\widehat{\mathcal{N}}_\Gamma(\delta_{ij})\mathcal{K}(\delta_{ij},z_{ij}) \label{eq:mathcal_I}
        \end{align}
        where $\mathcal{K}(\delta_{ij},z_{ij})$ is given by eq.~\eqref{eq:def_K} and
        \begin{align}
            \widehat{\mathcal{N}}_\Gamma(\delta_{ij}) = \frac{\prod\limits_{j=1}^{k}\Gamma(\delta_{j \, k+1} + \delta_{0 j}-1)}{\Gamma( \Delta_0 + \Delta_{k+1}  - \delta_{0 \, k+1}-1-k)} \, .
        \end{align}
        Combining eqs.~\eqref{eq:Fq_in_terms_of_I}, \eqref{eq:I} and \eqref{eq:mathcal_I}, 
        we conclude that
        \begin{align}
            \langle \mathcal{O}_1(n_1) \dots \mathcal{O}_k(n_k) \rangle_{q} = \sigma_{\text{tot}}^{-1} \int [d \delta] \widetilde{M}(\delta_{ij}) K(\delta_{ij}, z_{ij})\hspace{-0.5 cm} \prod_{0<i<j<k+1}  \hspace{-0.5 cm} \Gamma(\delta_{ij}) z_{ij}^{-\delta_{ij}} 
        \end{align}
        with an integral kernel $K(\delta_{ij},z_{ij})$ explicitly given by
        \begin{align}\label{eq:general_K_COM}
             K(\delta_{ij}, z_{ij}) \hspace{-0.1 cm} = 
             \left( \prod\limits_{j=1}^k \frac{\Gamma(\delta_{j \, k+1} + \delta_{0j} -1)} {2^{\Delta_j} q^0}\right)
             \frac{(4 \pi)^k \cdot 2 \pi^3 ((q^0)^2/4)^{\Delta_O-2}}{\Gamma(\Delta_0 + \Delta_{k+1} - \delta_{0 k+1}-1-k)} \mathcal{K}(\delta_{ij},z_{ij})
        \end{align}
        where $\mathcal{K}(\delta_{ij},z_{ij})$ is the hypergeometric function given in eq.~\eqref{eq:def_K}.

        \subsubsection{Integrating the Schwinger parameters in general kinematics}
        Above, we focused on the special case $q = (q^0,\vec{0}\,)$.
        Based on the result we obtained in this centre of mass frame, the generalisation to general kinematics is however straightforward. 
        Indeed, the only possibly non-trivial change that a more general $q$ could bring is that it modifies the first theta function in eq.~\eqref{eq:I}. 
        In the centre of mass computation it was obvious that this first theta function can simply be dropped after expanding around the multi-collinear limit $z_{ij}=0$, as it was multiplied by a second theta function whose support was a strict subset of its support.
        For general $q$, the corresponding product of theta functions is
        \begin{align}
            \theta\left(1 -  \sum\limits_{j=1}^k \frac{q^2}{2q^0 (q \cdot n_j)}  \omega_j\right)  \nonumber  \theta(1 - \sum\limits_{j=1}^k \omega_j) \, .
        \end{align}
        While the first theta function is this time not as obviously redundant as in the centre of mass case, we can easily convince ourselves that
        \begin{align}\label{eq:inequality}
            \frac{q^2}{2 q^0 (q \cdot n)} \leq 1  \, ,
        \end{align}
        implying that the first theta function can again be dropped. 
        Concretely, inequality \eqref{eq:inequality} follows from
        \begin{align}
            2 q^0 (q \cdot n) - q^2 = (q^0)^2 - 2 q^0 (\vec{q} \cdot \vec{n}) + \vec{q}\,^2 = (q^0 - \vec{q} \cdot \vec{n})^2 + \vec{q}\,^2 - (\vec{q} \cdot \vec{n})^2  \geq 0\,.
        \end{align}
        The $\mathcal{I}(\delta_{ij},z_{ij})$ factor of the kernel $K(\delta_{ij},z_{ij})$ hence continues to be given by eq.~\eqref{eq:mathcal_I} beyond the COM frame without any changes.
        The prefactor multiplying this hypergeometric function on the other hand becomes 
        \begin{align}
            &\frac{2^{- \sum\limits_{j=1}^{k} \Delta_j} 2\pi^3 4^{2}}{\Gamma(\delta_{0 \, k+1}-1)} \hspace{-0.1 cm} \left[\prod_{0<i<j<k+1} \hspace{-0.1 cm} \frac{\Gamma(\delta_{ij})} {( n_i \cdot n_j/2)^{ \delta_{ij}}}\right] \cdot 
            \frac{(2\pi)^k(q^2)^{\delta_{0 \, k+1} -2}}{2^{2\Delta_O-k}}\prod\limits_{j=1}^k \left(\frac{q^2}{ q \cdot n_j}\right)^{ \delta_{j \, k+1} + \delta_{0 \, j}-1} \nonumber \\
            =& \prod_{0<i<j<k+1}\frac{\Gamma(\delta_{ij})} {z_{ij}^{ \delta_{ij}}} \prod\limits_{j=1}^k \left[ 2 \pi (q \cdot n_j)^{1-\Delta_j} \right] \frac{2^{k - \sum\limits_{j=1}^{k} \Delta_j} (q^{2})^{\frac{1}{2}\sum\limits_{j=1}^k \Delta_j-k}2 \pi^3 (q^2/4)^{\Delta_O-2} }{\Gamma(\delta_{0 \, k+1}-1)} \nonumber \\
            =& \prod_{0<i<j<k+1}\frac{\Gamma(\delta_{ij})} {z_{ij}^{ \delta_{ij}}} \prod\limits_{j=1}^k \left[ \frac{ \pi (q^{2}/4)^{\frac{1}{2}\Delta_j-1}}{(q \cdot n_j)^{\Delta_j-1}} \right] \frac{2 \pi^3 (q^2/4)^{\Delta_O-2}}{\Gamma(\delta_{0 \, k+1}-1)} 
        \end{align}
        We thus conclude that the generalised form of eq.~\eqref{eq:general_K_COM} is
        \begin{align}
             K(\delta_{ij}, z_{ij}) \hspace{-0.1 cm} = \hspace{-0.1 cm} \left( \prod\limits_{j=1}^k  \frac{\pi (q^{2}/4)^{\frac{1}{2}\Delta_j-1} \Gamma(\delta_{j \, k+1} + \delta_{0j}-1)}{(q \cdot n_j)^{\Delta_j-1}}  \right) \frac{2 \pi^3 (q^2/4)^{\Delta_O-2}}{\Gamma(\Delta_0 + \Delta_{k+1} - \delta_{0\,k+1}-1-k)} \mathcal{K}(\delta_{ij},z_{ij}).
        \end{align}
    \subsection{Integral representation of the kernel}
    \label{app:change_of_variables}
    In eq.~\eqref{eq:integral_two_thetas}, the argument of the second step function depends on the cross-ratios $z_{ij}$.
    This obscures the analyticity of the integral $\mathcal{I}(z_{ij})$.
    In this appendix, we perform a change of variables that allows us to more clearly analyse the analytic structure of $\mathcal{I}$ as a function of the $z_{ij}$ variables. 
    From these considerations, it will in particular follow that the integral is analytic in an open neighbourhood of $z_{ij} = 0$, which justifies the series expansion performed in Appendix \ref{app:schwinger_params}.

    Concretely, we replace the variables $\omega_1, \dots, \omega_k$ by $u_1, \dots, u_k$ defined as
    \begin{align}\label{eq:change_of_variables}
        u_\ell = \sum\limits_{i=\ell}^k \omega_i - \sum\limits_{\ell \leq i < j} \omega_i z_{ij} \omega_j && \omega_\ell = \frac{u_\ell - u_{\ell+1}}{1- \sum\limits_{j = \ell+1}^k z_{\ell j} \omega_j} \, .
    \end{align}
    In particular, $u_{k} = \omega_k$ and $u_{k+1} \equiv 0$.
    The Jacobian of this change of variables is a triangular matrix, since $u_i$ only depends on $\omega_i, \dots, \omega_k$.
    The diagonal entries of the Jacobian are the denominators in the second relation of eq.~\eqref{eq:change_of_variables}.
    Thus
     \begin{align}
        \prod\limits_{i=1}^k \frac{d \omega_i}{\omega_i} =  \prod\limits_{i=1}^k \frac{d u_i}{\omega_i \left( 1 - \sum\limits_{j=i+1}^k z_{ij} \omega_j\right)}  =  \prod\limits_{i=1}^k \frac{d u_i}{u_i - u_{i+1}}.
     \end{align}
     In order to give a geometric interpretation to the support of the Heaviside functions inside the $\omega_i \geq 0$ integration domain of eq.~\eqref{eq:integral_two_thetas}, let us introduce the auxiliary energies and four-momenta
     \begin{align}
         E_j \equiv \frac{q^2 \omega_j}{2 q \cdot n_j}, \qquad p_\ell \equiv q - \sum\limits_{j = \ell}^k E_j n_j \qquad \text{and} \qquad p_{k+1} \equiv q.
     \end{align}
     In the rest frame of the source,
     \begin{align}
         p_1^0 = q^0 \left( 1- \frac{1}{2} \sum\limits_{j=1}^k \omega_j \right) \quad \text{and} \quad p_1^2 = q^2\left(1 - \sum\limits_{j=1}^k \omega_j + \sum\limits_{i<j} \omega_i z_{ij} \omega_j \right).
     \end{align}
     Therefore, as $q^0 \geq 0$ and $q^2 \geq 0$, the geometric interpretation of the Heaviside functions in eq.~\eqref{eq:integral_two_thetas} is precisely to impose that the four-momentum $p_1$ lies inside of the closed forward light cone.
     We now use this geometric interpretation and argue that the support of the step functions in eq.~\eqref{eq:integral_two_thetas} maps to the simplex $0 \leq u_k \leq \dots \leq u_1 \leq 1$.

     To do so, let us first show that the step function support is a subset of this simplex. 
     This fact follows directly from the relation
     \begin{align}\label{eq:u_to_p}
         u_\ell = 1 - \frac{p_\ell^2}{q^2}
     \end{align}
     between the $u$-variables and the auxiliary momenta.
     Indeed, eq.~\eqref{eq:u_to_p} implies that
     \begin{align}\label{eq:difference_of_u}
         u_\ell - u_{\ell+1} = \omega_{\ell} \frac{n_\ell \cdot p_{\ell+1}}{n_\ell \cdot q}.
     \end{align}
     But on the support of the theta functions $p_1$ is future-directed and hence, as $E_j \geq 0$ and $n_j$ is an element of the forward light cone, 
     \begin{align}
         p_\ell = p_1 + \sum\limits_{j < \ell} E_j n_j
     \end{align}
     is future-directed for any $\ell$. 
     Therefore, $n_\ell \cdot p_{\ell+1} \geq 0$ and eq.~\eqref{eq:difference_of_u} implies that $u_\ell \geq u_{\ell+1}$ holds on the support of the theta functions.
     Since $p_1^2 \geq 0$ implies $u_1 \leq 1$ and since, furthermore, $u_k = \omega_k \geq 0$, we hence conclude that $0 \leq u_k \dots \leq u_1 \leq 1$ on the support of the Heaviside functions.

     Next, let us show that, vice versa, the interior of the simplex is a subset of the step function support and that the two integration regions hence coincide. 
     To do so, we inductively show that, inside the simplex and for any $\ell$, $\omega_\ell \geq 0$ holds and $p_{\ell+1}$ is future directed.
     The starting point is $\ell = k$ where the two statements are directly manifest: $\omega_k = u_k \geq 0$ and $p_{k+1} = q$ is future directed. 
     Now let us assume the statement is true for $\ell = j$ and deduce it for $\ell = j-1$.
     First of all, $u_j < 1$ implies $p_j^2 > 0$.
     Thus $p_j$ is time-like. 
     On the other hand, since $n_j$ is null, $p_j \cdot n_j = p_{j+1} \cdot n_j > 0$.
     Thus, $p_j$ is future directed. 
     Finally, by eq.~\eqref{eq:difference_of_u},
     \begin{align}
         \omega_{j-1} = (u_{j-1} - u_{j}) \frac{n_{j-1} \cdot q}{n_{j-1} \cdot p_{j}}
     \end{align}
     and thus $u_{j-1} - u_{j} > 0$ and $n_{j-1} \cdot p_{j} > 0$ imply $\omega_{j-1} > 0$, which is what we wanted to show.

     In conclusion,
     \begin{align}
          & \int\limits_{0}^\infty \frac{d\omega_1}{\omega_1} \dots  \int\limits_{0}^\infty \frac{d\omega_k}{\omega_k} \, \theta\left(1 - \frac{1}{2} \sum\limits_{j=1}^k \omega_j\right)  \theta(1 - \sum\limits_{j=1}^k \omega_j + \sum\limits_{i<j} \omega_i z_{ij} \omega_j ) \nonumber \\
          &= \int\limits_{0}^1du_1\int\limits_{0}^{u_1} du_2 \dots \int\limits_{0}^{u_{k-1}} du_k \prod\limits_{i=1}^k \frac{1}{u_i-u_{i+1}}.
     \end{align}
     The integral \eqref{eq:integral_two_thetas} can hence be rewritten in the simple form
    \begin{align}\label{eq:u_representation_of_I}
        \mathcal{I}(z_{ij})= \int\limits_{0}^1du_1\int\limits_{0}^{u_1} du_2 \dots \int\limits_{0}^{u_{k-1}} du_k \left(\prod\limits_{i=1}^k \frac{\omega_i^{\delta_{i \, k+1} + \delta_{0 i}}}{\omega_i(u_i-u_{i+1})} \right) (1-u_1)^{\delta_{0 \, k+1}-2}.
    \end{align}
     By substituting the remaining $\omega_i$ via eq.~\eqref{eq:change_of_variables}, this gives an explicit Euler-type integral representation of the $\mathcal{I}$ hypergeometric function, which in particular provides direct access to the analytic structure of the $z_{ij}$ dependence.

     Concretely, we can read off that convergence of the integral as $u_1$ approaches $1$ requires $\text{Re}(\delta_{0\, k+1}) > 1$. 
     Convergence in the small $\omega_i$ (which is equivalent to $u_i\to u_{i+1}$) regime requires $\text{Re}(\delta_{0j} + \delta_{j \, k+1})>1$, which is the condition imposed in eq.~\eqref{eq:t_j_constraint}.
     Finally, for small $z$, we have that $\omega_\ell \approx u_\ell - u_{\ell+1} \leq 1$ and so there are no additional divergences from large $\omega_i$ to be discussed -- the integral is manifestly an analytic function of the $z_{ij}$ in an open neighbourhood of $z_{ij} = 0$. 
     For larger values of the cross-ratios, additional non-analyticities can occur from regions where one of the $\omega_j$ diverges. 
     For more on the singularity structure of multi-detector correlators, see section~\ref{sec:kin-general}.

    \subsection{Reduction to the detector-detector correlator}\label{app:comparison_to_four_points}
     As a consistency check, let us reproduce eq.~(A.11) of Reference \cite{Belitsky:2013xxa}, namely the result
        \begin{align}\notag\label{app-fin1}
            \langle \mathcal{O}(n_1)   \mathcal{O}(n_2) \rangle_{q}  =   \pi^2  & \frac{(q^2/4)^{\Delta-2}}{((q\cdot n_1)(q \cdot n_2))^{\Delta-1}}   \int_{- \delta - i \infty}^{- \delta + i \infty} \frac{d j_1 d j_2}{(2 \pi i)^2}  M(j_1, j_2)
            \\[2mm] & \times \notag
            z^{-j_1-j_2}{}_2 F_1 \left( \genfrac{}{}{0pt}{}{\Delta-1-j_1-j_2, \, \Delta-1-j_1-j_2}{2\Delta-3-j_1-j_2} \middle| z \right)
            \\ & \times
             \frac{\Gamma(\Delta)\Gamma(\Delta-1) \Gamma(\Delta-1-j_1-j_2)^2}{\Gamma(j_1+j_2)\Gamma(\frac{\Delta}{2}-j_1)^2\Gamma(\frac{\Delta}{2}-j_2)^2\Gamma(2\Delta-3-j_1-j_2)}\,,
        \end{align}
        which should coincide with the special case\footnote{The original result of \cite{Belitsky:2013xxa} is strictly speaking slightly more than a special case of the formula we have derived here, since Belitsky et al.~gave an expression valid for arbitrary $D$. 
        Eq.~\eqref{app-fin1} is a special case of their formula, where we have already plugged in $D=4$.} $k=2$ and $\Delta_0 = \Delta_1 = \Delta_2 = \Delta_3 = \Delta$ of eq.~\eqref{eq:multi-point_Energy_Correlator_from_Mellin}. 
        And indeed, using the map
        \begin{align}
            \delta_{01} = \delta_{23} = \frac{\Delta}{2} - j_1, && \delta_{02} = \delta_{13} = \frac{\Delta}{2} - j_2 && \text{and} && \delta_{03} = \delta_{12} = j_1 + j_2 \label{eq:delta4ptchoice}
        \end{align}
        from the $\delta$-Mellin variables to their $j$-variables, we can directly verify that the product 
        \begin{align}
            z^{-\delta_{12}} {}_2 F_1 \left( \genfrac{}{}{0pt}{}{\delta_{13}+\delta_{01}-1,\,\delta_{23}+\delta_{02}-1}{2\Delta-3-\delta_{03}}  \middle| z \right)
        \end{align}
        of the $z$ dependent prefactor $z^{-\delta_{12}}$ in \eqref{eq:multi-point_Energy_Correlator_from_Mellin} with the series \eqref{eq:def_K}, which in the $k=2$ case reduces to a Gauss hypergeometric function, exactly reproduces the $z$ dependence in the second row of eq.~\eqref{app-fin1}.
        Likewise, the $q$ dependent factor in eq.~\eqref{eq:general_K}, once divided by the total cross-section of eq.~\eqref{eq:multi-point_Energy_Correlator_from_Mellin}, which for a unit-normalised source of dimension $\Delta$ is given by eq.~\eqref{eq: general Fourier/normalisation},
        \begin{align}
            \sigma_{\rm tot}=D_\Delta(q)=\frac{2\pi^3(q^2/4)^{\Delta-2}}{\Gamma(\Delta)\Gamma(\Delta-1)}\,,
        \end{align}
        reproduces the prefactor of eq.~\eqref{app-fin1}, including its normalisation.
        Finally, the product of $\delta_{ij}$ dependent Gamma functions that appears in the kernel is 
        \begin{align}
            \frac{\Gamma(\delta_{12})  \Gamma(\delta_{13}+ \delta_{01}-1)\Gamma(\delta_{23}+ \delta_{02}-1)}{\Gamma(2\Delta - \delta_{03}-3)}    
            = \frac{\Gamma(j_1 + j_2) \Gamma(\Delta-1-j_1-j_2)^2}{\Gamma(2\Delta-3-j_1-j_2)}
        \end{align}
        which agrees with eq.~\eqref{app-fin1} up to the factor
        \begin{align}
            \prod\limits_{i<j} \Gamma(\delta_{ij}) = \Gamma(j_1+j_2)^2 \Gamma(\frac{\Delta}{2}-j_1)^2 \Gamma(\frac{\Delta}{2}-j_2)^2
        \end{align}
        that accounts for the fact that we work with the reduced Mellin amplitude, see eq.~\eqref{eq:MellinToReduced}. 

\section{Position space multi-detector from discontinuities}\label{app:disc_two_three}

In this appendix, we compare the discontinuity formula \eqref{eq:Gdisc} with the literature and apply it to an explicit example. 
For two detectors, we show that it reduces to eq.~(2.39) of Ref.~\cite{Belitsky:2013xxa}, with $\mathrm{Reg}$ playing the role of the subtraction terms in the kernel of that reference. 
We then discuss what changes for three detectors, and finally use the formula to rederive the one-loop triple-scalar correlator of Section~\ref{sec:one-loop} directly from the five-point function in position space.

\subsection{Two detectors}\label{app:disc_two}
Appendix~\ref{app:comparison_to_four_points} compared the momentum-space result with eq.~(A.11) of~\cite{Belitsky:2013xxa}. Here we do the same for the position-space discontinuity formula \eqref{eq:Gdisc}, which for $k=2$ can be compared with eq.~(2.39) of~\cite{Belitsky:2013xxa}, and then comment on three detectors. At first sight the two formulas look different. Looking closely,  eq.~\eqref{eq:Gdisc} is an integral over $s_1,s_2\in(0,1)$ with the trivial measure $ds_1ds_2/(s_1^2s_2^2)$ and a prescription $\mathrm{Reg}$, while eq.~(2.39) of~\cite{Belitsky:2013xxa} is an integral over the double-cut region with an explicit kernel made of four terms. We show below that, after a change of variables, the first term of that kernel is our measure and the other three implement $\mathrm{Reg}$, up to a factor of $\gamma$ that reflects a different normalisation of $\mathcal{G}(\gamma)$.

We specialise to equal detector weights, $\Delta_1=\Delta_2\equiv\Delta$, and $\Delta_0=\Delta_3=\Delta_O$, but otherwise keep $\Delta$ general. Only the comparison with eq.~(2.39) of~\cite{Belitsky:2013xxa}, requires $\Delta=2$. The constraints $\sum_{b\neq a}\delta_{ab}=\Delta_a$ then imply
\begin{equation}
\delta_{01}=\delta_{23}\,,\qquad \delta_{02}=\delta_{13}\,.
\label{eq:bh_deltas}
\end{equation}
The configuration \eqref{eq:Xconf} with $k=2$ can be written as,
\begin{equation}
x_{0j}^2=\frac1{s_j}\,,\qquad x_{j3}^2=\frac{1-s_j}{s_j}\,,\qquad x_{12}^2=\frac1\gamma\,,\qquad x_{03}^2=1\,.
\end{equation}
In turn we can define the cross-ratios
\begin{equation}
u\equiv\frac{x_{01}^2x_{23}^2}{x_{03}^2x_{12}^2}=\frac{\gamma\,(1-s_2)}{s_1s_2}\,,\qquad
v\equiv\frac{x_{02}^2x_{13}^2}{x_{03}^2x_{12}^2}=\frac{\gamma\,(1-s_1)}{s_1s_2}\,.
\label{eq:bh_PR}
\end{equation}
The map $(s_1,s_2)\mapsto(u,v)$ takes the region of integration from $(0,1)^2$ to $(0,\infty)^2$. By \eqref{eq:bh_deltas} each Mellin monomial is a monomial in $u$ and $v$,
\begin{equation}
\prod_{a<b}(x_{ab}^2)^{-\delta_{ab}}=\gamma^{\,\delta_{12}+\delta_{13}+\delta_{23}}\,u^{-\delta_{23}}\,v^{-\delta_{13}}
=\gamma^{\Delta}\,u^{-\delta_{23}}\,v^{-\delta_{13}}\,,
\label{eq:bh_mono}
\end{equation}
where in the last step we used $\delta_{12}+\delta_{13}=\Delta-\delta_{01}=\Delta-\delta_{23}$. The relations \eqref{eq:bh_deltas} are those of the map \eqref{eq:delta4ptchoice} to the variables of~\cite{Belitsky:2013xxa}, $\delta_{01}=\delta_{23}=\tfrac\Delta2-j_1$ and $\delta_{02}=\delta_{13}=\tfrac\Delta2-j_2$, specialised there to $\Delta_O=\Delta$.

The Jacobian of the transformation \eqref{eq:bh_PR} is 
\begin{equation}
\frac{ds_1\,ds_2}{s_1^2s_2^2}=du\,dv\;K_\gamma(u,v)\,,\qquad
K_\gamma(u,v)=\frac{1}{\gamma\sqrt{(v-u+\gamma)^2+4u\gamma}}\,,
\label{eq:bh_measure}
\end{equation}
and eq.~\eqref{eq:Gdisc} becomes
\begin{equation}
\mathcal G(\gamma)=\frac{\gamma^{\Delta}}{\pi^2}\,\mathrm{Reg}\int_0^\infty du\,dv\;K_\gamma(u,v)\;\mathrm{Disc}_{13}\mathrm{Disc}_{23}\,\Phi(u,v)\,,
\label{eq:bh_GPR}
\end{equation}
where $\Phi$ is the Mellin integral of the monomials \eqref{eq:bh_mono} without the factor $\gamma^\Delta$,
\begin{equation}
\Phi(u,v)=\int[d\delta]\,M(\delta_{ab})\,u^{-\delta_{23}}v^{-\delta_{13}}\,.
\end{equation}
The variables of~\cite{Belitsky:2013xxa} are related to ours by
\begin{equation}
u=-w\bar w\,,\qquad v=(1-w)(\bar w-1)\,,\qquad du\,dv=|w-\bar w|\,dw\,d\bar w\,,
\label{eq:bh_wwbar}
\end{equation}
so that $u,v>0$ is the region $w<0<1<\bar w$, and
\begin{equation}
K_\gamma=\frac{1}{\gamma\sqrt{(w+\bar w-1+\gamma)^2-4\gamma w\bar w}}\,.
\end{equation}
This is the first term of the kernel in eq.~(2.39) of~\cite{Belitsky:2013xxa}, up to an overall factor $1/\gamma$ that the other three terms below share. Together with the prefactor $\gamma^{\Delta}$ in \eqref{eq:bh_GPR} it leaves, for $\Delta=2$, a factor $\gamma$, which only reflects the different normalisation of $\mathcal{G}(\gamma)$: eq.~(2.25) of~\cite{Belitsky:2013xxa} contains $\gamma^{j_1+j_2-1}$, whereas \eqref{eq:Ggamma} contains $\gamma^{\delta_{12}}=\gamma^{j_1+j_2}$.

The remaining terms of that kernel are the values of $K_\gamma$ on the boundaries $u=0$ and $v=0$ of the integration region,
\begin{equation}
\widehat K_\gamma(u,v)=K_\gamma(u,v)-K_\gamma(0,v)-K_\gamma(u,0)+K_\gamma(0,0)\,,
\end{equation}
with
\begin{equation}
K_\gamma(0,v)=\frac{1}{\gamma(v+\gamma)}\,,\quad K_\gamma(u,0)=\frac{1}{\gamma(u+\gamma)}\,,\quad K_\gamma(0,0)=\frac1{\gamma^2}\,.
\label{eq:bh_sub}
\end{equation}
That is, eq.~(2.39) of~\cite{Belitsky:2013xxa} uses a doubly subtracted kernel. Eq.~\eqref{eq:bh_GPR} contains no subtraction but contains $\mathrm{Reg}$. We now show that the two prescriptions agree.

By \eqref{eq:bh_GPR}, after the discontinuities have acted on each monomial, the $u,v$ integral to be computed is the Mellin transform of the kernel,
\begin{equation}
\mathcal K(a,b)=\int_0^\infty du\,dv\;u^{a-1}v^{b-1}\,K_\gamma(u,v)\,,\qquad a=1-\delta_{23}\,,\quad b=1-\delta_{13}\,.
\label{eq:bh_Mellin}
\end{equation}
Going back to the $s_j$ variables, this is the product of the two Beta integrals of \eqref{eq:betaid},
\begin{equation}
\mathcal K(a,b)=\gamma^{a+b-2}\,\frac{\Gamma(a)\,\Gamma(b)\,\Gamma(1-a-b)^2}{\Gamma(1-a)\,\Gamma(1-b)}\,,
\label{eq:bh_closed}
\end{equation}
and it converges for $\mathrm{Re}\,a>0$, $\mathrm{Re}\,b>0$, $\mathrm{Re}(a+b)<1$. In terms of the Mellin variables, this is $\mathrm{Re}\,\delta_{13},\mathrm{Re}\,\delta_{23}<1<\mathrm{Re}(\delta_{13}+\delta_{23})$, i.e.\ the region where \eqref{eq:betaid} converges. Outside it, \eqref{eq:bh_Mellin} diverges at $u\to0$ or $v\to0$, that is at $s_2\to1$ or $s_1\to1$. With the factors $(1-s_j)^{\epsilon_j}$ of $\mathrm{Reg}$, the two Beta integrals give \eqref{eq:bh_closed} with $\Gamma(a)\Gamma(b)/\big(\Gamma(1-a)\Gamma(1-b)\big)$ replaced by $\Gamma(a+\epsilon_2)\Gamma(b+\epsilon_1)/\big(\Gamma(1-a+\epsilon_1)\Gamma(1-b+\epsilon_2)\big)$, which is analytic at $\epsilon_j=0$. $\mathrm{Reg}$ therefore replaces \eqref{eq:bh_Mellin} by the analytic continuation of \eqref{eq:bh_closed}. The continuation has simple poles at $a=0$ and $b=0$, whose residues are the Mellin transforms of the boundary values \eqref{eq:bh_sub}.

To see that this is the same as subtracting the boundary values, consider first one variable. Let $f(u)$ be regular at $u=0$ and decay at infinity. Writing $f=[f-f(0)]+f(0)$, for $-1<\mathrm{Re}\,a<0$ the integral of $u^{a-1}[f(u)-f(0)]$ converges at both ends, while the integral of $u^{a-1}f(0)$ vanishes: the continuation of $\int_0^1du\,u^{a-1}$ is $1/a$, and $\int_1^\infty du\,u^{a-1}=-1/a$. Hence
\begin{equation}
\mathrm{Reg}\int_0^\infty du\,u^{a-1}f(u)=\int_0^\infty du\,u^{a-1}\big[f(u)-f(0)\big]\,,\qquad -1<\mathrm{Re}\,a<0\,.
\label{eq:bh_1d}
\end{equation}
We apply this first to $K_\gamma(u,v)$ as a function of $u$ at fixed $v$, which decays as $1/u$, and then to the result as a function of $v$, which is regular at $v=0$ and decays as $v^{a-1}\log v$. This gives
\begin{equation}
\mathrm{Reg}\int_0^\infty du\,dv\;u^{a-1}v^{b-1}K_\gamma(u,v)=\int_0^\infty du\,dv\;u^{a-1}v^{b-1}\,\widehat K_\gamma(u,v)\,,\qquad -1<\mathrm{Re}\,a,\ \mathrm{Re}\,b<0\,.
\label{eq:bh_lemma}
\end{equation}
In the variables \eqref{eq:delta4ptchoice} of~\cite{Belitsky:2013xxa}, $a=1-\tfrac\Delta2+j_1$ and $b=1-\tfrac\Delta2+j_2$, so for $\Delta=2$ the strip is $-1<\mathrm{Re}\,j_1,\mathrm{Re}\,j_2<0$. It contains the contours $\mathrm{Re}\,j_i=-\delta$ of \eqref{app-fin1}, which is why eq.~(2.39) of~\cite{Belitsky:2013xxa} needs one subtraction in each variable, over the whole range of $u$ and $v$ and with nothing added back. The form \eqref{eq:bh_lemma}, with the discontinuities taken first, requires the exponents to lie strictly inside the strip. For a fixed power with $a=0$, as at Born level, the discontinuity vanishes and the whole contribution comes from the regulator, see \eqref{eq:dol_spectator}.

\subsection{Three detectors}
For three detectors the main difference is that it is not possible anymore to write the dependence on the angle solely in the kernel.  The reason is simple. For $k=2$ there are two integration variables and the four-point function has two cross-ratios, and the map $(s_1,s_2)\mapsto(u,v)$ is one-to-one for every $\gamma$, so that $\gamma$ ends up only in the Jacobian. For $k=3$ there are three integration variables, three angles and five cross-ratios. Three of the cross-ratios can be used as integration variables, but the remaining two then depend both on the integration variables and on the angles, and they cannot be chosen to depend on the angles alone.

The change of variables can nevertheless be carried out explicitly, and it gives the closest analogue of eq.~(2.39) of~\cite{Belitsky:2013xxa}. At the configuration \eqref{eq:Xconf} the cross-ratios are generated by
\begin{equation}
u_{ij}\equiv\frac{x_{0i}^2\,x_{j\,k+1}^2}{x_{0\,k+1}^2\,x_{ij}^2}=\frac{\gamma_{ij}\,t_j}{s_is_j}\,,\qquad t_j\equiv1-s_j\,,\qquad i\neq j\,.
\label{eq:Uij}
\end{equation}
For $k=2$ these are the cross-ratios of \eqref{eq:bh_PR}, $u=u_{12}$ and $v=u_{21}$. For $k=3$ there are six of them, related by $u_{12}u_{23}u_{31}=u_{21}u_{32}u_{13}$, and five are independent.\footnote{They are simply related to the five cyclic cross-ratios $u_i$ of the five-point light-cone bootstrap of ref.~\cite{Bercini:2020msp}, $u_1=x_{12}^2x_{35}^2/(x_{13}^2x_{25}^2)$ and its cyclic images. Labelling the points of ref.~\cite{Bercini:2020msp} as $(x_1,x_2,x_3,x_4,x_5)=(x_0,x_1,x_4,x_2,x_3)$, i.e.\ sink, detector 1, source, detector 2, detector 3, one finds $u_1=u_{13}$, $u_2=u_{21}$, $u_3=u_{12}/u_{13}$, $u_4=1/u_{23}$ and $u_5=u_{31}/u_{21}$. Conversely, $u_{12}=u_1u_3$, $u_{21}=u_2$, $u_{13}=u_1$, $u_{31}=u_2u_5$ and $u_{23}=1/u_4$.} We take as integration variables $u_{12}$, $u_{21}$ and $u_{13}$. The first two are those of the two-detector case for detectors 1 and 2, with $\gamma=\gamma_{12}$, and at fixed $s_1$ the variable $u_{13}$ decreases monotonically from $\infty$ to $0$ as $s_3$ goes from $0$ to $1$. The map $(s_1,s_2,s_3)\mapsto(u_{12},u_{21},u_{13})$ is therefore one-to-one from $(0,1)^3$ onto $(0,\infty)^3$ for all angles. Its inverse is
\begin{equation}
t_1=\frac{u_{12}+u_{21}+\gamma_{12}-\sqrt{(u_{12}+u_{21}+\gamma_{12})^2-4u_{12}u_{21}}}{2u_{12}}\,, \,
t_2=\frac{u_{12}}{u_{21}}\,t_1\,,\,
s_3=\frac{\gamma_{13}}{u_{13}s_1+\gamma_{13}}\,,
\label{eq:k3inverse}
\end{equation}
where $t_1$ is the root in $(0,1)$ of $u_{12}t^2-(u_{12}+u_{21}+\gamma_{12})t+u_{21}=0$, and the measure becomes
\begin{equation}
\frac{ds_1\,ds_2\,ds_3}{s_1^2s_2^2s_3^2}=du_{12}\,du_{21}\,du_{13}\;K_{\gamma_{12}}(u_{12},u_{21})\,\frac{s_1}{\gamma_{13}}\,,
\label{eq:k3measure}
\end{equation}
with $K_\gamma$ the kernel \eqref{eq:bh_measure} and $s_1=1-t_1$ the function of $u_{12}$ and $u_{21}$ given by \eqref{eq:k3inverse}. For equal detector weights $\Delta$ and $\Delta_0=\Delta_4=\Delta_O$ we write $G=(x_{04}^2)^{-\Delta_O}\prod_{1\le i<j\le3}(x_{ij}^2)^{-\Delta/2}\,f$, with $f$ a function of the cross-ratios. At \eqref{eq:Xconf} the prefactor is $(\gamma_{12}\gamma_{13}\gamma_{23})^{\Delta/2}$, and it does not involve $x_{j4}^2$, so that the discontinuities act only on $f$. Eq.~\eqref{eq:Gdisc} then reads
\begin{multline}
\mathcal G(\gamma_{ij})=-\frac{(\gamma_{12}\gamma_{13}\gamma_{23})^{\Delta/2}}{\pi^3}\;\mathrm{Reg}\int_0^\infty du_{12}\,du_{21}\,du_{13}\;K_{\gamma_{12}}(u_{12},u_{21})\,\frac{s_1}{\gamma_{13}}\\
\times\mathrm{Disc}_{14}\mathrm{Disc}_{24}\mathrm{Disc}_{34}\,f\big(u_{12},u_{21},u_{13},u_{31},u_{23}\big)\,,
\label{eq:k3UVWformula}
\end{multline}
where $s_1=1-t_1$ and $s_2=1-t_2$ are given by \eqref{eq:k3inverse}, and the two remaining cross-ratios are
\begin{equation}
u_{31}=\frac{t_1\,(u_{13}s_1+\gamma_{13})}{s_1}\,,\qquad u_{23}=\frac{\gamma_{23}\,u_{13}\,s_1}{\gamma_{13}\,s_2}\,.
\end{equation}
Since $u_{ij}$ is proportional to $x_{j4}^2$, the continuations that define $\mathrm{Disc}_{j4}$ rotate the phases of the cross-ratios $u_{ij}$ with second index $j$, keeping the others fixed: $u_{21}$ and $u_{31}$ for $j=1$, $u_{12}$ for $j=2$, and $u_{13}$ and $u_{23}$ for $j=3$. The discontinuities therefore act on $f$ as a function of five independent cross-ratios, before \eqref{eq:k3inverse} and the expressions for $u_{31}$ and $u_{23}$ are used. The end points $s_1,s_2,s_3\to1$ are the faces $u_{21}=0$, $u_{12}=0$ and $u_{13}=0$, so the factors $(1-s_j)^{\epsilon_j}$ of $\mathrm{Reg}$ act at these faces, as for $k=2$. If, as in eq.~(2.39) of~\cite{Belitsky:2013xxa}, the boundary values were instead subtracted over the whole range of the three variables, the behaviour at infinity would have to be checked again, since with three variables there are more directions in which it can fail.

The integration region in \eqref{eq:k3UVWformula} is the same for all angles, and the first two integrations have exactly the structure of the two-detector case. The difference is that $u_{31}$ and $u_{23}$ depend on the integration variables and on the angles, so the angles enter also through the points at which $f$ is evaluated. In practice \eqref{eq:k3UVWformula} and \eqref{eq:Gdisc} are equally explicit, and in both cases the result for given angles is a three-dimensional integral of the triple discontinuity. The choice of $u_{12}$, $u_{21}$ and $u_{13}$ singles out detector 1; the other choices are related by permutations.

The other features of the analysis for $k=2$ carry over. Only the triple discontinuity in the channels $x_{j4}^2$ enters, so terms of the five-point function that are regular at $x_{j4}^2=0$ for some $j$ do not contribute. Terms with a pole there have no discontinuity either, but they contribute through the end points. At Born level, where each distance appears with a single power, the result comes entirely from the regulator at the end points, i.e.\ from the light-cone limits $x_{j4}^2\to0$, see \eqref{eq:dol_spectator}. And the formula can be applied directly to a five-point function known in position space, without computing its Mellin amplitude.

The practical difficulty is the continuation. The triple discontinuity requires $G$ at the end of eight paths, $x_{j4}^2\to e^{i\epsilon_j\theta}x_{j4}^2$ with $\epsilon_j=\pm1$ and $\theta$ from $0$ to $\pi$. For $k=2$ the paths move two cross-ratios, and the box function is single-valued in $z,\bar z$ up to the factor $1/(z-\bar z)$, so that the continuation reduces to following the branches of a few logarithms and dilogarithms, as in appendix~\ref{app:disc_one_loop}. There, near the light-cone limits, each discontinuity is computed as $1/(2i)$ times the change along a loop, which can be followed in any convenient variables, provided the result is evaluated at the image of $x_{j4}^2\to-x_{j4}^2$. For five points the paths move all the cross-ratios, since $u_{ij}\to e^{i\epsilon_j\theta}u_{ij}$, and we do not know of a comparable simplification. In addition, the exchange condition of footnote~\ref{fn:exchange} now involves two sink--detector differences $\delta_{0j}-\delta_{j4}$ instead of one.

\subsection{One-loop triple-scalar flow from discontinuities}\label{app:disc_one_loop}
In section~\ref{sec:one-loop} we obtained the one-loop position-space correlator \eqref{Cresult}, and with it \eqref{eq:OOO 1-loop position space expression}, from the Mellin representation \eqref{BoxMellin} of the box integral. Here we rederive both from the discontinuity formula \eqref{eq:Gdisc}, working with the five-point function \eqref{G1Loop} in position space and with the variables \eqref{eq:Uij}--\eqref{eq:k3measure}. The aim is to show how the formula works in practice, and in particular how the discontinuities and $\mathrm{Reg}$ enter. At Born level the computation is immediate: every detector enters through the factor $1/(x_{0j}^2x_{j4}^2)$, which has a pole but no discontinuity at $x_{j4}^2=0$, and the result comes entirely from the regulator at the end points, see below \eqref{eq:dol_spectator}. One loop is the first order at which genuine discontinuities appear, and at which the local correlator has to be continued along the paths described below \eqref{eq:G_disc_naive}.

For three detectors with $\Delta_j=2$ and $\Delta_O=3$, the correlator is
\begin{equation}
\mathcal G(x_0,0;n_i)=\frac{i\pi^3}{8}\,\frac{\mathcal G(\gamma_{ij})}{(x_0\cdot n_1-i\epsilon)(x_0\cdot n_2-i\epsilon)(x_0\cdot n_3-i\epsilon)}\,,
\label{eq:dol_norm}
\end{equation}
where $\mathcal G(\gamma_{ij})$ is given by \eqref{eq:Gdisc} with $k=3$, applied to $G_{\langle 32223\rangle}$ at the configuration \eqref{eq:Xconf}. Denoting by $\mathcal G_{0124}(\gamma_{12})$ the contribution of the term proportional to $I_{0124}$ in \eqref{G1Loop}, we show that
\begin{equation}
\mathcal G_{0124}(\gamma_{12})=16\pi^2c_1\mathcal{R}\left(\zeta_2-\text{Li}_2\!\left(\frac{\gamma_{12}-1}{\gamma_{12}}\right)\right),
\label{eq:dol_target}
\end{equation}
which, inserted in \eqref{eq:dol_norm}, is \eqref{Cresult}, and agrees with \eqref{eq:G_0124 sum of Mellin integrals} evaluated with~\eqref{eq:non vanishing Mellin integral expression}.

\subsubsection{Reduction to two detectors}
The term proportional to $I_{0124}$ in \eqref{G1Loop} is
\begin{equation}
    \frac{8 c_1}{x_{03}^2x_{34}^2}\bigg[\frac{\mathcal{R}\,x_{04}^2x_{12}^2}{x_{01}^2x_{02}^2x_{14}^2x_{24}^2}+\frac{\widehat{\mathcal R}_{123}}{x_{01}^2x_{24}^2}+\frac{\widehat{\mathcal R}_{213}}{x_{02}^2x_{14}^2}\bigg]B_{0124} \equiv \frac{8 c_1}{x_{03}^2x_{34}^2} G_{0124}\,.
\end{equation}
The point $x_3$ enters only through the overall factor, while $G_{0124}$ depends only on $x_0$, $x_1$, $x_2$ and $x_4$. Detector $3$ is therefore a spectator: $\mathrm{Disc}_{34}$ acts only on $1/x_{34}^2$, while $\mathrm{Disc}_{14}\mathrm{Disc}_{24}$ acts only on $G_{0124}$. We use $(u_{12},u_{21},u_{13})$ as integration variables, since $u_{12}$ and $u_{21}$ do not involve $s_3$. At the configuration \eqref{eq:Xconf}, $x_{03}^2=1+y$ and $x_{34}^2=y$ with $y\equiv u_{13}s_1/\gamma_{13}$, and by \eqref{eq:k3measure} the measure for $u_{13}$ is $dy$.

Since $1/x_{34}^2$ has no discontinuity, $\mathrm{Disc}_{34}$ gives a factor $\sin\pi=0$, while the integral diverges at $y\to0$, that is at $x_{34}^2\to0$. With the factor $(1-s_3)^\epsilon=(x_{34}^2/x_{03}^2)^\epsilon$ of $\mathrm{Reg}$, see section~\ref{sec:discontinuities}, inserted before the discontinuity, the $s_3$-integral becomes
\begin{equation}
-\frac1\pi\int_0^\infty dy\;\mathrm{Disc}_{34}\,\frac{(x_{34}^2/x_{03}^2)^{\epsilon}}{x_{03}^2\,x_{34}^2}
=\frac{\sin\pi\epsilon}{\pi}\int_0^\infty dy\,\frac{y^{\epsilon-1}}{(1+y)^{1+\epsilon}}=\frac{\sin\pi\epsilon}{\pi\epsilon}\;\xrightarrow[\epsilon\to0]{}\;1\,.
\label{eq:dol_spectator}
\end{equation}
As $\epsilon\to0$ the integrand tends to $\delta(y)$, so the spectator is localised on the light cone $x_{34}^2=0$ of the source. The same happens for every detector at Born level, where each enters \eqref{eq:five pt correlator Born level} through $1/(x_{0j}^2x_{j4}^2)$, so that $\mathcal G^{(0)}(\gamma_{ij})=c_0\mathcal{R}$ and \eqref{eq:dol_norm} reproduces \eqref{eq:Gtreeresult}.

Since $s_1$ and $\gamma_{13}$ have dropped out, the triple discontinuity takes the form of the two-detector formula \eqref{eq:bh_GPR}, applied to the four-point function $G_{0124}$ with $\gamma=\gamma_{12}$,
\begin{equation}
\mathcal G_{0124}(\gamma_{12})=\frac{8c_1}{\pi^2}\,\mathrm{Reg}\int_0^\infty dU\,dV\;K_{\gamma_{12}}(U,V)\;\mathrm{Disc}_{14}\mathrm{Disc}_{24}\,G_{0124}\,,\qquad U\equiv u_{12}\,,\quad V\equiv u_{21}\,,
\label{eq:dol_k2}
\end{equation}
where $K_\gamma$ is the kernel \eqref{eq:bh_measure}.

\subsubsection{The double discontinuity of the box}
By \eqref{eq:Uij}, $U=x_{01}^2x_{24}^2/(x_{04}^2x_{12}^2)$ and $V=x_{02}^2x_{14}^2/(x_{04}^2x_{12}^2)$ are the cross-ratios \eqref{zzbar} of the box for the ordering $(i,j,k,l)=(0,1,4,2)$. Since the box is symmetric in its four points, we may write \eqref{OneLoopBox} as
\begin{equation}
B_{0124}=\frac{\pi^2}{x_{04}^2x_{12}^2}\,\Phi(U,V)\,,\qquad
\Phi(U,V)=\frac{2\,\text{Li}_2(z)-2\,\text{Li}_2(\bar z)+\log(z\bar z)\log\frac{1-z}{1-\bar z}}{z-\bar z}\,,
\label{eq:dol_box}
\end{equation}
with $U=z\bar z$ and $V=(1-z)(1-\bar z)$. At the configuration \eqref{eq:Xconf},
\begin{equation}
G_{0124}=\pi^2\gamma_{12}^2\,\Phi(U,V)\bigg[\frac{\mathcal{R}}{UV}+\frac{\widehat{\mathcal R}_{123}}{U}+\frac{\widehat{\mathcal R}_{213}}{V}\bigg]\,.
\label{eq:dol_GprimeUV}
\end{equation}
Since $U\propto x_{24}^2$ and $V\propto x_{14}^2$, $\mathrm{Disc}_{24}$ and $\mathrm{Disc}_{14}$ are the discontinuities in $U$ and $V$. The rational factors only change sign, so we only need $\mathrm{Disc}_{14}\mathrm{Disc}_{24}\Phi$. Near $U,V\to0$, that is $z\to0$ and $\bar z\to1$, a loop of $U$ around the origin at fixed $V$ can be deformed into a loop of $z$ around $0$ at fixed $\bar z$, and a loop of $V$ at fixed $U$ into a loop of $\bar z$ around $1$ at fixed $z$. Each discontinuity is then $1/(2i)$ times the change along the corresponding loop, evaluated at the end point $(U,V)\to(-U,-V)$, where $z,\bar z$ become the variables $w,\bar w$ of \eqref{eq:bh_wwbar}. Along the first loop only $\log(z\bar z)$ changes, by $2\pi i$, which leaves $2\pi i\log\frac{1-z}{1-\bar z}/(z-\bar z)$. In this expression only $\log(1-\bar z)$ changes along the second loop, again by $2\pi i$, and it enters with a minus sign, so that
\begin{equation}
\mathrm{Disc}_{14}\mathrm{Disc}_{24}\,\Phi(U,V)=\frac{(2\pi i)(-2\pi i)}{(2i)^2}\,\frac{1}{z-\bar z}\bigg|_{(z,\bar z)\to(w,\bar w)}=\frac{\pi^2}{\bar w-w}=\pi^2K_1(U,V)\,,
\label{eq:dol_dd}
\end{equation}
with $K_1$ the kernel \eqref{eq:bh_measure} at $\gamma=1$. The right-hand side is analytic for $U,V>0$, so \eqref{eq:dol_dd} holds on the whole integration region, and
\begin{equation}
\mathcal G_{0124}(\gamma_{12})=8\pi^2c_1\,\gamma_{12}^2\;\mathrm{Reg}\int_0^\infty dU\,dV\;K_{\gamma_{12}}(U,V)\,K_1(U,V)\bigg[\frac{\mathcal{R}}{UV}-\frac{\widehat{\mathcal R}_{123}}{U}-\frac{\widehat{\mathcal R}_{213}}{V}\bigg]\,.
\label{eq:dol_ddG}
\end{equation}

\subsubsection{The remaining integrals}
The integrand of \eqref{eq:dol_ddG} diverges as $1/U$ for $U\to0$ in the $\mathcal{R}$ and $\widehat{\mathcal R}_{123}$ terms, and as $1/V$ for $V\to0$ in the $\mathcal{R}$ and $\widehat{\mathcal R}_{213}$ terms. As shown around \eqref{eq:bh_1d} and \eqref{eq:bh_lemma}, $\mathrm{Reg}$ then amounts to subtracting from $K_\gamma$ its value on the corresponding boundary, over the whole range of integration. This is allowed because, without the kernel, these terms decay as $1/U^2$ and $1/V^2$ at infinity, so that their exponents lie strictly inside the strip of \eqref{eq:bh_lemma}. The $\mathcal{R}$ term is thus integrated against $\widehat K_\gamma$, the $\widehat{\mathcal R}_{123}$ term against $K_\gamma(U,V)-K_\gamma(0,V)$, and the $\widehat{\mathcal R}_{213}$ term against $K_\gamma(U,V)-K_\gamma(U,0)$.

Rescaling $U$ and $V$ in \eqref{eq:bh_measure} gives $\gamma^2K_\gamma(U,V)=K_1(\tfrac U\gamma,\tfrac V\gamma)$, so that, e.g., $\gamma^2K_\gamma(0,V)=\gamma/(\gamma+V)$. In the variables $w=-a$ and $\bar w=1+b$ of \eqref{eq:bh_wwbar}, $U=a(1+b)$ and $V=b(1+a)$ with $a,b>0$, the double discontinuity is absorbed into the measure, $K_1(U,V)\,dU\,dV=da\,db$, and
\begin{equation}
k(a,b)\equiv K_1\big(\tfrac U\gamma,\tfrac V\gamma\big)=\frac{\gamma}{\sqrt{(\gamma+a+b)^2+4(\gamma-1)\,ab}}\,.
\end{equation}
Using the symmetry under $a\leftrightarrow b$ for the $\widehat{\mathcal R}_{213}$ term, we find
\begin{equation}
\mathcal G_{0124}(\gamma_{12})=8\pi^2c_1\Big[\mathcal{R}\,J_0(\gamma_{12})-\big(\widehat{\mathcal R}_{123}+\widehat{\mathcal R}_{213}\big)J_1(\gamma_{12})\Big]\,,
\label{eq:dol_GJ}
\end{equation}
with
\begin{align}
J_0(\gamma)&=\int_0^\infty\frac{da\,db}{ab\,(1+a)(1+b)}\Big[k(a,b)-\frac{\gamma}{\gamma+a+ab}-\frac{\gamma}{\gamma+b+ab}+1\Big]\,,\nonumber\\
J_1(\gamma)&=\int_0^\infty\frac{da\,db}{a\,(1+b)}\Big[k(a,b)-\frac{\gamma}{\gamma+b+ab}\Big]\,.
\label{eq:dol_J}
\end{align}
The argument of the square root in $k$ is quadratic in $a$, so the $a$-integrals are elementary. With $L(b)\equiv\log\frac{b(\gamma+b)}{\gamma(1+b)}$, they give
\begin{align}
\int_0^\infty\frac{da}{a}\Big[k(a,b)-\frac{\gamma}{\gamma+b+ab}\Big]&=\frac{\gamma}{\gamma+b}\,L(b)\,,\nonumber\\
\int_0^\infty\frac{da}{a(1+a)}\Big[k(a,b)-\frac{\gamma}{\gamma+a+ab}-\frac{\gamma}{\gamma+b+ab}+1\Big]&=2\log\Big(1+\frac b\gamma\Big)-\frac{b}{\gamma+b}\,L(b)\,.
\end{align}
Under $b\to\gamma/b$ the measure $\gamma\,db/((1+b)(\gamma+b))$ is invariant while $L(b)$ changes sign. Hence $J_1(\gamma)=\int_0^\infty db\,\gamma L(b)/\big((1+b)(\gamma+b)\big)=0$, and the $\widehat{\mathcal R}$ structures do not contribute, as in the Mellin computation of section~\ref{sec:one-loop}. For the same reason the second term in the $a$-integral of $J_0$ integrates to zero, and
\begin{equation}
J_0(\gamma)=2\int_0^\infty db\;\frac{\log(1+b/\gamma)}{b\,(1+b)}=2\left(\zeta_2-\text{Li}_2\!\left(\frac{\gamma-1}{\gamma}\right)\right),
\label{eq:dol_Jresult}
\end{equation}
where the last step holds since both sides vanish as $\gamma\to\infty$ and have the same derivative, $-2\log\gamma/(\gamma(\gamma-1))$. Inserting this into \eqref{eq:dol_GJ} gives \eqref{eq:dol_target}.

The other two terms of \eqref{G1Loop} follow by relabelling. In $I_{0134}$ and $I_{0234}$ the spectators are detectors $2$ and $1$, and with the variables \eqref{eq:Uij} relabelled accordingly the computation is the same. Since $\mathcal{R}$ is invariant under permutations of the detectors, each term gives \eqref{eq:dol_target} with $\gamma_{12}$ replaced by the corresponding $\gamma_{ij}$, and by \eqref{eq:dol_norm} their sum is \eqref{eq:OOO 1-loop position space expression}.

Finally, the difficulty pointed out at the end of the previous subsection, that for five points the paths move all the cross-ratios, does not arise at one loop. Each term of \eqref{G1Loop} is a four-point function times rational factors, and the third detector always enters through one of these factors. This is no longer the case at two loops, where integrals depending on all five points appear.

\section{Two-loop five-point Mellin integrals}\label{app:two-loop-mellin}
Five-point correlation functions start to have integrals that depend on all five points only at second order in perturbation theory. The goal of this appendix is to present the Mellin amplitudes of some integrals that appear in the five-point correlation function of half-BPS operators at two loops, and to discuss subtleties that arise when we go beyond four points. The two-loop integrals that we analyse in this appendix are~\cite{Bargheer:2022sfd}
\begin{align}
L_{1;23;45}=\int\frac{\dd^4x_7\,\dd^4x_8}{x_{17}^2x_{18}^2x_{27}^2x_{37}^2x_{48}^2x_{58}^2x_{78}^2}\,,  \qquad S_{1;23;45}=\int\frac{\dd^4x_7\,\dd^4x_8\;x_{17}^2}{x_{18}^2x_{27}^2x_{37}^2x_{38}^2x_{47}^2x_{57}^2x_{58}^2x_{78}^2}\,.
\end{align}
Up to an overall factor $\pi^4$, the reduced Mellin amplitude of $L$ is $M_L$ below. Applying the same rules to $S$ gives $M_S$, but we show below that $M_S$ is not the reduced Mellin amplitude of $S$ on any contour
\begin{align}
M_L&=\frac{H(\delta_{23}-1)-H(\delta_{45}-1)}{\delta_{23}-\delta_{45}}\,,\\
M_S&=-\frac{H(\delta_{24}-1)-H(\delta_{13}-1)}{\delta_{24}-\delta_{13}}-\frac{H(\delta_{24}-1)-H(\delta_{15}-1)}{\delta_{24}-\delta_{15}}\,,\label{app:MS}
\end{align}
where $H(z)$ is the harmonic number. The weight $\Delta_i$ of each point, the number of propagators minus the number of numerators that end there, fixes $\sum_{j\neq i}\delta_{ij}=\Delta_i$ through \eqref{eq:Mellin variables constraints}. It is $\Delta=(2,1,1,1,1)$ for $L$ and $\Delta=(0,1,2,1,2)$ for $S$, where at $x_1$ the propagator $1/x_{18}^2$ and the numerator $x_{17}^2$ compensate each other.

For the $L$ integral it is possible to find a straight contour. For example
\begin{align}\label{app:Lcont}
\mathrm{Re}(\delta_{1j})=\frac{1}{2}\quad(2\le j\le5)\,,\qquad \mathrm{Re}(\delta_{ij})=\frac{1}{6}\quad(2\le i<j\le 5)
\end{align}
satisfies $\sum_{j}\mathrm{Re}(\delta_{1j})=2$ and $\sum_{j\neq i}\mathrm{Re}(\delta_{ij})=1$ for $i\ge2$. All real parts are positive, so the poles of the Gamma functions, and those of $M_L$ at $\delta_{23},\delta_{45}=0,-1,\dots$, lie to the left of the contour. This contour allows one, for example, to reproduce the light-cone expansion of $L$~\cite{Bercini:2024pya}.

\begin{figure}[htbp]
\centering
\resizebox{\textwidth}{!}{%
\definecolor{poleL}{HTML}{1F5FBF}
\definecolor{poleR}{HTML}{C0392B}
\definecolor{contourC}{HTML}{1E8449}
\begin{tikzpicture}[x=4.4cm,y=1.45cm,
  poleleft/.style={draw=#1,line width=0.9pt,circle,minimum size=6pt,inner sep=0pt,fill=white},
  poleright/.style={draw=#1,line width=1.1pt,cross out,minimum size=6pt,inner sep=0pt},
  contour/.style={contourC,line width=1.3pt,
    postaction={decorate,decoration={markings,
      mark=at position 0.10 with {\arrow{Latex[length=5pt]}},
      mark=at position 0.92 with {\arrow{Latex[length=5pt]}}}}}]
  \draw[black!30,line width=0.6pt] (-1.6,0) -- (1.55,0);
  \draw[contour]
    (-0.3,-1.7) -- (-0.3,0)
    -- plot[domain=180:0,samples=40] ({-0.2+0.1*cos(\x)},{0.42*sin(\x)})
    -- plot[domain=180:360,samples=40] ({0.1*cos(\x)},{0.42*sin(\x)})
    -- (0.1,1.15);
  \foreach \p in {-1.4,-0.4} \node[poleleft=black!45] at (\p,0) {};
  \foreach \p in {0.2,0.4,1.2,1.4} \node[poleright=black!45] at (\p,0) {};
  \foreach \p in {-1,0} \node[poleleft=poleL] at (\p,0) {};
  \foreach \p in {-0.2,0.8} \node[poleright=poleR] at (\p,0) {};
  \draw[-{Latex[length=4pt]},poleL] (0.38,0.72) -- (0.02,0.05);
  \node[poleL,anchor=south west,font=\small] at (0.30,0.72) {$\Gamma(\delta_{12})$: $\delta_{12}=0$};
  \draw[-{Latex[length=4pt]},poleR] (-1.0,-0.55) -- (-0.23,-0.06);
  \node[poleR,anchor=north west,font=\small] at (-1.58,-0.55) {$\Gamma(\delta_{15})$: $\delta_{12}=-(\delta_{13}+\delta_{14})$};
  \node[anchor=north east,align=left,font=\small,text=black!80] at (1.56,-0.22)
    {as $\delta_{13}+\delta_{14}\to0$, the red $\times$\\
     moves onto the blue $\circ$ at $0$ and the\\
     contour is trapped: the integral acquires\\
     the factor $\Gamma(-\delta_{13}-\delta_{14})$};
  \draw[line width=0.6pt] (-1.6,-1.75) -- (1.55,-1.75);
  \foreach \t/\l in {-1.5/{-1.5},-1/{-1.0},-0.5/{-0.5},0/{0},0.5/{0.5},1/{1.0},1.5/{1.5}}
    \draw[line width=0.6pt] (\t,-1.75) -- ++(0,-2.5pt) node[below,font=\small] {$\l$};
  \node[font=\small] at (0,-2.23) {$\mathrm{Re}\,\delta_{12}$};
  \begin{scope}[shift={(-1.5,-2.6)},font=\small]
    \node[poleleft=poleL] at (0,0) {};            \node[anchor=west] at (0.04,0) {must lie to the left};
    \node[poleright=poleR] at (0.86,0) {};        \node[anchor=west] at (0.90,0) {must lie to the right};
    \node[poleleft=black!45] at (1.80,0) {};      \node[poleright=black!45] at (1.88,0) {};
    \node[anchor=west] at (1.92,0) {other $\Gamma$ functions};
    \draw[contourC,line width=1.3pt] (2.78,0) -- (2.90,0); \node[anchor=west] at (2.91,0) {contour};
  \end{scope}
\end{tikzpicture}
}
\caption{First step of the argument, in the $\delta_{12}$-plane, for $\delta_{13}=\delta_{14}=0.1$ and $\delta_{23}=\delta_{24}=0.3$. The pole of $\Gamma(\delta_{15})$ (red) lies to the left of the pole of $\Gamma(\delta_{12})$ (blue), but a deformed contour still separates them: the two families of poles overlap. The poles of the other Gamma functions (grey) stay away from the origin.}
\label{fig:A6step1}
\end{figure}
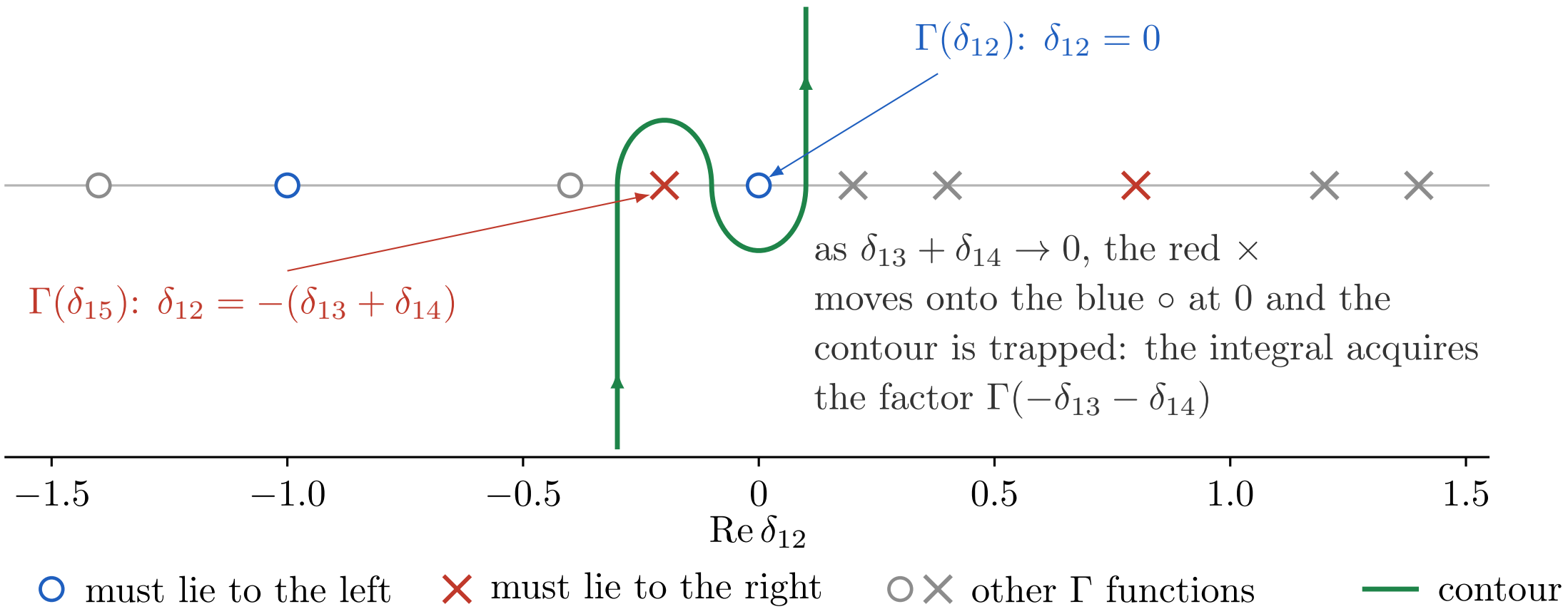

For the $S$ integral there is no straight contour since we cannot simultaneously satisfy $\mathrm{Re}(\delta_{ij})>0$ (needed because the integral does not vanish in any of its light-cone limits) and $\sum_{j}\mathrm{Re}(\delta_{1j})=\Delta_1=0$. Nor is there a deformed contour. To see this, we start by picking $\delta_{12},\delta_{13},\delta_{14},\delta_{23}$ and $\delta_{24}$ as independent Mellin variables and noting that the integral should not vanish in any of the limits $x_{1j}^2\rightarrow 0$. There are infinite sequences of poles coming from the $\Gamma$ functions, and the contour has to separate the left-going from the right-going ones. 
In Figure \ref{fig:A6step1} we show an example of a deformed contour that achieves this in the $\delta_{12}$ plane. 
In this argument only the $\Gamma$ functions matter.

To analyse its consequences, we shift the $\delta_{12}$-contour to the left across $\delta_{12}=0$ only. The integral becomes the residue at $\delta_{12}=0$ plus an integral along the shifted contour. The residue term contains $\Gamma(-\delta_{13}-\delta_{14})$, that is, $\Gamma(\delta_{15})$ at $\delta_{12}=0$, whose poles must therefore lie to the right in the $\delta_{13}$-plane. Repeating the procedure for the $\delta_{13}$-integral, with the pole at $\delta_{13}=0$, gives a residue term that contains $\Gamma(\delta_{14})\Gamma(-\delta_{14})$, which pinches the $\delta_{14}$-contour at $\delta_{14}=0$.  

A contour cannot pass between two poles that sit at the same point. It has to leave $\delta_{14}=0$ entirely on one side, and so it violates one of the two requirements. The limit $x_{14}^2\to0$ shows that either choice gives the wrong function. If the contour leaves it to its right, against the requirement coming from $\Gamma(\delta_{14})$, the integral vanishes as $x_{14}^2\to0$ which is in clear contradiction with the integrand. If it leaves it to its left, against the requirement coming from $\Gamma(-\delta_{14})$, it produces a divergent $\log^2x_{14}^2$: at $\delta_{12}=\delta_{13}=0$ the amplitude \eqref{app:MS} contains $H(\delta_{15}-1)=H(-\delta_{14}-1)$, whose pole at $\delta_{14}=0$ turns the double pole of $\Gamma(\delta_{14})\Gamma(-\delta_{14})$ into a triple one. This is also not consistent with taking the limit at the integrand level. So no contour, straight or deformed, reproduces $S$ from \eqref{app:MS}. The amplitude is nevertheless correct as a meromorphic function (as we check below). What fails is the application of \eqref{eq:scalar correlator Mellin def} to $S$ on its own.

The problem can be avoided by splitting $S$ into terms that admit straight contours. The splitting uses an identity for a single integration point $x_0$ with one numerator $x_{a0}^2$ and propagators to points $x_j$ with weights $\Delta_j$. If $\sum_j\Delta_j=d+1$, so that the integrand has weight $d$ at $x_0$, then
\begin{align}\label{app:numid}
\int \dd^dx_0\;\frac{x_{a0}^2}{\prod_j(x_{j0}^2)^{\Delta_j}}
=\sum_j x_{aj}^2\;\frac{\Delta_j}{\pi}\int \dd^{d+2}x_0\;\frac{1}{x_{j0}^2\prod_k(x_{k0}^2)^{\Delta_k}}\,,
\end{align}
where on the right the points are embedded in $\mathbb R^{d+2}$.\footnote{Write each propagator as $(x_{j0}^2)^{-\Delta_j}=\Gamma(\Delta_j)^{-1}\int_0^\infty\dd\alpha_j\,\alpha_j^{\Delta_j-1}e^{-\alpha_jx_{j0}^2}$ and do the Gaussian integral over $x_0$. With $A=\sum_j\alpha_j$ and $Q=\sum_{j<k}\alpha_j\alpha_kx_{jk}^2$,
\begin{align*}
\int\dd^dx_0\;x_{a0}^2\,e^{-\sum_j\alpha_jx_{j0}^2}=\Big(\frac{\pi}{A}\Big)^{d/2}e^{-Q/A}\,\Big[\sum_j\frac{\alpha_j}{A}\,x_{aj}^2-\frac{Q}{A^2}+\frac{d}{2A}\Big].
\end{align*}
The last two terms do not contribute. 
With $\alpha_j=\lambda\rho_j$ and $\sum_j\rho_j=1$, the measure gives $\lambda^{\sum_j\Delta_j-1}=\lambda^d$, and these two terms become proportional to $\int_0^\infty\dd\lambda\,\partial_\lambda\big(\lambda^{d/2}e^{-\lambda Q(\rho)}\big)=0$. In the first term, $(\alpha_j/A)(\pi/A)^{d/2}e^{-Q/A}=(\alpha_j/\pi)\int\dd^{d+2}x_0\,e^{-\sum_k\alpha_kx_{k0}^2}$, and $\alpha_j\cdot\alpha_j^{\Delta_j-1}/\Gamma(\Delta_j)=\Delta_j\,\alpha_j^{\Delta_j}/\Gamma(\Delta_j+1)$ raises the power of $x_{j0}^2$ by one. Undoing the Schwinger parameters gives \eqref{app:numid}. It is a special case of the reduction of tensor integrals to scalar integrals in shifted dimensions~\cite{Davydychev:1991va}.} Each integral on the right is again conformal at $x_0$, now in $d+2$ dimensions, since its weights add up to $d+2$.

We apply \eqref{app:numid} at $x_7$, with $d=4$, numerator $x_{17}^2$, and propagators to $x_2,x_3,x_4,x_5,x_8$, all with weight one. This gives
\begin{align}\label{app:Sdec}
S_{1;23;45}=\sum_{j=2}^5x_{1j}^2\,S_j+S_8\,,
\end{align}
with
\begin{align}
S_j=\frac1\pi\int\frac{\dd^6x_7\,\dd^4x_8}{x_{j7}^2\,x_{27}^2x_{37}^2x_{47}^2x_{57}^2x_{78}^2\;x_{18}^2x_{38}^2x_{58}^2}\,,\qquad
S_8=\frac1\pi\int\frac{\dd^6x_7\,\dd^4x_8}{x_{27}^2x_{37}^2x_{47}^2x_{57}^2x_{78}^4\;x_{38}^2x_{58}^2}\,.
\end{align}
In the term $j=8$ the prefactor $x_{18}^2$ cancels the propagator $1/x_{18}^2$, so $S_8$ does not depend on $x_1$, and it is effectively a four-point integral.

In $S_j$, $x_1$ enters only through $1/x_{18}^2$, so $\Delta_1=1$ and the four conditions $\mathrm{Re}(\delta_{1j})>0$ can now be met. To see that $S_j$ has a straight contour, and to find its amplitude, note that it is built from two star integrals. A star integral is a one-loop integral whose weights add up to the dimension, $\sum_k\Delta_k=D$, so that it is conformal at the integration point. Its Mellin representation is due to Symanzik~\cite{Symanzik:1972wj},
\begin{align}\label{app:star}
\int\dd^Dx_0\,\prod_{k=1}^n\frac{1}{(x_{k0}^2)^{\Delta_k}}=\frac{\pi^{D/2}}{\prod_k\Gamma(\Delta_k)}\int[\dd\beta]\prod_{p<q}\Gamma(\beta_{pq})\,(x_{pq}^2)^{-\beta_{pq}}\,,\qquad \sum_{q\neq p}\beta_{pq}=\Delta_p\,,
\end{align}
with the measure \eqref{eq:Mellin integration measure}. Its reduced amplitude is a constant, and for $0<\mathrm{Re}\,\Delta_k<D/2$ the contour can be taken straight, with all $\mathrm{Re}\,\beta_{pq}>0$. 

The integral over $x_7$ in $S_j$ is a star in $D=6$. Its propagators go to $x_2,\dots,x_5$ with weights $w_p$, where $w_j=2$ and $w_p=1$ for $p\neq j$, and to $x_8$ with weight one. By \eqref{app:star} it equals $\pi^3$ times an integral over $\beta_{pq}$, $p<q\in\{2,3,4,5,8\}$. What is left at $x_8$ is $1/(x_{18}^2x_{38}^2x_{58}^2)\prod_{p=2}^5(x_{p8}^2)^{-\beta_{p8}}$. This is a star in $D=4$, with weights $v_1=1$, $v_2=\beta_{28}$, $v_3=1+\beta_{38}$, $v_4=\beta_{48}$, $v_5=1+\beta_{58}$, which add up to four because $\sum_p\beta_{p8}=1$. Applying \eqref{app:star} again gives $\pi^2/\prod_p\Gamma(v_p)$ and new variables $\gamma_{pq}$, $1\le p<q\le5$. With the factor $1/\pi$ in $S_j$, the overall prefactor is $\pi^4$. We set $\delta_{1q}=\gamma_{1q}$ and $\delta_{pq}=\beta_{pq}+\gamma_{pq}$ for $2\le p<q\le5$, and keep the $\beta_{pq}$ with $2\le p<q\le5$ as integration variables. Then $S_j$ takes the form \eqref{eq:scalar correlator Mellin def}, with reduced amplitude
\begin{align}\label{app:Kbeta}
K_j=\frac{1}{\prod_{2\le p<q\le 5}\Gamma(\delta_{pq})}\int[\dd\beta]\;\frac{\prod_{2\le p<q\le5}\Gamma(\beta_{pq})\,\Gamma(\delta_{pq}-\beta_{pq})}{\beta_{38}\,\beta_{58}}\,.
\end{align}
The factor $1/(\beta_{38}\beta_{58})$ is what is left of $\prod_p\Gamma(\beta_{p8})/\Gamma(v_p)$. The constraints at $x_7$ fix $\beta_{p8}=w_p-\sum_{q\neq p}\beta_{pq}$, with the sum over $q\in\{2,3,4,5\}$, and the constraint $\sum_p\beta_{p8}=1$ then becomes $\sum_{2\le p<q\le5}\beta_{pq}=2$. The integral therefore runs over five independent variables. To do it, we write $1/\beta_{38}=\int_0^1\dd t_3\,t_3^{\beta_{38}-1}$ and $1/\beta_{58}=\int_0^1\dd t_5\,t_5^{\beta_{58}-1}$. Since $\beta_{38}-1=e_3-\sum_{q\neq3}\beta_{3q}$, with $e_3=1$ for $j=3$ and $e_3=0$ otherwise, and similarly for $\beta_{58}$, the $\beta$-dependence becomes $t_3^{e_3}t_5^{e_5}\prod_{p<q}(t_pt_q)^{-\beta_{pq}}$ with $t_2=t_4=1$. The constraint is imposed by writing the integral as $\int_0^\infty\dd\mu\,\mu\prod_{p<q}\int\frac{\dd\beta_{pq}}{2\pi i}\,\mu^{-\beta_{pq}}$, where the $\mu$ integral is a Mellin inversion that sets $\sum\beta_{pq}=2$. This leaves six independent Barnes integrals, $\int\frac{\dd\beta}{2\pi i}\,\Gamma(\beta)\Gamma(\delta-\beta)\,y^{-\beta}=\Gamma(\delta)\,(1+y)^{-\delta}$ with $y=\mu t_pt_q$, whose $\Gamma(\delta_{pq})$ cancel the prefactor in \eqref{app:Kbeta}. The result is $K_2=K_4=K_{00}$, $K_3=K_{10}$, $K_5=K_{01}$, with
\begin{align}
K_{e_3e_5}=\int_0^\infty\!\dd\mu\,\mu\int_0^1\!\!\int_0^1\!\dd t_3\,\dd t_5\;
\frac{t_3^{e_3}\,t_5^{e_5}}{(1+\mu)^{\delta_{24}}(1+\mu t_3)^{\delta_{23}+\delta_{34}}(1+\mu t_5)^{\delta_{25}+\delta_{45}}(1+\mu t_3t_5)^{\delta_{35}}}\,.
\end{align}
The prefactor $x_{1j}^2$ replaces $\delta_{1j}$ by $\delta_{1j}+1$, and since $\Gamma(\delta_{1j}+1)=\delta_{1j}\Gamma(\delta_{1j})$, the reduced amplitude of $x_{1j}^2S_j$ is $\delta_{1j}K_j$, with a contour $-1<\mathrm{Re}(\delta_{1j})<0$ and all other real parts positive. There is no pole at $\delta_{1j}=0$ any more, so the pinch disappears. The four amplitudes add up to \eqref{app:MS},
\begin{align}\label{app:sumK}
(\delta_{12}+\delta_{14})K_{00}+\delta_{13}K_{10}+\delta_{15}K_{01}=M_S\,.
\end{align}
This is an identity between meromorphic functions. It does not mean that $M_S$ is the Mellin amplitude of $S$ after all, for two reasons. First, the four terms are integrated on four different contours, and they cannot be moved to a common one without crossing poles. On the contour $C_j$ of $x_{1j}^2S_j$, $\delta_{1j}$ has negative real part and the other three $\delta_{1k}$ have positive real part. Moving from $C_j$ to $C_k$ crosses the pole of $\Gamma(\delta_{1k})$ at $\delta_{1k}=0$, which is still present in the term $j$. Second, $S_8$ does not appear in \eqref{app:sumK}. The decomposition therefore gives
\begin{align}\label{app:Sfinal}
S_{1;23;45}=\sum_{j=2}^5\pi^4\int_{C_j}[\dd\delta]\;\delta_{1j}K_j\prod_{i<k}\Gamma(\delta_{ik})\,(x_{ik}^2)^{-\delta_{ik}}\;+\;S_8\,.
\end{align}
The last term is a genuine part of $S$ and cannot be dropped. It is not of the five-point form \eqref{eq:scalar correlator Mellin def} on a straight contour, since as a function of the cross-ratios that contain $x_1$ it is a constant, and a constant has no Mellin transform. It is a four-point function of $x_2,\dots,x_5$, built from the same two stars with positive weights, and it has its own straight contour in four-point Mellin variables. When $S$ is inserted in \eqref{eq:multi-point_Energy_Correlator_from_Mellin}, each $x_{1j}^2S_j$ therefore enters on its own contour, and $S_8$ enters separately, together with the prefactor that multiplies $S$ in the correlator. Whether the combinations in which these integrals appear in the correlator admit a common straight contour is left for future work.

\section{One-loop event shapes at the end points}\label{app:endPoints}
In section~\ref{sec:one-loop} the one-loop event shapes were derived in the interior of their physical regions: the two-detector function \eqref{F1result} for $0<z<1$, and the triple-scalar result \eqref{eq:OOO 1 loop from correlators final expression} away from coplanar configurations, $\mathbf z\neq0$. At the end points, $z=1$ and $\mathbf z=0$ respectively, these functions are not integrable and the event shapes are distributions. In this appendix we derive these distributions from the position-space correlator \eqref{eq:OOO 1-loop position space expression}. We first fix the contact term of the two-detector event shape, and then follow it through the Schwinger-parameter integral \eqref{shiftedFT} that relates two- and three-detectors event shapes at one loop.

\subsection{Two detectors}
The two-detector event shape is defined by the Fourier transform \eqref{eq:FTnoblue} which we write explicitly below
\begin{multline}
\int d^4x_0\;e^{iq\cdot x_0}\,\frac{2i\pi^5c_1\mathcal{R}}{(x_0\cdot n_1-i\epsilon)(x_0\cdot n_2-i\epsilon)}\left(\zeta_2-\text{Li}_2\!\left(\frac{\gamma_{12}-1}{\gamma_{12}}\right)\right)\\
=\frac{128\,i\pi^8c_1\mathcal{R}}{q^2\,(n_1\cdot n_2)}\,F^{(1)}(z_{12})\,,
\label{eq:ep_FT}
\end{multline}
where $F^{(1)}$ in the interior of the physical region is given by \eqref{F1result}, which we also recall below
\begin{equation}\label{F1Recall}
    F^{(1)}(z)=-\frac{z}{4}\frac{\log(1-z)}{1-z}.
\end{equation}
To see what happens at the end point $z_{12}=1$, we decompose the momentum along the two detector directions and the plane orthogonal to them,
\begin{equation}
q=\alpha\,n_1+\beta\,n_2+q_\perp\,,\qquad q_\perp\cdot n_1=q_\perp\cdot n_2=0\,,
\end{equation}
where $\alpha,\beta>0$ in the physical region and $q_\perp$ is spacelike, so that~\eqref{eq:zij} becomes
\begin{equation}
1-z_{12}=-\frac{q_\perp^2}{2\alpha\beta\,(n_1\cdot n_2)}\,.
\label{eq:ep_oneminusz}
\end{equation}
At fixed $\alpha$ and $\beta$, the back-to-back configuration $z_{12}=1$ is therefore the origin $q_\perp=0$ of a two-dimensional plane, and for functions of $z_{12}$ the measure on this plane is
\begin{equation}
    \int d^2q_\perp=2\pi\alpha\beta\,(n_1\cdot n_2)\int_0^1dz_{12}\,, 
\end{equation}
Thus, integrating the right-hand side of \eqref{eq:ep_FT} over $q_\perp$ amounts to integrating~\eqref{F1Recall} over $z_{12}$, which diverges at $z_{12}=1$. As a distribution, the event shape therefore takes the form
\begin{equation}
F^{(1)}(z)=-\frac z4\left[\frac{\log(1-z)}{1-z}\right]_+ +c\,\delta(1-z)\,,
\label{eq:ep_F1c}
\end{equation}
with the prescription
\begin{equation}
    \int_0^1dz\,[f(z)]_+\,g(z)=\int_0^1dz\,f(z)\,\big(g(z)-g(1)\big)
\end{equation}
so that, only the constant $c$ remains to be fixed. To find it we integrate both sides of \eqref{eq:ep_FT} over $q_\perp$ at fixed $\alpha$ and $\beta$. On the right-hand side the plus distribution integrates to zero and only the delta function term survives, so
\begin{equation}\label{appCRHS}
\int d^2q_\perp\;\frac{128\,i\pi^8c_1\mathcal{R}}{q^2\,(n_1\cdot n_2)}\,F^{(1)}(z_{12})=\frac{128\,i\pi^9c_1\mathcal{R}}{n_1\cdot n_2}\;c\,.
\end{equation}
On the left-hand side, the integral over $q_\perp$ sets to zero the components of $x_0$ orthogonal to $n_1$ and $n_2$, which gives $\gamma_{12}=1$, and the one-loop function reduces to the constant $\zeta_2-\text{Li}_2(0)=\zeta_2$. The left-hand side is therefore
\begin{align}
&\int d^2q_\perp\int d^4x_0\;e^{iq\cdot x_0}\,\frac{2i\pi^5c_1\mathcal{R}}{(x_0\cdot n_1-i\epsilon)(x_0\cdot n_2-i\epsilon)}\left(\zeta_2-\text{Li}_2\!\left(\frac{\gamma_{12}-1}{\gamma_{12}}\right)\right)\nonumber\\
&\qquad=2i\pi^5c_1\mathcal{R}\,\zeta_2\int d^2q_\perp\int d^4x_0\;\frac{e^{iq\cdot x_0}}{(x_0\cdot n_1-i\epsilon)(x_0\cdot n_2-i\epsilon)}\nonumber\\
&\qquad=-2i\pi^5c_1\mathcal{R}\,\zeta_2\,(2\pi)^4\int d^2q_\perp\int_0^\infty d\omega_1\,d\omega_2\;\delta^{(4)}(q-\omega_1n_1-\omega_2n_2)\nonumber\\
&\qquad=-\frac{32\,i\pi^9c_1\mathcal{R}\,\zeta_2}{n_1\cdot n_2}\,,\label{appCLHS}
\end{align}
where in the third line we used the Schwinger parametrisation \eqref{eq:Schwinger parametrisation def}, and in the last one $\delta^{(4)}(q-\omega_1n_1-\omega_2n_2)=\delta(\alpha-\omega_1)\,\delta(\beta-\omega_2)\,\delta^{(2)}(q_\perp)/(n_1\cdot n_2)$ to perform the integrals over the Schwinger parameters.

Comparing~\eqref{appCLHS} with~\eqref{appCRHS}, fixes the constant $c=-\zeta_2/4$ and results in
\begin{equation}
F^{(1)}(z)=-\frac z4\left[\frac{\log(1-z)}{1-z}\right]_+-\frac{\zeta_2}{4}\,\delta(1-z)\,,
\label{eq:ep_F1}
\end{equation}
the same one-loop two-detector event shape as in~\cite{Belitsky:2013bja}.

\subsection{Three detectors}
It is enough to follow the term depending on $\gamma_{12}$; the other two follow by relabelling the detectors. By \eqref{shiftedFT}, and as in \eqref{eq:G_0124 1-loop momentum space},
\begin{align}
\widetilde{\mathcal G}^{\,(1)}_{0124}(z_{ij})&=-\frac{8\,\pi^8q^2c_1\mathcal{R}}{(q\cdot n_1)(q\cdot n_2)(q\cdot n_3)}\,T_{12}\,,
\end{align}
where the remaining Schwinger integral $T_{12}$ of \eqref{eq:form of integral for 1 loop result} acts on the two-detector event shape,
\begin{align}
T_{12}&=4\int_0^1\frac{dt}{Q_{12}(t)}\,\frac{F^{(1)}\big(z_{12}(\tilde q)\big)}{z_{12}(\tilde q)}\,,
\label{eq:ep_tF}
\end{align}
where the shifted momentum and the polynomials of \eqref{eq:form of integral for 1 loop result} are recalled below
\begin{align}
    &\tilde q=q-\frac{q^2}{2(q\cdot n_3)}\,t\,n_3 \qquad \qquad
    Q_{12}(t)=(1-tz_{13})(1-tz_{23})\,,\\
    &\frac{P_{12}(t)}{Q_{12}(t)}=1-z_{12}(\tilde q) \qquad
    P_{12}(t)=Q_{12}(t)-z_{12}(1-t)=z_{13}z_{23}(t-\mathbf z_{12}^+)(t-\mathbf z_{12}^-)\,.
    \label{eq:ep_P}
\end{align}
Inserting the ordinary function \eqref{F1Recall} reproduces the interior result \eqref{eq:relation one-loop integrals and I_ij},
\begin{align}
T_{12}&=I_{12}\,.
\label{eq:ep_interior}
\end{align}
To extend this result to the end point, we use the distribution \eqref{eq:ep_F1} instead. The connection with the two-detector problem is immediate if we decompose the shifted momentum along the same two null directions,
\begin{align}
\tilde q&=\frac{\tilde q\cdot n_2}{n_1\cdot n_2}\,n_1
+\frac{\tilde q\cdot n_1}{n_1\cdot n_2}\,n_2+\tilde q_\perp\,,
\qquad \tilde q_\perp\cdot n_1=\tilde q_\perp\cdot n_2=0\,.
\label{eq:ep_shift}
\end{align}
Equation~\eqref{eq:ep_oneminusz} then gives
\begin{align}
1-z_{12}(\tilde q)
&=-\frac{(n_1\cdot n_2)\,\tilde q_\perp^{\,2}}{2(\tilde q\cdot n_1)(\tilde q\cdot n_2)}\nonumber\\
&=\frac{z_{13}z_{23}}{Q_{12}(t)}
\left[(t-\mathbf z_{12})^2+\frac{\mathbf z^2}{4z_{13}^2z_{23}^2}\right],
\label{eq:ep_complex}
\end{align}
where $\mathbf z_{12}=\operatorname{Re}\mathbf z_{12}^\pm$ is given in \eqref{eq:coplanar limit of z_ij^pm}.
Varying $t$ translates $\tilde q_\perp$ along the transverse projection of $n_3$; the component orthogonal to this line is proportional to $\mathbf z$. Thus the two-detector end point is reached only at a coplanar configuration, at
\begin{align}
\mathbf z&=0\,,\qquad t=\mathbf z_{12}\,,\qquad 0<\mathbf z_{12}<1\,.
\end{align}
These are precisely the configurations selected by the Born-level support factor $\hat\Theta(z_{ij})$.

Near such a configuration, we normalise the transverse plane using the value of $Q_{12}$ at the end point,
\begin{align}
w&=\sqrt{\frac{z_{13}z_{23}}{z_{12}(1-\mathbf z_{12})}}
\left(t-\mathbf z_{12}-\frac{i\,\mathbf z}{2z_{13}z_{23}}\right).
\label{eq:ep_w}
\end{align}
Then \eqref{eq:ep_complex} becomes $1-z_{12}(\tilde q)\simeq |w|^2$, and the two-detector distribution \eqref{eq:ep_F1} gives
\begin{align}
\frac{F^{(1)}\big(z_{12}(\tilde q)\big)}{z_{12}(\tilde q)}&\simeq-\frac14\left[\frac{\log|w|^2}{|w|^2}\right]_+-\frac{\zeta_2}{4}\,\delta\big(|w|^2\big)\,.
\label{eq:ep_2d}
\end{align}
Here and below, $\simeq$ retains the non-integrable and contact terms. The omitted locally integrable terms are supplied by the exact interior expression \eqref{eq:ep_interior}, which we restore at the end.

To perform the remaining Schwinger integral in \eqref{eq:ep_tF}, write $w=x+iy$, with
\begin{align}
x=\operatorname{Re}w
&=\sqrt{\frac{z_{13}z_{23}}{z_{12}(1-\mathbf z_{12})}}\,(t-\mathbf z_{12})\,,\\
y=\operatorname{Im}w
&=-\frac{\mathbf z}{2\sqrt{z_{12}z_{13}z_{23}(1-\mathbf z_{12})}}\,.
\end{align}
For a fixed detector configuration, $y$ is fixed, while varying $t$ varies $x$. Thus the Schwinger integral runs along a horizontal line in the $w$ plane, at a distance $|y|$ from the origin. Its result is a distribution in $y$, and hence in $\mathbf z$.

Since the end point lies inside the $t$ interval, the corresponding $x$ interval contains $x=0$. To extract the singular terms, we may extend this interval to the whole real line and replace $Q_{12}(t)$ by its value at the end point. These replacements affect only locally integrable terms. The change of variable then gives
\begin{align}\label{missingPref}
\frac{4\,dt}{Q_{12}(t)}
&\simeq\frac{4}{\sqrt{z_{12}z_{13}z_{23}(1-\mathbf z_{12})}}\,dx\,.
\end{align}
We first evaluate the integral over $x$ in the singular expression \eqref{eq:ep_2d}. The overall prefactor will be restored at the end, together with the locally integrable terms supplied by \eqref{eq:ep_interior}.

The plus prescription in \eqref{eq:ep_2d} subtracts the test function at $x=y=0$ inside the disk $x^2+y^2<1$. Integrating the right-hand side of \eqref{eq:ep_2d} over $x$ gives

\begin{align}
&-\frac14\int_{-\infty}^{\infty}dx\,
\left(\left[\frac{\log(x^2+y^2)}{x^2+y^2}\right]_+
+\zeta_2\,\delta(x^2+y^2)\right)\nonumber\\
&\qquad=-\frac\pi2\left(\left[\frac{\log(2|y|)}{|y|}\right]_+
+\zeta_2\,\delta(y)\right).
\label{eq:ep_proj}
\end{align}
The plus prescription on the right subtracts the test function at $y=0$ over $|y|<1/2$. The logarithmic term follows from
\begin{align}
\int_{-\infty}^{\infty}dx\;\frac{\log(x^2+y^2)}{x^2+y^2}
&=\frac{2\pi}{|y|}\log(2|y|)\,.
\end{align}
The explicit delta function in \eqref{eq:ep_2d} supplies half of the contact term in \eqref{eq:ep_proj}, using
\begin{align}
\int_{-\infty}^{\infty}dx\;\delta(x^2+y^2)&=\pi\,\delta(y)\,.
\end{align}
The other half comes from converting the subtraction over the disk in the $(x,y)$ plane to the subtraction over the interval in $y$. Indeed,
\begin{align}
\int\limits_{\substack{|w|<1\\|\mathrm{Im}\,w|>\eta}}d^2w\;\frac{\log|w|^2}{|w|^2}&=-2\pi\log^2(2\eta)-\pi\zeta_2+O(\eta)\,,
\end{align}
whereas integrating the projected logarithm over $\eta<|y|<1/2$ gives only the first term. Restoring the zero integral of the radial plus distribution over the unit disk supplies the remaining contact term in \eqref{eq:ep_proj}.

We now multiply \eqref{eq:ep_proj} by the prefactor~\eqref{missingPref} above and return to the original variables using \eqref{eq:ep_w}, evaluated at the end point,
\begin{align}
\frac{dt}{Q_{12}}&=\frac{dx}{\sqrt{z_{12}z_{13}z_{23}(1-\mathbf z_{12})}}\,,\qquad
2|y|=\frac{\sqrt{\mathbf{z}^2}}{\sqrt{z_{12}z_{13}z_{23}(1-\mathbf z_{12})}}\,,\\
\delta(y)&=2\sqrt{z_{12}z_{13}z_{23}(1-\mathbf z_{12})}\;\delta(\mathbf z)\,.
\end{align}
On the Born support, the logarithmic part of \eqref{eq:ep_proj} reproduces the singular behaviour of the interior result,
\begin{align}
I_{12}&=\frac{2\pi}{\sqrt{\mathbf z^2}}\,\log\frac{z_{12}z_{13}z_{23}(1-\mathbf z_{12})}{\mathbf z^2}+O(1)\,,
\label{eq:ep_sing}
\end{align}
which, summed over the three pairs, is the coplanar divergence of $2\mathcal A/\sqrt{\mathbf z^2}$ given in section~\ref{sec:one-loop}.
Outside the support of $\hat\Theta$, the interior expression has a finite coplanar limit. Restoring the locally integrable terms from \eqref{eq:ep_interior} gives the full distribution,
\begin{align}
T_{12}&=\left[I_{12}\right]_+-4\pi\zeta_2\,\hat\Theta(z_{ij})\,\delta(\mathbf z)\,.
\label{eq:ep_contact}
\end{align}
With the other local kinematic coordinates held fixed, the plus prescription
on the Born support acts on a smooth test function $\varphi$ as
\begin{equation}
\int d\mathbf z\,[I_{ij}]_+\,\varphi(\mathbf z)
=\int d\mathbf z\,\left[
I_{ij}\varphi(\mathbf z)
-\theta(\omega_{ij}-|\mathbf z|)\,
\frac{2\pi}{|\mathbf z|}\log\frac{\omega_{ij}^2}{\mathbf z^2}\,\varphi(0)
\right],
\end{equation}
where $\omega_{ij}^2=z_{12}z_{13}z_{23}(1-\mathbf z_{ij})$ is evaluated
at $\mathbf z=0$. Outside the Born support, the subtraction is absent.
Restoring the overall normalisation and adding the three detector pairs gives the complete one-loop event shape in terms of plus distributions,
\begin{align}
\langle \mathcal{O}(n_1) \mathcal{O}(n_2) \mathcal{O}(n_3) \rangle^{(1)}
&=\frac{3g^2}{128\pi^5}\frac{\langle S_1\rangle\langle S_2\rangle\langle S_3\rangle}{(q\cdot n_1)(q\cdot n_2)(q\cdot n_3)}\nonumber\\
&\quad\times\sum_{1\le i<j\le3}\Big(\left[I_{ij}\right]_+-4\pi\zeta_2\,\hat\Theta(z_{ij})\,\delta(\mathbf z)\Big)
\label{eq:ep_final_plus}
\end{align}
This is the result quoted in \eqref{FtotalPlusEnd}. Each plus prescription is the one defined above, whose subtraction region is
\begin{align}
\mathbf z^2<z_{12}z_{13}z_{23}(1-\mathbf z_{ij})\,.
\end{align}

Alternatively, we can also write \eqref{eq:ep_final_plus} without the plus symbol by introducing a small cutoff $\eta>0$ and keeping the ordinary expression only for $|\mathbf z|>\eta$. The delta-function term below cancels the divergence as this interval shrinks and includes the finite contact contribution. The full event shape then becomes
\begin{align}
&\langle \mathcal{O}(n_1) \mathcal{O}(n_2)  \mathcal{O}(n_3) \rangle^{(1)} = \frac{3 g^2}{128 \pi^5}\frac{\langle S_1 \rangle \langle S_2 \rangle \langle S_3 \rangle}{(q \cdot n_1)(q \cdot n_2)(q\cdot n_3)}\nonumber\\
&\times\lim_{\eta\to0}\sum_{1\le i<j\le3}\Bigg[\theta(|\mathbf z|-\eta)\,I_{ij} -\pi\left(4\zeta_2+\log^2\frac{\eta^2}{z_{12}z_{13}z_{23}(1-\mathbf z_{ij})}\right)\hat\Theta(z_{ij})\,\delta(\mathbf z)\Bigg],
\label{eq:ep_final}
\end{align}
The squared logarithm cancels the divergence of the first term as $\eta\to0$, while the term proportional to $4\zeta_2$ gives the finite contact contribution in \eqref{eq:ep_final_plus}. The limit is taken after integrating both terms together against a smooth function of the detector configuration.

\section{Scalar-scalar detector correlators at strong coupling}\label{app:scalar-scalar-strong}

In this appendix, we derive the expression \eqref{eq:scalar_scalar_result} for the two \textbf{20}' scalar detector correlations in an arbitrary $O_p$ state.
As in the case of three scalar detectors, our starting point for this computation is a Mellin amplitude. 

\subsection{Local correlator}
Correlators of four arbitrary single trace half-BPS operators in planar $\mathcal{N}=4$ at strong coupling have been bootstrapped in Refs.~\cite{Rastelli:2016nze,Rastelli:2017udc}.
For our purposes, we only require an expression for the correlation function
\begin{align}\label{eq:Gfree+H}
    \langle O_p O_2 O_2 O_p \rangle = G^{\text{free}} + d_{03}^{p-2} R H_p(u,v),
\end{align}
for which we follow the exposition of Appendix A and B of Ref.~\cite{Goncalves:2019znr}.
Here, $R$ is the function
\begin{align}
    R ={}&v \,d_{03}^2 d_{12}^2  + \frac{v}{u} d_{01}^2 d_{23}^2  + \frac{v^2}{u} \,d_{02}^2 d_{13}^2  + \frac{v}{u}(v -u -1 ) d_{03} d_{01} d_{23} d_{12} \nonumber\\
    &+\frac{v}{u}( 1- u-v) d_{03} d_{02} d_{13} d_{12}+ \frac{v}{u}(u-1-v)d_{01} d_{02} d_{13} d_{23} 
\end{align}
and we are using the propagators
\begin{align}
    d_{ij} = \frac{y_{ij}^2}{x_{ij}^2}.
\end{align}
In this expression, $u$ and $v$ are the cross-ratios
\begin{align}
    u = \frac{x_{03}^2 x_{12}^2}{x_{01}^2x_{23}^2} \qquad \text{and} \qquad v = \frac{x_{02}^2 x_{13}^2}{x_{01}^2x_{23}^2}   .
\end{align}
Imposing $d_{12} = 0$ i.e.~removing cross-talk reduces $R$ to a sum of three terms,
\begin{align}
    R = \frac{v}{u} d_{01}^2 d_{23}^2  + \frac{v^2}{u} \,d_{02}^2 d_{13}^2  + \frac{v}{u}(u-1-v)d_{01} d_{02} d_{13} d_{23} \,.
\end{align}
Furthermore imposing $y_{01}^2/y_{13}^2 = y_{02}^2/y_{23}^2 = \rho $ simplifies $R$ to
\begin{align}
     R = \rho^{-2} \frac{y_{01}^4y_{02}^4}{x_{03}^4x_{12}^4} u^2 \,. 
\end{align}
The function $H_p$ has the simple Mellin representation
\begin{align}\label{eq:Mellin_Hp}
    x_{03}^{-2p}x_{12}^{-4}H_p(u,v) = \int [d\delta] \widetilde{M}_p'(\delta_{ij}) (\delta_{01})_2(\delta_{23})_2 \prod_{0 \leq i<j \leq 3}\Gamma(\delta_{ij}) (x_{ij}^2)^{-\delta_{ij}}\,.
\end{align} 
Reference \cite{Goncalves:2023oyx} states\footnote{In Ref.~\cite{Goncalves:2023oyx} the result is stated as a function of two parameters $s$ and $t$ in terms of which  $\delta_{03} = p-\tfrac{s}{2}$, $\delta_{12}=2-\tfrac{s}{2}$, $\delta_{02}=\delta_{13}=\tfrac{p+2-t}{2}$, $\delta_{01}=\delta_{23}=\tfrac{s+t-p-2}{2}$.} the expression
\begin{align}
    \widetilde{M}_p'(\delta_{ij}) = \frac{c_p}{(p-\delta_{03}-\delta_{12})(2-\delta_{02}-\delta_{13})(-2-\delta_{01}-\delta_{23})}
\end{align}
with $c_p = 32$. 
In our conventions, we need to take
\begin{align}\label{eq:cp}
    c_p = 2 p \left( \frac{N_c}{8 \pi^2}\right)^{p+2} \cdot \frac{1}{N_c^2} \cdot \frac{16 p}{\Gamma(p-1)} .
\end{align}
The first factor in this expression accounts for the fact that we do not work with the unit normalised operators of Ref.~\cite{Goncalves:2023oyx}, but with the normalisation specified in section~\ref{sec:operator_normalisations} (see also footnote \ref{fn:mellin_strong_coupling}).
The second factor is the overall $N_c$ scaling of the connected correlator, which is suppressed in Ref.~\cite{Goncalves:2023oyx}.
The third factor reduces to the value $32$ stated in Ref.~\cite{Goncalves:2023oyx} for $p=2$.  For $p > 2$ we found that expression (B.9) of Ref.~\cite{Goncalves:2023oyx} is incompatible with factorisation into three-point functions and we replace the $p$ independent number $32$ by $\frac{16 p}{\Gamma(p-1)}$ in order to correct this deficiency.
See also Footnote \ref{fn:mellin_strong_coupling} for the analogous correction that we implemented in the case of the five-point Mellin amplitude.

Combining the $d_{03}^{p-2} R$ prefactor with the expression \eqref{eq:Mellin_Hp} for the function $H_p$, we conclude that, after imposing the strong cross talk condition,
\begin{align}
    \langle O_p(x_0) O_2(x_1) O_2(x_2) O_p(x_3) \rangle_{\text{conn}} = \int [d\delta] \widetilde{M}_p(\delta_{ij}) \prod_{0 \leq i<j \leq 3}\Gamma(\delta_{ij}) (x_{ij}^2)^{-\delta_{ij}}\,,
\end{align}
with
\begin{align}\label{eq:p22p_Mellin}
    \widetilde{M}_p(\delta_{ij}) = c_p \rho^{-2} y_{01}^4 y_{02}^4 y_{03}^{2p-4} \, \frac{(\delta_{03})_2(\delta_{12})_2}{(p-4-\delta_{03}-\delta_{12})(2-\delta_{02}-\delta_{13})(2-\delta_{01}-\delta_{23})}
\end{align}
and $c_p$ is given by eq.~\eqref{eq:cp}.
Relative to eq.~\eqref{eq:Mellin_Hp}, these expressions involve shifts $\delta_{03} \rightarrow \delta_{03} + 2$, $\delta_{12} \rightarrow \delta_{12} + 2$, $\delta_{01} \rightarrow \delta_{01} - 2$ and $\delta_{23} \rightarrow \delta_{23} - 2$ by which the factor of $u^2$ originating from $R$ is absorbed into the Mellin amplitude.

The expression given in eq.~\eqref{eq:p22p_Mellin} accounts for both the connected part
\begin{align}
    2p\left(\frac{N_c}{8\pi^2}\right)^{p+2}\frac{2p(p-1)}{N_c^2}\; d_{03}^{\,p-2}\, d_{01}\, d_{02}\, d_{13}\, d_{23}
\end{align}
of the free-field term $G^{\text{free}}$ in eq.~\eqref{eq:Gfree+H} and the contribution of $H_p$. In eq.~\eqref{eq:p22p_Mellin} the factor $(\delta_{12})_2$ cancels the pole of $\Gamma(\delta_{12})$ at $\delta_{12}=0$, but the amplitude's poles at $\delta_{13}=1$ and $\delta_{01}=1$ pinch the contour as $\delta_{12}\to0$. After the $b$-integration below, this appears as the pole of $\Gamma(\delta_{12})$ at $\delta_{12}=0$. The Mellin representation \eqref{eq:Mellin_Hp} of $H_p$ corresponds to $-1<\text{Re}(\delta_{12})<0$, whereas the $\Delta=2+2\epsilon$ prescription below places the contour to the right of $\delta_{12}=0$. The contribution of this singularity reproduces the free-field term.

\subsection{Detector correlator}

In terms of the two independent Mellin variables
\begin{align}
    a = \delta_{01} + \delta_{13} - 1 \qquad \text{and} \qquad b = \delta_{01} - \delta_{13},
\end{align}
the Mellin amplitude \eqref{eq:p22p_Mellin} reads
\begin{align}
    \widetilde{M}_p(a,b) = \langle S_1 \rangle \langle S_2 \rangle y_{03}^{2p} c_p \frac{(p-a)(p-1-a)(a-1)}{2(a-b-1)(a+b-1)}.
\end{align}
The relevant special case of eq.~\eqref{eq:multi-point_Energy_Correlator_from_Mellin} reads
\begin{align}\label{eq:strong_coupling_OO}
    \langle \mathcal{O}(n_1) \mathcal{O}(n_2) \rangle_q = \sigma_{\text{tot}}^{-1} \int \frac{da  db}{2(2\pi i )^2}  &\frac{\pi^2\Gamma(a)^2}{(q \cdot n_1) (q \cdot n_2)} \frac{2 \pi^3 (q^2/4)^{p-2}}{\Gamma(p+a-2)} \cdot \nonumber\\
    & \,_2F_1(a,a;p+a-2;z_{12}) \Gamma(1-a) z_{12}^{a-1} \widetilde{M}_p(a,b).
\end{align}
The integral contours run parallel to the imaginary axis and are most conveniently described by employing the $\Delta = 2 + 2\epsilon$ prescription that led to the contours \eqref{eq:contours} in the main text.
Concretely, we thus fix $\text{Re}(a)=1+\epsilon$ and $\text{Re}(b) = 0$.
The $b$-dependent part of the integral is then simply
\begin{align}
    \int\limits_{-i \infty}^{i \infty}\frac{db}{2\pi i}\,\frac{(a-1)}{(a-b-1)(a+b-1)}=\frac{1}{2}.
\end{align}
On the other hand, after performing the integral over $b$, the remaining integral over $a$ is 
\begin{align}
    \lim_{\epsilon\to0} \int\limits_{1+\epsilon - i \infty}^{1+\epsilon + i \infty} \frac{da}{2\pi i} &\frac{\Gamma(a)^2\,\Gamma(1+2\epsilon-a)}{\Gamma(p+a-2)}\,z_{12}^{\,a-1-2\epsilon}\,{}_2F_1(a,a;p+a-2;z_{12})\,(p-a)(p-1-a) \nonumber \\
    =& \frac{1}{p!} \left[ p(p-1)^2(p-2) + 2p(p-2)z_{12} + 4 z_{12}^2 \right]
\end{align}
Multiplying this result with all the additional $a$ and $b$-independent factors that appear in eq.~\eqref{eq:strong_coupling_OO} leads to 
\begin{align}\label{eq:strong_coupling_OO_result}
    \langle \mathcal{O}(n_1) \mathcal{O}(n_2) \rangle_q = \left(\prod\limits_{i=1}^2 \frac{\langle S_i \rangle}{4\pi (q \cdot n_i)} \right)\left[ p(p-1)^2(p-2) + 2p(p-2)z_{12} + 4 z_{12}^2 \right],
\end{align}
and thus the result \eqref{eq:scalar_scalar_result} that we set out to derive. 

As a consistency check, note that the special case where the source and the sink are \textbf{20}' operators as well i.e.~$p=2$ was treated in Ref.~\cite{Belitsky:2013xxa}. 
And indeed, for $p=2$ eq.~\eqref{eq:strong_coupling_OO_result} simplifies to
\begin{align}
    \langle \mathcal{O}(n_1) \mathcal{O}(n_2) \rangle_q = \frac{\langle S_1 \rangle \langle S_2 \rangle}{4 \pi^2 (q \cdot n_1)(q \cdot n_2)} z^2_{12} = \frac{4\langle S_1 \rangle \langle S_2 \rangle}{q^2 (n_1 \cdot n_2)} \frac{z^3_{12}}{8 \pi^2} .
\end{align}
Taking into account an extra factor of $2$ for each scalar detector due to the difference between our Definition \eqref{eq:scalar detector contracted S def} and the corresponding eq.~(20) of Ref.~\cite{Belitsky:2013xxa}, and plugging in $\langle S_i\rangle = 1/4$ reproduces eq.~(4.29) of Ref.~\cite{Belitsky:2013xxa}.

\section{Tensor structures in the detector limit}\label{ap: Spinning detector correlators}
In a CFT, like $\mathcal{N}=4$ SYM, correlation functions involving spinning operators can be decomposed into tensor structures allowed by conformal symmetry, multiplied by scalar functions of conformal cross-ratios \cite{Costa:2011mg}. In this appendix, we examine how these structures behave in the detector limit and determine which can contribute when the detector directions are separated. We use polarisation vectors $\xi_i$, with $\xi_i^2=0$, to encode symmetric traceless indices. For example, a spin-$J_i$ operator is written as
\begin{align}
O_{J_i}(x_i,\xi_i)
&=
\xi_i^{\mu_1}\cdots \xi_i^{\mu_{J_i}}
O_{\mu_1\cdots\mu_{J_i}}(x_i) .
\end{align}
In the parity-even sector, the correlation function with two or three tensor detectors and two scalars with dimension $\Delta_O$ representing the source/sink can then be written formally as \cite{Costa:2011mg}
\begin{align}\label{eq: HVcorrelator4}
&\langle O(x_0) O_{J_1}(x_1,\xi_1) O_{J_2}(x_2,\xi_2) O(x_3)\rangle = \sum_{\ell_{ij},n_{ij}}\mathcal{P}_{OO_{J_1}O_{J_2}O}\times\nonumber\\
&\times H_{12}^{\ell_{12}}V_{103}^{n_{10}}V_{123}^{n_{12}}V_{203}^{n_{20}}V_{213}^{n_{21}}\,f_{J_i,\ell_{ij},n_{ij}}(u,v),
\end{align}
and
\begin{align}\label{eq: HVcorrelator5}
&\langle O(x_0) O_{J_1}(x_1,\xi_1) O_{J_2}(x_2,\xi_2) O_{J_3}(x_3,\xi_3)  O(x_4)\rangle  = \sum_{\ell_{ij},n_{ij}}\mathcal{P}_{OO_{J_1}O_{J_2}O_{J_3}O}\times\nonumber\\
&\times H_{12}^{\ell_{12}}H_{13}^{\ell_{13}}H_{23}^{\ell_{23}} V_{104}^{n_{10}}V_{124}^{n_{12}}V_{134}^{n_{13}}V_{204}^{n_{20}}V_{214}^{n_{21}}V_{234}^{n_{23}} V_{304}^{n_{30}}V_{314}^{n_{31}}V_{324}^{n_{32}} \,\,f_{J_i,\ell_{ij},n_{ij}}(u_1,\dots, u_5) \, .
\end{align}
The prefactors are given by
\begin{align}
    \mathcal{P}_{OO_{J_1}O_{J_2}O}=\frac{\bigg(\frac{x_{01}^2}{x_{02}^2}\bigg)^{\frac{h_{J_2}-h_{J_1}}{2}}}{(x_{03}^2)^{\Delta_O}(x_{12}^2)^{\frac{h_{J_1}+h_{J_2}}{2}}}, \ \
    \mathcal{P}_{OO_{J_1}O_{J_2}O_{J_3}O}=\frac{\bigg(\frac{x_{01}^2}{x_{02}^2}\bigg)^{\frac{h_{J_2}-h_{J_1}}{2}} \bigg(\frac{x_{04}^2}{x_{03}^2x_{34}^2}\bigg)^{\frac{h_{J_3}}{2}} }{(x_{04}^2)^{\Delta_O}(x_{12}^2)^{\frac{h_{J_1}+h_{J_2}}{2}}}\,,\label{eq:prefactorSpinning5pt}
\end{align}
$V_{ijk}$ and $H_{ij}$ are the building blocks for correlation functions with spinning operators
\begin{align}
V_{ijk} = \frac{(\xi_{i}\cdot x_{ij})x_{ik}^2-(\xi_{i}\cdot x_{ik})x_{ij}^2}{x_{jk}^2}\,, \ \ \ \ H_{ij}  = (\xi_{i}\cdot x_{ij})(\xi_{j}\cdot x_{ij})- \frac{(\xi_i\cdot \xi_j) x_{ij}^2}{2}\,,\label{eq:tensorstructures}
\end{align}
and $h_{J_i} = \Delta_{J_i}+J_i$. The cross-ratios $u$ and $v$ were introduced in~\eqref{zzbar} identifying $(i,j,k,l)\to(0,1,2,3)$ while $u_1,\dots,u_5$ are defined in \eqref{eq: 5pt cross ratios}. Each $V_{ijk}$ carries one power of the polarisation $\xi_i$, while each $H_{ij}$ carries one power of $\xi_i$ and one power of $\xi_j$. Therefore, for a correlator with spinning operators of spins $J_i$, the allowed tensor structures are obtained by choosing non-negative integers $n_{ij}$ and $\ell_{ij}$ such that the total number of $\xi_i$ at each point equals $J_i$.

We now take the detector limit. A spin-$J$ detector is defined by \eqref{eq: spinning detector definition} with the exponent of $x_+$ being the twist $\tau\equiv \Delta_J-J$. While $n$ tells us where the detector is located on the celestial sphere, $\bar n$ is a conjugate null vector that projects the flux component measured by the detector. Thus, we can obtain the detector component by choosing $\xi^\mu_i=\bar n^\mu_i$.

Using the replacements in (\ref{eq: replacements detector detector}--\ref{eq:xjk+1}), we obtain the detector-limit rule
\begin{align}
 H_{ij} \rightarrow{}& \big(x_{i+}(n_i\cdot\bar n_i)-x_{j+} (n_j\cdot \bar{n}_i)\big) \big(x_{i+} (n_i\cdot \bar{n}_j)-x_{j+}(n_j\cdot \bar n_j)\big)\nonumber\\
 &+ x_{i+} x_{j+} (n_i\cdot n_j )(\bar{n}_i\cdot \bar{n}_j)\,,
 \end{align}
for the $H_{ij}$ structure with $i,j$ detectors and the rules for $V_{ijk}$
\begin{align}
    V_{ijk}\to \frac{2(n_i\cdot \bar n_i)x^2_{i+}n_i\cdot (x_k-x_j)}{-x^2_{jk}+i\epsilon x^0_{jk}}\ \ \ \ \ \textrm{for $i$ detector, $j$ sink and $k$ source}, \label{eq: Vijk 1} \\ 
    V_{ijk}\to -\frac{2(n_i\cdot \bar n_i)x^2_{i+}(n_i\cdot n_j)}{2n_j\cdot x_k-2(n_j\cdot \bar n_j)x_{j-}\pm i\epsilon}\ \ \ \ \ \textrm{for $i,j$ detector and $k$ source(+)/sink(-)}\, . \label{eq: Vijk 2}
\end{align}
To obtain a finite non-zero result, we must ensure that the overall $\prod_i x_{i+}$ factor coming from the correlation function in the detector limit cancels the $\prod_ix^\tau_{i+}$ in the detector operator definition \eqref{eq: spinning detector definition}. Otherwise, if a non-zero net power of $x_{i+}$ remains, we could have a divergence if the power is positive, or a term that does not contribute if the power is negative. To verify this, we must not forget to take into account the prefactors in (\ref{eq: HVcorrelator4}) and (\ref{eq: HVcorrelator5}) which scale generally as $\prod_i x_{i+}^{-h_i}$. Moreover, the cross-ratios $u_i$ have their leading $x_{i+}$ powers cancel and the functions $f_{J_i,\ell_{ij},n_{ij}}$ in (\ref{eq: HVcorrelator4}) and (\ref{eq: HVcorrelator5}) do not enter into this analysis.

At a detector point $i$, the detector definition in \eqref{eq: spinning detector definition} contributes a factor $x_{i+}^{\tau_i}$, while the conformal prefactor contributes $x_{i+}^{-h_i}$. Therefore the tensor structure must provide
\begin{align}
x_{i+}^{h_i-\tau_i}&=x_{i+}^{2J_i},
\end{align}
in order to give a finite non-zero contribution. This is precisely what is supplied by a product of $J_i$ structures $V_{ijk}$.

The situation is different for $H_{ij}$. Although $H_{ij}$ carries one spin unit at each of the detector points $i$ and $j$, it has total large-$x_+$ degree two. By contrast, a tensor structure with the same spin degree built from one $V$-structure at $i$ and one at $j$ scales as $x^2_{i+}x^2_{j+}$. Thus, structures containing $H_{ij}$ lose two powers in the detector limit. We conclude that only tensor structures made exclusively out of $V$-blocks can contribute at leading order.

We can go a bit further and analyse the $V_{ijk}$ structure with $i,j,k$ detectors. This structure does not appear in our basis used in (\ref{eq: HVcorrelator4}) and (\ref{eq: HVcorrelator5}) but it can appear with
\begin{align}\label{eq: changebasis}
    V_{ijk}=\frac{x^2_{ik}x^2_{jl}}{x^2_{jk}x^2_{il}}V_{ijl}-\frac{x^2_{ij}x^2_{kl}}{x^2_{jk}x^2_{il}}V_{ikl}.
\end{align} 
In the detector limit, the $\mathrm{O}(x^2_{i+})$ terms cancel between the two terms and structures containing at least one all-detector $V$-block do not contribute.

It is also useful to note that the same counting rules out divergences from individual tensor structures. Suppose that $p_i$ factors of $H$ are incident on detector point $i$. Since each such factor carries one spin unit at point $i$, the remaining $J_i-p_i$ spin units must be supplied by $V$-structures based at $i$. These $V$-structures contribute $x_{i+}^{2(J_i-p_i)}$. The incident $H$-structures can contribute at most $x_{i+}^{2p_i}$ at point $i$. Therefore the maximal scaling at point $i$ is
\begin{align}
x_{i+}^{2(J_i-p_i)}x_{i+}^{2p_i}
&=
x_{i+}^{2J_i},
\end{align}
which is precisely the scaling required for a finite detector limit and never exceeds it.

The preceding power counting applies to separated detector directions, $z_{ij}\neq 0$. The power counting need not be uniform as $z_{ij}\to0$. Structures that are suppressed at separated angles may contribute terms localised at coincident detectors.

\section{Extraction of the strong-coupling correlator with one stress tensor}\label{ap: Strong-coupling correlation functions with one spinning operator}

In this appendix, we compute the strong-coupling five-point correlator involving one stress tensor and four scalar $\mathbf{20'}$ operators. This is the correlator that enters the $\expval{\mathcal{E}\mathcal{O}\mathcal{O}}$ detector correlator calculation in the main text. Our starting point is the six-point Mellin amplitude of the $\mathbf{20'}$ scalar operators, determined up to an overall factor in \cite{Goncalves:2025jcg}. 

The calculation relies on taking the lightcone OPE in one pair of external operators, which isolates the leading twist-two contribution through the residue of the corresponding Mellin pole. At strong coupling, due to the decoupling of heavier operators, the relevant twist-two sector consists of three protected operators: the scalar $\mathbf{20'}$, the $R$-symmetry current $J_\mu$ and the stress tensor $T_{\mu\nu}$ \cite{Rastelli:2017udc}. Their individual contributions can be isolated by projecting the residue onto the corresponding $SU(4)$ representations. We then match the projected six-point residue to a general spinning five-point Mellin representation, thereby determining the Mellin amplitudes associated with its independent tensor structures.

The connected six-point function of $\mathbf{20'}$ operators admits a Mellin representation as in \eqref{eq:scalar correlator Mellin def}. It is convenient to express this correlator in terms of the nine independent six-point conformal cross-ratios $u_a$ and $U_b$\footnote{\label{footnote cross ratios}For a six-point function, we choose cross-ratios
\begin{align}\label{eq: 6pt cross ratios}
    u_1\equiv \frac{x^2_{12}x^2_{35}}{x^2_{13}x^2_{25}}, \quad u_{i+1}\equiv u_i\bigg|_{x_j\to x_{j+1}}, \quad U_1\equiv \frac{x^2_{13}x^2_{46}}{x^2_{14}x^2_{36}}, \quad U_{i+1}\equiv U_i\bigg|_{x_j\to x_{j+1}},
\end{align}
where the points are identified cyclically ($x_1=x_7$) and the set of nine conformal cross-ratios is $\{u_1,u_2,u_3,u_4,u_5,u_6,U_1,U_2,U_3\}$.
For a five-point function with points $x_0,\dots,x_4$, we use the following set of independent cross-ratios
\begin{align}\label{eq: 5pt cross ratios}
    u_1=\frac{x^2_{01}x^2_{24}}{x^2_{02}x^2_{14}},\,u_2=\frac{x^2_{03}x^2_{12}}{x^2_{02}x^2_{13}},\, u_3=\frac{x^2_{14}x^2_{23}}{x^2_{13}x^2_{24}},\,u_4=\frac{x^2_{02}x^2_{34}}{x^2_{03}x^2_{24}},\,u_5=\frac{x^2_{04}x^2_{13}}{x^2_{03}x^2_{14}}.
\end{align}}
\begin{align}\label{eq: 6point strong cross-ratios}
    \expval{O_2(x_1,Y_1)\cdots O_2(x_6,Y_6)}^{\textrm{strong}}=&\frac{1}{(x^2_{12}x^2_{34}x^2_{56})^2}\int[dj']M_6^{\textrm{strong}}(j'_{i},y_{ij})\prod^6_{a=1}u^{j'_a}_a\prod^3_{b=1}U^{j'_{b+6}}_b.
\end{align}
Here $j'_i$ are the nine independent Mellin variables resulting from solving the constraints \eqref{eq:Mellin variables constraints}
\begin{align}\label{eq: Mellin j'}
    j'_1&=2-\delta_{12}, \quad j'_2=-\delta_{23},\quad j'_3=2-\delta_{34}, \quad j'_4=-\delta_{45},\quad j'_5=2-\delta_{56},\quad j'_6=-\delta_{16},\nonumber\\
    \quad j'_7&=\delta_{23}-\delta_{45}-\delta_{46},\quad j'_8=\delta_{16}-\delta_{23}-\delta_{24},\quad j'_9=-\delta_{16}-\delta_{26}+\delta_{45}.
\end{align}
On the other hand, using the lightcone OPE \cite{Ferrara:1974,Antunes:2021kmm} we can write 
\begin{align}\label{eq: OPE strong6}
\begin{split}
    &\expval{O_2(x_1)\cdots O_2(x_6)}=\sum_J C_{O_2O_2O_J}\int^1_0 [dt]\frac{\expval{O_J(x_2+tx_{12},x_{21})O_2(x_3)\cdots O_2(x_6)}}{(x^2_{12})^\frac{2\Delta-\tau}{2}},
\end{split}
\end{align}
with
\begin{align}\label{eq: prefactor lightcone OPE}
    [dt]=\frac{\Gamma(\Delta_J+J)}{\Gamma^2(\frac{\Delta_J+J}{2})}(t(1-t))^{\frac{\Delta_J+J}{2}-1} dt,
\end{align}
and where we sum over $J=0,1,2$. Since the external operators have $\Delta=2$ and the exchanged operators have $\tau=2$, the singularity is $(x^2_{12})^{-1}$. In Mellin space, this lightcone singularity corresponds to a pole at $\delta_{12}=1$, which can be easily seen from \eqref{eq:scalar correlator Mellin def}. Therefore, to isolate this protected exchange we take the residue
\begin{align}\label{eq: Mellin residue}
    \underset{\delta_{12}\to 1}{\textrm{Res}}M_6^{\textrm{strong}}(\delta_{ij},y_{ij}),
\end{align}
which eliminates one Mellin variable from \eqref{eq:scalar correlator Mellin def}. Using the spinning structures introduced in  Appendix \ref{ap: Spinning detector correlators}, we can decompose the five-point function as
\begin{align}\label{eq: five point match}
    \expval{O_J(x_2+tx_{12},x_{21})O_2(x_3)\cdots O_2(x_6)}=\mathcal{P}_{O_2O_JO_2O_2O_2}\sum_{\substack{i_1,i_2\geq 0\\i_1+i_2\leq J}}V^{J-i_1-i_2}_{235}V^{i_1}_{245}V^{i_2}_{256}f^{i_1,i_2}_J(u_i),
\end{align}
with the prefactor \eqref{eq:prefactorSpinning5pt} and the five-point cross-ratios \eqref{eq: 5pt cross ratios}, both with $x_0\to x_6$ and $x_i\to x_{i+1}$. The number of independent $V$-structures is fixed by the spin of the exchanged operator. For $J=1$, there are three allowed structures while for $J=2$ that number is six. Each unknown function $f^{i_1,i_2}_J$ depends on the five-point cross-ratios and also admits a Mellin representation
\begin{align}\label{eq: f}
    f^{i_1,i_2}_J=\int [dj]M^{i_1,i_2}_{5,J}(j_1,\ldots ,j_5)\prod_{1\leq r\leq 5} u^{j_r}_r.
\end{align}

To match the five-point correlator appearing in the lightcone OPE to the residue of the six-point Mellin amplitude, both sides of equation \eqref{eq: OPE strong6} must first be expressed as monomials in the same set of independent six-point cross-ratios. This rewriting produces factors that are linear combinations of cross-ratios such as $((1-t)u_a+t\,U_b)^\beta$ which can be decomposed in terms of monomials as
\begin{align}\label{eq: extraMellin}
    ((1-t)u_a+t\, U_b)^\beta=\int[d\hat j]\frac{\Gamma(\hat j)\Gamma(-\beta-\hat j)(t \, U_b)^{\beta+\hat j}}{u^{\hat j}_a(1-t)^{\hat j}\Gamma(-\beta)}.
\end{align}
This introduces additional Mellin variables. After this step, the five-point lightcone expression depends on eight Mellin variables ($j_i,\hat j_i$), matching the number of independent variables in the residue of the six-point Mellin amplitude ($j'_i$). This rewriting reduces the $t$-integrals to the Euler beta function
\begin{align}\label{eq: t beta integration}
    \int^1_0 dt\, t^{a-1}(1-t)^{b-1}=\frac{\Gamma(a)\Gamma(b)}{\Gamma(a+b)}.
\end{align}
Moreover, we also obtain linear combinations such as $(A+B)^p$ where $A$ and $B$ are products of cross-ratios which can be dealt with using a binomial expansion
\begin{align}\label{eq: binom}
    (A+B)^p=\sum^p_{\ell=0} \binom{p}{\ell} A^{p-\ell}B^\ell.
\end{align}
Now both sides of the lightcone OPE \eqref{eq: OPE strong6} can be expressed as monomials in the same eight independent cross-ratios. Equating these powers with those obtained from the six-point Mellin representation gives 
\begin{align}\label{eq: Mellin system}
    &j_1=J -i_2 -\delta_{16}-\delta_{26}, \quad j_2=3+i_1+i_2-\delta_{45}-\delta_{46}-\delta_{56}, \quad j_3 =-\delta_{34}, \\ 
    &j_4=1+ i_1-\delta_{45}, \quad  j_5=1+i_2-\delta_{56}, \quad \hat j_1 =\ell_1+\delta_{23}, \quad \hat j_2=\ell_2+\delta_{16}, \quad \hat j_3=\ell_3+\delta_{24}\nonumber.
\end{align}

At this point the spacetime dependence of the two sides has been matched. What remains is to match the Mellin-space coefficients. Absorbing the OPE coefficient in \eqref{eq: OPE strong6} into the Mellin amplitudes, the matching can be written schematically as
\begin{align}
\begin{split}\label{eq: mathcing}
    \!\!\!\!\!\!\!\sum_{i_1,i_2}T_J^{i_1,i_2} (\tilde j_i;\delta_{16},\delta_{23},\delta_{24}) M^{i_1,i_2}_{5,J}(\tilde j_1-i_2,\tilde j_2+i_1+i_2,\tilde j_3,\tilde j_4+i_1,\tilde j_5+i_2)-\underset{\delta_{12}\to 1}{\textrm{Res}} M^{\textrm{strong}}_6\bigg|_{\mathcal{R}}=0.
\end{split}
\end{align}
Here, we defined 
\begin{align}\label{eq: delta jt map}
    \begin{split}
    \tilde j_1\equiv J-\delta_{16}-\delta_{26}, \quad \tilde j_2\equiv3- \delta_{45}-\delta_{46}-\delta_{56},\\ \quad \tilde j_3\equiv -\delta_{34},\quad \tilde j_4\equiv1-\delta_{45} ,\quad \tilde j_5\equiv 1-\delta_{56},
    \end{split}
\end{align}
and $T^{i_1,i_2}_J$ is given by
\begin{align}\label{eq: mathcing kernel}
    &T^{i_1,i_2}_{J}(\tilde j_i; \delta_{16},\delta_{23},\delta_{24})\equiv 2^{-J}\frac{\Gamma (2 J+2)}{\Gamma(J+1)^2}\sum_{\ell_1,\ell_2,\ell_3}B^{\ell_1,\ell_2,\ell_3}_{J,i_1,i_2}I^{\ell_1,\ell_2,\ell_3}_{J,i_1,i_2}\beta^{\ell_1,\ell_2,\ell_3}_{J,i_1,i_2}\,.
\end{align}
The Gamma-function ratio comes from the lightcone OPE measure defined in \eqref{eq: prefactor lightcone OPE} while $2^{-J}$ comes from the $J$ factors of $V_{ijk}$ blocks. The binomial factors from \eqref{eq: binom} are collected in
\begin{align}
        B^{\ell_1,\ell_2,\ell_3}_{J,i_1,i_2}\equiv (-1)^{\ell_1+\ell_2+\ell_3}\binom{J-i_1-i_2}{\ell_1}\binom{i_2}{\ell_2}\binom{i_1}{\ell_3}\,.
\end{align}
The Gamma factors from the identity \eqref{eq: extraMellin} are combined in
\begin{align}
\begin{split}
    I^{\ell_1,\ell_2,\ell_3}_{J,i_1,i_2}\equiv &\frac{\Gamma(\ell_1+\delta_{23})\Gamma(J-i_1-i_2-\ell_1-\tilde j_2-\delta_{23}+2)}{\Gamma(J-i_1-i_2-\tilde j_2+2)}\times\\
    &\times\frac{\Gamma(\ell_2+\delta_{16})\Gamma(J+i_2-\ell_2-\tilde j_1-\delta_{16})}{\Gamma(J+i_2-\tilde j_1)}\times\\
    &\times\frac{\Gamma(\ell_3+\delta_{24})\Gamma(i_1-\ell_3+\tilde j_2+\tilde j_3-\tilde j_5-\delta_{24})}{\Gamma(i_1+\tilde j_2+\tilde j_3-\tilde j_5)}\,,
\end{split}
\end{align}
while the Gamma factors in \eqref{eq: t beta integration} are gathered in
\begin{align}
    \beta^{\ell_1,\ell_2,\ell_3}_{J,i_1,i_2}\equiv \frac{\Gamma(A)\Gamma(B)}{\Gamma(A+B)},
\end{align}
with
\begin{align}
    A&\equiv 1-i_2-\ell_1+\ell_2-\ell_3+\tilde j_1+\delta_{16}-\delta_{23}-\delta_{24},\\
    B&\equiv i_2+\ell_1-\ell_2+\ell_3-\tilde j_3+\tilde j_5-\delta_{16}+\delta_{23}+\delta_{24}-1.
\end{align}
Three Mellin variables remain since they are associated with the extra variables from (\ref{eq: extraMellin}). They are not part of the unknown five-point Mellin amplitude, but instead sit in the matching kernel $T^{i_1,i_2}_J$.  

Before proceeding to solve the matching equation \eqref{eq: mathcing} there is still another aspect we have to take into account. The six-point residue at $\delta_{12}=1$ contains simultaneously the contributions of the protected operators exchanged in the $(12)$ channel. Following \cite{Goncalves:2025jcg,Goncalves:2014rfa}, these contributions can be separated by acting with the quadratic $SO(6)\simeq SU(4)$ Casimir on the $R$-symmetry polynomials and decomposing them into the different representation sectors. The notation $\big|_{\mathcal R}$ in \eqref{eq: mathcing} denotes this projection onto the exchanged $R$-symmetry representation. The factorisation residue still contains the $R$-symmetry structures of the left three-point function which must be removed. Since the stress tensor is an $R$-symmetry singlet, the $R$-symmetry structure is simply $y^4_{12}$.\footnote{For a scalar or current exchange, the exchanged representation is non-singlet and its internal $R$-symmetry indices are contracted between the two lower-point functions. Recovering the right correlator then requires inverse gluing rather than ordinary division; see Appendix A.4 of \cite{Goncalves:2023oyx}.}

The six-point residue is reduced to the $R$-symmetry structure appropriate to the desired exchanged operator. Since the matching equation \eqref{eq: mathcing} must hold for arbitrary values of the remaining Mellin variables, we expand in them and require each coefficient to match separately. Solving the system, we obtain the Mellin amplitudes associated with the different tensor structures identified by $(i_1,i_2)$. They are given in the ancillary file \texttt{Mellin\_fivepts.m}. 

In \eqref{eq: mathcing}, these amplitudes are evaluated at the shifted arguments
\begin{align}
    (\tilde j_1-i_2,\tilde j_2+i_1+i_2,\tilde j_3,\tilde j_4 +i_1, \tilde j_5+i_2).
\end{align}
For the detector calculation of section~\ref{sec: EOO strong coupling}, it is convenient to absorb these shifts into a common set of Mellin variables,
\begin{align}
    \nu_1&\equiv J-i_2-\delta_{16}-\delta_{26}, \ \ 
    \nu_2\equiv 3+i_1+i_2-\delta_{45}-\delta_{46}-\delta_{56}, \ \
    \nu_3\equiv -\delta_{34},\label{eq: new variables}\\\nonumber
    \nu_4&\equiv 1+i_1-\delta_{45}, \ \ 
    \nu_5\equiv 1+i_2-\delta_{56}.\nonumber
\end{align}
Renaming the points back, $x_6\to x_0$ and $x_i\to x_{i-1}$, and keeping in mind the Wightman ordering required for detector correlators, the final strong-coupling correlation function may be expressed as
\begin{align}\label{OOJOOO strong}
&\left\langle O_2(x_0,Y_0)O_J(x_1,\xi_1)O_2(x_2,Y_2)O_2(x_3,Y_3)O_2(x_4,Y_4)\right\rangle^{(\textrm{strong})}
\nonumber\\
&\qquad \propto\mathcal P_{O_2O_JO_2O_2O_2}
\sum_{\substack{i_1,i_2\geq 0\\ i_1+i_2\leq J}}(-1)^{i_2}
V_{104}^{i_2}V_{124}^{J-i_1-i_2}
V_{134}^{i_1}\int[d \,\nu_i]\, M^{i_1,i_2}_{5,J}(\nu_i)
\prod_{r=1}^{5}u_r^{\nu_r}.
\end{align}
The sign $(-1)^{i_2}$ comes from $V_{140}=-V_{104}$, and the proportionality constant is the overall factor of the six-point Mellin amplitude, which is not fixed in \cite{Goncalves:2025jcg}.

For the energy-scalar-scalar correlator, each Mellin variable is integrated along a line parallel to the imaginary axis, with real part inherited from the six-point Mellin representation after imposing the factorisation pole $\textrm{Re}\, \delta_{12}=1$. The real parts satisfy \eqref{eq:Mellin variables constraints} and are positive, so as to separate the poles of the $\Gamma(\delta_{ij})$ factors. A convenient choice is
\begin{align}
\begin{gathered}
    \textrm{Re}\,\delta_{13}=\textrm{Re}\,\delta_{23}=\textrm{Re}\,\delta_{14}=\textrm{Re}\,\delta_{24}=\frac{1}{4}-\frac{\epsilon}{2}, \\
    \textrm{Re}\,\delta_{15}=\textrm{Re}\,\delta_{25}=\frac{1}{4}+\epsilon, \qquad \textrm{Re}\,\delta_{16}=\textrm{Re}\,\delta_{26}=\frac{1}{4},\\
    \textrm{Re}\,\delta_{34}=\textrm{Re}\,\delta_{35}=\textrm{Re}\,\delta_{45}=\frac{1}{2}, \\
    \textrm{Re}\,\delta_{36}=\textrm{Re}\,\delta_{46}=\frac{1}{2}+\epsilon, \qquad \textrm{Re}\,\delta_{56}=\frac{1}{2}-2\epsilon,
\end{gathered}
\end{align}
with $0< \epsilon< \frac{1}{4}$ to keep contours away from the pole hyperplanes. Substituting these values into \eqref{eq: new variables} gives, for $J=2$,
\begin{equation}
\begin{split}\label{eq: Mellin contour choice}
     \textrm{Re}\,\nu_1=\frac{3}{2}-i_2, \quad  \textrm{Re}\,\nu_2=\frac{3}{2}+i_1+i_2+\epsilon,\\
     \textrm{Re}\,\nu_3=-\frac{1}{2}, \quad   \textrm{Re}\,\nu_4=\frac{1}{2}+i_1,\quad     \textrm{Re}\,\nu_5=\frac{1}{2}+i_2+2\epsilon.
\end{split}
\end{equation}
These contours lie in the same chamber as the original six-point contour and can be used for all six stress-tensor structures. For $\Delta=2$ the chamber of \eqref{eq:Mellin_constraints}, where the detector--source and detector--sink variables have real part larger than one, contains no straight contour. The two chambers may differ by pole contributions; we assume, as the factorised form of \eqref{eq: EOO result} suggests, that these only change the overall constant, which is fixed by the sum rule \eqref{eq: non trivial test}.

The condition \eqref{eq: asymptotic restriction} ensures the required decay at large $\nu_4$ and the contour may be closed to either side. The resulting residue sum must be simplified before determining the $\nu_1$ poles, since apparent poles of the individual $\nu_4$ residues may cancel. The $\nu_1$ integration is then performed and, denoting the resulting function by $\mathcal{R}_{i_1,i_2}$, we write
\begin{align}
    \expval{\mathcal{E}\mathcal{O}\mathcal{O}}^{(\rm strong)}=\sum_{\substack{i_1,i_2\geq 0\\ i_1+i_2\leq J}}\int [d\, \nu_2][d\, \nu_3][d\, \nu_5]\mathcal K'_{2,i_1,i_2}(\nu_2,\nu_3,\nu_5;z_{ij})\mathcal{R}_{i_1,i_2}(\nu_2,\nu_3,\nu_5).
\end{align}
The remaining Mellin integrals are evaluated by residue summation. Expanding the $F_3$ function allows the resulting sums to be evaluated using finite binomial identities and, for $i_2\neq0$, auxiliary Euler integrals that produce Appell functions. These non-polynomial terms cancel upon summing all six tensor structures.

\section{Amplitudes for triple scalar detector correlations} \label{app:amplitudes for triple detectors correlators at weak coupling}

Here we will compute the amplitudes and associated differential cross sections needed for the triple scalar detector correlator considered in the main text. Up to one-loop we shall have a single state contributing at each order in the coupling, namely $| sss \rangle$ (three scalars) at Born level and $| s s s g \rangle$ (three scalars and a gluon) at one loop, seeing as scalar detectors are blind to anything that is not a scalar. Otherwise, we would also have to consider the state $| s s \lambda \lambda \rangle$ (two scalars and two gluinos) at order $g^2$ and others at higher orders.

\subsection{Three particle final states}\label{app:three_particle_final}

\begin{figure}[t]
    \centering
    \includegraphics[scale=1]{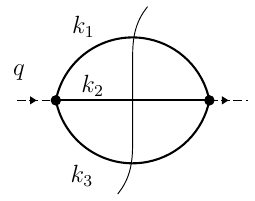}
    \caption{Feynman diagram of the Born level contribution to $\sigma_\text{tot}$. The vertical line represents a unitarity cut. Because quantum corrections cancel each other this gives the total cross section.}
    \label{fig:Feynman diagram for total cross section}
\end{figure}

Let us first compute the amplitude at tree level. To lowest order in $g$, the operator $O_3$ creates three scalars such that the corresponding amplitude is
\begin{align} \label{eq:M_O3->sss}
    \mathcal{M}_{O_3 \rightarrow sss} = \langle s(k_1) s(k_2) s(k_3) | O_3 (0,Y) | 0 \rangle \, .
\end{align}
We start by pointing out that the generators $T^a$ satisfy the following identity
\begin{align} \label{eq:trace of three SU(N) generators}
    \text{Tr} \left[ T^m T^n T^q \right] = \frac{1}{4} \left( d^{m n q} + i \, f^{m n q} \right) \, , 
\end{align}
where $d^{m n q}$ and $f^{m n q}$ are the totally symmetric and antisymmetric structure constants, respectively. Using the above identity we can rewrite $O_3$ as 
\begin{align}
    O_3(x,Y) & = \frac{1}{4} Y^I \, Y^J \, Y^K \, \Phi^{I m} \, \Phi^{J n} \, \Phi^{K q} \left( d^{m n q} + i f^{m n q} \right) \nonumber \\
    & = \frac{1}{4} Y^I \, Y^J \, Y^K \, \Phi^{I m} \, \Phi^{J n} \, \Phi^{K q} \, d^{m n q} \, ,
\end{align}
where the second term vanishes because we are contracting $f^{m n q}$ with a totally symmetric object in the colour indices. Each of the scalar fields can be expanded as
\begin{align}
    \Phi^{I}_{m} (x) = \int \frac{d^3 p}{(2 \pi)^3 (2 p^0)} \, \left( a^{I}_{m}(p) \, e^{- i p \cdot x} + a^{I \, \dagger}_{m}(p) \, e^{i p \cdot x} \right) \, , 
\end{align}
where the ladder operators satisfy the usual commutation relations
\begin{align} \label{eq:ladder commutation relation app}
    \left[a^{I}_m (p), a^{J \, \dagger }_n (k) \right] = (2\pi)^3 \, 2 p^0 \, \delta^{(3)}(\vec{p} - \vec{k}) \delta^{I J} \delta_{m n} \, .
\end{align}
As a result, the state created by $O_3$ acting on the vacuum can be written as 
\begin{align} \label{eq: O3 on vacuum in terms of ladder integrals}
    O_3(0,Y) | 0 \rangle = \frac{1}{4}  Y^I Y^J Y^K \, d^{mnq} \int \frac{d^3 p_1 \, d^3 p_2 \, d^3 p_3}{(2 \pi)^9 \, 8 p_1^0 \, p_2^0 \, p_3^0} \, a^{I \, \dagger}_m (p_1) \, a^{J \, \dagger}_n (p_2) \, a^{K \, \dagger}_q (p_3) | 0 \rangle \, ,
\end{align}
where the remaining terms vanish because $Y^2 = 0$ and $d^{m m n}=0$. Moreover,
\begin{align} \label{eq:three scalars bra by ladders}
    \langle s_{r_1}^{L_1}(k_1) s_{r_2}^{L_2}(k_2) s_{r_3}^{L_3}(k_3)| = \langle 0 | a_{r_1}^{L_1}(k_1) a_{r_2}^{L_2}(k_2) a_{r_3}^{L_3}(k_3) \, .
\end{align}
Combining (\ref{eq: O3 on vacuum in terms of ladder integrals}) and (\ref{eq:three scalars bra by ladders}) we get
\begin{align}
    \mathcal{M}_{O_3 \rightarrow sss} = &\frac{1}{4} Y^I Y^J Y^K \, d^{mnq}  \int \frac{d^3 p_1 \, d^3 p_2 \, d^3 p_3}{(2 \pi)^9 \, 8 p_1^0 \, p_2^0 \, p_3^0} \times \nonumber \\
    &\times \langle 0 | a^{L_1}_{r_1}(k_1) a^{L_2}_{r_2}(k_2) a^{L_3}_{r_3}(k_3) a^{I \, \dagger}_m  (p_1) \, a^{J \, \dagger}_n (p_2) \, a^{K \, \dagger}_q (p_3) | 0 \rangle \, ,
\end{align}
which after performing all Wick contractions gives $3!=6$ terms that can easily be integrated over the momenta. Knowing that the factor $Y^I Y^J Y^K \, d^{mnq}$ is symmetric in all indices, each term is identical after relabelling and we thus get
\begin{align} \label{eq:M_O3->sss final expression}
    \mathcal{M}_{O_3 \rightarrow sss} = \frac{1}{4} \cdot 3! \, d^{r_1 r_2 r_3} \, Y^{L_1} Y^{L_2} Y^{L_3} = \frac{3}{2} \, d^{r_1 r_2 r_3} \, Y^{L_1} Y^{L_2} Y^{L_3} \, .
\end{align}
Finally, to obtain the associated differential cross section we take the modulus squared and sum over colour and $SO(6)$ indices
\begin{align} \label{eq:sigma_0 final expression}
    \sigma_0 = | \mathcal{M}_{O_3 \rightarrow sss}|^2 &= \frac{1}{3 !} \left( \frac{3}{2} \, d^{r_1 r_2 r_3} \, Y^{L_1} Y^{L_2} Y^{L_3} \right) \left( \frac{3}{2} \, d^{r_1 r_2 r_3} \, \overline{Y}^{L_1} \overline{Y}^{L_2} \overline{Y}^{L_3} \right) \nonumber \\
    &= \frac{3}{8} \left( Y \cdot \overline{Y} \right)^3 \frac{(N_c^2 - 1)(N_c^2 - 4)}{N_c} \, ,
\end{align}
where we have used
\begin{align} \label{eq:symmetric structure constants identity}
    d^{m n q} \, d^{m n q} = \frac{(N_c^2 - 1)(N_c^2 - 4)}{N_c} \, .
\end{align}
In addition we have included a factor of $1/3!$ to account for identical particles. Indeed, when computing the squared amplitude and summing over the several indices and polarisations we shall always keep track of symmetry factors,
\begin{align}
    |\mathcal{M}_{O_3 \rightarrow X}|^2 \equiv \frac{1}{S_X} \sum_{\text{colours}, \, SO(6), \, \text{pol}} |\langle X| O_3(0,Y)|0 \rangle |^2 \, ,
\end{align}
where $X$ is a given final state and $S_X$ the associated symmetry factor. Equipped with $\sigma_0$ we can now compute the total cross section $\sigma_\text{tot}$, which is necessary for the normalisation of our observables. By the same arguments of \cite{Belitsky:2013bja} we can write
\begin{align} \label{eq:sigma_tot relation to two pt function}
    \sigma_{\text{tot}} = \int d^4 x e^{i q \cdot x} \langle 0 | O_3(x,\overline{Y}) O_3(0,Y) | 0 \rangle \, .
\end{align}
Since the two point function of $O_3$ is protected from quantum corrections, the total cross section is given only by the Born level term, implying
\begin{align} \label{eq:sigma_tot relation to sigma_0}
    \sigma_{\text{tot}} = \int d\text{LIPS}_3 \, | \mathcal{M}_{O_3 \rightarrow sss}|^2 = \sigma_0   \int d\text{LIPS}_3 \, .
\end{align}
In other words it only receives a contribution from the Feynman diagram in figure \ref{fig:Feynman diagram for total cross section}.
Performing the integrations over the phase space of three massless particles yields
\begin{align} \label{eq:sigma_tot final expression}
    \sigma_\text{tot} = \sigma_0 \frac{q^2}{256 \pi^3} = \frac{3 \, q^2}{2048 \pi^3} \frac{(N_c^2 - 1)(N_c^2 - 4)}{N_c}\left( Y \cdot \overline{Y} \right)^3 \, .
\end{align}

\subsection{Four particle final states}
\begin{figure}[H]
    \centering
    \includegraphics[scale = 0.9]{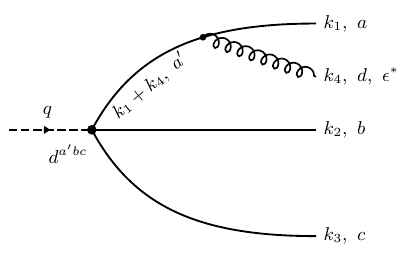}
    \caption{Type of Feynman diagrams contributing to $\mathcal{M}_{O_3 \rightarrow sssg}$ at first order in $g$.}
    \label{fig:M_O_sssg_emission_leg1}
\end{figure}

\begin{figure}[H]
    \centering
    \includegraphics[scale=1]{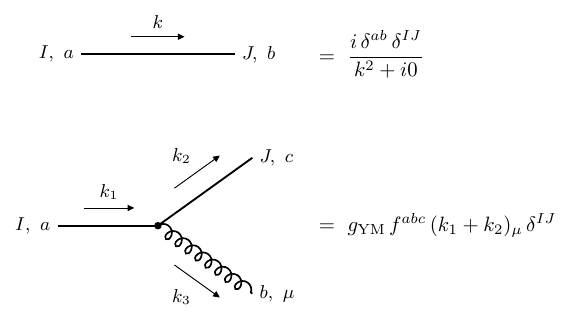}
    \caption{Feynman rules for $\mathcal{M}_{O_3 \rightarrow sssg}$ at first order.}
    \label{fig:Feynman rules gluon case}
\end{figure}

We now move on to consider final states involving four particles, which as mentioned before comprehends only one case for the observable studied here: $sssg$. To first order in the coupling the only diagrams contributing to $\mathcal{M}_{O_3 \rightarrow sssg}$ are the ones of the type depicted in figure  \ref{fig:M_O_sssg_emission_leg1}, with a single gluon emitted from one of the scalar legs.
Besides the colour indices and the momenta labels, $\epsilon^\mu$ refers to the polarisation of the gluon and we stress that the intermediate scalar in the cubic vertex is off-shell, whereas all other lines refer to on-shell particles. Equipped with the Feynman rules in figure \ref{fig:Feynman rules gluon case}
we can write an expression for the contribution of the diagram in figure \ref{fig:M_O_sssg_emission_leg1},
\begin{align} \label{eq:M_O_sssg_emission_leg1 expression}
    \mathcal{M}_{O_3 \rightarrow sssg}^{\text{leg} 1} &= g_{\text{YM}} f^{a' d a}\left[ (2k_1+k_4)\cdot \epsilon^* \right] \, \frac{i}{(k_1 + k_4)^2} \, d^{a' b c} \widetilde{\mathcal{M}}_{O_3 \rightarrow sss} \nonumber \\
    & = - g_{\text{YM}} \, \frac{k_1 \cdot \epsilon^*}{k_1 \cdot k_4} \, C_1 \, \widetilde{\mathcal{M}}_{O_3 \rightarrow sss} \, ,
\end{align}
where we have used the on-shell condition $k_i^2 = 0$ of the final states and the transversality of the gluon $k_4 \cdot \epsilon^* = 0$. Notice also that we have multiplied by the tree level result $\mathcal{M}_{O_3 \rightarrow sss} = \widetilde{\mathcal{M}}_{O_3 \rightarrow sss} \, d^{a' b c}$ (see (\ref{eq:M_O3->sss final expression})) coming from the left vertex where $O_3$ creates two on-shell and one off-shell scalars. For simplicity, we have defined $C_1 = i f^{a d a'} \, d^{a' b c}$, with the indices omitted. In addition to this amplitude, we have two more identical ones where the gluon is emitted from the other two legs. The result is similar to (\ref{eq:M_O_sssg_emission_leg1 expression}) with $k_1$ replaced by $k_{2,3}$ and with coefficients $C_2 = i f^{b d b'} d^{a b' c}$ and $C_3 = i f^{c d c'} d^{a b c'}$. Putting everything together we get
\begin{align} \label{eq:M_o3_sssg expression}
    \mathcal{M}_{O_3 \rightarrow sssg} &= - g_{\text{YM}} \, \widetilde{\mathcal{M}}_{O_3 \rightarrow sss} \left( C_1 \frac{k_1 \cdot \epsilon^*}{k_1 \cdot k_4} + C_2 \frac{k_2 \cdot \epsilon^*}{k_2 \cdot k_4} + C_3 \frac{k_3 \cdot \epsilon^*}{k_3 \cdot k_4} \right) \\
    & \nonumber = - g_{\text{YM}} \mathcal{M}_{O_3 \rightarrow sssg}^\mu \, \epsilon_\mu^*   \, \, .
\end{align}
Importantly, the coefficients $C_i$ satisfy $C_1 + C_2 + C_3 = 0$ because the structure constants obey the identity
\begin{align} \label{eq:identity f's and d's}
    f^{a d a'} d^{a' b c} + f^{b d b'} d^{a b' c} + f^{c d c'} d^{a b c'} = 0 \, ,
\end{align}
which is the statement that $d^{abc}$ is an invariant tensor of $SU(N_c$). Moreover, if we replace $\epsilon^*$ by $k_4$ we obtain the Ward identity $\mathcal{M}_{O_3 \rightarrow sssg}^\mu  \, k_{4 \mu}= 0$. 

Taking the squared modulus, summing over polarisations and colours and taking the symmetry factor into account yields
\begin{align} \label{eq:squared M_O3_sssg expression 1}
    |\mathcal{M}_{O_3 \rightarrow sssg}|^2 = - 2 g_{\text{YM}}^2  |\widetilde{\mathcal{M}}_{O_3 \rightarrow sss}|^2 \frac{1}{3!} \sum_{i < j} \left( C_i \cdot C_j^* \right) \frac{k_i \cdot k_j}{(k_i \cdot k_4)(k_j \cdot k_4)} \, .
\end{align}
In computing the above expression we have made use of the identity
\begin{align} \label{eq:sum polarisations identity}
    \sum_{h = \pm} \epsilon_\mu^* (k_4,h) \epsilon_\nu (k_4,h) = - g_{\mu \nu} + \frac{k_{4 \mu} v_\nu  + v_\mu k_{4 \nu}}{k_4 \cdot v} \, ,
\end{align}
where $v^\mu$ is an arbitrary auxiliary null vector, together with the fact that the second term of the right hand side vanishes due to the Ward identity when we contract both sides by $\mathcal{M}_{O_3 \rightarrow sssg}^{\mu} \mathcal{M}_{O_3 \rightarrow sssg}^{\nu *}$,
\begin{align} \label{eq: sum polarisations contracted with amplitudes}
    \sum_{h = \pm} \epsilon_\mu^* (k_4,h) \epsilon_\nu (k_4,h) \mathcal{M}_{O_3 \rightarrow sssg}^{\mu} \mathcal{M}_{O_3 \rightarrow sssg}^{\nu *} = - \mathcal{M}_{O_3 \rightarrow sssg} \cdot \mathcal{M}_{O_3 \rightarrow sssg}^*  \, .
\end{align}
Additionally, the diagonal terms, with $i=j$, vanish due to the on-shell condition $k_i^2 = 0$. These correspond to the diagrams of type (b) shown in figure \ref{fig:OOO one loop cut diagrams}, while the surviving off-diagonal terms correspond to the diagrams of type (a). Finally, in order to determine the value of $C_i \cdot C_j^*$ we start by computing $C_i \cdot C_i^*$. For $i=1$ we have
\begin{align} \label{eq:C1 squared expression}
    C_1 \cdot C_1^* = f^{a d a'} f^{a d a''} d^{a' b c} d^{a'' b c} = \left( N_c^2 - 1 \right)(N_c^2 - 4) \, ,
\end{align}
where we have used 
\begin{align} \label{eq:identity antisymmetric structure constants}
    f^{a b c} f^{a b d} = N_c \, \delta^{c d} \, , 
\end{align}
and (\ref{eq:symmetric structure constants identity}). The same result is valid for $C_2 \cdot C_2^*$ and $C_3 \cdot C_3^*$. Because $\sum_i C_i = 0$ it is also true that
\begin{align} \label{eq:sum C_i squared}
    0 = |C_1 + C_2 + C_3|^2 = \sum_i C_i \cdot C_i^* + 2 (C_1 \cdot C_2^* + C_2 \cdot C_3^* + C_3 \cdot C_1^*) \, ,
\end{align}
where in the second equality we used the fact that $C_i \cdot C_j^* = C_j \cdot C_i^*$ since the structure constants are real. However, the three terms $C_i \cdot C_j^*$ inside the parentheses are all equal since we can obtain one from another by a relabelling of indices. Indeed, $C_1 \cdot C_2^* = f^{a d a'} d^{a' b c} f^{b d b'} d^{a b' c}$ can be transformed into $C_2 \cdot C_3^* = f^{b d b'} d^{a b' c} f^{c d c'} d^{a b c'}$ by cyclically renaming $(a,b,c) \rightarrow (b,c,a)$ together with $a' \rightarrow b'$, $b' \rightarrow c'$ and using the symmetric property of $d^{abc}$ (a similar argument gives $C_3 \cdot C_1^*$). Hence, using (\ref{eq:C1 squared expression}) we obtain
\begin{align} \label{eq:C_i C_j* value}
    C_i \cdot C_j^* = - \frac{1}{2} \left( N_c^2 - 1 \right) \left( N_c^2 - 4 \right) \qquad (i \neq j) \, .
\end{align}
Expressing the results in terms of the Mandelstam invariants $s_{ij}=(k_i + k_j)^2$,
\begin{align}
    \frac{k_i \cdot k_j}{(k_i \cdot k_4)(k_j \cdot k_4)} = \frac{2 s_{ij}}{s_{i4} s_{j4}} \, ,
\end{align}
and using $|\widetilde{\mathcal{M}}_{O_3 \rightarrow sss}|^2 = \frac{9}{4} (Y \cdot \overline{Y})^3 $ finally yields
\begin{align} \label{eq:squared M_O3_sssg expression 2}
    |\mathcal{M}_{O_3 \rightarrow sssg}|^2 &= \frac{3}{4} g_{\text{YM}}^2 (Y \cdot \overline{Y})^3 \left( N_c^2 - 1 \right) \left( N_c^2 - 4 \right) \left[ \frac{s_{12}}{s_{14} s_{24}} + \frac{s_{13}}{s_{14} s_{34}} + \frac{s_{23}}{s_{24} s_{34}} \right] \\
    & = 2 g^2 \sigma_0 \sum_{i < j} \frac{s_{ij}}{s_{i4} s_{j4}} \, ,  \nonumber
\end{align}
where we used the 't Hooft coupling definition \eqref{eq:c1 def}.

\section{Phase space integrals } \label{app:phase space integrals}
In this appendix we compute the phase space integrals of section~\ref{sec:triple detector correlators from amplitudes}, where the triple scalar detector correlator is obtained from amplitudes.
The same integrals appear in the correlation function computation of section~\ref{sec:weak}, where the Schwinger parameters of the Fourier transform play the role of the energies of the detected particles.
The two sets of integrals coincide, see eqs.~\eqref{eq:OOO Born level correlator integral} and~\eqref{eq:triple scalar detector correlator at Born level formula 3} at Born level and eq.~\eqref{eq:relation one-loop integrals and I_ij} at one loop.

\subsection{Born level integrals}
At Born level, the triple scalar detector correlator is given by (\ref{eq:OOO Born level formula}). Inserting the explicit formula for $|\mathcal{M}_{O_3 \rightarrow sss}|^2$, written in (\ref{eq:sigma_0 final expression}), and using (\ref{eq:sigma_tot final expression}) gives in the rest frame
\begin{align} \label{eq:triple scalar detector correlator at Born level formula 2}
    \langle \mathcal{O}(n_1) \mathcal{O}(n_2) \mathcal{O}(n_3) \rangle^{(0)} & =  \frac{192 \pi^3}{q_0^2}\langle S_1 \rangle \langle S_2 \rangle \langle S_3 \rangle \int d\text{LIPS}_3 \prod_{i=1}^3 \frac{ \delta^{(2)}\left(\Omega_{\vec{k}_{i}} - \Omega_{\vec{n}_i}  \right)}{k_i^0} \, .
\end{align}
The integrals over $k_i^0$ can be easily done because of the $\delta_+(k_i^2)$ factors inside the integration measure,
\begin{align} \label{eq:integral in k^0}
    \int dk_i^0 \frac{\delta(k_i^2) \theta(k_i^0)}{k_i^0} = \int dk_i^0\frac{\delta(k_i^0 - |\vec{k}_i|)}{2 \left( k_i^0\right)^2} = \frac{1}{2 |\vec{k}_i|^2} \, . 
\end{align}
Using $d^3 k_i = |\vec{k}_i|^2 d|\vec{k}_i| d^2 \Omega_{\vec{k}_i}$, it is easy to see that the factors of $|\vec{k}_i|^2$ cancel. Next, the solid angle Dirac delta distributions force each particle direction to be parallel to the corresponding detector, i.e. $\vec{k}_i = \omega_i \vec{n}_i$, where $\omega_i = |\vec{k}_i|$. Performing the solid angle integrals and setting $k_i^0 = |\vec{k}_i|$ in the remaining delta function we are then left with
\begin{align} \label{eq:triple scalar detector correlator at Born level formula 3}
    \langle \mathcal{O}(n_1) \mathcal{O}(n_2) \mathcal{O}(n_3) \rangle^{(0)} =  \frac{192 \pi^3}{q_0^2} \frac{\langle S_1 \rangle \langle S_2 \rangle \langle S_3 \rangle}{(2\pi)^5 \cdot 8} & \int_0^\infty d\omega_1 d\omega_2 d\omega_3 \,  \delta^{(4)}(q - \sum_{i=1}^{3} \omega_i n_i) \, ,
\end{align}
where the $1/(2\pi)^5$ came from $d\text{LIPS}_3$ and the $1/8$ came from (\ref{eq:integral in k^0}) for each particle. To compute the final integrals over the $\omega_i$ variables we introduce a new vector $m$ normalised as $\epsilon_{\mu \nu \rho \sigma} m^{\mu} n_1^{\nu} n_2^{\rho} n_3^{\sigma} = 1$. For non-collinear configurations of the detectors, $\{n_1,n_2,n_3,m\}$ provides a different basis of $\mathbb{R}^{1,3}$ such that we can write $q$ in terms of its components as
\begin{align} \label{eq:expansion of q in new basis}
    q = a \, n_1 + b \, n_2 + c \, n_3 + d \, m \, ,
\end{align}
where $a$, $b$, $c$ and $d$ are constants. In particular, contracting (\ref{eq:expansion of q in new basis}) with $\epsilon_{\mu \nu \rho \sigma} n_1^{\nu} n_2^{\rho} n_3^{\sigma}$ allows us to determine $d = \epsilon_{\mu \nu \rho \sigma} q^{\mu} n_1^{\nu} n_2^{\rho} n_3^{\sigma} \equiv \epsilon(q,n_1,n_2,n_3)$. If we now insert (\ref{eq:expansion of q in new basis}) in the delta function of (\ref{eq:triple scalar detector correlator at Born level formula 3}) and note that this change of components in the new basis has unit Jacobian factor $|\text{det}(n_1,n_2,n_3,m)| = |\epsilon(m,n_1,n_2,n_3)|=1$, we can write
\begin{align} \label{eq:change of basis for dirac function}
    \delta^{(4)}(q - \sum_{i=1}^3 \omega_i \, n_i) = \delta(\omega_1 - a) \delta(\omega_2 - b) \delta(\omega_3 - c) \delta(\epsilon(q,n_1,n_2,n_3)) \, .
\end{align}
It follows that the three integrations over $\omega_i$ are trivial and produce 
\begin{align} \label{eq:delta function triple omega integral}
    \int_0^\infty d\omega_1 d\omega_2 d\omega_3 \,  \delta^{(4)}(q - \sum_{i=1}^{3} \omega_i n_i)  = \theta(a) \theta(b) \theta(c) \delta(\epsilon(q,n_1,n_2,n_3)) \, ,
\end{align}
where the Heaviside thetas appear because of the integration domain of the $\omega_i$ variables. By contracting (\ref{eq:expansion of q in new basis}) with $n_1$, $n_2$, $n_3$ respectively, we can determine $a$, $b$, $c$, which on the support of the delta function read
\begin{align}
    &a = \frac{q^2}{4 (q \cdot n_1)} \frac{z_{12} + z_{13} - z_{23}}{z_{12} z_{13}} \, , \quad
    b = \frac{q^2}{4 (q \cdot n_2)} \frac{z_{12} + z_{23} - z_{13}}{z_{12} z_{23}} \, , \\
    & \hspace{2.7cm} c = \frac{q^2}{4 (q \cdot n_3)} \frac{z_{13} + z_{23} - z_{12}}{z_{13} z_{23}}  \nonumber \, ,
\end{align}
where we have used (\ref{eq:zij}) to relate $n_i \cdot n_j$ with $z_{ij}$. We can thus recognise the product of these three Heaviside functions as (\ref{Theta}). Putting everything together yields the covariant expression (\ref{eq:OOO Born level expression covariant way}) that reduces to (\ref{eq:OOO Born level expression rest frame}) in the rest frame $q = (q^0,\vec{0})$ if we use
\begin{align} \label{eq:delta function on rest frame}
    \delta(\epsilon(q,n_1,n_2,n_3)) \xrightarrow[\;\text{rest frame}\;]{} \delta(q^0 \, \vec{n}_1 \cdot (\vec{n}_2 \times \vec{n}_3)) = \frac{1}{q^0} \delta(\vec{n}_1 \cdot (\vec{n}_2 \times \vec{n}_3)) \, .
\end{align}

\subsection{One-loop integrals}
To compute the one-loop contribution of $\langle \mathcal{O}(n_1) \mathcal{O}(n_2) \mathcal{O}(n_3) \rangle$ we start by inserting the explicit expression of $|\mathcal{M}_{O_3 \rightarrow sssg}|^2$, given in \eqref{eq:squared M_O3_sssg expression 2}, into (\ref{eq:OOO one loop formula 1}) to obtain in the rest frame
\begin{align}
    \langle \mathcal{O}(n_1) \mathcal{O}(n_2) \mathcal{O}(n_3) \rangle^{(1)} = \frac{384 \pi^3 g^2}{q_0^2} \langle S_1 \rangle \langle S_2 \rangle  \langle S_3 \rangle \int & d\text{LIPS}_4 \, \prod_{i=1}^3 \frac{ \delta^{(2)}\left(\Omega_{\vec{k}_{i}} - \Omega_{\vec{n}_i}  \right)}{k_i^0} \times \nonumber \\
    &\times \sum_{1 \le i < j \le 3} \frac{s_{ij}}{s_{i4} s_{j4}} \, . \label{eq:OOO one loop formula 2}
\end{align}
Similarly to the Born level, we can perform the $k_i^0$ integrals for the scalars, with $i=1,2,3$ (the gluon momentum is denoted by $k_4$), resulting in the cancellation of all the $k_i^0$ factors. Then, the solid angle integrals over $\Omega_{\vec{k}_i}$ fix the directions of the scalars $\vec{k}_i = \omega_i \vec{n}_i$. The integral over the gluon momentum $k_4$ can easily be done due to the momentum conservation delta distribution
\begin{align} \label{eq:gluon momentum integral}
    \int d^4 k_4 \, \delta_{+}(k_4^2) \delta^{(4)} \left(q - \sum_{i=1}^4 k_i \right) =   \delta_+ \left( k_4^2 \right) \Big|_{k_4 = q-k_1-k_2-k_3} \, .
\end{align}
Putting everything together,
\begin{align} \label{eq:OOO one loop formula 3}
    \langle \mathcal{O}(n_1) \mathcal{O}(n_2) \mathcal{O}(n_3) \rangle^{(1)} = \frac{3 g^2}{16 \pi^5 q_0^2} \langle S_1 \rangle \langle S_2 \rangle  \langle S_3 \rangle \int d^3 \omega \,  \delta_+ (k_4^2) \, \sum_{1 \le i < j \le 3} \frac{s_{i j}}{s_{i 4} s_{j 4}} \, ,
\end{align}
where $d^3 \omega = d\omega_1 d\omega_2 d\omega_3$ and $k_4 = q - k_1 - k_2 - k_3$, which allows us to write
\begin{align}
    & s_{i j} = 2 \omega_i \omega_j \, n_i \cdot n_j \,\, , \quad s_{i 4} = 2 \omega_i q_0 - \sum_{j \neq i} s_{i j} \, , \quad k_4^2 = q_0^2 - 2 q_0 \sum_i \omega_i + \sum_{i < j} s_{i j} \, .
\end{align}
We now introduce dimensionless variables $\eta_i = 2 k_i^0 /q_0$, satisfying $\eta_1 + \eta_2 + \eta_3 + \eta_4 = 2$ and $0 \le \eta_i \le 1$. For the scalars  $\eta_i = 2 \omega_i /q_0$. Expressed in these variables, we have for $i,j \in \text{scalars}$,
\begin{align}
    &s_{i j} = q_0^2 \, \eta_{i} \, \eta_{j} z_{i j} \, , \quad s_{i 4} = q_0^2 \eta_i a_i(\eta) \,\, ,\qquad \text{with} \,\,\,a_i(\eta) \equiv 1 - \sum_{j \neq i} z_{i j} \eta_{j} \, , \\
    &k_4^2 = q_0^2 f(\eta) \, , \,\, \text{with} \,\,\, f(\eta) \equiv 1 - \sum_{i=1}^{3} \eta_{i} + \sum_{1 \le i < j \le 3} z_{i j} \eta_{i} \eta_{j} \, , \quad k_4^0 = \frac{q_0}{2} \left( 2 - \sum_{i=1}^{3} \eta_i \right) \, ,
\end{align}
and the one loop contribution is given as
\begin{align}
    \langle \mathcal{O}(n_1) \mathcal{O}(n_2) \mathcal{O}(n_3) \rangle^{(1)} =  \frac{3 g^2}{128 \pi^5 q_0^3} \langle S_1 \rangle \langle S_2 \rangle  \langle S_3 \rangle \sum_{1 \le i < j \le 3} I_{i j}  \, ,\label{eq:OOO one loop formula 4} 
\end{align}
where we defined
\begin{align}
    I_{i j} = \int_0^1 d^3 \eta \, \delta\left( f(\eta) \right) \theta\left( 2-\sum_{\ell=1}^3 \eta_\ell \right)  \frac{z_{i j}}{a_i(\eta) \, a_{j}(\eta)} \, . \label{eq:I_ij integrals def}
\end{align}

To evaluate this integral we single out the energy fraction of the third scalar, $t \equiv \eta_k$ with $k \neq i,j$, and use the delta function to eliminate one of the other two, say $\eta_j$. Since $\partial f/\partial \eta_j = -a_j(\eta)$, this produces the Jacobian $1/|a_j(\eta)|$, with $a_j(\eta) = 1 - t\, z_{jk} - z_{ij}\, \eta_i$. Due to the Heaviside function and the requirement that $\eta_j \geq 0$, the integration domain of $\eta_i$ is $0 \le \eta_i \le (1-t)/(1 - t\, z_{ik})$, where $a_j(\eta) > 0$. In this domain all three energy fractions automatically satisfy the upper bound $\eta_\ell \le 1$ of the original integral. Moreover, on the support of the delta distribution, the product $a_i(\eta)\,a_j(\eta)$ depends only on $t$, namely $a_i(\eta)\, a_j(\eta) = P_{ij}(t)$, with $P_{ij}$ and $Q_{ij}$ the polynomials of eq. \eqref{eq:form of integral for 1 loop result}, and the remaining integral over $\eta_i$ is elementary,
\begin{align} \label{eq:I_ij reduction}
    I_{ij} = \int_0^1 dt \, \frac{z_{ij}}{P_{ij}(t)} \int_0^{\frac{1-t}{1-t\, z_{ik}}}
    \frac{d\eta_i}{1 - t\, z_{jk} - z_{ij}\, \eta_i}
        = \int_0^1 dt \, \frac{\log\left( \frac{Q_{ij}}{P_{ij}} \right)}{P_{ij}}  = T_{ij} \, .
\end{align}
This is the relation \eqref{eq:relation one-loop integrals and I_ij} with the integrals $T_{ij}$ found in the correlation function computation. To perform the last integral we change variables from $t$ to an angle $u$ through
\begin{align} \label{eq:change of variables t to u}
    t = \frac{2\, (1-z_{ij}) \sin u}{\sqrt{\mathbf{z}^2}\, \cos u + (z_{ik}+z_{jk}-z_{ij}) \sin u} \, ,
\end{align}
where $\mathbf{z}^2$ was defined in \eqref{eq:z bold squared}. With \eqref{eq:change of variables t to u}, the range $0 \le t \le 1$ is mapped to $0 \le u \le E/2$, with $E$ given in \eqref{eq:spherical excess def} below, and $dt/P_{ij} = 2\, du/\sqrt{\mathbf{z}^2}$. Moreover, the ratio of the polynomials is given by
\begin{align} \label{eq:P over Q in terms of u}
    \frac{P_{ij}}{Q_{ij}} = \frac{(1-z_{ij})\, \sin\phi_i\, \sin\phi_j}{\sin(\phi_i-u)\, \sin(\phi_j-u)} \, ,
\end{align}
with the variables $\phi_i$ and $E$ defined through 
\begin{align} \label{eq:spherical angles def}
    &\cos \phi_i = \frac{z_{i j} + z_{i k} - z_{j k} - 2 z_{i j} z_{i k}}{2 \sqrt{z_{i j} z_{i k}(1-z_{i j})(1-z_{i k})} } \, , \quad \sin \phi_i = \frac{\sqrt{\mathbf{z}^2}}{2 \sqrt{z_{i j} z_{i k}(1-z_{i j})(1-z_{i k})}} \, , \\
    & \hspace{3.9cm} \tan\left( \frac{E}{2}\right) = \frac{\sqrt{\mathbf{z}^2}}{2-z_{12}-z_{13}-z_{23}} \, , \label{eq:spherical excess def}
\end{align}
where $0 < \phi_i < \pi$ and $0<E<2\pi$. The variables $\phi_i$ can be interpreted as the inner angles of the spherical triangle defined by the vectors $\vec{n}_i$ on the celestial sphere while the variable $E$, referred to as the spherical excess, gives the area of that same triangle. They are related to each other by
\begin{align} \label{eq:relation E and phi's}
    E = \phi_1 + \phi_2 + \phi_3 - \pi \, .
\end{align}
With this change of variable, \eqref{eq:I_ij reduction} becomes
\begin{align} \label{eq:I_ij intermediate expression}
    I_{ij} = \frac{2}{\sqrt{\mathbf{z}^2}} \left\{ \int_0^{E/2} du \left[ \log \sin(\phi_i - u) + \log \sin(\phi_j - u) \right] - \frac{E}{2} \log \left[ (1 - z_{ij}) \sin \phi_i \sin \phi_j \right] \right\} \, , 
\end{align}
where the integration over the $u$ independent term has already been performed. To compute the remaining integrals over $u$ we use $\log \sin(\phi - u) = \log [2 \sin(\phi - u)] - \log 2$. In this way, the two $-\log 2$ terms integrate to $-E \, \log 2$ combined, while the other two terms are of the type
\begin{align} \label{eq:log sin integral}
    \int_0^{E/2} du \, \log \left[ 2 \sin(\phi - u) \right] = \tfrac12 \left[ \text{Cl}_2(2\phi - E) - \text{Cl}_2(2\phi) \right] \, ,
\end{align}
with $\text{Cl}_2$ the Clausen function,
\begin{align} \label{eq:Clausen function def}
    \text{Cl}_2 (\phi) = - \int_0^\phi d\theta \log \left[ 2 \sin \left(\frac{\theta}{2} \right) \right]  = \text{Im} \, \text{Li}_2 \left( e^{i \phi} \right) \, .
\end{align}
Putting everything together, we thus find that the $I_{ij}$ integrals are given in closed form by
\begin{align} \label{eq:I alpha beta expression}
    I_{i j} = \frac{1}{\sqrt{\mathbf{z}^2}} \left\{ \sum_{\ell = i, j} \left[ \text{Cl}_2(2 \phi_\ell - E) -   \text{Cl}_2(2 \phi_\ell)\right] - E \log \left[ 4(1-z_{i j}) \sin(\phi_i) \sin (\phi_j) \right] \right\} \, .
\end{align}
Summing \eqref{eq:I alpha beta expression} over the three pairs as in \eqref{eq:OOO one loop formula 4}, leads to
\begin{align} \label{eq:relation sum I_ij and curly A}
    \sum_{1 \le i<j \le 3} I_{ij} = \frac{2\, \mathcal{A}}{\sqrt{\mathbf{z}^2}} \, ,
\end{align}
with $\mathcal{A}$ defined in \eqref{eq:curly A def}. Inserting this in
\eqref{eq:OOO one loop formula 4} gives the one loop result \eqref{eq:OOO one loop final expression}.

\bibliographystyle{utphys2}
\bibliography{EEEC_from_correlation_functions_bibliography}

\end{document}